\documentclass[11pt,letterpaper]{article}
\usepackage[letterpaper,left=1.015in,right=1.025in,top=1.07in,bottom=1.062in,includefoot,footskip=19.35pt]{geometry}
\usepackage{amsmath,amsthm,amssymb,booktabs,array,xcolor}
\usepackage{needspace}
\usepackage{tikz}
\definecolor{navy}{HTML}{18394F}
\definecolor{teal}{HTML}{116A69}
\usepackage[colorlinks=true,linkcolor=navy,citecolor=teal,urlcolor=teal]{hyperref}
\hypersetup{pdftitle={Near-Minimum Cuts and Minimum Cuts in Weighted Graphs: Structure and Deterministic Linear-Time Algorithms},pdfauthor={Mu-Xia Sun}}
\hypersetup{bookmarksdepth=2,bookmarksopen=true,bookmarksopenlevel=0}
\newtheorem{theorem}{Theorem}[section]
\newtheorem{lemma}[theorem]{Lemma}
\newtheorem{proposition}[theorem]{Proposition}
\newtheorem{corollary}[theorem]{Corollary}
\newtheorem*{reweighting}{Corollary}
\newtheorem{claim}[theorem]{Claim}
\theoremstyle{definition}
\newtheorem*{definition}{Definition}
\numberwithin{equation}{section}
\newcommand{\cut}{\partial}
\newcommand{\PP}{\mathbb P}
\makeatletter
\renewcommand*{\l@section}[2]{%
  \addpenalty{-\@highpenalty}\vskip .14em \@plus .06em
  \begingroup\bfseries \@dottedtocline{1}{0em}{1.65em}{#1}{#2}\endgroup}
\let\l@appendixgroup\l@section
\renewcommand*{\l@subsection}{\@dottedtocline{2}{1.65em}{2.25em}}
\newcommand*{\toclevel@appendixgroup}{0}
\newcommand*{\AppendixEntries}{%
  \setcounter{tocdepth}{1}%
  \renewcommand*{\l@section}{\@dottedtocline{1}{1.65em}{2.25em}}}
\makeatother
\newcommand{\appendixentry}[2]{%
  \par\def\entrykey{#1}\def\entrytitle{#2}}
\newcommand{\prooflocation}[1]{{\phantomsection\label{from:#1}\ref{#1}}}
\newcommand{\entrynumber}{%
  \refstepcounter{subsection}\label{\entrykey}%
  \addcontentsline{toc}{subsection}{\protect\numberline{\thesubsection}\entrytitle}%
  \hyperref[from:\entrykey]{\textnormal{\bfseries\thesubsection}}\quad}
\newcommand{\eps}{\varepsilon}
\newcommand{\E}{\mathbb E}

\newcommand{\F}{\mathcal F}
\hypersetup{pageanchor=false}

\begin{document}
\begin{titlepage}
\centering
\vspace*{.32in}
{\Large\bfseries Near-Minimum Cuts and Minimum Cuts in Weighted Graphs:\\[5pt]
Structure and Deterministic Linear-Time Algorithms\par}
\vspace{.30in}
{\large Mu-Xia Sun\textsuperscript{1,2}\par}
\vspace{.40em}
{\normalsize \textsuperscript{1}Beijing Huairou Laboratory\par
\textsuperscript{2}Tsinghua University\par}
\vspace{.34em}
{\normalsize\href{mailto:sunmuxia@bise.hrl.ac.cn}{\texttt{sunmuxia@bise.hrl.ac.cn}}\par}
\vspace{.26in}
\begin{minipage}{.92\linewidth}
\begin{center}\large\bfseries Abstract\end{center}

\setlength{\parindent}{1.3em}
\noindent
The classical cactus theorem implies that the vertices of a weighted
undirected graph can be arranged on a circle so that each side of
every minimum cut forms an arc. A single circular order may no
longer suffice even for cuts arbitrarily close to the minimum.
We show that four circular orders suffice for near-minimum cuts,
with each such cut dividing the circle into two arcs in at least
one of the four orders. Moreover, we can choose these orders so
that entire families of related cuts share a common order. This
stronger structural property allows us to recover cuts lost under
contraction.

Our approach to constructing and searching circular orders yields
deterministic linear-time algorithms for three classical cut problems.
\mbox{\textbf{(i) Global minimum cuts.}} We find a global minimum cut and
construct a labeled cactus representing all minimum cuts in linear
time. \mbox{\textbf{(ii) Minimum 2-respecting cuts.}} When cuts are required
to cross at most two edges of a given tree, a single cactus may no
longer suffice. In linear time, we find a minimum cut under this
constraint and represent all optimal cuts by a constant number of
labeled cacti. In both (i) and (ii), our linear-time algorithms
also count the distinct cuts in the represented family and build
an index. Given any two vertices, the index reports in constant time
how many of these cuts separate them. \mbox{\textbf{(iii) Vertex partitions.}}
We compute in linear time both the partition induced by all
near-minimum cuts and the Kawarabayashi--Thorup partition induced
by the nontrivial ones. This improves on a randomized near-linear-time
algorithm for a narrower range of cut weights. For either partition,
we can identify a separating cut in constant time for any two
vertices in \mbox{different classes}.

The linear-time bounds for all three problems hold in two models
of computation. For real edge weights, we assume that addition,
subtraction and comparison take constant time. For binary integers
and aligned fixed-point weights of arbitrary length, both time and
space are linear in the number of input words. This running time
is optimal even~on~paths.

\end{minipage}
\vfill
\end{titlepage}
\pagenumbering{roman}
\hypersetup{pageanchor=true}
\pdfbookmark[1]{Contents}{contents}
\begingroup
\fontsize{10.95}{11.2}\selectfont
\tableofcontents
\endgroup
\clearpage
\pagenumbering{arabic}

\section{Introduction}\label{intro}

In weighted undirected graphs, deterministic linear time suffices
to compute the partitions induced by near-minimum cuts, to construct
a cactus representing all minimum cuts, and to represent all
minimum-weight cuts subject to a tree constraint. Each of these
problems can involve quadratically many cuts even in a sparse graph.

In Karger's minimum cut algorithm~\cite{karger}, sampling can
change which cut is lightest, but an original minimum cut remains
near-minimum with high probability. A packing of spanning trees
in the sample reduces the search in the original graph to cuts
crossing at most two edges of one of these trees. Even one
$n$-vertex tree gives $\binom n2$ candidates, one for each choice
of one or two edges. In deterministic linear time we find the minimum
weight and represent all cuts attaining it. One cactus need not
suffice, but a constant number always does.

Near-minimum cuts also determine which vertices can be contracted
together. Kawarabayashi and Thorup~\cite{kt} reduced simple
graphs to $\widetilde O(n)$ edges while preserving all nontrivial
near-minimum cuts, that is, those with at least two vertices on
each side. Two vertices can be identified without losing any of
these cuts precisely when none of the cuts separates them.

The partition induced by \emph{all} minimum cuts does not even
determine their number. A star and a cycle with unit edge weights
both yield $n$ singleton classes, yet the star has $n-1$ minimum
cuts and the cycle has $\binom n2$. A cactus of size $O(n)$
suffices to represent all minimum cuts.

For all three problems, we construct and search a constant number
of circular orders of the vertices. For each cut of interest, the
vertices on either side are consecutive in at least one order. Two sweeps per order, using the original
weights, select $O(n)$ cuts that preserve all separations by
near-minimum cuts. For minimum cuts they also preserve the crossing
structure needed to recover the cactus. For the tree problem we
construct different orders and adapt the sweeps to enforce the
crossing constraint.

\subsection{Main Results}\label{intro:results}

Let $G=(V,E)$ be an undirected graph on $n\ge2$ vertices with
nonnegative real edge weights. We merge parallel edges by summing
their weights and let $m$ denote the number of adjacent vertex
pairs. A cut $C=\{X,V\setminus X\}$,
$\varnothing\ne X\subsetneq V$, has weight $c(C)=c(X)$ equal to
the total weight of edges between its sides. Write
$\lambda=\min_C c(C)>0$. Theorems~\ref{gc:atoms:global}--\ref{gc:joint}
assume that weights can be added, subtracted and compared in
constant time. Theorem~\ref{in:main} gives time and space bounds
in terms of the number of input words.

\paragraph{Vertex partitions.}
For a family $\mathcal C$ of cuts, let $\Pi(\mathcal C)$ put
two vertices in the same class exactly when no cut in $\mathcal C$
separates them. Let $\mathcal C_T$ consist of all cuts of weight at
most $T$, and let $\mathcal C_T^{\rm nt}$ consist of the nontrivial
cuts among them.

\Needspace{5\baselineskip}
\begin{theorem}[Computing partitions induced by near-minimum cuts]\label{gc:atoms:global}
Fix a rational $1\le g<5/4$. For $T=g\lambda$ or a given
$0\le T\le g\lambda$, a deterministic algorithm computes
$\Pi(\mathcal C_T)$ and $\Pi(\mathcal C_T^{\rm nt})$ in
$O_g(m)$ time and space. Within these bounds it also builds an
index for each family. In $O(1)$ time the index returns a cut in
the family separating any two specified vertices or reports that
none exists.
\end{theorem}

The index specifies the cut by two gaps in a stored circular order,
and the two arcs between these gaps are the sides of the cut.

The classes of $\Pi(\mathcal C_T)$ are the \emph{atoms} at $T$.
The partition $\Pi(\mathcal C_T^{\rm nt})$ is the
\emph{Kawarabayashi--Thorup (KT) partition}~\cite{ben,gcbg,agl}.
Apers, Gawrychowski and Lee~\cite{agl} compute both partitions
in randomized $O(m\log^5 n)$ time for $\lambda\le T\le17\lambda/16$.
Theorem~\ref{gc:atoms:global} extends this range and removes
both the polylogarithmic factor and the randomization.

\Needspace{12\baselineskip}
\paragraph{All minimum cuts.}
A \emph{cactus} is a connected graph in which each edge lies on
at most one simple cycle. In a labeled cactus $H$, each vertex of
$G$ labels one node. A node may have several labels or none.
Let $\mathcal C(H)$ consist of the distinct cuts obtained by
deleting a bridge or two edges on one cycle and separating the
labels according to the two resulting components. Both components
must contain labels.

\Needspace{5\baselineskip}
\begin{theorem}[Constructing a cactus of all minimum cuts]\label{gc:main}
A deterministic algorithm computes $\lambda$, a minimum cut,
$|\mathcal C_\lambda|$ and a labeled cactus $H$ of size $O(n)$
with $\mathcal C(H)=\mathcal C_\lambda$ in $O(m)$ worst-case
time and space. These bounds include the construction of an index
that reports in $O(1)$ time how many minimum cuts separate any
two specified vertices.
\end{theorem}

He, Huang and Saranurak~\cite{hhs} gave a deterministic
$m^{1+o(1)}$-time algorithm for constructing the cactus.
Our earlier algorithm~\cite[Theorem~2.1]{sun} takes randomized
$O(m\log n)$ time.

\paragraph{Minimum cuts subject to a tree constraint.}\label{intro:comparison}
A cut \emph{2-respects} a tree $F$ on $V$ if it crosses at most
two edges of $F$. The tree edges need not belong to $G$.
Let $\mu_F$ be the minimum weight of a cut that 2-respects $F$.
In the four-vertex example of Section~\ref{ft:sec:fixed},
$\lambda=2$ and $\mu_F=3$, so the optimum can lie outside the
entire range of Theorem~\ref{gc:atoms:global}. All four optimal
cuts divide the same circular order into two arcs, yet no single
cactus represents exactly these four cuts.

\Needspace{6\baselineskip}
\begin{theorem}[Representing all optimal 2-respecting cuts]\label{ft:main}
Given $G$ and $F$, a deterministic algorithm computes $\mu_F$,
one side of an optimal cut and the number of distinct optimal cuts
in $O(m)$ time and space. It constructs $k=O(1)$ labeled
cacti $H_1,\ldots,H_k$ of total size $O(n)$ with
\[
 \bigcup_{i=1}^k\mathcal C(H_i)
   =\{C:\text{$C$ 2-respects $F$ and }c(C)=\mu_F\}.
\]
The $O(m)$ bounds include the construction of an $O(n)$-space
index that reports in $O(1)$ time how many distinct optimal cuts
separate any two specified vertices.
\end{theorem}

\paragraph{Circular orders for near-minimum cuts.}\label{intro:orders}
A circular order \emph{displays} a set if its vertices are
consecutive. It displays a cut if it displays either side.
A family of orders \emph{covers} a family of cuts if each cut is
displayed by at least one order.

By the cactus theorem~\cite{dkl}, one order covers all minimum cuts.
To obtain it, traverse the cactus in depth-first order, visiting the branches of each cycle in cyclic
order and listing the labels of each node on the first visit. Each
branch and each cyclic run of branches is then consecutive. As soon
as $g>1$, however, one order can fail to cover $\mathcal C_{g\lambda}$ (Section~\ref{overview:wheel}).

Gholami, Hajiaghayi and Mittal (GHM)~\cite[Theorems~2 and~4]{ghm4}
find a minimum cut and construct a cover of
$\mathcal C_{(1+10^{-9})\lambda}$ by a constant number of orders
in deterministic linear time. Searching these orders by the
methods of Section~\ref{chapter:read} gives the minimum-cut
cactus and both partitions in this range. Our construction
covers $\mathcal C_{g\lambda}$ for every fixed $1\le g<5/4$.
It also controls which cuts appear together in one order. We use this property to undo contractions.

Suppose a path crosses a cut once. Contracting an interior
segment containing the crossing destroys the cut. Placing the new
vertex on one side or the other gives two cuts. If one order
displays both, we can expand it to display the original cut
(Section~\ref{overview:path}).

Fix $o\in V$ and identify each cut with the side that does not contain
$o$. If $o$ lies outside the segment, deleting the contracted vertex
from the larger of the two sets above gives the smaller one.
A \emph{deletion path} from $X$ removes one vertex at a time,
keeping the set nonempty and its cut weight at most $T$.
Write $\mathcal D_T(X)$ for all sets reached in this way,
including $X$.

\Needspace{9\baselineskip}
\begin{theorem}[Main structural result on near-minimum cuts]\label{gc:joint}
Fix $1\le g<5/4$ and let $T=g\lambda$. Given $G$ and $o\in V$,
a deterministic algorithm constructs circular orders
$\pi_1,\ldots,\pi_k$ in $O_g(m)$ time and space, where
\[
    k\le\begin{cases}
       2 & \text{if }1\le g<6/5,\\
       4 & \text{if }6/5\le g<5/4.
    \end{cases}
\]
For each nonempty $X\subseteq V\setminus\{o\}$ with $c(X)\le T$,
there is an $i\in\{1,\ldots,k\}$ such that $\pi_i$ displays
every $Y\in\mathcal D_T(X)$.
\end{theorem}

The order may depend on $X$, but it must work for every deletion
path from $X$. On a unit cycle, deleting endpoints of the path
$V\setminus\{o\}$ yields every nonempty subpath. The order chosen
for this one starting set must therefore display all $\binom n2$
minimum cuts.
The bound $5/4$ is sharp. At equality there need not be a
single order displaying all of $\mathcal D_T(X)$
(Section~\ref{overview:wheel}). Whether four orders are ever
necessary below $5/4$ is open.

If each edge weight changes by at most ten percent, every new
minimum cut had weight at most $(1.1/0.9)\lambda=11\lambda/9$
in the original graph. Thus the orders constructed for $g=11/9<5/4$
already cover all the new minimum cuts.

\Needspace{9\baselineskip}
\begin{reweighting}[Changes in edge weights]
Fix $0\le\delta<1/9$. In deterministic $O_\delta(m)$ time and
space we can construct at most four circular orders covering
all minimum cuts for every weighting $c'$ with
$(1-\delta)c(e)\le c'(e)\le(1+\delta)c(e)$ for each edge $e$.
Given $c'$, we can then compute the new minimum cut weight and
labeled cactus in $O(m)$ time and space.
\end{reweighting}
\begin{proof}
Let $X$ minimize $c'$ and $Y$ minimize $c$. Then
\[
 (1-\delta)c(X)\le c'(X)\le c'(Y)\le(1+\delta)\lambda .
\]
Thus the orders of Theorem~\ref{gc:joint} for
$g=(1+\delta)/(1-\delta)<5/4$ work for every such $c'$.
For each $c'$, the linear-time search of
Lemma~\ref{lead:reader} on these orders suffices. All forest
computations and recursive calls take place in preprocessing.
\end{proof}

\paragraph{Orders for a prescribed tree.}
For a prescribed tree $F$ the relevant scale is the least weight $L$ of a
cut crossing exactly one edge of $F$. Since $\mu_F\le L$, a cover
of the 2-respecting cuts of weight at most $L$ suffices for
Theorem~\ref{ft:main}. For every fixed $1\le\alpha<2$,
Theorem~\ref{ft:display} covers all such cuts up to weight $\alpha L$
by $O_\alpha(1)$ orders in deterministic $O_\alpha(m)$ time and space.

\paragraph{Running time and input length.}\label{intro:model}
For real weights, Theorems~\ref{gc:atoms:global}, \ref{gc:main}
and~\ref{gc:joint} use the comparison bound of Khanna, Putterman
and Song~\cite{kps} for spanning forests and the reduction of
Pettie and Ramachandran~\cite{gcpr} (Appendix~\ref{proof:mst}).
The algorithms for a prescribed tree or supplied orders and
the input-length bounds below are independent of this comparison
bound.

Let $S$ count the input words, including any supplied tree, orders
or threshold. We use a word RAM with $w=\Theta(\log(2+S))$ bits
per word and a sufficiently large implicit constant. In
\emph{aligned} binary fixed-point notation all digits up to the
common binary point are stored. For example, $2^{-k}$ uses $k$
fractional bits, whereas an integer in another record needs none.
A common positive scale may be stored once. A supplied threshold
uses the same format and scale as the weights.

\Needspace{9\baselineskip}
\begin{theorem}[Linear time and space in the input length]\label{in:main}
For fixed factors, the following bounds hold on the word RAM.
\begin{enumerate}
\item For binary integers or aligned fixed-point weights,
the algorithms of Theorems~\ref{gc:atoms:global}--\ref{gc:joint}
and~\ref{ft:display} take deterministic $O(S)$ time and space.
Reported weights are exact up to the common scale.
\item If each weight has its own binary numerator and positive
binary denominator, the order constructions in
Theorems~\ref{gc:joint} and~\ref{ft:display} take deterministic
$O(S)$ time and space.
\end{enumerate}
\end{theorem}

Comparing two weights exactly can take more than $m$ word operations. We construct the orders with rounded
weights, allowing enough slack to retain every cut of interest.
Rounding can create ties, so we search the orders with the
original weights. The difficulty is to compare long sums
repeatedly. An addition frees the shorter array on each side
of the binary point. Section~\ref{input:length} shows how to charge
repeated comparisons to the space freed by later additions.

\paragraph{Optimality.}
The running times for the partitions and representations in
Theorems~\ref{gc:atoms:global}--\ref{ft:main} are optimal even
on paths. Fix $1\le g=p/q<5/4$ with $p,q$ positive integers. On an $n$-vertex
path give the first edge weight $qB$ and all other edges weight
$pB$, where $B=2^n$. Then $\lambda=qB$. Deleting an internal edge
gives a nontrivial cut of weight $g\lambda$. Increasing its weight
by changing any one of its low-order zero words makes it impossible
to separate its endpoints at this threshold, since every such
cut crosses that edge. The minimum is unchanged. Both partitions
therefore change. A deterministic algorithm must inspect all these
words. Each of the $n-3$ internal edges has $\Theta(n/w)$ such
words and $S=\Theta(n+n^2/w)$. For $g=1$ the
same change removes a minimum cut. Taking the path as $F$ gives
the same lower bound for the representation in Theorem~\ref{ft:main}.

\subsection{Model of Computation}\label{intro:machine}

\paragraph{Graph representation.}
Given $M$ edge records, we discard loops, radix-sort the rest by endpoint
pair and sum the weights of parallel edges. This changes each $O(m)$ bound
to $O(n+M)$. The $m$ pairs include those of total weight zero.
The \emph{positive support} $G_0$ has one edge per pair of
positive total weight, $m_+$ edges in all. If $G_0$ is disconnected,
its components are found in linear time and a cut has weight zero
exactly when it leaves each component intact.
Otherwise $n\le m_++1$.

In the unit-cost model we can copy a real register in constant
time. Indices use $\Theta(\log(2+n+m))$ bits, replacing $m$ by
$M$ for individual records and including additional input lists
in the size. Before the threshold sweep we find $\lambda$ and
check any supplied $T$ against $g\lambda$. For $g=p/q$ we
compare $qT$ with $p\lambda$. For coverage alone we can round a fixed
real factor up to a rational in the same range.

\paragraph{Spanning forests.}
Suppose we can find a maximum spanning tree of $G_0$ in
$T_{\rm MST}(m_+,n)$ time. Including this computation in
Section~\ref{gc:classification},
the algorithms of Theorems~\ref{gc:atoms:global}, \ref{gc:main}
and~\ref{gc:joint} take $O_g(m)+T_{\rm MST}(m_+,n)$ time.
Indeed, even for real input weights the auxiliary costs in
Section~\ref{gc:forest} have integer keys of polynomial range
(Appendix~\ref{app:prices}). With word operations on indices we
can use the algorithm of Fredman and Willard~\cite{fw94} for
these forests, as in Section~\ref{wd:section}.

\subsection{Related Work}\label{intro:prior}

\paragraph{Vertex partitions.}
A Gomory--Hu tree~\cite{gomory} records a minimum separating
cut for each vertex pair. Deleting its edges of weight at most
$T$ leaves components that are the atoms at $T$. For a single
threshold, at most $n-1$ cuts suffice, since each refinement adds
a class.
Apers, Gawrychowski and Lee~\cite[Section~2]{agl} select
$O(n)$ cuts per tree for $O(\log n)$ trees. Our selections
on circular orders also preserve the crossings needed for
the cactus.

\paragraph{Representing minimum and near-minimum cuts.}
Karger and Panigrahi~\cite{kp09} gave a randomized near-linear-time
algorithm for constructing the minimum-cut cactus. For polynomially
bounded integer weights, the reduction of He, Huang and
Saranurak~\cite{hhs} combined with the trees of Henzinger, Li, Rao
and Wang~\cite{hlrw} gives a deterministic $O(m\,\mathrm{polylog}\,n)$
bound~\cite[p.~2]{hhs}.

Bencz\'ur~\cite{ben} and Bencz\'ur and Goemans~\cite{gcbg}
extended the cactus representation to cuts of weight strictly
below $6\lambda/5$ using deformable polygons. Computing the atoms is a step in constructing
these polygons~\cite[Section~1.2]{agl}. At $6\lambda/5$ a
family of cuts can already contain a \emph{comb}, one of the
obstructions to a polygon representation~\cite{gcbg}. For the larger
range $g<5/4$ we remove the cut crossing the three disjoint sides
of each comb, apply the polygon theorem to the remaining families
and combine their orders (Section~\ref{chapter:host}).

\paragraph{Tree packings.}
Karger's reduction~\cite{karger} led to faster searches on
a single tree~\cite{mn20,gmw,gmw2}. Gawrychowski, Mozes and
Weimann~\cite[Theorem~2]{gmw} find a minimum 2-respecting
cut in deterministic $O(m\log n)$ time. Our earlier randomized
linear-time algorithm~\cite[Lemma~2.2]{sun} includes each
fixed optimal cut in its cactus with constant probability.
We represent all optimal cuts in deterministic linear time
(Theorem~\ref{ft:main}).

\paragraph{Circular orders and contraction.}
GHM also place related cuts in a common order to undo
contractions. Close to the minimum they group crossing pairs and pairwise crossing triples
of cuts~\cite[Lemmas~28.8 and~29.5]{ghm4}. Their Algorithm~12
recurses separately on several contracted graphs. In our
construction, different cuts may use different forests, but all
forests share one quotient graph and one recursive call per level. Section~\ref{discuss}
compares the constructions and derives consequences of the
GHM cover using our searches.

\section{Technical Overview}\label{overview}

A circular order on $n$ vertices displays $\binom n2$ cuts,
one for each pair of gaps. We first show how to search these
cuts in linear time (Section~\ref{chapter:read}). We then
construct the orders, first for a prescribed tree
(Section~\ref{ft:sec:fixed}) and then for the whole graph.

The two constructions are linked by cuts crossing at most two
edges of a tree. In the recursive algorithm of
Section~\ref{chapter:return} we apply the tree arguments to
several forests at each weight scale set by
Section~\ref{chapter:chain}. The forests share a single
contraction. To recover a cut lost in the contraction, we need
its replacements to appear together in one order.
Section~\ref{chapter:host} shows how to do this even when the
orders at hand cover only some of the light cuts.

\subsection{From circular orders to partitions and cacti}\label{overview:select}

Fix a vertex $o$ and number the other vertices $1,\ldots,n-1$
clockwise after it. In a displayed cut, the side omitting $o$ is an interval $[i,j]=\{i,\ldots,j\}$. Write $c(i,j)$
for its weight.

\paragraph{Searching one order.}
Among the lightest intervals, keep the longest one at each possible
start and at each possible end~\cite[after Theorem~G.6]{sun}.
Every interval $[i,j]$ of minimum weight is the intersection of the two intervals
kept for $i$ and $j$,
\[
       [i,j]=[i,b]\cap[a,j],\qquad a\le i\le j\le b.
\]
On a unit cycle in its natural order these are a suffix and a prefix.

In row $i$ list $c(i,j)$ for $j=i,\ldots,n-1$. Sweep the rows
in decreasing order of $i$. If $j<k$ and $c(i,k)\le c(i,j)$,
discard $j$. Adding vertices on the left preserves the inequality,
since the added vertices send at least as much weight into $[i,k]$
as into $[i,j]$. The surviving weights thus increase strictly with
the endpoint. Each step adds the new vertex's weighted degree to
the row and then subtracts twice the weight of each newly internal
edge from a suffix. If we store differences of consecutive entries,
each subtraction becomes a single update. Each endpoint disappears
at most once, so the sweep and its reverse take linear time (Lemma~\ref{ch:sweep}).

\paragraph{Preserving all separations.}
At a higher threshold $T$, a whole prefix of the surviving endpoints
may qualify in each row. We group consecutive endpoints, initially
one per group. In each row we test the first surviving endpoint of each group
until a test fails. We select the intervals that pass and merge their
groups. Each success after the first removes a group boundary,
so the two sweeps select only $O(n)$ intervals.

These selections generate all qualifying intervals by unions
and intersections of overlapping sets, that is, sets that meet without either containing the other (Lemma~\ref{gc:atoms:one}). Neither operation
can separate two vertices kept together by both inputs. Singletons
and the full interval cannot overlap another interval, so dropping
them gives the same conclusion for nontrivial cuts. Combining the
selections from all orders in a cover gives both partitions.

\paragraph{Recovering the cactus.}
The partition alone would leave the star and the cycle of
Section~\ref{intro} indistinguishable, but the selections preserve
more. Join two cuts when they cross, meaning that all four
intersections of their sides are nonempty. Their sides omitting $o$ then overlap.
By Theorem~\ref{cross:transfer}, adding the cuts generated by the
selections preserves the nontrivial crossing components and the
classes of inseparable vertices within each component.

At the minimum, each such component gives a cactus cycle with one
branch per class. The edge weight between two classes is $\lambda/2$
for neighbors on this cycle and zero otherwise, so these weights
determine the cyclic order. Section~\ref{sec:reader} assembles
the cycles and isolated cuts without listing all crossing pairs.
The component theorem itself holds without optimality, a fact
we use again for near-minimum cuts.

\subsection{Cuts that cross a tree at most twice}\label{overview:tree}

For a prescribed tree $F$, one or two edges determine a unique
cut crossing exactly those edges. Let $d_e$ be the weight of the
fundamental cut of $e$, or equivalently the total weight of the graph
edges whose tree paths use $e$. We call $d_e$ the \emph{load} on $e$.
Write $L=\min_e d_e$ and let $p_{ef}$ be the weight of the graph
edges whose tree paths use both $e$ and $f$. A graph edge crosses the
cut $C$ determined by the pair if and only if its tree path uses exactly one of $e$ and $f$. Hence
\[
    c(C)=d_e+d_f-2p_{ef}.
\]
A pair of weight at most $\alpha L$, $1\le\alpha<2$, satisfies
$p_{ef}\ge(1-\alpha/2)L$ and $|d_e-d_f|\le\alpha L$.

If all loads are $O(L)$, only a bounded number of disjoint branches
beyond $e$ can each carry $(1-\alpha/2)L$ of its load. This lets us
cover the eligible pairs by paths with bounded congestion
(Lemma~\ref{ft:traffic}). Color the paths so that paths of the same
color are edge-disjoint. For each color, a walk around the tree
can follow every path of that color in one direction without
encountering any vertex label along the way. The outer subtrees
of any pair of edges on such a path then occupy adjacent runs of
labels.

Contracting high-load edges can destroy even a minimum
2-respecting cut. In a lost pair of weight at most $\alpha L$,
both loads must be large and close. Paths using both edges
carry most of the load on each intervening edge in the same narrow
load range. Following these majorities and adapting the grouping
rule of GHM~\cite[Section~24]{ghm}, we cover the lost pairs by groups
along paths in which \emph{every} pair costs $O(L)$.

Fix an end edge $a$ of a group. As $e$ moves away from $a$, the
middle components left by deleting $a,e$ are nested. Their cuts
can all be fundamental in one tree. The symmetric difference
of the components for $a,e$ and $a,f$ is a side of the cut for
$e,f$. Theorem~\ref{ft:loads} combines the groups into a constant
number of trees of bounded load and gives orders covering the
lost pairs. We use the load bound again when we split trees
into blocks in Section~\ref{overview:scale}. The weight of
graph edges separated within a tree is at most the sum of
the loads of the tree edges we delete.

An order can also display cheaper cuts with too many crossings.
We assign a bit to each gap, flipping it at vertices
of odd tree degree. An interval has equal boundary bits precisely when
it crosses an even number of tree edges. Since the tree is connected,
this number is then at least two. Among these intervals we minimize
the number of crossings first and the weight second. We compare the lightest two-crossing cuts with the fundamental cuts.
Section~\ref{ft:sec:parity} also counts ties across orders.

\subsection{Recovering cuts lost under contraction}\label{overview:path}

For a prescribed tree we know where to look for a cut.
In Karger's packing~\cite{karger}, however, different cuts may
2-respect different trees. To share the work among trees,
one might contract sets that no nontrivial cut of interest
separates. But even for minimum cuts, a cycle with many parallel
copies of each edge permits no such contraction~\cite{kt}.

For near-minimum cuts this obstruction persists even in complete
weighted graphs. Start with a unit cycle on $n\ge4$ vertices
and add every missing edge with weight $(g-1)/n$, where
$1<g<5/4$. Each consecutive pair of vertices has boundary
weight $2+2(n-3)(g-1)/n<2g\le g\lambda$. These pairs
separate every two vertices. Yet the original cycle order
covers the entire family. Any cut it misses crosses at least
four unit edges, whereas the cut isolating one vertex gives
$g\lambda<g(g+1)<4$.

\paragraph{Recovering a crossing.}
Consider a path from $a$ to $b$ crossing a cut once. Label the
two sides $0$ and $1$, with $a$ on side $0$. Contract a segment
containing the crossing to an internal vertex $v$. Moving the
crossing to either end gives two cuts differing only at $v$.

If one order displays both cuts, removing $v$ leaves one run of each
bit. The gap left by $v$ must lie between the two runs, since it
accepts either bit. We can therefore orient the segment without
knowing the cut. If we meet $a$ before $b$ clockwise from the gap,
the next run consists of zeros. Otherwise it consists of ones.
A single expansion thus recovers every crossing within the segment.

With two independently movable crossings, the alternatives can
form two deletion paths from $X\cup\{u,v\}$ to $X$, according to
which contracted vertex we delete first. Displaying each of these
cuts in some order does not guarantee one order for both paths.
On the unit cycle $0,1,2,3$, the orders $0,2,1,3$ and $0,1,3,2$
together cover all six minimum cuts. Yet a single deletion from
$\{1,2,3\}$ can give $\{1,2\}$, displayed only by the first order,
or $\{2,3\}$, displayed only by the second.

\subsection{Keeping related cuts in one order}\label{overview:wheel}

In the recursion we may have orders displaying each alternative
for a particular crossing, but no guarantee for cuts elsewhere in
the graph. Starting from this partial cover, we need to bring the
alternatives together in a common order.

Fix $1\le g<5/4$, a vertex $o$ and $0<T\le g\lambda$. Given $h\ge1$
orders, call a nonempty $R\subseteq V\setminus\{o\}$ \emph{admitted}
if $c(R)\le T$ and at least one input order displays $R$.
Theorem~\ref{gc:or:variation} constructs at most four orders, or
two for $g<6/5$. For each admitted $R$, one output order displays
$R$ and every set reachable from it by single-vertex deletions
through admitted sets. With $p$ edge records this takes
$O_g(hp+h^2n)$ time and space. Once the input orders cover all
cuts up to $T=g\lambda$, this is the conclusion of
Theorem~\ref{gc:joint}.

\paragraph{The obstruction at $5/4$.}
Give the $k\ge3$ rim edges of a wheel weight $(k-1)/(2k)$ each
and the spokes weight $1/k$ each. Isolating the hub costs one.
Every other cut crosses at least two rim edges and one spoke,
so $\lambda=1$. Two consecutive rim vertices have boundary
weight $1+1/k$. For any $g>1$ we can take $k$ large enough
that every such pair must be displayed. A single order would
then have to place each rim vertex next to both of its rim
neighbors, leaving no room for the hub. Thus two orders are
sometimes necessary for every $1<g<6/5$.

\begin{figure}[!htb]
\centering
\begin{tikzpicture}[x=1pt,y=1pt,line cap=round,line join=round,
    vertex/.style={circle,fill=white,draw=navy,inner sep=1pt,
                   minimum size=14pt,text=navy},
    required/.style={draw=teal,line width=2pt},
    other/.style={draw=navy!60,line width=.75pt}]
\foreach \offset in {0,144,288}{
 \begin{scope}[shift={(\offset,0)}]
  \coordinate (a) at (-31,23);
  \coordinate (b) at (31,23);
  \coordinate (c) at (31,-23);
  \coordinate (d) at (-31,-23);
  \ifnum\offset=0
   \coordinate (h) at (0,0);
   \draw[navy,line width=1pt] (a)--(b)--(c)--(d)--cycle;
   \draw[navy] (a)--(c) (b)--(d);
   \node[above] at (0,23) {$3$};
   \node[fill=white,inner sep=1pt] at (-17,12.6) {$2$};
   \node at (0,-59) {The wheel};
  \else
   \ifnum\offset=144
    \coordinate (h) at (0,-39);
    \draw[other] (a)--(b) (c)--(h)--(d);
    \draw[required] (a)--(d) (b)--(c);
    \node at (0,-59) {Delete $3$, then $x$};
   \else
    \coordinate (h) at (48,0);
    \draw[other] (a)--(d) (b)--(h)--(c);
    \draw[required] (a)--(b) (c)--(d);
    \node at (0,-59) {Delete $1$, then $x$};
   \fi
  \fi
  \foreach \name/\vname in {a/0,b/1,c/2,d/3,h/x}
    \node[vertex] at (\name) {$\vname$};
 \end{scope}
}
\end{tikzpicture}
\caption{The wheel and two orders displaying the two deletion
paths from $\{1,2,3,x\}$, with $o=0$. In each path the first
deletion forces the thick edge incident to $0$ and the second
forces the other thick edge. No order has all four adjacencies.}
\label{fig:wheel}
\end{figure}
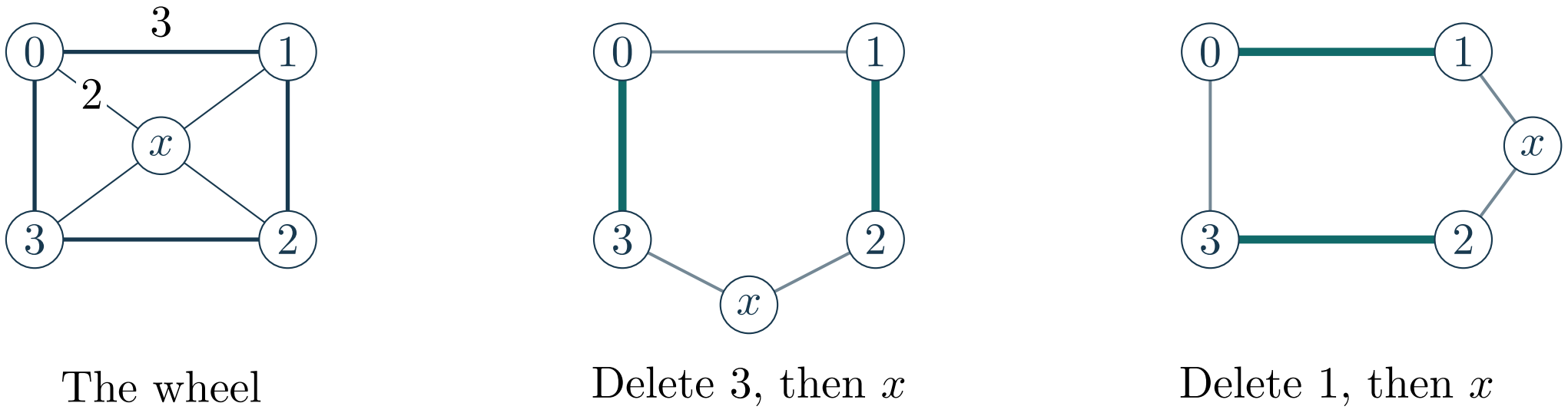

For $k=4$, scale the weights by eight. Each rim edge now
weighs three and each spoke two, so $\lambda=8$. Take $o=0$
on the rim and let $x$ be the hub. From $X=\{1,2,3,x\}$
delete $3$ and then $x$, or $1$ and then $x$. All four resulting cuts
weigh ten. The first path forces the adjacencies $\{0,3\}$
and $\{1,2\}$, and the second forces $\{0,1\}$ and $\{2,3\}$. Again
there is no room for the hub (Figure~\ref{fig:wheel}).
Thus at $T=5\lambda/4$ no circular order displays all
of $\mathcal D_T(X)$ for this $X$.

\paragraph{Choosing an order once.}
Suppose we assign each admitted $R$ a nonempty set $L(R)$ of
indices of orders displaying it. If $L(R)\subseteq L(S)$ whenever
$S$ is obtained by deleting one vertex from $R$ and $S$ is admitted, then any index
chosen at the start works for every path.

A single input order can admit quadratically many sets.
Section~\ref{chapter:host} selects a family of only linearly
many sets, called \emph{witnesses}, such that each admitted set
is a witness or the intersection of two crossing witnesses.
Allowing slightly heavier witnesses lets us group them into
a bounded number of laminar families per input order.

In a \emph{comb}, one cut, the handle, crosses three disjoint
sides. The two ends of an interval cannot split all three, so
we set the handles aside for one order of their own.
For the remaining witnesses we can use the same theorem as in
the cactus construction. Adding the sets they represent preserves
the nontrivial crossing components and their classes of inseparable
vertices (Theorem~\ref{cross:transfer}). At the minimum these
classes form the branches of a cactus cycle. Here we use a
polygon for each nontrivial component~\cite{gcbg}. A witness occupies an arc
of the perimeter, but an atom inside the polygon may have no position
on the perimeter recording all its memberships correctly.

A \emph{placement} assigns each atom $x$ a position on the
perimeter that lies on the arc of every witness containing $x$.
For a represented set $R$, intersect the arcs of all witnesses
containing $R$. A placement works for $R$ if this intersection
contains exactly the atoms of $R$. As $R$ loses a vertex, the intersection
shrinks. The key to preserving a choice is to exclude the deleted
vertex as well (Lemma~\ref{down:main}).

The first placement puts each inside atom at the left end of its trimmed interval of possible positions, and the second puts it at the right end. If both placements fail for
one set, five sets forming a cycle omit a common atom. Both this
obstruction and a comb require some witness of weight at least
$6\lambda/5$. For $g<6/5$ we keep even the heavier witnesses
strictly below this bound, so neither can occur.
In the wider range, a single third placement handles all the
failures at once. Each represented cut needs a placement at
only one component, unless a tree edge already gives the cut.
Combining the $i$th placements across components therefore
gives two orders below $6/5$, and at most three plus the
handle order below $5/4$.

\subsection{One recursive call for many forests}\label{overview:scale}

Different cuts may use different forests, but we want to contract
one graph for all of them. Even if the graph shrinks quickly,
a light edge may survive many contractions. We therefore process the
edges in decreasing weight ranges. At each level the
\emph{active graph} represents the edges processed so far,
some by stars. We move the endpoints of the lighter, deferred
edges to a small set of vertices called \emph{terminals}.

\begin{figure}[!htb]
\centering
\noindent\makebox[\linewidth][c]{%
\begin{tikzpicture}[x=1pt,y=1pt,>=stealth,
  every node/.style={font=\small,align=center,inner sep=2pt},
  stage/.style={draw=navy!68,rounded corners=2pt,minimum height=34pt,
    fill=navy!3,inner sep=4pt},
  link/.style={->,semithick,draw=navy},
  back/.style={->,semithick,draw=teal}]
\node (F) at (0,17) {Blocks for $F_1$};
 \node at (0,2) {$\vdots$};
 \node (L) at (0,-17) {Blocks for $F_h$};
 \node[stage] (Q) at (91,0) {Contract the\\common\\refinement};
\node[stage,fill=teal!5,draw=teal] (R) at (192,0) {One call returns\\a graph and\\four orders};
 \node (E) at (293,17) {Expand for $F_1$};
 \node at (293,2) {$\vdots$};
 \node (D) at (293,-17) {Expand for $F_h$};
 \node[stage] (P) at (386,0) {Reduce to\\four orders};
 \draw[link] (F.east) -- ([yshift=5pt]Q.west);
 \draw[link] (L.east) -- ([yshift=-5pt]Q.west);
 \draw[link] (Q) -- (R);
 \draw[back] ([yshift=5pt]R.east) -- (E.west);
 \draw[back] ([yshift=-5pt]R.east) -- (D.west);
 \draw[back] (E.east) -- ([yshift=5pt]P.west);
 \draw[back] (D.east) -- ([yshift=-5pt]P.west);
\end{tikzpicture}}
\caption{A cut that leaves the blocks of one partition intact
survives in the common refinement. To return to that partition
we keep the same representative of each block in all four
orders. With two crossings in a subtree we may need both
attachment vertices (Section~\ref{gc:cells}). We always
retain the centers of the stars added at deeper levels.}
\label{fig:recursion}
\end{figure}
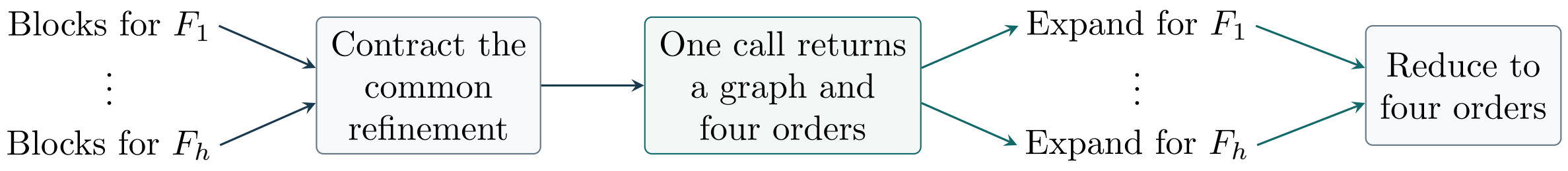

We build several forests on the active graph. Each cut of
interest crosses at most two edges of some forest. In that
forest we can move crossings at little extra cost to make the
labeling constant on the blocks of a partition. The terminal
bits stay fixed, so the deferred cost does not change.
The new labeling is also constant on the blocks of the
\emph{common refinement}, which are the nonempty intersections of one
block from each partition. We contract these blocks and
recurse once (Figure~\ref{fig:recursion}).

\paragraph{Choosing the forests.}
In suitable units, each cut of interest has active cost at most
one. A forest of isolated vertices has no crossings, yet it
would leave one block per vertex. To keep the quotient small,
we also need few trees, little weight between trees and
bounded loads (Theorem~\ref{gc:forestlemma}).

We grow forests with temporary centers and assign charges to
graph edges independently of the cut. If every extension of the cut to
the centers crosses at least three forest edges, then the weighted sum of
the charges on the graph edges crossing the cut is at least a fixed
positive constant. By raising prices on
heavily charged edges, we keep each edge's mean charge over the
forests below that constant. The edges crossing the cut have total weight
at most one, so some forest succeeds. We then remove the centers and apply
Theorem~\ref{ft:loads}.

\paragraph{Choosing the blocks.}
We choose one map to the terminals that keeps each deferred
endpoint in its own tree in every forest. In a forest with at most
two crossing edges, an endpoint can change sides only by
crossing one of them. The proof of Lemma~\ref{gc:projectionlemma}
bounds the weight moved across each.

Within each tree we group endpoints of active edges so that the cost
of a cut with at most two crossings changes little. In the auxiliary
graph used to choose the blocks, consider a subtree with just one
crossing. Within the subtree, mark every terminal and every vertex
incident to an edge leaving the subtree. Also mark the branching vertices
of the minimal subtree spanning these marks. Suppose the
crossing lies between successive marks. Moving it along the path
between them leaves all marked bits fixed. Only internal edges can
change their contribution, so the cost of moving from $e$ to $f$ is
$d_f-d_e$, the difference of the loads in this graph.
We keep a cheapest position and a cheapest one on each nonempty
side of it. Each omitted position then has two replacements
of no greater cost. Both may lie to its right, in which case
we expand the intervening block leftward to include every
part strictly between it and the left mark
(Figure~\ref{fig:transition}).

If two crossings lie in one subtree, moving either can affect
the cost of moving the other. A cut with one side confined to
the subtree can be recovered locally. Otherwise a second
partition preserves the labels at the two attachment points.
In the last case of Section~\ref{gc:cells} we insert two paths
between these points to recover both crossings.

\paragraph{Size of the quotient.}
Let $b$ bound the sum, over the partitions, of the active weight
between blocks. Each edge crossing the common refinement contributes
at least once. Suppose every proper cut weighs at least $r>0$ when we
include the deferred edges. Then every proper block without a terminal
has active boundary weight at least $r$. With $t$ terminals the quotient
therefore has at most $1+t+2b/r$ vertices and inherits active
edges of total weight at most $b$.

The weight bound limits the number of heavy edges passed on.
As the threshold decreases, only recent groups can still
contribute lighter edges, whose number we bound on arrival.
At level $i$
the allowed error $\varepsilon_i$ in extension cost bounds
the active graph size by $O_g(m\varepsilon_i^3)$
(Lemma~\ref{gc:oldlinks}). The work per vertex and record is
polynomial in $1+\log(1/\varepsilon_i)$. The errors decrease
at least geometrically, so these costs sum to
$O_g(\sum_i m\varepsilon_i)=O_g(m)$.

Grouping deferred edges costs $O_g(m)$ in total
(Section~\ref{chapter:chain}). We stop when the graph is small
enough to enumerate the qualifying cuts by two-terminal cut
tests, form one order per cut and reduce the list to four in
$O_g(m)$ time (Section~\ref{gc:base}).

\paragraph{Returning from the recursive call.}
The call returns a graph replacing the deferred edges and
four orders for its union with the contracted active graph.
Let $\ell$ be the cost of a labeling on entry and $\Phi$ the
least cost of extending it to the new vertices on return.
A light cut needs a light extension. Conversely, a spurious
cheap extension could lower the minimum so far that
Theorem~\ref{gc:or:variation} no longer applies. We compare
the costs whenever either is small.

Replacing edges by stars and moving deferred endpoints change
the entry cost by a small amount $\delta$. Moving crossings to
the retained positions changes the active cost by $\Delta$.
This can be a large decrease. The terminal bits stay fixed,
however, so the deferred edges and their replacements keep
their respective costs for every choice at the new vertices.
The corresponding costs in the recursive call satisfy
\[
       \ell'=\ell+\delta+\Delta,\qquad \Phi'=\Phi+\Delta .
\]
The term $\Delta$ cancels in the difference. Only its upper
bound matters for applying the induction (Lemma~\ref{gc:lift}).

Theorem~\ref{gc:or:variation} puts the alternatives for each cut
in a common order. After expanding for all forests, we apply it
again to obtain four orders (Figure~\ref{fig:recursion}).

\paragraph{Finding the minimum.}
Section~\ref{chapter:chain} supplies a constant-factor lower
bound $\underline\lambda$ on $\lambda$. For a fixed rational
$\max\{g,6/5\}\le a<5/4$, one trial gives four orders covering
every cut of weight at most $a\underline\lambda$. We search them
with the original weights. If the least weight found is at most
$a\underline\lambda$, it must equal $\lambda$. Otherwise we
increase the lower bound by a factor of $a$. A constant number
of trials therefore suffices, including a final one with the
exact minimum. The sweeps give both partitions and the cactus.
Applying Theorem~\ref{gc:or:variation} on the original graph gives
the common order required by Theorem~\ref{gc:joint} for each
starting set and the prescribed $o$.

\section{Computing the partitions and the minimum-cut cactus}\label{chapter:read}
\label{gc:global}

We select $O(n)$ cuts per order, preserving all separations
by near-minimum cuts and, at the minimum, the crossing
components that determine the cactus. For both applications we use
the following cover of the positive support $G_0$, with
$P=2+n+m_+=O(m)$.
\Needspace{3\baselineskip}
\begin{lemma}[Cover by orders]\label{gc:cover}
Fix $1\le g<5/4$. Given $G_0$, we can compute $\lambda$
and four circular orders of $V$ covering all cuts of weight
at most $g\lambda$ in deterministic $O_g(P)$ time and space.
\end{lemma}

Section~\ref{chapter:return} constructs this cover using a sweep
that itself needs neither a cover nor the value of $\lambda$. We
present the sweep first and then combine the results on the four
orders.

\subsection{Finding the lightest cuts in one order}\label{ft:sec:interval}
For the search on one order we allow disconnected graphs.
Let $V$ be the vertex set after any contractions, and let $n=|V|\ge2$
and $N=n-1$. Let $p$ be the number of edge records, including parallel
copies. Fix $o\in V$. Number the other vertices $1,\ldots,N$
in circular order starting just after $o$. Gap $0$ follows
$o$, and gap $j$ follows vertex $j$. Represent a cut by
its side $X$ omitting $o$. The order displays the cut
exactly when $X=[i,j]$ for some $1\le i\le j\le N$.
Its boundary gaps are $i-1$ and $j$. Write $c(i,j)$ for
the weight of this cut.

\Needspace{12\baselineskip}
\begin{theorem}[All lightest cuts in a circular order]\label{ft:interval}
Let the edge weights be nonnegative scalars or fixed-length
tuples of nonnegative reals ordered lexicographically.
Given the graph and a circular order, a deterministic algorithm
computes in $O(n+p)$ time and space
\begin{enumerate}
\item the least weight $\mu$ of a displayed cut and an interval attaining it,
\item a labeled cactus of size $O(n)$ representing exactly
the displayed cuts of weight $\mu$, and
\item the number of distinct such cuts and an $O(n)$-space
index counting those separating any two given vertices in
$O(1)$ time.
\end{enumerate}
Given a map of $L$ original labels to $V$, the index supports
the same queries on labels with $O(L)$ additional preprocessing
time and space.
\end{theorem}

For a single circular order, the minimum weight $\mu$ of a displayed cut
can be zero or exceed $\lambda$. Our earlier algorithm~\cite[Appendix~G]{sun} recovered
all ties in linear time. Here we find the extreme intervals directly,
using a sweep that also works above the minimum.
Tuples allow us to minimize first the number of tree crossings
and then the cut weight in Section~\ref{ft:sec:parity}.
The identities below hold coordinatewise and lexicographic order
is invariant under translation.

\paragraph{Two extreme intervals.}
In the array $c(i,j)$, let $r_i$ be the column index of the
rightmost minimum in row $i$ and $\ell_j$ the row index of the
topmost minimum in column $j$. Then $\mu=\min_i c(i,r_i)$. For $c(i,j)=\mu$,
\[
       [i,j]=[i,r_i]\cap[\ell_j,j].
\]
Both intervals have weight $\mu$. These two lists of longest minimizing
intervals~\cite[after Theorem~G.6]{sun} have at most $N$ entries
each, and reversing the order interchanges the two searches.
Lemma~\ref{ch:sweep} finds
$\mu$ and an interval of weight $\mu$. Section~\ref{sec:reader}
recovers all ties from the two lists.

\paragraph{Updating the cut weights.}
When we add vertex $i$ on the left, its weighted degree $d_i$
contributes to the whole row. Each edge from $i$ to a vertex $t>i$
becomes internal precisely for endpoints $j\ge t$.

Discard loops and include edges to $o$ in the degrees.
Initialize $b_1,\ldots,b_N$ to zero. For $i=N,\ldots,1$,
set $b_i=d_i$ and subtract $2w$ from $b_t$ for each record
of weight $w$ joining $i$ to $t>i$. After these updates,
\begin{equation}\label{ch:prefix}
       c(i,j)=\sum_{t=i}^j b_t \qquad(1\le i\le j\le N).
\end{equation}
The sum counts each degree in the interval and removes
both copies of every internal edge. Each record away
from $o$ causes just one subtraction in the sweep.

\paragraph{Live right endpoints.}
On the cycle $0,1,2,3$ with weights $1,1,2,1$ in cyclic
order, row $1$ has weights $2,3,2$. Stopping at the first
increase would miss the rightmost minimum.

Call $j\ge i$ \emph{live} if $c(i,j)<c(i,k)$ for every $k>j$.
Live weights increase strictly from left to right. Once a later
endpoint $k$ ties or beats $j$, it continues to do so as $i$
decreases, since the new degree adds equally to both weights and
every subtraction affecting $j$ also affects $k$. Thus we can
delete $j$ permanently. To locate the remaining endpoints we use the
following operation, here on a path and later on a tree.

\Needspace{4\baselineskip}
\begin{lemma}[Nearest active ancestor]\label{gc:or:near}
Let a rooted tree on $s$ vertices be fixed. Initially all
vertices are active, and the root remains active. An online
sequence of permanent deactivations and $q$ nearest active
ancestor queries takes $O(s+q)$ total time. A vertex counts
as its own ancestor.
\end{lemma}
\begin{proof}
Gabow and Tarjan's static tree set union~\cite[pp.~210--211]{gt}
fixes the parent edges in advance and accepts links and
finds online. To deactivate $x$, link its set to the current
set of its parent, even if the parent is already inactive.
Each set induces a subtree with one active vertex, its
shallowest member. A find returns this vertex, the nearest
active ancestor of every member. On a path rooted at one
end this gives successor or predecessor queries under
deletions.
\end{proof}

Place a boundary after each live endpoint to partition
$[i,N]$ into \emph{blocks}. By~\eqref{ch:prefix}, the sum
of $b_t$ over a block is the increase in cut weight from the
preceding live endpoint, measured from zero for the first
block. Recall that a family of sets is \emph{laminar} if
any two are nested or disjoint.

\Needspace{12\baselineskip}
\begin{lemma}[Interval sweep]\label{ch:sweep}
The updates in~\eqref{ch:prefix} maintain the ordered list
of live endpoints and the block sums as $i$ decreases from
$N$ to $1$, in $O(n+p)$ total time and space.
\begin{enumerate}
\item The first live endpoint in row $i$ is $r_i$, and the
first block has sum $c(i,r_i)$. The intervals $[i,r_i]$
are laminar.
\item For either test $c(i,j)<T$ or $c(i,j)\le T$, the
rightmost endpoint passing the test, if any, is live.
\item While $j<N$ remains live, the increase in cut weight from
$j$ to its live successor is nonincreasing.
\end{enumerate}
For fixed $1\le u\le N$, the same bounds suffice to locate
the rightmost minimum over $u\le j\le N$ in each row $i\le u$.
\end{lemma}
\begin{proof}
Delete $j$ whenever consecutive remaining endpoints $j<k$
satisfy $c(i,k)\le c(i,j)$. Each deletion replaces an
endpoint by one farther right of no greater weight, and
the comparison persists in every later row. Following a
chain of replacements leads to a remaining endpoint.
Once the remaining weights increase strictly, each of them is smaller
than all weights to its right, including those at deleted endpoints.
Thus precisely the live endpoints remain. The first is $r_i$,
and no deleted endpoint can be the
last to pass either test.

During the updates keep a boundary after each remaining
endpoint and store the sum of each block. For successive
endpoints $j<k$, the block $[j+1,k]$ has sum
$c(i,k)-c(i,j)$. If this sum is nonpositive, erase the
boundary after $j$ and add the two adjacent block sums.
Retest the combined block unless it is now first. When
the tests finish, the first block ends at $r_i$ and has
sum $c(i,r_i)$.

Keep the positions before $i$ as singletons. On exposing
$i$, test the former first block if it exists, since its
sum may be zero. Retest any noninitial block whose sum
changes by a subtraction in~\eqref{ch:prefix}. Until the row is
complete, a comparison leading to deletion remains valid
under every subsequent subtraction. To find the block
containing $t$, use Lemma~\ref{gc:or:near} on the path
rooted at $N$, deactivating an endpoint as soon as we
delete it. The nearest active ancestor of $t$ is the end
of its block. There is at most one test per update or
new position and one per deletion.

For a surviving $j<N$, a subtraction cannot increase the
difference to its successor. Deleting that successor
replaces it by an endpoint of no greater weight. To prove
laminarity, suppose $i<k\le r_i<r_k$. In row $k$ we have
$c(k,r_k)\le c(k,r_i)$. The inequality persists in row
$i$, contradicting the choice of $r_i$.

To minimize over $j\ge u$ only, merge each new
singleton $i<u$ into the first block unconditionally.
The term $b_i$ contributes to every allowed interval, so
the remaining updates and comparisons are unchanged.

Record the first block's endpoint and sum in each
unrestricted row. Keep the interval from every row attaining the smallest
recorded sum. This gives the first list of extreme intervals in $O(n+p)$
time.
\end{proof}

\subsection{Computing the atoms and the KT partition}\label{chapter:threshold}

A threshold can admit quadratically many live endpoints over
all rows. For example, take a cycle in its natural order and let the
edge weights increase strictly from $1$ to $g>1$ starting at $o$.
Every row increases strictly, yet every interval weighs at most
$2g\le g\lambda$.

\subsubsection{Two lists of intervals per order}\label{cr:generate}

Fix the same vertex $o$ for all orders. Two sets $X,Y$ avoiding
$o$ \emph{overlap} if they meet and neither contains the other.
Since $o$ lies outside their union, two such sets overlap exactly
when their cuts cross.

For a family $\mathcal B$ of nonempty subsets of $V\setminus\{o\}$,
let $\langle\mathcal B\rangle$ be its closure under unions
and intersections of overlapping sets. We say that
$\mathcal B$ \emph{generates} the sets in this closure.
Two vertices that agree on membership in every set of
$\mathcal B$ still agree after either operation.

Call an interval $[i,j]$ avoiding $o$ \emph{eligible} if it passes
the prescribed weight test, $c(i,j)<T$ or $c(i,j)\le T$.
Thus an eligible interval generated by other eligible intervals
separates no new pair, even if intermediate sets exceed
the threshold.

We again extend each eligible interval as far as possible in
both directions and intersect the extensions. This time the
extensions themselves may have to be generated by unions.

\paragraph{Grouping the right endpoints.}\phantomsection\label{ch:groups}
The blocks of Lemma~\ref{ch:sweep} maintain weights. To limit
the number of tests, we also keep \emph{groups} of consecutive
positions. A group may contain several live endpoints, but only
its first live endpoint is tested.

Each newly exposed position starts in a group of its own.
When a group loses its last live endpoint, merge it with
its right neighbor, which exists since $N$ stays live.
We also merge groups after successful tests. The following
crossing bound applies both here and under a different
merging rule in Section~\ref{gc:orders}.

\Needspace{5\baselineskip}
\begin{claim}[Crossings in one sweep]\label{ch:groupcross}
Suppose groups only merge as starts decrease and each
selected endpoint is the first live one in its group at
selection. Assume that for each endpoint selected in a step,
the smaller live endpoints lie in at most $k$ groups at
the end of that step. Then at most $k+1$ selected intervals
cross pairwise.
\end{claim}
\begin{proof}
In a pairwise crossing family the right endpoints decrease
strictly as the starts decrease. Every interval contains
the largest start. At the end of the step for this start,
all other right endpoints of the family have been exposed
and are still live, since we select them later. No two of
them, say $u>v$, can share a group. Otherwise they would still be
together when we select $u$, with $v$ still live, violating
the selection rule. Hence there are at most $k$ others.
\end{proof}

\Needspace{12\baselineskip}
\begin{lemma}[Generating all cuts up to a threshold]\label{gc:atoms:one}
Fix a circular order and $o\in V$. Let $\mathcal A$ consist
of the intervals avoiding $o$ that pass the prescribed test
$c(i,j)<T$ or $c(i,j)\le T$. Given $p$ edge records of
nonnegative weight, a deterministic algorithm computes
two lists $\mathcal L_1,\mathcal L_2$ in $O(n+p)$ time and
space. With $\mathcal B=\mathcal L_1\cup\mathcal L_2$,
\[
     |\mathcal L_1|+|\mathcal L_2|\le4(n-1),\qquad
     \mathcal B\subseteq\mathcal A\subseteq\langle\mathcal B\rangle .
\]
Lengths count repetitions. Neither list contains three
pairwise crossing intervals. When the test is $c(i,j)\le\mu$, where $\mu$
is the minimum weight of a displayed cut, the lists are laminar and are
given by
\[
   \mathcal L_1=\{[i,r_i]:c(i,r_i)=\mu\},\qquad
   \mathcal L_2=\{[\ell_j,j]:c(\ell_j,j)=\mu\}.
\]
In the real-register model the algorithm also reports the
weight of each selected interval.
\end{lemma}

\begin{proof}
In each direction number the vertices $1,\ldots,N$ starting
just after $o$ and process starts from $N$ down to $1$.

Fix an eligible interval $[x,y]$ in the forward order.
Choose the largest $y'\ge y$ for which $[x,y']$ is eligible
and the smallest $x'\le x$ for which $[x',y]$ is eligible.
Then
\[
                  [x,y]=[x,y']\cap[x',y].
\]
Either one extension equals $[x,y]$ or the two overlap.
By Lemma~\ref{ch:sweep}, $y'$ is live at start $x$ in the
forward sweep. In reverse order $[x',y]$ starts at $N+1-y$
and ends at the live position $N+1-x'$. Thus it suffices
in each sweep to generate every eligible interval ending
at a live position.

\paragraph{One test per group.}
At start $j$, first update the live endpoints by
Lemma~\ref{ch:sweep}. The eligible live endpoints form a
prefix. Write $a_G$ for the first live endpoint of group $G$.
Starting with the first group $G$, test $[j,a_G]$.
If it fails, end the step. Otherwise select it. As long as
$G$ has a successor $H$ and $[j,a_H]$ passes, select
$[j,a_H]$ and merge $H$ into $G$.

This rule puts all eligible live endpoints in the first
group. To recover the intervals we skipped, we maintain
the following invariant. In any group let $a$ be its
first live endpoint and $q$ any live endpoint in it.
For every current or future start $1\le i\le j$,
\[
  a\le r\le q \quad\Longrightarrow\quad
  [i,r]\text{ and the selections so far generate }[i,q].
\]
We impose no weight condition on $[i,r]$. In the first
group, if there is any eligible live endpoint, we selected
$[j,a]$. Taking $i=j$ and $r=a$ now gives every eligible
interval ending at a live endpoint. Allowing $r>a$
preserves the assertion when the first live endpoint
moves to the right.

The invariant holds for singleton groups. Deleting a live
endpoint can only remove a choice of $q$ or increase $a$.
Merging a group with no live endpoints into its right
neighbor leaves the assertion for that neighbor unchanged.

Suppose selecting $[j,b]$ merges two groups with first
live endpoints $a<b$. The only new case is $a\le r<b\le q$,
with $q$ in the old right group. We first generate $[i,b]$.
If $i=j$, we have just selected it. If $i<j$, then
$i<j\le a\le r<b$. The intervals overlap even when $r=j$,
so
\[
                      [i,r]\cup[j,b]=[i,b].
\]
The invariant for the old right group now extends $[i,b]$
to $[i,q]$.

The two sweeps thus generate both extensions in the
intersection above. Each start gives at most one initial
selection and one failed test. Each further selection
eliminates a group, giving fewer than $2(n-1)$ selections
per direction. All live endpoints smaller than a selected
one are eligible and end the step in a single group. Thus
Claim~\ref{ch:groupcross} applies with $k=1$.

\paragraph{Implementing the tests.}
In row $i$ of either sweep,
keep the number of live endpoints per group, adding counts
at a merger and subtracting one at a deletion. For each
group $G$ in the current suffix maintain
\[
       X_G=\sum_{t\in G} b_t,\qquad
       Y_G=\sum_{\substack{t\in G\\ t\le a_G}} b_t .
\]
For the first group $G$ and its successor $H$, the two
tests use $c(i,a_G)=Y_G$ and $c(i,a_H)=X_G+Y_H$.

Store sums on the groups, the blocks and their common
refinement. The first piece of $G$ in the refinement ends
at $a_G$ and has sum $Y_G$. Updating $b_t$ changes one
sum in each partition. Delete a boundary from the refinement
as soon as it has disappeared from both other partitions.
All three partitions only coarsen, so linked lists and
Lemma~\ref{gc:or:near} give constant amortized work per
update or boundary deletion. The total time and space are
$O(n+p)$.

At the inclusive threshold $T=\mu$, at most one live
endpoint per row qualifies. When it exists, we select it.
It is the rightmost endpoint attaining $\mu$. The reverse sweep
selects the leftmost minimizing start for each eligible
right endpoint. Both lists are laminar by Lemma~\ref{ch:sweep}.
\end{proof}

\paragraph{An interval skipped in both directions.}
Give the edges $01,12,23,30$ of the four-cycle weights
$6,5,5,6$ and use the order $0,1,2,3$ with $o=0$. At the
inclusive threshold $T=12$, row $2$ selects $[2,2]$ and
$[2,3]$ of weights $10$ and $11$, grouping positions $2,3$
together. Row $1$ has weights $11,11,12$. The tie deletes
endpoint $1$, so we select $[1,2]$ and skip endpoint $3$
in the same group. By symmetry the reverse sweep also
skips $[1,3]$. We recover it as $[1,2]\cup[2,3]$.

\begingroup
\subsubsection{Finding a separating cut}\label{gc:atoms}

To return separating cuts we need the selections themselves,
since intermediate sets may be too heavy. We organize the selections
into laminar lists. In each list, the sets containing a given vertex
form a chain, which is determined by its smallest member.

A \emph{split} is an unordered bipartition into nonempty sets.
Two splits are \emph{compatible} if they do not cross.
The \emph{crossing graph} joins two listed sets when they
overlap, so a partition into laminar lists is a coloring of this
graph. Each directional list in Lemma~\ref{gc:atoms:one}
has a triangle-free crossing graph.

\Needspace{4\baselineskip}
\begin{lemma}[Decomposition into laminar families]\label{gc:or:lam}
Let $w$ be fixed. Given $q$ intervals on $1,\ldots,N$,
no $w+1$ of which cross pairwise, we can partition them
into $O_w(1)$ laminar families in $O_w(q+N)$ time and space.
\end{lemma}

\noindent Appendix~\prooflocation{app:lam} proves the lemma
by coloring one breadth-first level at a time without
listing the edges of the crossing graph.

\paragraph{Inclusion trees.}\phantomsection\label{ch:inclusions}
In each laminar list, give each distinct set its smallest
proper superset as parent, using an artificial root if
there is none. Replace repeated sets by chains in list
order, attaching the children to the last copy. For each vertex
other than $o$, attach a leaf to the deepest node containing it, or to
the root if none does. A listed node with a given property
is \emph{minimal} if no strict descendant has it. Thus
among equal copies with the property we use the deepest.

To build these trees, scan the positions in order. At each position,
open the intervals starting there, attach the leaf and then close the
intervals ending there. Open intervals in decreasing order of right
endpoint, making each new node a child of the top of a stack before
pushing it. The stack starts with the root. Pop the nodes in reverse nesting order. Bucket sorting gives $O(Hn+q)$ time and
space for $H$ lists of $q$ occurrences in total.

We will also use this scan when a set consists of several
intervals. Take its maximal consecutive pieces and reuse
the same node for all of them. For identical pieces open
the larger set first, breaking remaining ties by list order.
At the opening of any piece, precisely the ancestors of its
set are on the stack. Indeed the piece lies in one piece of
each superset, and a piece of a subset cannot open before
it. Thus all pieces give the same parent. Only openings,
closings and positions to be assigned need to be scanned
once these events are sorted.

\begin{proof}[Proof of Theorem~\ref{gc:atoms:global}]
\leavevmode\phantomsection\label{proof:atoms}%
Use the four orders and $\lambda$ of Lemma~\ref{gc:cover}.
On each order apply Lemma~\ref{gc:atoms:one} with the same
$o$ and the inclusive threshold $T$. Let $\mathcal A$
consist of all eligible sides omitting $o$, and $\mathcal B$
of the selections. Since each eligible cut occurs on some
order, $\mathcal B\subseteq\mathcal A\subseteq
\langle\mathcal B\rangle$. Thus agreement on all selections
is equivalent to agreement on all eligible sides.

For the KT partition, discard the selections with a singleton
on either side. Neither a singleton nor $V\setminus\{o\}$
overlaps any set avoiding $o$, so neither can occur as
an operand. Every eligible nontrivial cut is therefore
still generated by the remaining selections.

Partition each directional list into laminar lists by
Lemma~\ref{gc:or:lam} with $w=2$. Store the order index
and the two bounding gaps with each selection. Build the
inclusion trees twice, once for all selections and once
with the trivial cuts omitted. For either partition assign
each vertex a tuple with one coordinate per tree, namely
the deepest listed node containing it or the root if none
exists. In particular $o$ gets only roots. Each path from
a coordinate to the root identifies all containing sets
in that list. Equal tuples therefore give exactly the desired
classes. Tree traversals and stable integer sorting form
these classes in $O_g(m)$ time and space, including the
input scan, since the number of lists is bounded.

To answer a query, compare the two tuples. If they agree, report
that the vertices are in the same class. Otherwise choose
a differing coordinate and take the deeper of its two nodes,
breaking ties arbitrarily. This node is a listed set. If it
contained both vertices, it would be a strict ancestor of
the other node, contradicting the choice of the deeper node. Its stored order
index and gaps give the required separating cut, nontrivial
in the KT trees. Each query takes constant time. For
$T<\lambda$ both partitions have just one class.
\end{proof}

\subsection{The tree of crossing components}\label{cross:compute}

For the cactus we need to recover crossings as well as
separations. A single omitted cut can cross many selected
cuts. For example, on the unit cycle $0,1,\ldots,n-1$ with $o=0$ and
$n\ge5$, both sweeps skip $[2,n-2]$. It crosses every
selected prefix $[1,k]$ with $2\le k<n-2$.

A component $K$ of the crossing graph is \emph{nontrivial}
if it contains an edge. Its \emph{membership classes}, or
\emph{atoms of $K$}, form the partition $\Pi(K)$ of
Section~\ref{intro:results}, identifying each set with its
split. Two vertices lie in the same atom of $K$ exactly
when they agree on membership in every set in $K$.
Cuts in other components may separate them.

Bencz\'ur and Goemans~\cite[Section~5]{gcbg} organize the
components and their atoms in a tree. The following result
lets us build this tree from generators alone. It also applies
to the heavier witnesses in Section~\ref{chapter:host}.

In a tree with leaf set $V$, an edge represents the split
obtained by deleting it. The \emph{branches} at a node
are the components left after deleting the node.

\Needspace{12\baselineskip}
\begin{theorem}[Crossing components of a generated family]\label{cross:transfer}
Let $\mathcal A,\mathcal B$ be families of nonempty subsets
of $V\setminus\{o\}$ satisfying
\[
  \mathcal B\subseteq\mathcal A\subseteq\langle\mathcal B\rangle .
\]
\begin{enumerate}
\item Inclusion induces a bijection $K\mapsto K'$ between
the nontrivial crossing components of $\mathcal B$ and
$\mathcal A$, with $K\subseteq K'$ and $\Pi(K)=\Pi(K')$.
Any split of these classes compatible with every member
of the component isolates one class.
\item For $n\ge2$ there is a tree with leaf set $V$, no node
of degree two and at most $2n-3$ edges. Each $K'$ has a
distinguished node whose branch leaf sets are the classes
of $\Pi(K')$. Each isolated $X\in\mathcal A$ is represented
by a tree edge. Each nonisolated $X\in\mathcal A$ is a union
of branch leaf sets at a unique distinguished node, that of
its component, with at least two branches on each side.
\item For every $X\in\mathcal A\setminus\mathcal B$ there
is a nontrivial component $K$ of $\mathcal B$ with
$X\in\langle K\rangle$. If $X$ is isolated in $\mathcal A$,
its edge is incident to the node for $K'$.
\end{enumerate}
\end{theorem}

Some tree edges may represent splits outside $\mathcal A$.
Part~3 locates the isolated cuts of least weight missed by the
sweeps. In this application, as we will see, every edge incident
to a distinguished node represents a cut of that weight.

\begin{proof}
Consider one step of a generating expression. If $P$
overlaps $X\cap Y$, both $X$ and $Y$ meet $P$ and contain
a vertex outside it. At least one misses a vertex of $P$
and hence overlaps $P$.

If $P$ overlaps $X\cup Y$ and $X,Y$ overlap, then again $P$
overlaps at least one operand. Indeed, $P$ contains a
vertex outside the union. If neither operand overlapped
$P$, any operand meeting $P$ would lie inside it. The other operand
meets the first and would also have to lie inside $P$, a
contradiction.

Fix a generating expression for each member of $\mathcal A$,
using the set itself for a member of $\mathcal B$. At any
operation the two operands overlap. Tracing this crossing
back through one operand and then the other yields two
overlapping generators, one from each expression. Induction
therefore puts all generators of an expression in one
component of $\mathcal B$.

Now let $P,Q\in\mathcal A$ cross. Tracing back through
$Q$ and then $P$ gives a generator of $Q$ crossing $P$
and a generator of $P$ crossing that generator of $Q$.
Thus the two expressions use the same nontrivial component
of $\mathcal B$. Reversing the roles of $P,Q$ shows that
$Q$ too has a neighbor there. This argument connects
each set directly to a generator, even if intermediate
sets lie outside $\mathcal A$. Along a path of crossings
the component of the generators therefore stays the same.
Since every old crossing persists, this proves the
bijection. Every new membership is determined by the
memberships in that component, so its classes are unchanged.

\paragraph{Nesting of the components.}\phantomsection\label{cross:nesting}%
For each component $K$ of $\mathcal B$ let $U_K$ be the union
of its sets. The membership class containing $o$ is $V\setminus U_K$.
Form a family consisting of every $U_K$, all membership classes
that omit $o$, the singletons $\{v\}$ for $v\ne o$ and
$V\setminus\{o\}$. We claim this family is laminar.

Consider distinct components $K,L$ with
$U_K\cap U_L\ne\varnothing$. Choose intersecting sets
$X\in K,Y\in L$. They must be nested, say $X\subsetneq Y$.
Any crossing neighbor of $X$ meets $Y$ and cannot contain
it, so it too lies inside $Y$. Following crossing edges
in $K$ gives $U_K\subseteq Y$.

Every $Z\in L$ meeting $U_K$ meets some $X'\in K$.
If $X'\subsetneq Z$, the same reasoning gives
$U_K\subseteq Z$. The alternative $Z\subsetneq X'$
would give
\[
             U_L\subseteq X'\subseteq U_K\subseteq Y\subseteq U_L ,
\]
forcing $X'=Y$ in different components. Thus $U_K$ lies
in a single class of $L$ that omits $o$. This proves
laminarity. Equality $U_K=U_L$ requires $Y=U_L$, in which
case $Y$ has no crossing neighbor and $L$ is a singleton.

Build the inclusion tree on the distinct sets of this
family and attach $o$ above its root. For each nontrivial
$K$ distinguish the node $U_K$. Its children are exactly
the classes of $K$ that omit $o$, since every component
strictly inside $U_K$ lies in one such class. The branch
toward $o$ gives the remaining class. A crossing pair witnesses at
least four classes, so every distinguished node has
degree at least four.

For $n\ge3$ the singletons and omission of duplicates
ensure that every internal node has at least two children
and hence degree at least three. There are at most $n-2$
internal nodes and $2n-3$ edges. For $n=2$ use just the
unique edge.

\paragraph{Compatible splits and omitted sets.}
Fix a nontrivial component and a split $D\mid E$ of its
classes compatible with every member. For each member,
compatibility puts one of its two sides wholly in $D$ or
wholly in $E$. Choose that side. No member gives $D\mid E$
itself, since it has a crossing neighbor. The chosen sides
of any two crossing neighbors intersect, so they lie in
the same part of $D\mid E$. By connectivity all chosen
sides lie in one part. The other part is undivided and
hence consists of a single class. Conversely, a split of
the classes crossing a member uses at least two classes
on each side.

For $X\in\mathcal A\setminus\mathcal B$ the generating
expression uses at least one operation. Its generators
therefore belong to a nontrivial component, and $X$ is a
union of its classes. If $X$ is isolated in $\mathcal A$,
compatibility forces its split to isolate one class. The
edge leading to that class represents the split. An isolated
selection $X$ already has an edge for $U_K=X$ with
$K=\{X\}$. Every nonisolated member is a union of classes
with at least two on either side, since it has a crossing
neighbor.

A tree edge is compatible with every union of branches at
every node. To compare splits represented at two
distinct nodes, consider the path between them. At each node
one side of its cut avoids the path. These two sides are
disjoint. Moreover, a split using at least two branches on
each side leaves a branch of each side off the path. Seen
from the other node those two branches lie in a single
branch, so the split cannot be represented there. This proves
uniqueness. The same tree thus works for both families.
\end{proof}

Consecutive cuts along a deletion path differ at one
vertex. In Section~\ref{chapter:host} we use the following
restriction on their positions in the tree.

\Needspace{5\baselineskip}
\begin{corollary}[Changing one vertex]\label{cross:one}
In the tree of Theorem~\ref{cross:transfer}, let
$X\subsetneq Y$ be represented at distinct distinguished
nodes at distance $d$, each split using at least two
branches on each side. Then $|Y\setminus X|\ge d+1$.
In particular, if two members of $\mathcal A$ differ at
one vertex, they belong to the same nontrivial component
or at least one is represented by a tree edge.
\end{corollary}
\begin{proof}
Take the path from the node of $X$ to the node of $Y$.
At each end, the branches off the path contain vertices
on both sides of the corresponding cut, whereas the cut
at the other end is constant on all those branches. Since
$X\subset Y$, the set $Y$ contains all leaves off the path
at the first end, and $X$ misses all such leaves at the
last end. Each end therefore contributes at least one
vertex of $Y\setminus X$. So does each internal path node,
since its degree is at least three and any leaf on an
off-path branch there belongs to $Y$ and lies outside $X$.
\end{proof}

\subsubsection{Finding crossings between different orders}\label{ch:search}
The crossing graph can have quadratically many edges even
for one order. We find its components without listing the edges.

\paragraph{Breadth-first search.}
Say that $X$ \emph{mixes} $Y$ if $Y$ meets both $X$
and its complement. Then $Y$ either overlaps $X$ or
strictly contains it. Start each component at an
undiscovered set of maximum cardinality. When we remove $X$ from the
queue, we add each previously undiscovered $Y$ that $X$ mixes.

This finds exactly the undiscovered neighbors of $X$.
Indeed, all strict supersets of $X$ have already been
discovered. For a starting set this follows from maximality.
Otherwise, the search found $X$ while processing a set that also mixed
every superset of $X$. By the end of that step, all these supersets had
been discovered.

In each target inclusion tree, every listed ancestor of
a mixed node is also mixed. Thus we can start at the minimal
mixed nodes and walk up, skipping nodes seen earlier. The
next lemma bounds the number of these starting points even when
$X$ mixes a long chain of sets.

\Needspace{11\baselineskip}
\begin{lemma}[Crossings between two laminar families]\label{gc:or:mixed}
Let two laminar lists of sets avoiding $o$ be given by
their inclusion trees, one source and one target.
For each source set $X$, let $Y_1,\ldots,Y_k$ be the
minimal target sets mixed by $X$. Then
\[
 k\le
 \begin{cases}
  2 & \text{if both lists consist of intervals in one order},\\
  3 & \text{if all sets have weight at most }L_0<5\lambda/4
        \text{ in one graph with }\lambda>0 .
 \end{cases}
\]
Under either hypothesis, the targets crossing $X$ form
the union of at most $k$ ancestor paths. For all $X$ together
a deterministic algorithm finds the $Y_i$, a vertex in
$X\cap Y_i$ and one in $Y_i\setminus X$ for each $i$, and
the path endpoints in time linear in the total size of the
two trees.
\end{lemma}
\begin{proof}
Fix $X$. The minimal targets $Y_1,\ldots,Y_k$ mixed by $X$
are disjoint. On a common order each contains a boundary gap
of $X$ in its interior, giving $k\le2$ regardless of weights.

For the second bound, each $Y_i$ has two nonempty parts
$A_i=X\cap Y_i$ and $B_i=Y_i\setminus X$. Thus
\[
  2w(A_i,B_i)=c(A_i)+c(B_i)-c(Y_i)\ge 2\lambda-c(Y_i),
\]
where $w(A_i,B_i)$ is the total edge weight between the
parts. For different $i$ these edges form disjoint subsets
of the boundary of $X$.
Consequently, writing $g=L_0/\lambda$,
\[
   2k\lambda\le 2c(X)+\sum_{i=1}^k c(Y_i)\le (k+2)g\lambda,
   \qquad k\le\left\lfloor\frac{2g}{2-g}\right\rfloor .
\]
Hence $k\le2$ for $g<6/5$ and $k\le3$ throughout the
stated range.

Appendix~\prooflocation{app:mixed} uses this bound to find
the minimal mixed nodes and a vertex on each side of $X$
in each one. The algorithm works on the two inclusion
trees alone, without scanning any graph edges.

\paragraph{Mixed and crossing paths.}
Let $r_X$ be the lowest common ancestor of the leaves of
$X$ in the target tree. A postorder traversal of the source
tree computes all $r_X$, combining child answers by
constant-time lowest common ancestor queries~\cite{lca}.
The paths from the minimal mixed nodes up to but excluding
the artificial root contain exactly the mixed targets.
Every such target meets $X$ and is comparable with $r_X$.
Those at or above $r_X$ contain $X$, and those strictly
below it cross $X$. A minimal mixed node $R$ at or above
$r_X$ therefore gives an empty crossing path. Otherwise
the path runs from $R$ to the child of $r_X$ containing
$R$, found by a level ancestor query~\cite{level}.
\end{proof}

For $H$ lists with $q$ occurrences in total, apply
Lemma~\ref{gc:or:mixed} to every ordered pair of lists.
This costs $O(Hq+H^2n)$, including both sets of vertex
leaves in every pair. During breadth-first search use the
full paths, stopping just before the artificial root.
Deactivate each occurrence on discovery, including the
first set of each component. With one structure per list,
Lemma~\ref{gc:or:near} lets us walk up from each minimal
mixed node visiting only undiscovered nodes. We charge
one visit per discovery and one stopping test per path.
Using buckets by cardinality for the starting sets gives
$O(H(q+n))$ work after preprocessing. Equal copies do not
cross one another and have the same neighbors. They are
therefore either in one nontrivial component or all isolated.

Section~\ref{chapter:host} asks for all sets crossing $X$
regardless of the search history. There we use only the
shorter paths ending strictly below $r_X$.

\subsubsection{Constructing all the component graphs}\label{ch:contacts}

We need one quotient graph per component, both for the cactus
and later for the polygons. Although a graph edge can contribute
to many quotients, we record it individually only where the
paths from its endpoints first meet.

\paragraph{Weights between subtrees.}
Discard loops and give each graph vertex its own leaf in
a rooted tree, attaching a leaf at its node if necessary.
A contracted vertex may carry several original labels.
We use its leaf for all incident edges and keep the label
map separately. When the endpoints are original vertices,
we can give the individual labels their own leaves.

Write $d_i$ for the boundary weight of the subtree at $i$,
with $d_i=0$ at the root. The path of a graph edge
\emph{turns} at the lowest common ancestor $v$ of its
endpoint leaves. For distinct children $i,j$ of $v$ let
$w_{ij}$ be the total edge weight between their subtrees.
Let $p_i$ be the total weight from the subtree at $i$ to
the exterior of the subtree at $v$.

\Needspace{12\baselineskip}
\begin{lemma}[Weights between subtrees]\label{ch:turn}
In the real-register model, all $d_i$, all $p_i$ for
nonroot nodes and the nonempty lists of records contributing
to each $w_{ij}$ can be computed in time and space linear
in the number of nodes, labels and records.
For every internal node $v$ and child $i$ of $v$ we have
\begin{equation}\label{ch:exterior}
          p_i=d_i-\sum_{j\ne i}w_{ij},\qquad
          d_v=\sum_{i\text{ child of }v}p_i ,
\end{equation}
where the first sum ranges over the siblings of $i$.
For a set $I$ of children of $v$, the boundary weight of
the union of their leaf sets is
\begin{equation}\label{in:boundary}
              \sum_{i\in I}d_i-2\sum_{\{i,j\}\subseteq I}w_{ij}.
\end{equation}
\end{lemma}
\noindent See Appendix~\prooflocation{app:tree} for the proof.

We can find the turns and child indices without doing
arithmetic on the weights. We use the full calculation here and in
Section~\ref{ft:sec:fixed}. In Section~\ref{input:length}, we also use
the indices alone when weights occupy many words.

\paragraph{The quotient at a crossing component.}
Let $H\ge1$ laminar lists contain $q$ occurrences in all.
Each list comes with its inclusion tree, in which $o$ is attached
at the artificial root. Let $p$ be the number of input edge records,
including parallel copies.

We contract the atoms of each component $K$ to obtain
its quotient $G_K$. The sets in $K$ have union $U_K$,
and $V\setminus U_K$ is the atom containing $o$. For an isolated
occurrence the only other atom is the listed set itself.
The \emph{local inclusion tree} of a list at $K$ retains
only its occurrences in $K$, now viewed as sets of atoms.
Its leaves are the atoms of $K$, including the one containing $o$.

\Needspace{12\baselineskip}
\begin{lemma}[Component tree]\label{gc:or:components}
Given the component of each occurrence, a deterministic
algorithm constructs the tree of Theorem~\ref{cross:transfer},
all local inclusion trees and the quotient $G_K$ on the atoms
of each component $K$ in $O(p+H(n+q))$ time and space. After
pooling parallel edges,
\[
 \sum_K |V(G_K)|=O(n+q),\qquad
 \sum_K |E(G_K)|=O(p+n+q),\qquad
 \sum_{K\ \mathrm{nontrivial}} |V(G_K)|=O(n).
\]
These counts include the atom containing $o$ in each quotient.

Given $k=O(1)$ orders per quotient, one can construct $k$
circular orders of $V$ in $O(k(n+q))$ additional work. For
each $1\le i\le k$, global order $i$ displays every tree-edge
split and every split lifted from order $i$ of any quotient.
If the lists together are laminar, one can find an order
displaying all listed sets in $O(H(n+q))$ time and space
without the graph edges.
\end{lemma}
\begin{proof}
First build an auxiliary tree with a common root, one node
per component (including each isolated occurrence) and
one leaf per vertex. The leaves below $K$ must be exactly
$U_K$. Each child of $K$ then contributes leaves to just
one atom of $K$, by the \hyperref[cross:nesting]{nesting
argument in Theorem~\ref*{cross:transfer}}. Group children with identical
memberships in the sets of $K$. Each group gives one atom
that omits $o$. Appendix~\prooflocation{app:components}
finds each component's parent from a single representative
leaf, then builds the groups and the local inclusion trees
in $O(H(n+q))$ total time and space.

There are $O(n+q)$ atoms in all, since each component has
at most one more atom than it has children. For a nontrivial
component $K$, a crossing pair gives at least four classes,
so the number $b_K$ of children is at least three. Thus $K$
has at most $b_K+1\le2(b_K-1)$ atoms. In a tree with $n$ leaves,
summing the number of children minus one over all internal
nodes gives $n-1$. The nontrivial components therefore have
at most $2(n-1)$ atoms in total.

\paragraph{Edges in the quotients.}
Apply Lemma~\ref{ch:turn} to the auxiliary tree. An edge
inside $U_K$ joining distinct atoms must turn at $K$, since
each child lies in one atom. Replace the endpoints of every
edge turning at $K$ by their atoms and discard loops.
All other contributions come from edges leaving $U_K$.
For each child $i$ with $p_i>0$, add an edge of weight
$p_i$ from its atom to $V\setminus U_K$. In computing $p_i$ we
subtract the weight going to \emph{all} siblings, including
those in the same atom, since those edges are internal
to $U_K$.

Every union of atoms has the same cut weight in the
quotient as in the original graph. In particular, a lower
bound $\lambda$ on proper cuts still holds in the quotient.
There are at most $p$ turns and one exterior total per
child. Integer sorting by component and endpoints combines
parallel edges.

\paragraph{Expanding local orders.}
Fix $1\le i\le k$. At each component, start just after the atom
containing $o$ and read the other atoms in order $i$.
This orders the groups of children. Traverse the tree
in that order, breaking ties arbitrarily within groups
and at the common root. Every displayed local split has
a side avoiding $o$ that is an interval. It expands to a consecutive
block of leaves, so global order $i$ displays the lifted
split. Writing the leaves once per traversal takes
$O(k(n+q))$ work in all.

To obtain the tree of Theorem~\ref{cross:transfer}, insert
a node between $K$ and each group of children forming an
atom. Suppress unlabeled degree-two nodes, keeping a
pointer from each isolated occurrence to its resulting
edge. Suppression identifies repeated descriptions of
the same split. The resulting tree is precisely the tree
of distinct sets in the proof of that theorem. Every
group and every component has consecutive leaves in all
$k$ orders, so every tree-edge split is displayed.

For a laminar family each occurrence is isolated, with the
listed set and its complement as its two atoms. Expanding
the unique order of each pair displays the whole family
without using any graph edges.
\end{proof}

\endgroup

\subsection{Constructing the cactus and counting minimum cuts}\label{sec:reader}

The component tree supplies the branches of each cactus cycle.
We now order these branches, treating the minimum on one prescribed order
and the global minimum on a cover together.

\Needspace{5\baselineskip}
\begin{lemma}[Merging a bounded list of orders]\label{lead:reader}
Let $G$ have connected positive support, and let $O(1)$
circular orders cover $\mathcal C_\lambda$. In deterministic
$O(n+p)$ time and space one can construct a single order
displaying $\mathcal C_\lambda$ and compute $\lambda$, a
minimum cut, the labeled cactus, the count and the separation
index of Theorem~\ref{ft:interval} for this family.
\end{lemma}

For two crossing minimum cuts, each corner weighs at least
$\lambda$. For two crossing cuts of minimum weight $\mu$
in a fixed order, each corner is an arc and weighs at least
$\mu$, even if $\mu>\lambda$.

\Needspace{12\baselineskip}
\begin{lemma}[Edge weights around a cycle of classes]\label{cross:ring}
Let $\mathcal F$ consist of all global minimum cuts for
$\lambda>0$, or all lightest cuts displayed by one
prescribed order. In the latter case the minimum may be
zero and we allow lexicographic weights as in
Theorem~\ref{ft:interval}. Write $\mu$ for the common weight
of the cuts in $\mathcal F$. In each nontrivial crossing
component the membership classes admit a cyclic order
$D_1,\ldots,D_d$ satisfying
\begin{equation}\label{cross:contacts}
     2w(D_i,D_{i+1})=\mu,\qquad
     w(D_i,D_j)=0\quad\text{for nonneighbors}.
\end{equation}
Indices are cyclic. A nonempty proper union of classes gives
a cut in $\mathcal F$ if and only if it is a run in this
cyclic order. In the prescribed case the classes occur as
consecutive blocks in that order on the given circle.
\end{lemma}
\begin{proof}
We add cuts to a crossing component one at a time. The
first two cuts give four classes in cyclic order. Every
subsequent cut refines that order by subdividing classes.
For tuples we compute weights coordinatewise and compare
them lexicographically. A sum of nonnegative weights is
zero only if every summand is zero.

\paragraph{Two crossing cuts.}
Take two crossing cuts in $\mathcal F$ with sides $A,B$
avoiding $o$. Their four corners are
\[
     A\cap B,\quad B\setminus A,\quad
     V\setminus(A\cup B),\quad A\setminus B .
\]
All are nonempty proper sets. On a prescribed circle these
are arcs in cyclic order up to reversal. The inequalities
\[
 c(A\cap B)+c(A\cup B)\le 2\mu,\qquad
 c(A\setminus B)+c(B\setminus A)\le 2\mu
\]
are equalities, since every term on the left is at least
$\mu$. Thus all four corners have weight $\mu$. The slack in each
inequality is twice the edge weight between a pair of opposite
corners, so both of these edge weights vanish. The union of two
neighboring corners
is $A$, $B$ or the complement of one of them. Twice the
edge weight between these neighbors is therefore
$\mu+\mu-\mu=\mu$. Denote this common edge weight by $u$,
so $2u=\mu$ without any division.

\paragraph{Adding another cut.}
Add the remaining cuts of the component one at a time,
each crossing an earlier cut. Suppose the classes so far
satisfy~\eqref{cross:contacts} and, in the prescribed
case, are consecutive on the circle. Each nonempty proper
run has weight $2u=\mu$, since just two neighboring pairs
straddle its boundary. In particular, isolating a single
class gives a cut of weight $\mu$.

The new cut meets at least two old classes on each side,
since it crosses an earlier cut that is constant on every
old class. Thus for every class it divides, it crosses the
cut isolating that class. Apply the four-corner calculation
to these two cuts. The pieces of the divided class each
have boundary weight $\mu$, with weight $u$ between them.
Each piece therefore sends weight $u$ outside the class,
all to its own side of the new cut.

On a prescribed circle the pieces are arcs. When $\mu=0$,
all edge weights between distinct refined classes vanish,
including those between the new pieces. This proves the
induction step at zero.

For $\mu>0$ each divided class contributes $u$ to the new
cut of weight $2u$, so at most two classes are divided.
Suppose both neighbors of a divided class are undivided.
Each sends weight $u$ to the piece on its own side. They
must send it to different pieces, since each piece has
only $u$ going outside the class. This determines the order
of the pieces.

If two adjacent classes are divided, each still has an
undivided neighbor, since there are at least four classes.
In each divided class, one piece sends all its external
weight to that neighbor. The two remaining pieces account
for the entire weight $u$ between the divided classes.
Placing those pieces next to each other
preserves~\eqref{cross:contacts}.

These subdivisions agree with the prescribed circle when
one is given. With two divided classes, both changes of side
occur inside them. With just one divided class, the other
change lies between undivided classes, since each side meets
at least two old classes. In either case the undivided
neighbor abuts the piece on its own side.

Finally, when $\mu>0$, the weight of a union of classes is
$u$ times the number of changes of side around the cycle.
It equals $\mu$ precisely for two changes. At zero every
union has weight zero, but only runs are displayed on the
prescribed circle. This proves the characterization in
both cases.
\end{proof}

\begin{proof}[Proof of Theorem~\ref{ft:interval} and Lemma~\ref{lead:reader}]
For $n=2$ sum the weights between the two vertices and return
the unique cut. One marked edge gives the tree and cactus, and
two labels are separated exactly when they map to different
vertices.

\paragraph{Recovering the tree and the cycles.}
Use the same $o$ on all orders. Apply Lemma~\ref{ch:sweep}
in both directions to find the least displayed weight $\mu$
and an interval attaining it. If the orders cover all global minimum
cuts, then $\mu=\lambda$. For one prescribed order $\mu$ may
be a tuple. Keep the two lists of extreme intervals on each
order attaining $\mu$. By Lemma~\ref{gc:atoms:one} these laminar
lists together generate the family $\mathcal F$ of displayed
cuts of weight $\mu$.

The lists share an order or consist of cuts of weight
$\lambda>0$. Thus Lemma~\ref{gc:or:mixed} applies to their
crossing search. Build the tree by Lemma~\ref{gc:or:components}.
By Theorem~\ref{cross:transfer} the branches at each distinguished
node are the membership classes of the corresponding component
in the full family $\mathcal F$.

On a prescribed order, sort one representative of each class
by component and position. This works even when $\mu=0$. For global
minimum cuts, \eqref{cross:contacts} shows that removing the class containing $o$ leaves
a path. Two remaining classes are adjacent on this path exactly when the
weight between them is positive. To recover these paths it suffices to
scan the positive edges. Each edge joining two such classes turns
at the component node. Record the pair there, remove duplicates
by counting sort and reinsert the removed class between the ends of each path.

Root the tree at the leaf $o$. At each distinguished
node $Q$, now called a \emph{cycle node}, order the
branches cyclically as above and list the children starting
just after the parent branch. Mark the edge of each isolated
selection and every edge incident to a cycle node.
Every incident edge gives a cut in $\mathcal F$, since a single
branch is a run.

The marked edges represent exactly the isolated members
of $\mathcal F$. A tree edge crosses no represented split.
Conversely, each isolated minimum was either selected,
in which case we marked its edge, or omitted. In the
latter case Theorem~\ref{cross:transfer} puts it on an
edge incident to a cycle node, even if the branch on that
edge contains just $o$.

Every other member is a run at a cycle node. Traverse the
tree in the prescribed child order at cycle nodes and any
child order elsewhere. Reading the leaves other than $o$
in traversal order and inserting $o$ at the beginning gives
one circular order displaying every cut in $\mathcal F$.

\paragraph{From the tree to the cactus.}
Replace each cycle node of degree $d$ by a cycle of $d$
vertices, called \emph{ports}, one per incident edge in
cyclic order. Attach each old tree edge to its assigned
port at each replaced endpoint. An edge joining two cycle
nodes now joins two ports. Contract every tree edge
incident to a port and every unmarked edge. Each input
vertex carries its labels to the resulting cactus vertex.

The tree structure prevents two ports of one cycle from
being identified. Removing all edges of that cycle leaves
its ports in separate components, each carrying the labels
of the corresponding branch. Thus deleting two cycle edges
yields exactly the splits into two runs of branches.
In particular, we can still isolate a single branch after
contracting its incident tree edge. Every remaining marked
edge is a bridge. This gives precisely the required cuts.
One cut can still have two descriptions, as in
Figure~\ref{fig:qq}.

\begin{figure}[!htbp]
\centering
\begin{tikzpicture}[x=1pt,y=1pt,line cap=round,line join=round,
  site/.style={circle,draw=navy,fill=white,inner sep=0pt,minimum size=5.5pt},
  qp/.style={draw=navy,rounded corners=1pt,fill=white,inner sep=2pt}]
  \begin{scope}
  \draw[teal,densely dashed,thick] (0,52)--(0,0) (88,52)--(88,0)
                                          (0,52)--(88,0) (88,52)--(0,0);
  \draw[navy,thick] (0,52)--(88,52) (0,0)--(88,0);
  \foreach \x/\u/\v in {0/A/D,44/B/E,88/C/F}{
    \node[site,label=above:{$\u$}] at (\x,52) {};
    \node[site,label=below:{$\v$}] at (\x,0) {};
  }
  \end{scope}
  \begin{scope}[xshift=165pt]
  \draw[navy] (0,52)--(0,26)--(0,0) (0,26)--(36,0)
              (73,26)--(73,52) (73,26)--(73,0) (73,26)--(108,26);
  \draw[teal,very thick] (0,26)--(73,26);
  \node[qp] at (0,26) {$Q_1$};
  \node[qp] at (73,26) {$Q_2$};
  \node[site,label=above:{$A$}] at (0,52) {};
  \node[site,label=below:{$B$}] at (0,0) {};
  \node[site,label=below:{$C$}] at (36,0) {};
  \node[site,label=below:{$D$}] at (73,0) {};
  \node[site,label=right:{$E$}] at (108,26) {};
  \node[site,label=above:{$F$}] at (73,52) {};
  \end{scope}
  \begin{scope}[xshift=373pt]
  \draw[navy,thick] (0,26)--(-28,52)--(-56,26)--(-28,0)--cycle
                  (0,26)--(28,52)--(56,26)--(28,0)--cycle;
  \foreach \x/\y/\v/\pos in {-28/52/A/above,-56/26/B/left,-28/0/C/below,
                              28/0/D/below,56/26/E/right,28/52/F/above}{
     \node[site,fill=navy,label=\pos:{$\v$}] at (\x,\y) {};
  }
  \draw[teal,thick,fill=white] (0,26) circle (3.5pt);
  \end{scope}
\end{tikzpicture}
\caption{The graph, its marked tree rooted at $A$ and its
cactus. Solid graph edges weigh one and dashed edges $1/2$.
All seven tree edges are marked. The highlighted edge $Q_1Q_2$
for $ABC\mid DEF$ contracts to the unlabeled vertex shared by
both cycles. Either cycle gives this minimum cut.}
\label{fig:qq}
\end{figure}
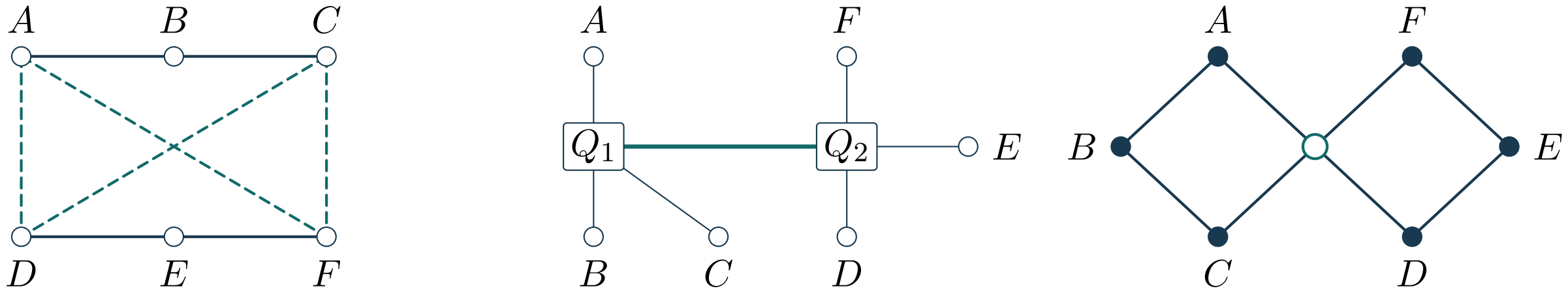

\Needspace{9\baselineskip}
\paragraph{Counting each cut once.}
Before contraction each marked tree edge represents one isolated optimal
cut. These cuts are distinct since
the tree has no internal node of degree two. In particular,
we count $ABC\mid DEF$ just once in Figure~\ref{fig:qq}.

A cycle node $Q$ has degree $d_Q\ge4$, since a crossing
pair has four nonempty corners. Of the $\binom{d_Q}{2}$
pairs of cycle edges, the $d_Q$ adjacent pairs isolate
single branches, already counted at marked edges. Every
other pair gives at least two branches on each side.
By Theorem~\ref{cross:transfer} its cut belongs to the
nontrivial component at $Q$ and has no other representing
node. Distinct pairs at $Q$ give distinct cuts since
each branch has a label. With $h$ marked edges the total is
\[
                 h+\sum_{Q\ \mathrm{cycle\ node}}
                      \left(\binom{d_Q}{2}-d_Q\right).
\]
The two cycles in Figure~\ref{fig:qq} give six cuts
each, with one in common. The formula gives
$7+(6-4)+(6-4)=11$ distinct minimum cuts.

\paragraph{Counting optimal cuts that separate two vertices.}\label{query:atport}
For two distinct vertices, first count the marked edges
on their tree path. A cycle node off the path contributes
nothing further because the vertices lie in one branch.
At a cycle node $Q$ on the path, let $a,b$ be the ports
used by the path. If the two arcs between them have lengths
$s$ and $d_Q-s$, the additional contribution is
\[
                           s(d_Q-s)-2 .
\]
Indeed, separating the ports requires choosing one edge
of each arc. Exactly two such choices give adjacent
edges, those isolating $a$ or $b$. We have already
counted both as marked edges.

In Figure~\ref{fig:qq} the path from $B$ to $E$ uses
three marked edges and opposite ports at each cycle
node. Thus $3+(4-2)+(4-2)=7$ minimum cuts separate $B$ and $E$.

Appendix~\prooflocation{app:query} implements these queries
in constant time. There are $O(1)$ lists of $O(n)$ intervals.
The crossing search, tree construction and indexing thus
take $O(n+p)$ time and space, including the input scans.
For contracted vertices, a final pass through the original
labels composes the two maps.
\end{proof}

\begin{proof}[Proof of Theorem~\ref{gc:main}]
\leavevmode\phantomsection\label{proof:minima}%
On the positive support $G_0$ apply Lemma~\ref{gc:cover}
at $g=1$, or reuse the cover for any fixed $1<g<5/4$.
Lemma~\ref{lead:reader} gives all outputs, including the
label map, in $O(P)=O(m)$ additional time and space.
\end{proof}

\section{Minimum-weight cuts crossing at most two tree edges}\label{ft:sec:fixed}

Fix a tree $F$ on $V$, whose edges need not belong to $G$.
Write $t(C)=|\partial_F C|$ for the number of tree edges
crossed by a cut $C$. Any nonempty set of tree edges determines
a unique cut crossing precisely those edges. Label one vertex
zero and propagate the labels along tree paths, changing the
bit exactly at the selected edges.
Thus even a path gives $\binom n2$ cuts that 2-respect it.

Deleting one tree edge gives a \emph{fundamental cut}.
Its weight is the \emph{load} $d_e$ on the deleted edge $e$.
We have
\[
 L=\min_e d_e=\min_{t(C)=1}c(C),\qquad
 \mu_F=\min_{t(C)\le2}c(C),\qquad 0<\lambda\le\mu_F\le L.
\]
Both inequalities bounding $\mu_F$ can be strict
(Section~\ref{ft:sec:parity}). To prove Theorem~\ref{ft:main},
we first cover the 2-respecting cuts up to weight $L$
and then enforce the tree constraint when searching the orders.
The same construction works with $\alpha L$ in place of $L$
for any fixed $1\le\alpha<2$.

\Needspace{4\baselineskip}
\begin{theorem}[Circular orders for 2-respecting cuts]\label{ft:display}
Fix $1\le\alpha<2$. Given $G$ and a tree $F$ on $V$,
we can construct $O_\alpha(1)$ circular orders covering
all cuts $C$ with $t(C)\le2$ and $c(C)\le\alpha L$ in
deterministic $O_\alpha(m)$ time and space.
\end{theorem}

The factor two is sharp. In a unit star with $F=G$ and
$n\ge3$, separating a pair of leaves from the rest crosses
two tree edges and costs $2L$. An order displays this cut exactly when the leaves are
consecutive. Each order thus covers at most $n-2$ pairs,
so all $\binom{n-1}{2}$ pairs require at least $(n-1)/2$
orders.

\paragraph{A cheaper cut crossing three tree edges.}
The lightest cut on every order of a cover can violate
the tree constraint. Let $F$ be a star
centered at $A$ with leaves $B,C,D$. Give $G$ just four
edges, $AB,AC$ of weight one and $BD,CD$ of weight two.
The restricted minimum is three, attained by
$\{B\},\{C\},\{B,D\},\{C,D\}$. Every circular order also
displays the cut isolating $A$. This global minimum weighs
two and crosses three tree edges.

The cuts $\{B,D\}$ and $\{C,D\}$ cross. In a single
cactus they would come from one cycle, since splits from
different blocks are compatible. Their alternating boundary
edges would divide the cycle into four arcs. Isolating
those arcs would also give the intersection $\{D\}$ and
the exterior $\{A\}$. Neither is a minimum 2-respecting cut.
Thus no single cactus represents exactly the four optimal cuts.

\subsection{From pairs of tree edges to circular orders}\label{ft:sec:display}

Route each graph edge along its path in $F$. The total weight
of the paths using $e$ is $d_e$. Attaching a leaf at each vertex for
its record endpoints, we compute all loads and $L$ by
Lemma~\ref{ch:turn}. For $e\ne f$ let $p_{ef}$ be the total
weight of the paths using both edges. For the cut $C$ crossing
exactly $e$ and $f$, a graph edge crosses $C$ if and only if
its path uses exactly one of them. Thus
\[
                c(C)=d_e+d_f-2p_{ef}.
\]

The pair improves on both fundamental cuts precisely when
$2p_{ef}>\max\{d_e,d_f\}$. Mukhopadhyay and
Nanongkai~\cite[extended version, Definitions~3.7--3.8
and Observation~3.15]{mn20} use tests of the form
$2p_{ef}>d_e$ to find candidates. Such a test can miss
ties. On a unit triangle with spanning path $e,f$, we have
$d_e=d_f=L=2$ and $p_{ef}=1$, yet the pair gives the
third minimum cut.

For $c(C)\le\alpha L$ the identity above and
$p_{ef}\le\min\{d_e,d_f\}$ give
\[
 p_{ef}\ge(1-\alpha/2)L,\qquad |d_e-d_f|\le c(C)\le\alpha L .
\]
Contract the tree edges whose loads exceed $244L$, the bound
of Theorem~\ref{ft:loads} at scale $U=2L$. On each remaining
edge only a bounded number of disjoint branches can carry
$(1-\alpha/2)L$ each. Lemma~\ref{ft:traffic} uses this
to cover the surviving pairs by paths. If either $e$ or $f$
is contracted, both loads are large and
$p_{ef}\ge\max\{d_e,d_f\}-\alpha L$. This allows us to
replace heavy fundamental cuts by light ones while recovering
the lost pairs (Theorem~\ref{ft:loads}).

After linear preprocessing we answer lowest common ancestor
and level ancestor queries in constant time~\cite{lca,level}.
For static range minima and maxima we obtain the same bounds
by building a Cartesian tree with a monotone stack, breaking
ties by position, and querying lowest common ancestors.
We group records by radix sorting integer keys of polynomial
range in the local input size. This requires no sorting of
real weights.

\subsubsection{Paths for tree edges of bounded load}

\paragraph{The contour walk.}\phantomsection\label{ft:contour}
Given edge-disjoint paths in a tree, we can construct
in linear time a circular order displaying every fundamental
cut and every cut determined by two edges of a single path
in the list.

Orient each path arbitrarily. At every vertex, order the
incident edges cyclically, placing the entering edge of
each path through the vertex immediately before its leaving
edge. These pairs of incidences are disjoint. Attach a leaf
carrying the vertex label in any gap that preserves the pairs.
For instance, where two paths pass through a vertex of
degree four, one cyclic order is
\[
       (e_{\mathrm{in}},e_{\mathrm{out}},f_{\mathrm{in}},f_{\mathrm{out}},
       \text{label leaf}).
\]
On arriving along an edge, the contour walk leaves by the
cyclic successor of that edge. It traverses each edge once in each
direction. This holds for a tree with one edge, and adding a leaf
inserts one trip to the leaf and back. Read the labels
as the walk visits their leaves. Removing one tree edge
gives two subtrees, each visited in one run.

Deleting two edges on an oriented path leaves two outer
subtrees on one side and the middle component on the
other. In the forward direction the walk passes from one
outer subtree to the other without visiting a label in
between. Their runs of labels are therefore consecutive.
Edge-disjointness bounds the total path length by the
number of tree edges. Setting the cyclic orders and
traversing the tree thus take linear time. For a single
vertex, take its unique order.

To use the walk, we must cover the desired pairs by
edge-disjoint paths, allowing a bounded number of such
collections. The following lemma uses a threshold on
$p_{ef}$ alone, so it will apply also to the local
searches in Section~\ref{chapter:return}.

\Needspace{6\baselineskip}
\begin{lemma}[Circular orders for pairs with $p_{ef}\ge\rho U$]\label{ft:traffic}
Fix $D$ and $\rho>0$. Given a tree on $n$ vertices, $p$
graph edge records of nonnegative weight and a scale $U>0$
in a real register, suppose $d_e\le DU$ for every tree edge
$e$. In deterministic $O_{D,\rho}(n+p)$ time and space we
can construct $O_{D,\rho}(1)$ circular orders covering all
fundamental cuts and all cuts crossing exactly two tree edges
$e,f$ with $p_{ef}\ge\rho U$.
\end{lemma}
\begin{proof}
Measure weights in units of $U$ for the analysis. Choose
a fixed dyadic $\delta>0$ with $64\delta\le\rho$. Clearing
fixed denominators lets us compare integer multiples of
weights and $U$. Keep a depth-first order for the
fundamental cuts.

We will cover every pair $e,f$ with $p_{ef}\ge\rho$
by a path and then color the paths so that paths of one
color are edge-disjoint. To bound the number of colors,
fix a tree edge. In each of the two constructions below
we will account for the paths through that edge by
disjoint sets of records using it. Each set has weight
bounded below by a positive constant, while the load
is at most $D$.

\paragraph{Maintaining the endpoint lists.}\phantomsection\label{ft:binupdate}
Root the tree and discard loops and zero-weight records.
For each tree edge $e$, list in preorder the endpoints
below $e$ of records using $e$, one endpoint per record.
If $f$ is below $e$, the endpoints below $f$ form a
consecutive range of weight $p_{ef}$. For $e,f$ in
different branches we seek records joining two such
ranges. We need to detect large values of $p_{ef}$ without
examining all endpoint ranges.

Partition each list into consecutive bins of weight at
most $\delta$, leaving any heavier record alone. Require
the combined weight of any two adjacent bins to exceed
$\delta$. Keeping only complete bins in a range loses at
most $2\delta$ in weight, since at most two bins are cut
and neither can be a singleton.

A postorder traversal constructs the lists without copying
a record at each edge on its path. Put a token of the
record's weight at each endpoint and order the tokens
by vertex preorder, breaking ties arbitrarily. Initially
each token is a bin. At a vertex $w$, concatenate its tokens
and the completed child lists in preorder. Erase both
tokens of every record with lowest common ancestor $w$.
For nonroot $w$ this leaves one token per record using
its parent edge. Merge adjacent bins whenever their
combined weight is at most $\delta$.

To locate a token's bin for erasure, mark the original
starting position of each bin. A merger keeps the earlier
marker. Erasing a token removes its bin's marker only if
the bin empties, so a marker may outlive its token.
The last marker at or before a surviving token identifies
its bin. Concatenation preserves this property because
child lists occupy disjoint preorder ranges. Prepend a
permanently marked position to the path of token positions.
Lemma~\ref{gc:or:near} then gives linear total time for
predecessor queries.

Keep linked lists of tokens and bins. Test each new
adjacency created by concatenation or deletion. When a bin
shrinks or two bins merge, retest both neighbors of the
resulting bin even if the adjacencies are unchanged.
Each merge destroys a bin, each token is inserted and
erased once, and each child list is concatenated once.
Thus the list updates take linear total time and space
\emph{regardless of the loads}. We account separately for
inspecting completed lists before their parents modify them.

\paragraph{Inspecting bounded lists.}
Pairing consecutive bins bounds the number of bins in
a completed list by $2D/\delta+2$. Fix a power of two $B$
above this bound. Before modifying a child list, save
each bin's weight, its two extreme endpoints and their
lowest common ancestor. Since subtrees are intervals
in preorder, this is the lowest common ancestor of all
endpoints in the bin. Identify a bin by the child and
its index there. We save at most $Bn$ descriptions.

At $w$, before concatenating the child lists, inspect
each record whose lowest common ancestor is $w$ and
whose endpoints both differ from $w$. Its tokens are
still in different child lists. Two predecessor queries
give the bin identifiers. Save this pair in child order
for the case of edges in different branches. Each record contributes
at most one pair.

\paragraph{One edge below the other.}
In the list for $e$, take each bin of weight at least
$\delta$ and each pair of consecutive lighter bins.
For each choice request the downward path from $e$ to
the lowest common ancestor of the chosen endpoints.
The two extreme endpoints suffice to find it. Every
record in the choice uses the whole path, and together
these records weigh at least $\delta$.

If $f$ is below $e$ and $p_{ef}\ge\rho$, the range of
endpoints below $f$ has weight at least $\rho\ge64\delta$.
Even after losing $2\delta$ at its ends, it contains a
complete bin of weight at least $\delta$ or two adjacent
lighter bins. The requested path then contains $e,f$.

One record can support requests starting at many
successive edges. We combine requests in a traversal
from the root. At each edge we keep the paths reaching
it, with lower endpoints pairwise incomparable by ancestry.
Process the requests starting at that edge one by one.
If a request ends at or above an existing endpoint, its
path is already covered. If it ends strictly below one,
extend that path. Otherwise start a new path. Each
operation preserves incomparability and leaves every
request so far covered.

For each path through the current edge consider the last
request that set its lower endpoint. Its supporting records,
of weight at least $\delta$, use the current edge and have
an endpoint in the subtree rooted at that path's end.
These subtrees are disjoint and the load is at most $D$,
so at most $D/\delta$ paths use the edge. Later extensions
only append edges farther down. Thus for each request we
can inspect all paths at the current edge in constant time.
Level ancestor queries route each unfinished path to its
next child. Both the total work and the sum of the final
path lengths are linear.

\paragraph{Edges in different branches.}
For tree edges in different branches, a record contributes
only at the lowest common ancestor of its endpoints.
Group the saved pairs of bin identifiers by two integer
sorting passes. Whenever the records for a bin pair
weigh at least $\delta/B^2$ in total, take the path
between the two saved ancestors. Every record in the
group uses the entire path, since its endpoints lie
below those ancestors in different branches.

Let $e,f$ be in different branches with $p_{ef}\ge\rho$.
All records using both edges were inspected at the lowest
common ancestor $w$ of their lower endpoints. In each of
the two child lists the endpoints below the corresponding
edge form a consecutive range. Removing partial bins from
both ranges loses at most $4\delta$ of $p_{ef}$.
At least $60\delta$ remains in at most $B^2$ pairs of
complete bins. Some pair passes the weight test. Its saved
ancestors lie below $e$ and $f$, so its path contains both.
Distinct groups use disjoint records. Each tree edge thus
occurs on at most $DB^2/\delta$ of these paths, giving
linear total length.

\paragraph{Coloring the paths.}
Bucket the paths by the depth of their highest vertices
and process them in increasing order of depth, breaking
ties arbitrarily. Inspect the one or two edges of the
current path incident to its highest vertex. Every earlier
path sharing an edge with it must use one of these. Indeed, both
highest vertices are ancestors of a shared edge, and that of the
earlier path is no deeper. The two constructions together
give at most $D(1+B^2)/\delta$ paths through any edge.
Hence at most $2D(1+B^2)/\delta$ colors are forbidden.
Choose the first available color and record it along the
path. The total path length is linear.
One \hyperref[ft:contour]{contour walk} per color gives the
required orders in linear total time.
\end{proof}

\subsubsection{Replacing forest edges of large load}

In the example of the star centered at $A$, increase the weight of
$BD$ to $1000$. The loads of $AB,AD,AC$ are now $1001,1002,3$,
yet $\{B,D\}$ still weighs three. Contracting the edges of load above
$244L$ identifies both $B$ and $D$ with $A$ and loses this cut. A tree
on the parts $\{B,D\}$ and $\{A,C\}$ recovers it as a fundamental cut.

We will make many such cuts fundamental at once. Here we
need the circular orders obtained from the new trees.
Section~\ref{gc:forest} uses the trees themselves to
bound the weight between parts when forest edges are
deleted. We state the result for a forest, with a bound
independent of the number of components.

Let $F$ now be a forest on $v$ vertices. Each of the $p$
graph edge records has nonnegative weight and both
endpoints in one component of $F$. Fix a scale $U>0$ given
in a real register. A binary labeling may be constant on
some or all components. Its \emph{cost} is the total
weight of graph edges joining opposite bits. A forest edge
crosses if its endpoints have different bits. We count
these crossings over all trees of $F$.

\Needspace{6\baselineskip}
\begin{definition}
A \emph{replacement forest} partitions each original
component into nonempty parts and gives a tree on those
parts. Its edges need not be graph edges. The load of a
new edge is the weight of its fundamental cut lifted to
the original component, counting only graph edges internal
to that component. A replacement forest \emph{preserves}
a labeling if each part is monochromatic.
\end{definition}
The parts then
inherit bits, and projecting graph edges onto them preserves
the cost. The number of crossings in the forest may change.

\Needspace{12\baselineskip}
\begin{theorem}[Reducing loads on a forest]\label{ft:loads}
Given $F$, the $p$ records and $U$, a deterministic algorithm
returns the following in $O(v+p)$ time and space.
\begin{enumerate}
\item A list of at most $65$ replacement forests with all
loads at most $122U$. The first forest is obtained by contracting exactly
those edges of $F$ whose load exceeds $122U$. For every
labeling of cost at most $U$ with at most two crossings in
$F$, some forest in the list preserves the labeling and
the inherited labeling has at most two crossings.
\item For each original tree, at most $64$ circular orders of
its vertices covering every cut of that tree's vertex set
of weight at most $U$ that crosses exactly two tree edges,
each of load greater than $121U$.
\end{enumerate}
\end{theorem}

\begin{proof}[Proof of Theorem~\ref{ft:display} using Theorem~\ref{ft:loads}]
\leavevmode\phantomsection\label{proof:treeorders}%
Set $U=2L$ and fix a cut that 2-respects $F$ and weighs
at most $\alpha L<U$. Suppose the contraction removes a tree
edge crossed by this cut. The cut must cross two tree edges,
since in the case of one edge its load equals the cut weight.
One load exceeds $122U$ and the two differ by at most
$\alpha L$, so both exceed $121U$. Part~2 covers this cut.

Project the graph onto the first replacement tree and
discard loops. Each path retains exactly its uncontracted
edges, preserving the corresponding $d_e$ and $p_{ef}$. Apply
Lemma~\ref{ft:traffic} with $D=122$ and
$\rho=(1-\alpha/2)/2>0$. This covers every remaining
fundamental cut and every surviving pair of interest,
since $p_{ef}\ge(1-\alpha/2)L=\rho U$. Expanding each
part into a consecutive block restores these cuts on $F$.
For fixed $\alpha$ the number of orders is bounded and
the time and space are linear.
\end{proof}

\paragraph{Reducing the loads (proof of Theorem~\ref{ft:loads}).}
Root each tree and write $S_e$ for the vertices below $e$.
Our aim is to group tree edges $e,f$ of large load on paths
where every pair gives a light cut. Fix one end edge $a$
of a group. It suffices to make the cut of $R_e=S_a\triangle S_e$
fundamental for each other edge $e$ of the group, since
\[
                    R_e\triangle R_f=S_e\triangle S_f .
\]
A pair avoiding $a$ then gives a cut crossing just two edges of the new tree.

The obstacle is that an intervening edge can have much
larger load than either $e$ or $f$. Section~\ref{ft:paths}
retains a narrow range of loads at a time, so the paths
using both $e$ and $f$ carry a majority on each intervening
edge that remains. Section~\ref{ft:groups} uses the
resulting paths to form compatible groups, and
Section~\ref{ft:realize} realizes their cuts in trees.

\paragraph{Capping the weights.}
We will group loads by their integer parts in units of
$U$. To keep these integers small, cap each input record
at $123U$. Every cut whose weight
changes still weighs at least $123U$, since a capped record
crosses it. Thus comparisons with $U$, $121U$ and
$122U$ are unchanged. A cut of weight at most $122U$
before or after capping retains its exact weight. Split
each capped weight into at most $123$ pieces of weight
at most $U$ by repeated subtraction and a final remainder.
Treat the pieces as separate records.

For the rest of the construction, measure the capped
weights in units of $U$. Let $A_e$ consist of the records
whose paths use edge $e$ of $F$, and let $w(A)$ denote
the weight of a set of records. Put
\[
   d_e=w(A_e),\qquad p_{ef}=w(A_e\cap A_f),\qquad
   \Delta(e,f)=w(A_e\triangle A_f).
\]
For distinct edges in one tree, $\Delta(e,f)$ is the capped
weight of the cut crossing exactly $e$ and $f$. The triangle inequality
follows from $A_e\triangle A_f\subseteq
(A_e\triangle A_h)\cup(A_h\triangle A_f)$ for every $h$.
If $\Delta(e,f)\le1$, then
\[
       |d_e-d_f|\le1,\qquad w(A_e\setminus A_f)\le1 .
\]

\paragraph{Which pairs to recover.}
For the first replacement forest, contract every edge with
$d_e>122$. Each surviving edge retains its original
fundamental cut weight. If every crossing edge of $F$ survives,
contraction joins equal bits and preserves the number of
crossings. In particular, a labeling of cost at most one
with at most one crossing per tree survives, since each
such edge then has load at most one.

It remains to treat two crossings in a single tree. Call
distinct edges $e,f$ of that tree a \emph{target pair} if
\[
             \Delta(e,f)\le1,\qquad \min\{d_e,d_f\}>121.
\]
Every lost pair of cost at most one is a target pair,
since one load exceeds $122$ and the other differs by
at most one. Part~2 also requires target pairs for which
both loads are at most $122$.

To group loads by their integer parts, compute the subtree
sums of Lemma~\ref{ch:turn}, storing each partial sum as
a signed integer multiple of $U$ and a real remainder in
$[0,U)$. Each piece weighs at most $U$. Combining two
remainders takes at most one carry or borrow, and the
integer parts have magnitude $O(1+p)$. This gives the load
indices without a floor operation on real registers.
Tabulating $iU$ through $i=123p+2$ takes $O(1+p)$ additions.
All integer sorting keys below have polynomial range in
$2+v+p$.

\subsubsection{Finding paths within a load range}\label{ft:paths}

Each target pair $e,f$ determines an integer
$j=\lfloor\min\{d_e,d_f\}\rfloor$. Both loads lie in
$[j,j+2)$, since they differ by at most one. For each
integer $j\ge120$ such that this range contains a load,
form $F_j$ by contracting all edges of $F$ with loads
outside the range. Each record's path retains precisely
its surviving edges, so $d_e$ and $p_{ef}$ are unchanged
for these edges.

Both $e$ and $f$ survive in their chosen range. The records
using both have weight $p_{ef}\ge d_e-1\ge j-1$ and traverse
the entire segment between them. Thus even without knowing
$e,f$, we can put them on one path by pairing incident edges
$a,b$ with $p_{ab}\ge j-1$ at each vertex of $F_j$ and
following the resulting pairs.

Keep the original identifiers of the surviving edges.
To construct all $F_j$ together, sort their subtree
intervals $S_e$ by component, $j$ and original preorder.
A stack of containing intervals gives each surviving
edge its parent edge in $F_j$. Store only components
with a surviving edge, using a root and one node per
such edge. Keep the original subtree intervals for
membership tests. Each tree edge survives in at most two
ranges, so the total time and space are linear.

A graph record can contribute to many
ranges. We need to find the pairs across all ranges
without copying records into each one. For a parent
and a child we know which two edges to test. We can
even tolerate extra pairs, provided that each passes a slightly
weaker majority test. We will use the same test for
specified descendants farther down a path. For siblings,
however, even listing the pairs to test could take quadratic
time at one vertex. We therefore find just the sibling pairs
$e,f$ with $p_{ef}\ge j-1$.

\Needspace{11\baselineskip}
\begin{claim}[Testing the weight routed through two edges]\label{ft:pairtest}
Given $F$ and the capped records split into pieces of weight
at most one, a deterministic algorithm performs the following
tasks in $O(v+p)$ time and space over all $F_j$.
\begin{enumerate}
\item Prepare a constant-time test for an edge $e$ of $F_j$
and any strict descendant edge $f$ in $F_j$, satisfying
\begin{equation}\label{ft:reach}
 p_{ef}\ge j-1 \ \Longrightarrow\
 \text{the test accepts } (e,f) \ \Longrightarrow\ p_{ef}\ge j-8 .
\end{equation}
\item In each $F_j$ list exactly the sibling pairs $e,f$
with $p_{ef}\ge j-1$.
\end{enumerate}
\end{claim}

We prove Claim~\ref{ft:pairtest} in Section~\ref{ft:band}.
At each vertex of $F_j$, pair the listed siblings.
Test the parent edge, if any, against every child edge
and pair the two whenever the test accepts. This includes
every incident pair $e,f$ with $p_{ef}\ge j-1$. Even the
extra pairs satisfy $p_{ef}\ge j-8$. A record using one incident edge can use at most
one other there. If an edge had two partners at this vertex, its load
would therefore be at least $2(j-8)>j+2$, which is impossible.

We thus have a matching at each vertex. Following the matched
pairs partitions the edges of each $F_j$ into paths.
In the range chosen for a target pair $e,f$, each pair of
consecutive edges $a,b$ along the segment from $e$ to $f$
satisfies $p_{ab}\ge j-1$ and hence is matched. Thus $e,f$
lie on one path. We test each child edge against its parent edge, if any, and
traverse each path once. This takes linear time over all ranges.

\subsubsection{Grouping path edges and combining load ranges}\label{ft:groups}

The matching controls $\Delta$ only for consecutive edges.
Along a long path these bounds could add up. To make
the cuts for pairs $a,e$ fundamental, we need a group
in which \emph{every} pair gives a light cut. We first
obtain such groups with $\Delta<20$, then join adjacent
groups to bring the two edges of each target pair together.

Split each path of $F_j$ at its highest vertex into one
or two downward paths. On each, begin a group at the top.
Before adding the next edge, apply~\eqref{ft:reach}
with the \emph{first} edge of the group as ancestor and
the next edge as descendant.
If the test fails, start a new group with that edge.
In a nonsingleton group the records using the first and
last edges have weight at least $j-8$ and traverse every
edge in between. Thus $p_{ef}\ge j-8$ for every pair in
the group. The same bound holds for consecutive edges
across a group boundary, since they are matched. In
either case
\[
              \Delta(e,f)<2(j+2)-2(j-8)=20 .
\]

Fix a target pair $e,f$ in its chosen range. The records
using both $e$ and $f$ have weight at least $j-1$ and use
every edge on the segment between them. If $e,f$ lie on
one downward path, say with $e$ above $f$, then as soon
as a new group starts below $e$ and at or above $f$, every
further test through $f$ passes. If they lie on different
downward paths, each belongs to the first group on its path,
and the two groups meet at the top. Thus $e,f$ lie in the
same group or in two consecutive groups.

Number the groups along the whole path from either end.
Form two partitions by merging consecutive pairs of groups.
In the first, merge groups $1,2$, then $3,4$ and so on.
In the second, merge $2,3$, then $4,5$ and so on. Keep
unpaired groups intact. At least one partition puts the
two edges of the target pair together. Discard single-edge
groups. For edges in different halves of a merged group,
apply the triangle inequality through the two edges at
the old boundary. Thus throughout each remaining group,
\[
                          \Delta(e,f)<20+20+20=60 .
\]
We use one test per edge after the first on each
downward path and two passes to merge groups. This takes
$O(v)$ time and space over all ranges.

\paragraph{Compatibility across groups.}
A separate tree for each load range could require linearly
many trees. Fix one of the two partitions and give each
group the index $j$ of its forest $F_j$. We show that
groups with the same index modulo $32$ can share a tree.
More precisely, any two cuts from distinct such groups
in one original component are compatible.

Take edges $e,f$ of one group and $g,h$ of another, with
indices $j$ and $k\ge j$ respectively. Let $P_{gh}$ be
the path in the original tree joining $g,h$, including
both edges. The bound $\Delta<60$ within a group gives
\[
 p_{ef}=(d_e+d_f-\Delta(e,f))/2>j-30>60,\qquad p_{gh}>k-30 .
\]
The cutoff $122$ leaves slack here. It gives $j\ge120$,
whereas $j\ge90$ would suffice for $p_{ef}>60$.

We claim that $P_{gh}$ avoids both $e$ and $f$.
For $k=j$, its edges surviving in $F_j$ all lie in the group of
$g,h$. For $k>j$ the spacing
$32=30+2$ ensures that $k-30\ge j+2$. Every edge of $P_{gh}$ then has
load at least $p_{gh}>k-30\ge j+2$, whereas $d_e,d_f<j+2$.

Suppose the cuts cross. Removing $e,f$ leaves a middle
component and two outer components. The second cut must
divide the middle component, so one of $g,h$ lies there.
Since $P_{gh}$ avoids $e,f$, both lie there. Each outer
component is therefore monochromatic for the second cut.
They must have opposite bits for that cut to divide their
union. Every record using both $e,f$ joins the two outer
components and so crosses the second cut. This forces
$\Delta(g,h)\ge p_{ef}>60$, a contradiction.

\subsubsection{Building the replacement forests}\label{ft:realize}

Fix a partition and a residue modulo $32$. In each group
of that residue choose an end edge $a$. For every other
edge $e$ of the group we will make $R_e=S_a\triangle S_e$
the side of a fundamental cut omitting the root. Restoring
the contracted edges between successive group edges lifts
the path in $F_j$ to a path in the original tree. As we
move away from $a$, the middle components left by deleting
$a,e$ are nested. Thus the splits for pairs $a,e$ are
compatible, even if the root lies in some of the middle
components. Splits from different groups are compatible
by Section~\ref{ft:groups}. Since each $R_e$ omits the
root, all these sets in a component form a laminar family.

Each $R_e$ is the symmetric difference of two nested or
disjoint preorder intervals. Merge adjacent pieces, leaving
at most two intervals. The \hyperref[ch:inclusions]{inclusion
tree scan} builds the tree in linear time with the whole
component at the root, assigning each vertex to its deepest
containing node. Every node receives a vertex. The original
root goes to the top. Each edge survives in at most two
consecutive ranges, hence in at most one range of the
chosen residue. It belongs to at most one group there.
Thus $R_e$ is the only set separating the endpoints of
$e$. The endpoint in $R_e$ therefore cannot lie in a proper subset
of $R_e$ in the tree and is assigned to $R_e$ itself.

The vertices assigned to a node form a part of the
replacement tree. The fundamental cut of the edge entering
$R_e$ lifts to $R_e$ and has capped weight $\Delta(a,e)<60$
in our units. Since $60U<123U$, restoring the original
weights leaves this load unchanged.

The groups also give edge-disjoint paths in the new tree. For each
group, take the path between the nodes receiving the
two endpoints of $a$. Its edges correspond exactly to
the cuts separating those endpoints, namely the sets
$R_e$ of the group. These paths are edge-disjoint, so
walking from the assigned endpoints up to their lowest
common ancestor finds all of them in linear total time.

A pair containing $a$ now gives a fundamental cut. For
$e,f$ distinct from $a$, the side $S_e\triangle S_f$ is
$R_e\triangle R_f$. The corresponding labeling is constant on every part
and changes bit precisely at the two corresponding edges of
the new path. The \hyperref[ft:contour]{contour walk}
therefore displays every pair's cut. Expanding each
part into a consecutive block of its vertices gives the
desired order of the original tree.

\paragraph{Circular orders and replacement forests.}
Use the same partition and residue in every component.
Each target pair has a range containing both edges
and a partition grouping them together in that range.
The corresponding order displays its cut. Thus the
$2\cdot32=64$ choices give at most $64$ orders per
original tree, covering all pairs of weight at most $U$
with both loads above $121U$ in the original units.

For the list of forests, include the first contraction as well,
giving at most $65$ entries. If that contraction loses a
labeling of cost at most $U$ with at most two crossings,
the two crossed edges form a target pair in one tree. The
choice for that pair preserves the labeling with at most two
crossings, since every other tree is monochromatic.
All new loads are below $60U$ except in the first
forest, where they are at most $122U$. Each pass takes
linear time and space. This proves Theorem~\ref{ft:loads}
subject to Claim~\ref{ft:pairtest}.

\subsubsection{Finding pairs of tree edges with large $p_{ef}$}\label{ft:band}

Each tree edge occurs in at most two forests $F_j$, but
one graph edge can contribute to many sibling tests. Take
two paths $w,u_1,\ldots,u_k$ and $w,v_1,\ldots,v_k$
from the root. Give their edges graph weight $1/2$ and
add edges $u_iv_i$ of weight $32$ for $i<k$ and $122$
for $i=k$. Take $U=1$. At depth $i$ both tree edges
have load $j_i+1/2$, of which $j_i=122+32(k-i)$ is routed through both.
They become siblings in $F_{j_i}$. Scanning their records
at every depth takes quadratic time, since $u_rv_r$
contributes at all $r$ depths $i\le r$.

Here the unions $S_e\cup S_f$ of the paired subtrees
are nested. We could add each record's weight once, at
the smallest union containing both endpoints, and then pass
the sum up to larger unions. We will find enough structure
among the candidate sibling pairs to do this in general.

\begin{proof}[Proof of Claim~\ref{ft:pairtest}]
For a given descendant edge we need only the test~\eqref{ft:reach}.
For siblings we need exactly the pairs with $p_{ef}\ge j-1$.
In both cases $j\le d_e,d_f<j+2$, so
\[
       p_{ef}\ge j-1\quad\Longrightarrow\quad
       d_e-p_{ef}<3,\qquad d_f-p_{ef}<3 .
\]
We work in the original forest with capped records of
weight at most one in units of $U$. Each $S_e$ is an
interval in the original preorder.

\paragraph{Testing a descendant edge.}
Run the \hyperref[ft:binupdate]{postorder construction} of
Lemma~\ref{ft:traffic} once on the original forest with
bins of weight at most one. At the lower endpoint of $e$
we have the list of endpoints in $S_e$ of records using $e$.
For a descendant edge $f$ the endpoints in $S_f$ form
an interval of weight $p_{ef}$ in this list. When
$p_{ef}\ge j-1$, the prefix and suffix outside this interval
together weigh less than three. We can therefore trim the two ends
once for $e$, before we know which descendants $f$ will
be queried.

For each $e$ of load at least $120$, skip whole bins from
each end until the weight skipped there exceeds three.
This loses at most eight units in all, since each bin weighs
at most one. It takes constant time, since every two adjacent
bins together weigh more than one. Store the lowest common ancestor of
the first and last remaining endpoints in preorder. This is the lowest
common ancestor of all remaining endpoints. Leave the entire list intact for the parent.

Accept $(e,f)$ exactly when the stored ancestor lies in
$S_f$. This takes constant time. If $p_{ef}\ge j-1$,
trimming removes all endpoints outside $S_f$, so the lowest
common ancestor of those left lies in $S_f$. Conversely,
if the stored ancestor lies in $S_f$, all remaining endpoints
lie there, giving $p_{ef}\ge d_e-8\ge j-8$. This proves~\eqref{ft:reach}. The single postorder traversal and
constant work per edge take $O(v+p)$ time and space.

\paragraph{Finding a candidate sibling.}
For siblings $e,f$ in $F_j$, $p_{ef}$ is the
total edge weight between $S_e$ and $S_f$. This time we
know $e$ and must find $f$. Look at the endpoints
\emph{outside} $S_e$ of records using $e$. If
$p_{ef}\ge j-1$, those that miss $S_f$ have total
weight less than three.

Each $e$ proposes at most one sibling per range. If
$p_{ef}\ge j-1$, then $e$ and $f$ will propose
each other. Conversely, a proposal guarantees only
$p_{ef}\ge4$. Four units suffice for the next step
because any four units using $e$ must include some weight
using $f$ whenever $p_{ef}\ge j-1$.

To obtain four units after trimming at most eight, we
start with twelve. At each vertex $w$, take the records
with lowest common ancestor $w$ and both endpoints
distinct from $w$. List both orientations of each record
in preorder of their tails. Close each bin as soon as its
weight reaches twelve. Discard any unfinished bin for
this step only. Each complete bin weighs between twelve
and thirteen.

For each complete bin, put a pointer to the bin at the
lowest common ancestor of its tails, marked with the
depth of $w$. The pointer lies in $S_e$ exactly when
every tail does. Sort the bin by preorder of the heads.
Remove whole records from each end until the weight
removed there exceeds three. At most eight units are
lost, leaving at least four. Save the two extreme
remaining head positions. Bucket sorts
order all orientations by lowest common ancestor and tail
preorder, then all complete bins by bin identifier and
head preorder, in linear time.

For each $e$, use postorder minima to choose a pointer
in $S_e$ minimizing the depth of its associated $w$,
breaking ties arbitrarily. If there is none or $w$ is
not strictly above $S_e$, make no proposal. Otherwise
propose the sibling in $F_j$ whose subtree contains both
saved head positions, if one exists. It contains all
remaining heads, so at least four units run from $S_e$
to that sibling. To locate the positions in all $F_j$
together, bucket sort the queries and sibling intervals
by $j$, parent and preorder.

To verify that $e$ proposes its intended sibling, fix a
pair with $p_{ef}\ge j-1$ and let $w$ be the lowest common
ancestor of their lower endpoints in the \emph{original}
tree. Each record using both has an orientation from
$S_e$ to $S_f$ at $w$. The tails in $S_e$ form a consecutive
range of weight at least $j-1$. Losing at most thirteen
at each end still leaves a complete bin, since $j\ge120$.
Thus some pointer in $S_e$ comes from $w$.

The chosen pointer must also lead to a bin from $w$.
A bin from a shallower vertex with all tails in $S_e$
would consist of records using $e$ and missing $f$.
These have total weight less than three, too little to
fill a bin. All ancestors above $S_e$ lie on one path,
so no other such vertex has the depth of $w$. In the
chosen bin, the records with heads outside $S_f$ have
weight less than three. They form a prefix and a suffix
in head order, both removed by trimming. Thus $e$ proposes
$f$ and, by symmetry, $f$ proposes $e$.

\paragraph{Making the sibling pairs laminar.}
Keep reciprocal proposals. Their guarantee $p_{ef}\ge4$
does not bound $\Delta(e,f)$ independently of $j$, whereas
$p_{ef}\ge j-1$ gives $\Delta(e,f)<6$. To compute these
weights by subtree sums, we make the unions $S_e\cup S_f$
laminar for each fixed lowest common ancestor and residue
of $j$ modulo $32$. The tests retain every pair with
$p_{ef}\ge j-1$.

Group reciprocal proposals $e,f$ by the lowest common
ancestor $w$ of their lower endpoints in the original
tree. Every record using both edges has this same lowest
common ancestor. Fix $w$ and return to the undirected
records at $w$ with both endpoints distinct from $w$,
including those left in unfinished bins. Give each
endpoint the full weight of its record. For an edge $e$
below $w$, write $h_w(e)$ for the total weight of these
endpoints in $S_e$. A record at $w$ cannot have both
ends in $S_e$, so $p_{ef}\le h_w(e)\le d_e$.

For this $w$, process together the indices $j$ in one
residue class modulo $32$. We apply two tests. The first makes
containment of proposed subtrees agree with the order of the indices.
The second makes nesting on one side of a pair imply
nesting on the other.
\begin{enumerate}
\item Discard a pair of index $j$ unless
$\min\{h_w(e),h_w(f)\}\ge j-1$.
\item For each remaining pair put a tag at the lower endpoint
of $e$ pointing to that of $f$, and the reverse tag. Keep
a pair only if every tag in $S_e$ points into $S_f$ and every
tag in $S_f$ points into $S_e$. Test all pairs simultaneously
against this entire set of tags.
\end{enumerate}

First consider the order of the indices. For fixed $w,j$
the subtrees in reciprocal pairs are disjoint. Reciprocal
pairs form a matching, and if $e$ survives in $F_j$, none
of its descendants there can have a sibling in a different
branch of $w$. Each edge occurs at most once in the chosen
residue class, because its possible indices are consecutive.
After the first test, every proposed subtree of index $j$
has $h_w$ in $[j-1,j+2)$. These intervals are disjoint
for different indices in the residue class. Since $h_w$
is nondecreasing under inclusion, strict containment
forces the larger subtree to have larger index.

Now fix a sibling pair with $p_{ef}\ge j-1$. It passes
the first test, since $h_w(e),h_w(f)\ge p_{ef}$. Consider
a tag in $S_e$ from another pair $e',f'$ that passed
that test, with $S_{e'}\subsetneq S_e$. The index of this pair is
smaller. The proposal guarantees at least four units
between $S_{e'}$ and $S_{f'}$. All these records use
$e$, since the subtrees lie in different branches of $w$.
Less than three units through $e$ miss $f$, so some
of these records also use $f$. Thus $S_{f'}$ meets
$S_f$. By the index order $S_{f'}\subsetneq S_f$.
The tag therefore points into $S_f$ and, symmetrically,
every tag in $S_f$ points into $S_e$. Both tests
preserve the pair.

Finally, if two surviving unions meet, some two subtrees
are nested, say $S_{e'}\subsetneq S_e$. The tag at the
root of $S_{e'}$ puts the root of $S_{f'}$ in $S_f$, so
$S_{e'}\cup S_{f'}\subseteq S_e\cup S_f$. This proves
laminarity for the chosen $w$ and residue class.

\paragraph{Computing $p_{ef}$ for sibling pairs.}
Build the inclusion tree of the surviving unions with an
artificial root. Assign each endpoint of a record at $w$
to the deepest union containing it, or to the root if
there is none. Add each record's weight once, at the
lowest common ancestor of its assigned nodes. The subtree
sum at $S_e\cup S_f$ counts precisely the records with
both ends in this union. Since no such record has both
ends in the same one of $S_e,S_f$, the sum is $p_{ef}$.
A postorder traversal thus lets us keep exactly the pairs
with $p_{ef}\ge j-1$.

For each $w$ and residue, sort the endpoints, tags and
subtree boundaries by preorder. Prefix differences give
$h_w$. To test the tags in $S_e$, it suffices to check
that the smallest and largest positions they point to
belong to the interval $S_f$. Static range queries give
both extrema, and similarly for $S_f$. Each surviving
union is given by two subtree intervals. Merge adjacent
pieces and use the \hyperref[ch:inclusions]{inclusion tree
scan} on their boundaries and the record endpoints.

Each record occurs only at its own lowest common ancestor,
in at most $32$ residue classes. There are $O(v)$ proposals.
Sorting all lists together with $w$ and residue in the keys
therefore takes $O(v+p)$ time and space, as do all scans
and tree operations.
\end{proof}

\subsection{Finding and counting the optimal cuts}\label{ft:sec:parity}

Return to the prescribed tree $F$. We know the weights of
the fundamental cuts, the lightest of which has weight $L$.
Among cuts crossing exactly two tree edges, we need only
consider those of weight at most $L$. Theorem~\ref{ft:display}
at $\alpha=1$ gives orders covering all these cuts. We enforce
the tree constraint within each order and then count each
optimal cut once across all orders.

\subsubsection{Enforcing the tree constraint}

In the four-vertex star example, every order displays a cheaper
cut crossing three tree edges. A parity test on the two boundary
gaps rules out odd numbers of crossings. A cheaper cut with
four crossings may still remain.

For example, let $G$ be the path $v_0,v_1,v_2,v_3,v_4$ with
successive weights $1,5,2,5$, and let $F$ be the star centered at
$v_0$. The unique minimum cut isolates $v_0$ and crosses
four tree edges. The cut with side $\{v_3,v_4\}$ weighs
two and crosses two tree edges. The lightest fundamental
cut isolates $v_4$ and weighs five. Thus
$\lambda=1<\mu_F=2<L=5$.

Every proper cut crosses the tree at least once, and every cut
passing the parity test crosses it at least twice. We can therefore
minimize the number of crossings first and the weight second.

\Needspace{5\baselineskip}
\begin{lemma}[Parity and lexicographic minimization]\label{ft:par}
Given $G$, $F$ and a circular order, consider the displayed
cuts $C$ with $t(C)=2$. We can represent all the lightest such
cuts by at most two labeled cacti or certify that no such cut
exists. This takes $O(m)$ time and space using
at most two applications of Theorem~\ref{ft:interval}
with lexicographic weights.
\end{lemma}
\begin{proof}
Assign bit zero to an arbitrary gap. Traverse the circle,
flipping the bit at each vertex of odd degree in $F$.
The number of such vertices is even, so the final bit
is zero. Write $b_x$ for the bit at gap $x$. For an
interval $S$ with boundary gaps $x,y$ we have
\[
 b_x+b_y\equiv\sum_{v\in S}\deg_F(v)
             \equiv |\cut_F S|\pmod 2 .
\]
Thus the two bounding gaps have the same bit precisely
when the interval crosses an even number of tree edges.

The bits thus divide the gaps into two parity classes. For each
class with at least two gaps, keep just those gaps and merge the
vertices between consecutive kept gaps into a block. The
induced circular order of blocks displays exactly the cuts
specified by pairs of kept gaps. Blocks need not induce connected
subgraphs. In the path order above, for instance, the bit
before $v_0$ gives the blocks $\{v_0\},\{v_1,v_2\},\{v_3,v_4\}$.
Minimizing weight alone would still select $\{v_0\}$.

Project $G$ and $F$ onto the blocks, discarding loops.
Replace the weight $w$ of each graph edge by $(0,w)$
and give each tree edge weight $(1,0)$. The objective for
a displayed cut $C$ is now $(t(C),c(C))$. Its first
coordinate is positive by connectivity of $F$ and even
by the gap test. Hence the lexicographic minimum has
first coordinate two exactly when this class admits a cut
$C$ with $t(C)=2$. Its second coordinate is then the least
weight of such a cut in the class.

Apply Theorem~\ref{ft:interval} to each remaining class.
If no class gives first coordinate two, no displayed cut
crosses exactly two tree edges. Otherwise keep the cactus of every class
attaining the least pair and compose the label maps to
lift all ties.
\end{proof}

\begin{proof}[Optimization and representation in Theorem~\ref{ft:main}]
\leavevmode\phantomsection\label{proof:treemin}%
Compute $L$ by the subtree sums of Section~\ref{ft:sec:display}.
Apply Lemma~\ref{ft:par} to each order of
Theorem~\ref{ft:display} at $\alpha=1$. The least weight
among the returned cuts and the fundamental cuts is $\mu_F$.
Indeed, every candidate is feasible, and since $\mu_F\le L$
the orders cover every optimal cut crossing exactly two tree edges.

Keep the cactus of each parity class attaining $(2,\mu_F)$.
If $\mu_F=L$, also keep the tree obtained by contracting
every edge of $F$ whose fundamental cut weighs more than $L$.
Its edges give exactly the optimal fundamental cuts. For
$n=2$ this gives the only cut. We obtain $O(1)$ cacti
of total size $O(n)$ in $O(m)$ time and space. To find one side
of an optimal cut, we delete a bridge or two edges of one cycle in
any retained cactus and scan its labels.
\end{proof}

In the four-vertex example, the order $A,B,D,C$ displays all
four optimal cuts. All tree degrees are odd, so the gap bits
alternate. The two parity classes give $\{B,D\}$ and $\{C,D\}$
separately, and the fundamental cuts give $\{B\}$ and $\{C\}$.
Thus one order suffices even though one cactus does not.

\subsubsection{Counting by inclusion--exclusion}\label{ft:sec:count}
\label{cross:intersect}

Several circles of blocks may display the same optimal cut $C$ with $t(C)=2$.
For inclusion--exclusion we need counts on every intersection,
including counts for cuts separating a given pair. A common
cut keeps every block intact and changes sides twice on
each circle. Expressing both conditions as cut weights
reduces the intersection to one search.

Consider $j=O(1)$ circular orders on the same $n$ labels,
$j\ge1$, each partitioned into consecutive blocks. On
circle $i$ let $f_i$ be a fixed-length tuple of cut
weights, each computed in a nonnegatively weighted graph
on the blocks. Let $\ell_i$ be a tuple of the same length
giving a lexicographic lower bound on $f_i$ over the
displayed cuts of blocks. Write
$\mathcal F_i$ for the family of displayed cuts attaining $\ell_i$,
lifted to cuts of the labels. Tuple lengths may differ
between circles. An empty tuple admits every displayed
cut of blocks.

\Needspace{5\baselineskip}
\begin{lemma}[Intersections of cut families]\label{cross:meets}
Given the $j$ orders, their blocks and the pairs
$(f_i,\ell_i)$, we can certify that
$\bigcap_{i=1}^j\mathcal F_i$ is empty or construct its
labeled cactus, count its distinct cuts and build the
constant-time separation index of Theorem~\ref{ft:interval}.
This takes deterministic $O(n+p)$ time and space for $p$
edge records in total.
\end{lemma}

\begin{proof}
If any circle has just one block, it admits no cut and
the intersection is empty. Otherwise expand each block
in an arbitrary internal order. On circle $i$, join the
labels of each block by a path and let $b_i(C)$ count the
path edges crossed by $C$. Let $r_i(C)$ count the edges
of the expanded cycle crossed by $C$, using two parallel
edges for a cycle on two vertices. A cut keeps the blocks
intact precisely when $b_i=0$. For every cut $r_i\ge2$,
with equality precisely when the expanded order displays it.

Extend $f_i$ to the labels by placing each edge between
blocks at arbitrary representatives of those blocks.
All coordinates are now cut weights on graphs with
nonnegative weights. On the first expanded order
minimize the concatenated tuple
\[
          \left(\sum_{i=1}^j b_i,\ \sum_{i=1}^j r_i,\ f_1,\ldots,f_j\right)
          \quad\text{with target}\quad
          (0,2j,\ell_1,\ldots,\ell_j).
\]
The first two coordinates are at least $0$ and $2j$,
respectively. Both bounds hold with equality precisely
when every $b_i=0$ and every $r_i=2$. Only then do the
$f_i$ matter in the comparison with the target. In that case each
$f_i$ is independent of the chosen representatives, and it is at
least $\ell_i$ because it evaluates a displayed cut of
blocks.

Thus the target is a lower bound, attained exactly on
$\bigcap_{i=1}^j\mathcal F_i$. Every member of this
intersection is displayed on the first expanded order.
Apply Theorem~\ref{ft:interval} there. If the minimum
exceeds the target, the intersection is empty. Otherwise
its cactus, count and index are the required outputs.
The construction adds only $O(1)$ coordinates and $O(jn)$
edges.
\end{proof}

\begin{proof}[Counting minimum 2-respecting cuts in Theorem~\ref{ft:main}]
\leavevmode\phantomsection\label{proof:treecount}%
First count the edges of $F$ whose fundamental cuts
have weight $\mu_F$. Give these edges length one and
the others length zero. The number of optimal fundamental
cuts separating any two vertices equals their tree distance,
computed from root distances and one lowest common ancestor
query.

\paragraph{Counting cuts common to several orders.}\label{ft:cycles}
Let $\mathcal I$ index the retained parity classes with
minimum $(2,\mu_F)$. For each nonempty
$J\subseteq\mathcal I$, apply Lemma~\ref{cross:meets} to
the circles of blocks indexed by $J$, with objective
$(t(C),c(C))$ on each. Once the block and cycle tests hold,
all projected objectives agree with the original one.
Thus a single copy of $(t(C),c(C))$ after the two integer
coordinates suffices. The resulting index counts each cut
in the intersection once.

Let $N_J$ be the count for this intersection, either
in total or for the cuts separating the queried pair.
Use zero for an empty intersection. In either case the answer
for optimal cuts with $t(C)=2$ is
\[
                \sum_{\emptyset\ne J\subseteq\mathcal I}(-1)^{|J|+1}N_J .
\]
Indeed, a cut belonging to $s$ retained families
contributes $\sum_{j=1}^s(-1)^{j+1}\binom{s}{j}=1$.
For $q=|\mathcal I|$ there are $2^q-1$ terms, with an
empty sum if $q=0$. There are $O(1)$ orders at $\alpha=1$
and at most two parity classes per order, so $q=O(1)$.
For each term, we compute the count and build an $O(n)$-space
index in $O(m)$ time and space. Each separation query then
takes one constant-time lookup per term. The counts and their sums fit in constantly many
words. Adding the fundamental count completes the answer,
since the two families are disjoint.
\end{proof}

These linear bounds have large constants. At $\alpha=1$
the proof of Theorem~\ref{ft:display} uses $D=122$ and
$\rho=1/4$. We may then take $\delta=2^{-8}$ and $B=2^{16}$
in Lemma~\ref{ft:traffic}. For tree edges in different
branches alone, the bound $DB^2/\delta$ on the number of
paths through one edge exceeds $10^{14}$. Constructing
the cacti for cuts with $t(C)=2$ takes at most two searches
per order. The count and separation index additionally
use $2^q-1$ intersections for $q$ retained parity classes.

\section{A common circular order for related near-minimum cuts}\label{chapter:host}

To find a minimum 2-respecting cut for a prescribed tree, we
could search the orders independently and compare the results
with a lightest fundamental cut. In Section~\ref{chapter:return}
we use Theorem~\ref{ft:loads} and Lemma~\ref{ft:traffic} to
construct orders for several forests. To recover a cut lost
under contraction, we use a single order displaying all the
alternatives for that cut.

\begingroup
\def\W{\mathcal W}\def\A{\mathcal A}
\subsection{Deletion paths in a partial cover}\label{gc:variations}

On a path crossing a cut once, contract an internal segment
containing the crossing to a vertex $v$. Moving the crossing
to either end of the segment gives two cuts differing only
at $v$. Their sides away from a fixed endpoint of the path
are $X\cup\{v\}$ and $X$. With two independently movable
crossings, we obtain four sets by deleting either, both or
neither of two vertices. We prove that one order can be
chosen before any deletions are specified, even for
arbitrarily long sequences of deletions.

Let $G$ have vertex set $V$ of size $n\ge2$, $p$ edge
records of nonnegative weight and minimum cut weight
$\lambda>0$. We count parallel edges separately in $p$.

\begin{definition}
Given $h\ge1$ circular orders of $V$, a vertex $o$ and a
threshold $T>0$, call a nonempty $R\subseteq V\setminus\{o\}$
\emph{admitted} if $c(R)\le T$ and some input order displays
$R$. Write $\A$ for the family of admitted sets. An
\emph{admitted deletion path} is a sequence
\[
      R=R_0\supset R_1\supset\cdots\supset R_s,\qquad
      |R_{i-1}\setminus R_i|=1\quad(1\le i\le s),
\]
with $R_i\in\A$ for $0\le i\le s$. We allow $s=0$.
\end{definition}
Different input orders may display the different $R_i$.
The input orders need not cover all cuts of weight at most $T$.

\Needspace{7\baselineskip}
\begin{theorem}[One order for all deletion paths from a set]\label{gc:or:variation}
Fix $1\le g<5/4$ and suppose $0<T\le g\lambda$. In deterministic
$O_g(hp+h^2n)$ time and space we can construct circular orders
$\pi_1,\ldots,\pi_k$ with $k\le4$, and $k\le2$ if $g<6/5$.
For each $R\in\A$ there is an $i\in\{1,\ldots,k\}$ such that
\[
   \pi_i\text{ displays }R_s
   \qquad\text{for every admitted deletion path }
          R=R_0\supset\cdots\supset R_s .
\]
\end{theorem}

The index $i$ depends only on $R$. Since each prefix is
itself an admitted path, $\pi_i$ displays every intermediate
set as well. The algorithm needs neither $\lambda$ nor a
list of the admitted sets or paths.

On the original graph, Lemma~\ref{gc:cover} supplies a cover
of all cuts up to $g\lambda$, which gives Theorem~\ref{gc:joint}
as shown in Section~\ref{gc:near}. During expansion in
Section~\ref{gc:cells} a partial cover suffices. We use the
following consequence to display the alternatives for one or
two movable crossings together.

\Needspace{4\baselineskip}
\begin{corollary}[Independent changes of side]\label{gc:variations:all}
Under the hypotheses of Theorem~\ref{gc:or:variation}, let
$X,D\subseteq V\setminus\{o\}$ be disjoint with $X\ne\varnothing$.
If $X\cup B\in\A$ for all $B\subseteq D$, one output order
displays every $X\cup B$ with $B\subseteq D$.
\end{corollary}
\begin{proof}
Start at $X\cup D$. For any $B\subseteq D$ delete the vertices
of $D\setminus B$ one at a time. All intermediate sets are
admitted, so the order for $X\cup D$ works for every $B$.
\end{proof}

Open this order at $o$. Each vertex of $D$ is an endpoint
of $X\cup D$, since deleting it leaves a nonempty interval.
Thus $|D|\le2$ even though deletion paths can be long.
For $D=\{a,b\}$ we check that all four sets are admitted,
possibly on different orders. To insert the segments it then suffices
to display $X\cup\{a\}$ and $X\cup\{b\}$ together. The
two intervals overlap on the line opened at $o$, so their
union and intersection are intervals too.

\paragraph{Keeping a choice of order.}
On the four-cycle in Section~\ref{overview:path}, each
input order displays the starting set but misses one of
the two possible first deletions. For each $R\in\A$ we
seek a nonempty set $L(R)$ of indices of output orders
displaying $R$ such that, for $R,S\in\A$,
\[
             S=R\setminus\{x\}
             \qquad\Longrightarrow\qquad L(R)\subseteq L(S).
\]
Thus any index chosen at $R$ works along every path from $R$.

Within a crossing component we prescribe arcs $J(R)$
nested like the sets. We place the vertices on the circle
in several ways, always putting all of $R$ in $J(R)$.
A placement works for $R$ if $J(R)$ contains \emph{exactly}
$R$. For a deletion within the component, $J(S)\subseteq
J(R)$ then leaves only one possible extra vertex in $J(S)$,
namely $x$. Section~\ref{cr:deletion} shows why its position
in every placement excludes it from $J(S)$.

\begin{center}
\small
\begin{tabular}{@{}lp{.79\linewidth}@{}}
\toprule
Section & Construction in Theorem~\ref{gc:or:variation} \\
\midrule
\ref{gc:orders} & Represent each admitted set by one or two witnesses.\\
\ref{sec:comb} & Set aside the handles of combs in one order, if needed.\\
\ref{cr:outside} & Build the component tree of the remaining witnesses.\\
\ref{gc:inside}, \ref{cr:computation} & Find two or three placements for each nontrivial component.\\
\ref{cr:deletion} & Combine placements of the same index across components.\\
\bottomrule
\end{tabular}
\end{center}

\subsection{Representing a cut by one or two witnesses}\label{gc:orders}

To specify the arcs without listing all admitted sets, we first
select a small family of cuts. The sweeps in
Section~\ref{chapter:threshold} allow unions and intersections.
Here we want intersections alone. To display $R=A\cap B$ in
an order opened at $o$, it suffices to enclose $A$ and $B$ in
intervals whose intersection is exactly $R$, even if each
interval contains extra vertices.

\begin{definition}
Let $\W$ be a family of nonempty subsets of $V\setminus\{o\}$.
We call its members \emph{witnesses}. The family \emph{represents}
a nonempty $R$ if $R\in\W$ or $R=A\cap B$ with $A,B\in\W$.
\end{definition}
Use $R$ itself whenever possible. Otherwise both witnesses
strictly contain $R$ and cross, since they meet and omit $o$.

\subsubsection{Two bounds on the weight of a witness}
If we extend an interval once to the right and once to the
left, the two extensions intersect in the given interval.
For Lemma~\ref{gc:or:components} we want these witnesses
in a bounded number of laminar lists per input order.
Requiring every witness to weigh at most $T$ can make
this impossible, even with arbitrarily many factors in
each intersection.

Number the vertices of a unit cycle from $0$ to $n-1$, where
$n=5k$, and add an edge of weight $1/(10n^2)$ between
every pair of vertices. Set $T=2+k(n-k)/(10n^2)$. Open
the cycle at $0$ and consider only sets omitting $0$.
A noninterval crosses at least four cycle edges. An interval
of size $s$ costs $2+s(n-s)/(10n^2)$. Thus $T/\lambda<6/5$,
and the nonempty sets of cut weight at most $T$ are precisely
the intervals of length at most $k$ or at least $n-k$.

The $k$ intervals of length $k$ starting at $k+1,\ldots,2k$
cross pairwise. Suppose one of them, $I$, is an intersection
of sets omitting $0$ and weighing at most $T$. Each of these
sets is an interval containing $I$, and at least one must
start where $I$ starts. From there fewer than $n-k$ vertices
remain on the line, so this interval has length at most $k$
and equals $I$. Thus all $k$ intervals must be witnesses,
requiring at least $k$ laminar lists.

Allowing weight $2+1/40$ here lets every interval extend
to either end of the line, giving two nested lists.
In general we allow an increase of $b=\rho T$. The common
bound $T+b$ lets us use the geometry of near-minimum cuts.
The sharper bound $c(R)+b$ for the witnesses chosen for
$R$ will let us remove the handles of combs without losing
other representations (Section~\ref{sec:comb}).

\Needspace{12\baselineskip}
\begin{theorem}[Witnesses for the admitted sets]\label{gc:or:index}
Under the hypotheses of Theorem~\ref{gc:or:variation}, fix a
rational $\rho>0$ with $(1+\rho)T<5\lambda/4$. A deterministic
algorithm constructs $O_\rho(hn)$ witnesses in $O_\rho(h)$
laminar lists in $O_\rho(hp+h^2n)$ time and space. Each list
is given as intervals in a single order. The family $\W$ of
witnesses satisfies
\[
  c(A)\le (1+\rho)T\qquad(A\in\W).
\]
For each $R\in\A$ there are $A,B\in\W$, possibly equal, with
\[
    R=A\cap B,\qquad
    \max\{c(A),c(B)\}\le c(R)+\rho T .
\]
\end{theorem}

\subsubsection{Selecting extensions in one sweep}
Open an input order at $o$ and write $c(i,j)$ for the cut
weight of $[i,j]$. A start $i$ is \emph{active} if some
$j\ge i$ satisfies $c(i,j)\le T$. An endpoint $j$ is live
at $i$ if $c(i,j)<c(i,k)$ for every $k>j$. Thus cut weights
at live endpoints increase strictly from left to right.
A single long extension per active start might exceed
the allowance for a lighter interval. We keep a few
earlier endpoints as well.

\Needspace{9\baselineskip}
\begin{lemma}[Choosing right endpoints with bounded excess]\label{gc:or:clique}
For one input order and $b=\rho T$, $O_\rho(p+n)$ work
suffices to select $O(1+1/\rho)$ right endpoints $k$ per
active start $i$, all with $c(i,k)\le T+b$, such that
\[
 c(i,j)\le T\quad\Longrightarrow\quad
 \text{some selected }k\ge j\text{ satisfies }c(i,k)\le c(i,j)+b .
\]
In particular the last selected endpoint $y_i$ satisfies
$y_i\ge j$ whenever $c(i,j)\le T$. Every pairwise crossing
family of selected intervals has size $O_\rho(1)$.
\end{lemma}
\begin{proof}
Run the sweep of Lemma~\ref{ch:sweep}, decreasing $i$.
The increase in cut weight from a live endpoint to its
live successor cannot grow, even if the successor changes.

Use the \hyperref[ch:groups]{endpoint groups} of
Section~\ref{cr:generate}, keeping the last live endpoint
in a separate final group. Let $a_G$ be the first live
endpoint of group $G$. By~\eqref{ch:prefix}, the prefix sums
of the $b_t$ in row $i$ are $c(i,j)$. Write $X_G$ for the sum
of $b_t$ over $G$ and $Y_G$ for the sum in $G$ through $a_G$.
For consecutive groups $G,H$ the increase across $G$ is
\begin{equation}\label{ch:increment}
            c(i,a_H)-c(i,a_G)=X_G-Y_G+Y_H .
\end{equation}
This sums the increases at all live endpoints in $G$.

Start each new position in its own group. After updating
the live endpoints, merge any group with none into its
right neighbor. Merge adjacent nonfinal groups whenever
their combined increase is at most $b$. The increases add
by telescoping and can only decrease between mergers, since
deleting an endpoint removes its contribution. Absorbing
a group with no live endpoint adds nothing. Thus a group
with increase above $b$ has only one live endpoint.

Maintain sums on the groups and on their common refinement
with the blocks ending at live endpoints, as in
Section~\ref{cr:generate}. The sum on $G$ gives $X_G$.
The first piece of $G$ ends at $a_G$ and gives $Y_G$, even
if the block ending there begins before $G$. Each update
to $b_t$ changes one sum of each kind. By~\eqref{ch:increment}
an update or endpoint deletion affects only a bounded number of
increases. Test the affected pairs and all new adjacencies.
Each boundary disappears at most once, giving linear work.

At an active start, select the first live endpoint, the position
of the rightmost minimum in the row. Then advance to the first live endpoint of
each successive group, selecting it while its weight is
at most $T$. If the next move would raise the weight above $T$,
select the new endpoint if and only if the increase from the
last selected endpoint is at most $b$. Stop in either case. The scan
ends at the final group if no such move occurs.

The last selected endpoint $y_i$ satisfies $c(i,y_i)\le T+b$.
If we declined a move, the increase exceeds $b$, so $y_i$
is its group's only live endpoint. In every case all later
live endpoints have weight above $T$, giving $y_i\ge j$
whenever $c(i,j)\le T$ by Lemma~\ref{ch:sweep}. Two
consecutive moves increase the weight by more than $b$,
so we make $O(1+T/b)=O(1+1/\rho)$ moves.

Fix $j$ with $c(i,j)\le T$, and let $u$ be the last endpoint
with $c(i,u)\le c(i,j)$. Then $u$ is live and $j\le u\le y_i$.
If we selected $u$, take $k=u$. Otherwise its group contains
an earlier live endpoint, so the increase across the group
is at most $b$. The sweep passed this group on its way to $y_i$,
selecting the first live endpoint $k$ of the next group. It satisfies
$c(i,k)\le c(i,u)+b\le c(i,j)+b$.

Every selected endpoint is first among the live endpoints
of its group, with all smaller live endpoints in the
$O(1+1/\rho)$ groups already passed. Groups only merge.
Claim~\ref{ch:groupcross} gives the crossing bound.
\end{proof}

\begin{proof}[Proof of Theorem~\ref{gc:or:index}]
Apply Lemma~\ref{gc:or:clique} in both directions of
each order. On any input order displaying $R$ we select
a left and a right extension of weight at most $c(R)+b$.
They intersect in $R$. All selected intervals weigh at
most $T+b$. Keeping just the last extension per start
and direction would give at most $2hn$ witnesses and still
represent every $R$, but would give only the common bound.

In each direction of each order, Lemma~\ref{gc:or:lam}
and the crossing bound give $O_\rho(1)$ laminar lists.
The sweeps and decompositions take $O_\rho(hp+h^2n)$
time and space. For either selection the search of
Section~\ref{cross:compute} with $L_0=(1+\rho)T$ finds
the crossing components and breadth-first levels in
$O_\rho(h^2n)$ time and space, including repeated copies.
\end{proof}

\paragraph{When one order suffices.}
A common order of the witnesses displays every admitted
set by intersection. To find such orders we use rooted
PQ-trees. A P-node permits any permutation of its children,
whereas a Q-node permits only a specified order and its reverse. Independent
choices at the nodes give a leaf order called a \emph{frontier}.
\Needspace{4\baselineskip}
\begin{lemma}[PQ-tree intersection {\cite[Lemma~8]{mrs}}]\leavevmode\label{lead:intersect}%
Given two rooted PQ-trees on the same $k$ leaves, neither
with unary nodes, a deterministic $O(k)$-time algorithm
returns a PQ-tree representing exactly their common frontiers
or reports that there are none.
\end{lemma}
For a subfamily, take the inclusion tree of its members
in each list on the leaves $V\setminus\{o\}$ and make every
internal node a P-node. The frontiers of this tree are exactly the
orders displaying these members, since child blocks must
be consecutive and siblings may be permuted freely.
Suppress unary nodes before and after intersections,
and then restore $o$ to obtain a circular order.

For a subset of leaves, prune the others and discard empty
nodes \emph{before} intersecting. In $O_\rho(hn)$ additional
time this finds a common order whenever one exists.
Section~\ref{cr:computation} uses this restriction even
when no order works on the full set.

\subsection{Removing the handles of combs}\label{sec:comb}

To use the deformable polygons of Bencz\'ur and
Goemans~\cite[Theorem~4]{gcbg}, we must rule out three-cycles
and \emph{combs} in each crossing component. The weight
bound excludes three-cycles, but a comb can occur at $6/5$.
In our range, one cut of a comb, the \emph{handle},
crosses three disjoint sets, the \emph{teeth}. No order
can display all four cuts, since the two boundary gaps of
the handle cannot divide three disjoint intervals.

We will display the handles separately. To preserve the
representations of all other admitted sets, choose a
rational $g<\beta<5/4$, with $\beta<6/5$ if $g<6/5$,
and a positive rational $\rho$ such that
\[
               (1+\rho)g<\beta,\qquad \rho g<5-4\beta .
\]
Apply Theorem~\ref{gc:or:index}. We obtain $q=O_g(hn)$
witness occurrences in $\ell=O_g(h)$ laminar lists, keeping
one empty list if necessary. Witnesses may weigh more than
$T$, but all weigh at most $(1+\rho)T<\beta\lambda$.
Represent each admitted $R$ by itself if $R$ is a witness, and
otherwise by two crossing witnesses of weight at most $c(R)+\rho T$
each. We will show that a handle in this pair forces the
other witness to outweigh $R$ by at least $(5-4\beta)\lambda$,
contrary to the second inequality.

\subsubsection{Restrictions on membership patterns}

To exclude a configuration of cuts, we bound their total
weight from below using the membership patterns of vertices.
We extend the three-cut argument of Goemans and
Ramakrishnan~\cite[Theorem~15]{gr}. Usually we need only
unit radii. Comparing two five-cycles in
Section~\ref{cr:centralcondition} will also require radius two.

\Needspace{11\baselineskip}
\begin{lemma}[Packing Hamming balls]\label{cr:patterns}
Let $p(v)$ be the membership string of $v$ in $k$ sets
$A_1,\ldots,A_k$ defining cuts, and let $d$ denote Hamming
distance. Replacing the strings by binary strings without
increasing any pairwise distance and discarding constant
coordinates gives cuts of total weight at most
$\sum_{t=1}^k c(A_t)$.

In particular, let $p_1,\ldots,p_s$ be realized strings
with $s\ge2$. For positive integer radii $r_1,\ldots,r_s$ with
$d(p_i,p_j)\ge r_i+r_j$ for $i\ne j$, we have
\[
 \sum_{t=1}^k c(A_t)
 \ \ge\ \sum_{i=1}^s\sum_{j=0}^{r_i-1} c\bigl(\{v:d(p_i,p(v))\le j\}\bigr)
 \ \ge\ \lambda\sum_{i=1}^s r_i .
\]
\end{lemma}
\begin{proof}
Each edge contributes its weight times the Hamming
distance between its endpoints' strings. For the second
assertion use membership in the listed balls as the new
coordinates. Changing one bit crosses at most one boundary
about each center, since the distance changes by one. It
cannot cross boundaries about two centers, since points
in their respective balls are at distance at least
$d(p_i,p_j)-(r_i-1)-(r_j-1)\ge2$. Following a shortest
path in the binary cube proves that no distance increases.
Each ball contains its center and excludes the others,
so all these cuts are proper.
\end{proof}

Four distinct patterns of one parity on three cuts have
pairwise distance at least two. Unit radii force total
weight at least $4\lambda$. For disjoint $X,D$ omitting
$o$, with $X\ne\varnothing$, three distinct $v_i\in D$
give sets $X\cup\{v_i\}$ realizing $111,100,010,001$.
Thus $c(X\cup\{v\})<4\lambda/3$ for all $v\in D$ implies
$|D|\le2$, even without input orders.

The bound $4/3$ for three independent changes is sharp. Add two vertices $o,x$ to a
unit triangle and join each of them to all three triangle
vertices by edges of weight two. Separating $o$ and $x$
costs six or eight. Keeping them together and placing $j$
triangle vertices on the other side costs $4j+j(3-j)$.
Thus $\lambda=6$. With $X=\{x\}$ and $D$ the three triangle
vertices, all eight sets $X\cup B$, $B\subseteq D$, cost
at most $4\lambda/3$, and we can supply one order for each.

The same four patterns bound the number of factors in an
intersection. In Section~\ref{cr:computation}, connectivity of the
intersection will let us test containment by examining only neighbors.
\Needspace{5\baselineskip}
\begin{lemma}[Intersections of cut sides]\label{intro:triple}
Let $\mathcal B$ be a nonempty family of nonempty sets,
all omitting a common vertex and of cut weight less than
$4\lambda/3$.
Then $X=\bigcap_{A\in\mathcal B}A$ is the intersection of
one or two members of $\mathcal B$. If $X\ne\varnothing$,
then $c(X)<5\lambda/3$ and $X$ induces a connected subgraph
of the positive support. Pairwise intersection of the
members of $\mathcal B$ implies $X\ne\varnothing$.
\end{lemma}
\begin{proof}
Take a minimal nonempty subfamily defining $X$. If it has
at least three members, each of the first three has a vertex
it alone excludes. These vertices and the common omitted
vertex give the forbidden patterns $011,101,110,000$.
This also proves the assertion about pairwise intersection.
A single member already satisfies the weight bound. For
two members $A,B$ with nonempty intersection, submodularity gives
\[
  c(A\cap B)\le c(A)+c(B)-c(A\cup B)<5\lambda/3 .
\]
If $X$ had two or more components in the positive support,
their boundary weights would sum to $c(X)\ge2\lambda$.
\end{proof}

The same forbidden patterns also give the count needed
in the base case of Section~\ref{gc:base}.

\Needspace{5\baselineskip}
\begin{corollary}[Determining a cut by two vertices]\label{gc:paircount}
In an $n$-vertex graph of minimum cut weight $\lambda>0$,
let $\mathcal B$ be a family of nonempty sets omitting $o$
and of cut weight less than $4\lambda/3$. For each
$R\in\mathcal B$ there is a set $X\subseteq R$ of one or
two vertices such that $R$ is the least member of
$\mathcal B$ containing $X$. In particular,
$|\mathcal B|\le\binom n2$.
\end{corollary}
\begin{proof}
Following Goemans and Ramakrishnan~\cite[Theorem~15]{gr},
choose a smallest nonempty $X\subseteq R$ such that every
member containing $X$ contains $R$. If $|X|\ge3$, choose
three vertices of $X$. For each such vertex, minimality
gives a member containing the rest of $X$ but missing that
vertex. These three vertices and $o$ give the forbidden
patterns $011,101,110,000$. There are only
$n-1+\binom{n-1}{2}=\binom n2$ possible choices of one or
two vertices, giving the sharp bound of Nagamochi,
Nishimura and Ibaraki~\cite{nni}.
\end{proof}

\subsubsection{Cycles and combs}\label{cr:handles}
For the rest of this section measure cut weights $c$ and
the weight $w(A,B)$ between disjoint sets in units of
$\lambda$. Only the analysis uses this normalization.
The algorithm compares weights with fixed rational multiples
of $T$. Every cut now weighs at least one. An admitted set
weighs at most $T/\lambda\le g$ and the allowance for its
witnesses is $\rho T/\lambda\le\rho g$.

On any $k$ cuts of weight at most $\beta$, including
witness cuts, at most $\lfloor k\beta\rfloor$ patterns of
each parity occur by Lemma~\ref{cr:patterns} with unit radii.
Thus three cuts cannot realize four distinct patterns of the same parity,
and four cuts cannot realize five such patterns. Either orientation of each cut works,
since complementing a bit reverses every parity.

We recover the cycle and comb bounds of Bencz\'ur and
Goemans~\cite[Definitions~1--3 and Lemmas~22--23]{gcbg}.
A \emph{cycle} of $k\ge4$ sets omits a common vertex.
Consecutive sets in cyclic order meet and nonconsecutive
ones are disjoint. Thus neighbors cross, since each meets
a set disjoint from the other. For $k=3$ require a common
omitted vertex and a vertex in each pair but outside the
third. The zero string and the $k$ strings with ones just
in two consecutive positions give $k+1$ even patterns.
Hence $k\beta\ge k+1$ for sets of cut weight at most
$\beta$. In particular $k\ge5$, and $k\ge6$ if $\beta<6/5$.

Fix one side $H$ of a cut with $c(H)\le\beta$. Each cut
of weight at most $\beta$ crossing $H$ divides $H$ into
two nonempty parts. The resulting splits of $H$ are
pairwise compatible. Otherwise two cuts realize all four
patterns on $H$. Both bits also vary on $\overline H$, so
there we see a diagonal pair $00,11$ or $01,10$. Choose
the pair of opposite parity on $H$. Including the bit for
$H$ now gives four patterns of one parity, a contradiction.

In a \emph{comb}~\cite[Definition~2]{gcbg} we can choose
one side of each of the three tooth cuts so that, on
each side of the handle, the three membership bits realize
all three patterns with a single one or all three with
two ones. The choice of triple may differ on the two
sides. We allow either side of a witness cut as a tooth.

To recognize a handle it suffices to look on one side.
To remove it we need the drop in weight from a tooth to
either piece cut off by the handle.

\Needspace{12\baselineskip}
\begin{lemma}[The teeth and the handle of a comb]\label{cr:substitute}
Let $\mathcal F$ consist of cuts of weight at most~$\beta$.
\begin{enumerate}
\item A cut in $\mathcal F$ with side $H$ is a handle in
$\mathcal F$ if and only if three cuts in $\mathcal F$
crossing it have sides $A_1,A_2,A_3$ pairwise disjoint on
$H$. In every such triple the three sides, called teeth,
are pairwise disjoint on $V$.
\item For any such triple, $\beta\ge6/5$. If $P\in\{H,\overline H\}$,
$C\subsetneq P$ and $c(C)\le\beta$, then $C$ meets at most
one tooth.
\item Given such a triple, every cut of weight at most $\beta$
crossing $H$ has a unique side $W$ disjoint from at least
two teeth.
With any two teeth it misses, $W$ can serve as the third.
For $P\in\{H,\overline H\}$,
\[
        c(W\cap P)\le c(W)-(5-4\beta),
        \qquad c(P\setminus W)>\beta .
\]
\item The handles in $\mathcal F$ are pairwise compatible.
If $S=R\setminus\{x\}$ with $x\in R$ and $R,S$ are sides
of cuts of weight at most $\beta$, neither cut can be a handle
in $\mathcal F$.
\end{enumerate}
\end{lemma}
\begin{proof}
Suppose the three sets are disjoint on $H$. Each pair
realizes $10,01,00$ there, so it cannot realize both
$11,00$ on $\overline H$ by the parity bound. Thus on
$\overline H$ each pair is disjoint or covers the side.
If $A,B$ are disjoint there and $B,C$ cover it, then
$A\subseteq C$ there. Comparable nonempty proper subsets
can neither be disjoint nor cover the side. Hence either all
pairs are disjoint or all pairs cover the side. In the latter case, a
vertex missing any one set belongs to the other two.
Those three patterns and the three singleton patterns on
$H$ give six of one parity on four cuts, a contradiction.

Such a disjoint triple gives a comb. Conversely, in a comb
complement all three chosen sides if necessary to obtain
the singleton patterns on $H$. The same six-pattern
argument forces singleton patterns on $\overline H$ too.
If two chosen sides met on $H$, they would realize $11,00$
there, the latter from the third singleton. Together with
$10,01$ on $\overline H$ this violates the parity bound.
Hence the chosen sides are disjoint on $H$, thus everywhere.

\paragraph{Proper subsets of one side of a handle.}
Suppose $A,B$ are disjoint sets of cut weight at most $\beta$
crossing $H$. If $C\subseteq H$ has weight at most $\beta$
and meets both $A$ and $B$, then $C$ contains
$H\setminus(A\cup B)$. Indeed, a vertex there outside $C$
would give the five odd patterns on $(H,A,B,C)$
\[
             1101,\quad1011,\quad1000,\quad0100,\quad0010 .
\]
The last two exist since $A,B$ cross $H$.

Consequently a proper subset $C$ of $H$ with $c(C)\le\beta$
meets at most one tooth. If it met exactly two, a vertex
of the third on $H$ would contradict the observation.
If it met all three, apply the observation to two teeth
avoiding a fixed vertex of $H\setminus C$. The argument
on $\overline H$ is identical.

\paragraph{Substituting a tooth.}
Any cut of weight at most $\beta$ crossing $H$ divides
$H$ into two parts, one meeting at most one tooth. Indeed,
if the cut divides the portion of a tooth on $H$, compatibility
puts one part inside this portion. Otherwise one part
contains at most one of the three intact portions. The
side $W$ cutting out this part and any two teeth it misses
on $H$ are disjoint there, hence everywhere. We can replace
the remaining tooth by $W$.

For this new tooth put $C=W\cap H$, $D=W\setminus H$
and $a=w(C,D)$. Then
\begin{equation}\label{cr:teeth}
 2\le c(C)+c(D)=c(W)+2a,\qquad
 s:=1-\beta/2\le a\le\beta-2s=:t=2\beta-2 .
\end{equation}
Indeed, the first inequality gives $a\ge s$ since
$c(W)\le\beta$. The three teeth account for disjoint
portions of $c(H)$ of weight at least $s$ each. Thus
$3s\le\beta$, giving $\beta\ge6/5$, and the other two
teeth leave at most $\beta-2s$ for $a$. By~\eqref{cr:teeth}
and $c(D)\ge1$,
\[
             c(C)\le c(W)+2t-1=c(W)-(5-4\beta).
\]
The same holds for $D$. Each of $H\setminus W$ and
$\overline H\setminus W$ meets the two untouched teeth and
thus costs more than $\beta$ by part~(2). This also proves
uniqueness, since a replacement must have both pieces of
weight at most $\beta$.

\paragraph{Compatibility and isolation under deletion.}
If two handles cross, choose a side of each that can
replace a tooth at the other. Call these sides $H,H'$.
Substituting $H'$ at $H$ gives $c(H'\setminus H)\le\beta$.
Yet the two teeth untouched by substituting $H$ at $H'$
both meet $H'\setminus H$, contradicting part~(2).

If $R$ defines a handle, deleting $x$ empties at most
one of its intersections with the three teeth. Then $S$
meets at least two, contrary to part~(2). If $S$ defines
a handle, apply this argument to
$\overline R=\overline S\setminus\{x\}$.
\end{proof}

\paragraph{The thresholds $6/5$ and $5/4$.}
Take two triangles joined by a perfect matching. The
triangles give the handle and the matched pairs the teeth. In
unscaled units let triangle edges weigh three and matching
edges four. Every weighted degree is ten. A pair spans
weight at most four and a triple at most nine, so $\lambda=10$.
All four cuts weigh twelve, giving a comb at $6/5$.

Instead use triangle weights $3,2,2$ and matching weights
$3,3,4$ making every weighted degree eight. A pair spans
at most four and a triple at most seven, so $\lambda=8$.
The handle weighs ten and the teeth weigh $10,10,8$.
In either triangle the ends of the edge of weight three
give a proper subset of cut weight ten meeting two teeth.
Thus part~(2) can fail at $5/4$.

\subsubsection{Removing all handles at once}

Let $\mathcal H$ consist of the witnesses whose cuts are
handles in the full witness family. They omit $o$, so
Lemma~\ref{cr:substitute}(4) makes them laminar. Every
admitted path meeting $\mathcal H$ has length zero.

\Needspace{6\baselineskip}
\begin{lemma}[Removing the handles]\label{cr:build}
Removing $\mathcal H$ leaves a family with no comb that
still represents every $R\in\A\setminus\mathcal H$.
Given the $\ell$ laminar lists of witnesses, a deterministic
algorithm identifies $\mathcal H$, constructs a circular
order displaying all its members and removes all their
occurrences from the lists in $O_g(\ell^2n)$ time and space.
\end{lemma}
\begin{proof}
If $R\in\A\setminus\mathcal H$ is itself a witness,
there is nothing to prove. Otherwise suppose its chosen
representation is $R=H\cap W$ with $H\in\mathcal H$.
Since $W$ crosses $H$ and $c(R)\le g<\beta$, it is $W$
that can replace a tooth by Lemma~\ref{cr:substitute}(3).
Together with Theorem~\ref{gc:or:index}, this gives
\[
          5-4\beta\le c(W)-c(R)\le\rho T/\lambda
                    \le\rho g<5-4\beta ,
\]
a contradiction. No comb remains, since any such comb
would already have been present.

\paragraph{Finding candidates for teeth.}
Fix $H$ in a source list. In each target list the
witnesses crossing $H$ form at most three ancestor paths
by Lemma~\ref{gc:or:mixed}, with $L_0=(1+\rho)T<5\lambda/4$
in original units. On each path take the lowest set and
the complement of the highest as candidates. Each side
of every crossing witness cut contains a candidate.
Shrinking to these $O(\ell)$ candidates preserves
disjointness on $H$.

Store a representative in each part of $H$ cut out by a
candidate. The crossing search supplies a vertex of $H$ in
the lowest set and hence in the highest. The highest set is a subtree
that misses part of $H$. Hence either the first or the last vertex of $H$
in the target tree's preorder lies outside the highest set and therefore
outside the lowest. A postorder scan of the source tree finds both
vertices for every $H$.

\paragraph{Testing for three disjoint restrictions.}
If no witness crosses $H$, skip it. Otherwise let one
candidate divide $H$ into $A,B$. We seek two vertices,
one in $A$ and one in $B$, that are separated by every candidate
cut. If the search fails, it will give three disjoint
restrictions instead.

Fix a vertex of $B$. For each candidate cut, let $X$ be
the part of $H$ omitting this vertex. By compatibility of
the splits of $H$, $X$ and $A$ are nested or disjoint.
They meet exactly when one of their representatives belongs
to the other set, which we test by subtree intervals. If they
are disjoint, replace $X$ by $H\setminus X$. Now $X$ and
$A$ are comparable.

Since $X\subseteq A$ or $A\subseteq X$, the cut separates
a pair in $A\times B$ precisely when its first vertex lies
in $X$ and its second outside $X$. We therefore seek a common vertex
of the sets in each of the lists
\[
                A\cap X\quad\text{on }A,\qquad
                B\setminus X\quad\text{on }B .
\]
The entries are $X,B$ or $A,H\setminus X$. A membership
test gives a representative of $A\cap X$ from those of
$A,X$, and similarly for $B\setminus X$. Each list is
laminar by compatibility, since its entries omit the
other side.

Start at a representative of the first set in a list.
Whenever the current vertex misses the next set, move to
its representative. Test the final vertex against the list.
If it misses $Z$, find the first move leaving $Z$ after
processing $Z$. The old and new vertices witness both
differences between $Z$ and the set causing the move.
By laminarity the two sets are disjoint. Both are proper
subsets of one side, say $A$, hence restrictions of sides
of candidate cuts. Together with $B$ they give three teeth
by Lemma~\ref{cr:substitute}(1).

If both searches succeed, every side of every crossing
witness cut contains a candidate and hence one of the
two vertices found. This excludes three disjoint sides.
The scans, final check and at most one search for a move
take $O(\ell)$ time per proposed handle.

\paragraph{The order for the handles.}
Restrict the lists to $\mathcal H$. Every occurrence is now
isolated, so the expansion in Lemma~\ref{gc:or:components}
gives one order displaying them all without scanning graph
edges. To remove the handles, traverse each original tree
once, attaching each retained nonroot node to its nearest
retained strict ancestor.

Each list comes from one sweep with distinct intervals and
is laminar, so it has $O(n)$ members. Hence $q=O(\ell n)$ even
with repetitions across lists. The searches between pairs of
lists take $O(\ell^2n)$ work in all, and the tests for all
occurrences take $O(\ell q)$. Constructing the order and pruning
the lists fit the same time and space bounds.
\end{proof}

\subsection{The polygon of a crossing component}\label{cr:outside}

Write $\W$ for the witnesses left by Lemma~\ref{cr:build}.
If $\beta<6/5$, there were no handles to remove. A witness
can weigh more than $T/\lambda$, so $\W$ need not lie in
$\A$. We have
\[
          \W \subseteq \W\cup(\A\setminus\mathcal H)
              \subseteq \langle\W\rangle .
\]
Here $\langle\W\rangle$ denotes closure under unions and
intersections of overlapping sets. The second inclusion
holds since each added set is the intersection of two
crossing witnesses.

Join witnesses whose cuts cross. As in
Section~\ref{cross:compute}, the \emph{atoms} of a component
$K$ are the classes of $\Pi(K)$, determined by membership in
the witnesses of $K$ alone. By Theorem~\ref{cross:transfer}, adding the
represented sets preserves the nontrivial components
(those with a crossing pair) and their atoms. Thus the tree
built from $\W$ alone locates every $R\in\A\setminus\mathcal H$.
Either a tree edge gives its cut, displayed by every expansion,
or $R$ is a union of branches at a unique distinguished node,
with at least two branches on each side. The branches are
the atoms there. The witnesses representing $R$ belong
to this component, since a cut crossing an intersection
crosses a factor and the two factors cross each other.

Find the components by Lemma~\ref{gc:or:mixed} and the
breadth-first search of Section~\ref{cross:compute}.
Lemma~\ref{gc:or:components} constructs the tree and the
quotient on each component's atoms. It combines the $i$th
orders of all quotients into one global order preserving
every local display at index $i$. Thus two or three orders
per component give just as many global orders. At an isolated
component either order of its two atoms suffices.

Fix a nontrivial component with witness cuts $\F$, $v$
atoms and $p'$ quotient edge records. Work on the quotient,
writing $o$ also for the atom containing the original vertex $o$.
Each list stays laminar and distinct sets
remain distinct on the atoms, giving $O(v)$ nodes in
each local inclusion tree. Every cut
with at least two atoms on each side crosses a member of
$\F$ by Theorem~\ref{cross:transfer}.

For minimum cuts Lemma~\ref{cross:ring} put every branch
on a cycle. On the wheel of Section~\ref{overview:wheel}
with five rim vertices, the adjacent pairs leave no place
for the hub. They form a cycle of sets omitting it.
Considering both sides of every cut in $\F$, call an atom
\emph{inside} if a cycle of these sets omits it, and
\emph{outside} otherwise.

\paragraph{Polygon facts of Bencz\'ur and Goemans.}\phantomsection\label{cr:bgfacts}
The characterization underlying their result below $6/5$
has no weight hypothesis. For a symmetric family (both
sides of each cut) with connected crossing graph, one node
per complementary pair, the absence of three-cycles and
combs gives a deformable polygon representing the cuts by
diagonals~\cite[Theorem~4]{gcbg}. We use two consequences
for the set $O$ of outside atoms.
\begin{itemize}
\item Some circular order of $O$ displays the restriction
of every set to $O$, and every inclusion-minimal set consists
entirely of outside atoms~\cite[Corollary~7 and Proposition~10]{gcbg}.
\item Restriction to $O$ preserves crossings. If there is
also no four-cycle, distinct sets have distinct
restrictions~\cite[Propositions~19 and~20]{gcbg}.
\end{itemize}

These facts apply to both sides of the cuts in $\F$.
The crossing graph is connected. A comb would lift to a
comb of remaining witnesses, contrary to Lemma~\ref{cr:build}.
Every quotient cut lifts with its weight unchanged, so
weighs at least one. Since witness weights are at most
$\beta<5/4$, Section~\ref{cr:handles} excludes three- and
four-cycles.

\begin{definition}
A circular order on a subset $E$ of atoms is \emph{faithful}
if it displays both sides of every cut of $\F$ restricted
to $E$ and every nonempty intersection of two sides meets $E$.
\end{definition}
This includes differences by taking a complement. The
order on $O$ above is faithful. Every side contains a
minimal side, and crossing cuts have all four corners
represented. For distinct compatible cuts choose sides
$A\subsetneq B$. Besides $A,\overline B$, the difference
$B\setminus A$ meets $O$, since the restrictions differ.

\paragraph{Drawing arcs on a faithful order.}
The atom $o$ may be inside. To open the order choose an
outside atom $s$ in a smallest side among both sides of all
witness cuts~\cite[Proposition~10]{gcbg}. Fix a faithful
order on $E\subseteq O$ containing $s$. Section~\ref{cr:computation}
finds one before identifying all outside atoms.

Mark the atoms of $E$ on a circle and open at $s$. Each
side omitting $s$ gives a run of marks, and by faithfulness distinct
sides give distinct runs. A \emph{gap} lies between
successive marks. Place an endpoint in each gap bounding
a run. Copies share endpoints, whereas distinct cuts do not.
In each gap, put endings before beginnings. Order tied
beginnings by decreasing last mark and tied endings by
decreasing first mark. Thus disjoint runs stay disjoint
and for nested runs the larger starts first and ends last.

The open sectors between successive endpoints are the
\emph{slots}. Several can lie in one gap. Each side now
has an arc of slots, complementary sides having complementary
arcs. A mark has its own memberships in its slot, but
the pattern of an unmarked slot need not occur at any atom.

Two sides meet exactly when their arcs meet. A nonempty
intersection contains a mark. Conversely, disjoint runs
have disjoint arcs, and nesting gives the same assertion
when one side is complemented. Two complements both contain
$s$. Testing $A$ against $\overline B$ shows that the arcs
also preserve containment in both directions.

A slot is an \emph{exact position} for $x$ if it records
all its memberships, that is, if no arc of a side omitting
$x$ contains it. For covers alone take the arcs closed at
their endpoints. Only one side of each cut omits $x$, so
no two of these arcs meet at a single point. Covering every
slot is equivalent to covering the circle.

\Needspace{5\baselineskip}
\begin{claim}[Cycles and covers of the perimeter]\label{gc:or:coverarc}
Fix an atom $x$ and take the side omitting $x$ of each
witness cut. The arcs of any cycle of these sets cover
the circle. Conversely, the sets in any inclusion-minimal
cover by these arcs form such a cycle. A cover exists if
and only if $x$ is inside. Every cover has at least five
arcs, and at least six if $\beta<6/5$.
\end{claim}
\begin{proof}
If the arcs of a cycle missed a slot, opening there would
give an induced cycle of length at least four among linear
intervals. Both neighbors of an interval with least right
endpoint would contain that endpoint and hence meet,
a contradiction.

Conversely, a minimal cover has at least three arcs, since
the complements of any two meet at $x$ and this incidence
is preserved. For each arc, choose a slot covered by it
alone, and order the arcs cyclically by these slots. Each
arc stays between its neighbors' chosen slots on the side
containing its own. Successive arcs must therefore meet
between their slots. Neither contains the other, so their
sides cross since both omit $x$.

For three arcs each pair's overlap lies between its two
chosen slots, beyond reach of the third. By faithfulness
it contains a mark. For four or more arcs nonneighbors
are disjoint, as are their sets. Thus the sets form a
cycle omitting $x$, of length at least five and at least
six if $\beta<6/5$ by Section~\ref{cr:handles}.
\end{proof}

Fix an exact position for each outside atom, including
those left unmarked. The slots chosen are distinct since
atoms have distinct patterns. Even for an inside atom
any four memberships can be recorded in one slot, since
four arcs of sides omitting it cannot cover the circle.

\subsection{Placing the atoms on the perimeter}\label{gc:inside}

For factors below $6/5$, Karlin, Klein and Oveis
Gharan~\cite[Lemma~I.7]{kko} give a lower bound on the number
of sides of a polygon cell containing an inside atom.
We need to place even these atoms on the perimeter. Since no slot
records all the memberships of an inside atom $x$, we first
require only that the slot chosen for $x$ lie on the arc of
every witness containing $x$.

Keep the outside atoms in their exact positions and the
arc endpoints fixed. Return from the opening at $s$ to
the witnesses $A$ omitting $o$. Write $J_A$ for
the arc of $A$, taking the complementary arc whenever
the side chosen at $s$ contains $o$.

\paragraph{Nested arcs for intersections.}
Choosing a pair of witnesses separately for each set
can destroy nesting. On the unit cycle $0,\ldots,5$
opened at $0$, take $A=[2,4]$, $B=[2,5]$, $C=[1,3]$ and
$[3,4]$, the last to separate $2$ and $3$. Deleting $4$
from $A$ gives $B\cap C$. Yet $J_B$ starts before $J_A$
in the gap before $2$, which $J_C$ spans. Thus $J_B\cap J_C$
contains a slot outside $J_A$.

For a nonempty intersection $Q$ of one or more witnesses
in this component, take \emph{all} witnesses containing
$Q$ as its defining witnesses. At an atom $x$ call a
witness and its arc \emph{positive} if $x$ belongs to the
witness and \emph{negative} otherwise. Define
\[
  J(Q)=\bigcap_{A:\,Q\subseteq A}J_A,\qquad
  I_x=\bigcap_{A:\,x\in A}J_A .
\]
The defining witnesses intersect in $Q$. For a witness
$Q$, containment of arcs gives $J(Q)=J_Q$. Every defining
witness of $R$ also defines $S$ if $S\subseteq R$, so
$J(S)\subseteq J(R)$. Similarly $x\in Q$ gives
$I_x\subseteq J(Q)$. Only the proof uses all these
intersections.

We have $I_o$ equal to the entire perimeter. Every other
atom has a positive witness separating it from $o$.
The arcs defining $J(Q)$ or $I_x$ meet pairwise by
faithfulness. To open any such nonempty family on one
line, fix one arc. Within its complement the others cover
only prefixes and suffixes. Thus the fixed arc and at
most two others reaching farthest from the two ends cover
the entire union. Their witnesses omit $o$, so
Claim~\ref{gc:or:coverarc} gives a missed slot even if
$o$ is inside. Opening there gives pairwise intersecting
intervals on a line, with a nonempty common interval.

For $x\ne o$ the last positive arc to start and the first
to end determine $I_x$. They may coincide. In turn
$I_x$ determines all memberships of $x$,
\[
                  x\in A\quad\Longleftrightarrow\quad I_x\subseteq J_A .
\]
Indeed, a negative arc containing $I_x$ and the complements
of the two extreme positive arcs would cover the circle
with at most three arcs of sets omitting $x$. For $o$,
no witness arc covers the circle. A negative arc meeting
$I_x$ meets every positive arc at $x$, so the same opening
argument gives a single interval of intersection with $I_x$.

\begin{definition}
A \emph{placement} assigns each atom $x$ a slot in $I_x$.
It is \emph{usable} for $Q$ if the atoms assigned to slots of
$J(Q)$ are precisely those in $Q$.
\end{definition}
Every placement puts all atoms of $Q$ in $J(Q)$. If no other
atom lies there, reading the atoms in slot order displays $Q$,
however we break ties.

\Needspace{11\baselineskip}
\begin{lemma}[Placements of a crossing component]\label{cr:placements}
Let a nontrivial component of the remaining witnesses have
$v$ atoms, $p'$ quotient edge records and $\ell$ laminar lists.
One can construct two placements if $\beta<6/5$ and three
otherwise, such that
\begin{enumerate}
\item every outside atom has an exact position in every placement,
\item for every nonempty intersection $Q$ of one or more witnesses,
some placement is usable for $Q$, and
\item $J(S)\subseteq J(R)$ for any two such intersections
$S\subseteq R$.
\end{enumerate}
Computing the outside positions and the arcs takes
$O(\ell p'+\ell^2v)$ time and space. Placing the inside atoms
takes $O(\ell v)$ additional time and space.
\end{lemma}

The first two placements can fail for the same $Q$ by
putting different extra atoms in $J(Q)$. We seek \emph{one}
further placement usable for \emph{all} sets missed by both.
We prove the placement properties here and give the
algorithms in Section~\ref{cr:computation}.

\subsubsection{Two positions for each inside atom}
Fix an inside atom $x$. Negative arcs cover $I_x$, since
a missed slot would be exact. We can avoid all those
reaching in from either end.

Read $I_x$ clockwise. If $x=o$, open the circle at any slot and
put a copy of that slot at each end of the line.
Trim the longest prefix and longest suffix of $I_x$ each
covered by a single negative arc. Either may be empty.
The remaining interval
\[
                         K_x=[b_x^0,b_x^1]
\]
is nonempty. Otherwise the trimming arcs and, for $x\ne o$,
the complements of the two extreme positive arcs would
cover the circle with at most four arcs of sets omitting
$x$, contrary to Claim~\ref{gc:or:coverarc}. The slots
$b_x^0,b_x^1$ may coincide.

Every negative arc meeting $K_x$ lies strictly inside
$I_x$. For $x\ne o$ its intersection with $I_x$ is one
interval and would have been trimmed away had it reached
either end. For $x=o$ all arcs are negative and
those through the opening appear as a prefix and a suffix,
both removed. Both copies of the opening slot disappear.
No negative arc can cover $K_o$, since together with the
trimming arcs it would cover the circle.

Place each inside atom $x$ at $b_x^0$ in the first placement
and at $b_x^1$ in the second. For example, take the five
adjacent pairs $H_i=\{i,i+1\}$ modulo five on the rim of
Figure~\ref{fig:center}, each of weight $6/5$. For $o=0$
the witnesses positive at the hub $x$ are the complements
of $H_0,H_4$. Their arcs intersect in $I_x$. Trimming
leaves both choices for $x$ inside $J(H_2)=J_{H_2}$,
yet $x\notin H_2$.

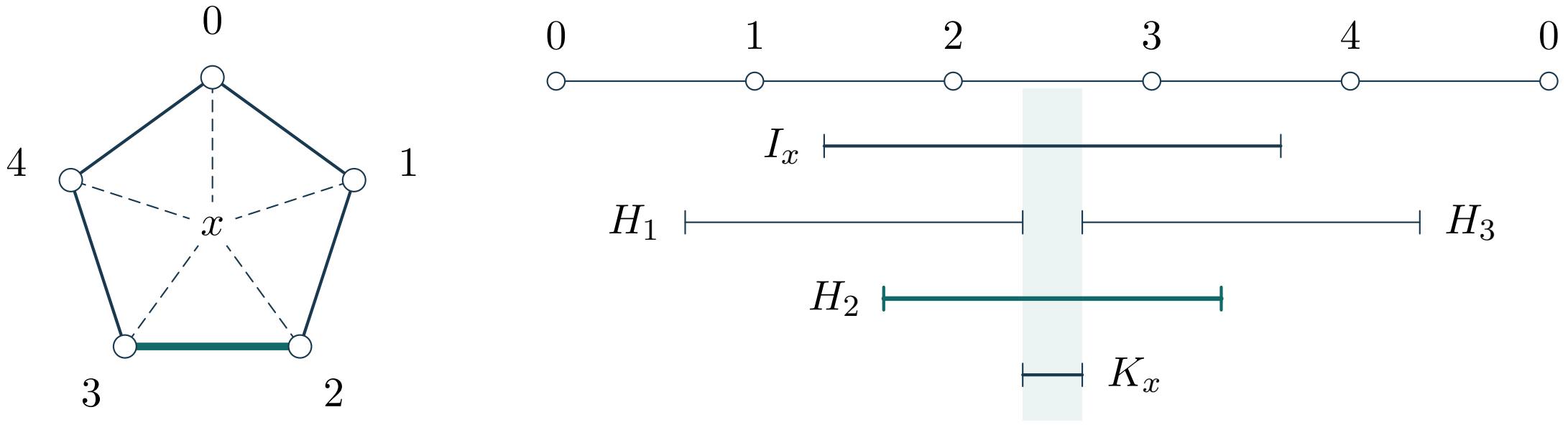
\begin{figure}[!htbp]
\centering
\begin{tikzpicture}[line cap=round,line join=round]
 \begin{scope}[yshift=33pt]
  \foreach \i in {0,...,4}{
   \draw[navy,densely dashed] (0,0)--({90-72*\i}:39pt);
   \draw[navy,thick] ({90-72*\i}:39pt)--({90-72*(\i+1)}:39pt);
   \node at ({90-72*\i}:54pt) {$\i$};
  }
  \draw[teal,line width=2pt] (-54:39pt)--(-126:39pt);
  \foreach \i in {0,...,4}
    \draw[navy,fill=white] ({90-72*\i}:39pt) circle (3pt);
  \node[circle,fill=white,inner sep=1.7pt] at (0,0) {$x$};
 \end{scope}
 \begin{scope}[xshift=90pt,x=52pt,y=1pt]
  \fill[teal!8] (2.35,-18) rectangle (2.65,69);
  \draw[navy] (0,71)--(5,71);
  \foreach \i in {0,...,5}{
     \pgfmathtruncatemacro{\vmark}{mod(\i,5)}
     \draw[navy,fill=white] (\i,71) circle (2.3pt);
     \node at (\i,83) {$\vmark$};
  }
  \draw[navy,thick] (1.35,54)--(3.65,54);
  \foreach \i in {1.35,3.65} \draw[navy] (\i,51)--(\i,57);
  \node[anchor=east] at (1.31,54) {$I_x$};
  \draw[navy] (0.65,34)--(2.35,34) (2.65,34)--(4.35,34);
  \foreach \i in {0.65,2.35,2.65,4.35} \draw[navy] (\i,31)--(\i,37);
  \node[anchor=east] at (0.60,34) {$H_1$};
  \node[anchor=west] at (4.40,34) {$H_3$};
  \draw[teal,very thick] (1.65,14)--(3.35,14);
  \foreach \i in {1.65,3.35} \draw[teal,thick] (\i,11)--(\i,17);
  \node[anchor=east] at (1.61,14) {$H_2$};
  \draw[navy,thick] (2.35,-6)--(2.65,-6);
  \foreach \i in {2.35,2.65} \draw[navy] (\i,-9)--(\i,-3);
  \node[anchor=west] at (2.70,-6) {$K_x$};
 \end{scope}
\end{tikzpicture}
\caption{Why the first two placements can fail at $g=6/5$.
Rim edges weigh $2/5$ and spokes $1/5$. The order is opened
at $0$. Trimming $I_x$ by the arcs of $H_1$ and $H_3$
leaves the single shaded slot $K_x$. Both placements put
the hub $x$ there, inside the arc of the highlighted pair
$H_2=\{2,3\}$.}
\label{fig:center}
\end{figure}

\paragraph{When both placements fail for the same set.}
Suppose both placements fail for $Q$, say
$b_x^0,b_y^1\in J(Q)$ for $x,y\notin Q$. Each extra
atom is inside, since a defining witness omits it and
outside atoms have exact positions. A defining witness
omitting $x$ has a negative arc meeting $K_x$, so $J(Q)$
lies strictly inside $I_x$,
without wrapping even on the opened line for $x=o$.
Likewise $J(Q)$ lies strictly inside $I_y$.

The arcs $I_x$ and $I_y$ are nested. If every witness containing $y$
contains $x$, then $I_x\subseteq I_y$. Otherwise a witness
containing $y$ and omitting $x$ has an arc meeting $K_x$
at $b_x^0$. This puts $I_y$ strictly inside $I_x$.

Suppose $I_y\subseteq I_x$. Within $I_y$ we have
$b_x^0\le b_y^0$. Indeed, if $b_x^0$ comes after its start,
the arc trimming the prefix at $x$ covers the prefix of
$I_y$ up to the slot preceding $b_x^0$. Its witness omits
$y$ too, since the arc misses $b_x^0\in I_y$. Thus $y$
trims at least that far. Now $J(Q)$ contains both extremes
of $b_x^0\le b_y^0\le b_y^1$, hence all of $K_y$. For
$I_x\subseteq I_y$ the reflected argument gives
$K_x\subseteq J(Q)$. This includes $x=y$.

\begin{definition}
An inside atom $x$ is a \emph{center} of $Q$ if $x\notin Q$
and $K_x\subseteq J(Q)$.
A witness $A$ is \emph{central} at an inside atom $x\ne o$ if
\[
                    x\notin A,\qquad K_x\subseteq J_A .
\]
\end{definition}
A center makes both placements fail. Thus both fail exactly
when $Q$ has a center. If $o$ is inside, it cannot be a center,
since no negative arc covers $K_o$.
At a center $x$ of $Q$, some defining witness omits $x$
and every such witness is central at $x$.

\paragraph{Why five sets appear.}
For a witness central at $x$, we can cover the circle
by at most five arcs of sets omitting $x$. The complements
of the two extreme positive arcs cover the exterior of
$I_x$, the two trimming arcs cover $I_x\setminus K_x$,
and the central arc covers $K_x$. By
Claim~\ref{gc:or:coverarc} all five arcs are necessary.
Thus both trims are nonempty and the five sets form a cycle.
For $\beta<6/5$ such a cycle is impossible, proving the
two-placement assertion of Lemma~\ref{cr:placements}.

\subsubsection{Central witnesses and their five-cycles}\label{cr:centralcondition}

Suppose $\beta\ge6/5$. For the third placement of $x$ we
can again use all of $I_x$. In Figure~\ref{fig:center} moving
$x$ to either end of $I_x$ takes it out of $J_{H_2}$.

Fix an atom $y$. For each $Q$ with a center $x$ and
$y\notin Q$, we must keep $y$ out of $J(Q)$. The defining
witnesses omitting $x$ already intersect in $Q$. Indeed,
their arcs lie strictly inside $I_x$, whereas those of
the other defining witnesses contain $I_x$. Faithfulness
gives the same containments for the sets.

Thus some central witness $A$ omits $y$ and has
$J(Q)\subseteq J_A$. Conversely, each central witness is
itself missed by both placements. The slots for $y$
satisfying all these exclusions are exactly
\begin{equation}\label{cr:avoid}
       I_y\setminus\bigcup\{J_A:y\notin A,\,
                        A\text{ is central at some atom}\}.
\end{equation}
An outside atom's exact position works. We can place
each inside atom independently, but it must also avoid
arcs central at other atoms.

\paragraph{Two centers on one rim.}
Give the edges of the cycle $0,\ldots,5$ and an edge
$xy$ weight two each. Join $x$ to $0,1,2$ and $y$ to
$3,4,5$ by unit edges. Dividing the rim costs at least
four on the rim and one off it, since the other edges
connect all vertices. Other cuts cost five or six, giving
$\lambda=5$ before normalization.

Take $H_i=\{i,i+1\}$ modulo six and $B=\{3,4,5,y\}$.
All seven cuts weigh $6/5$ after normalization and form
one crossing component. For $o=s=0$ the witnesses omit
$0$. The second and fourth arcs of each five-cycle trim
$I_x$ in the first row and $I_y$ in the second.
\[
\begin{array}{c|ccccc|l}
 \text{Omitted atom}&\multicolumn{5}{c|}{\text{Five-cycle}}
       &\text{Positive witnesses}\\ \hline
 x&H_0&H_1&H_2&B&H_5&
       \overline{H_0},\overline{H_5}\\
 y&\overline B&H_2&H_3&H_4&H_5&
       \overline{H_0},\overline{H_5},B
\end{array}
\]
The only slot left at $x$ lies between the end of $H_1$
and the start of $B$, inside $H_2$. At $y$ it lies between
the end of $H_2$ and the start of $H_4$, inside $H_3$.
Thus $H_2$ is central at $x$ and $H_3$ at $y$. The first
slot of $I_y$ avoids $H_3$ but puts $y$ between $2$ and
$3$, spoiling $H_2$. The last slot of $I_y$ and the first
slot of $I_x$ avoid both.

Here the central arcs cross and $I_x,I_y$ have the same
right endpoint. More generally, when two central arcs cross
and have distinct centers $x,y$, the arcs $I_x,I_y$ share
exactly one endpoint. Tracking which endpoint changes along
a sequence of crossing arcs will rule out a cover of
$I_y$ by the arcs excluded in~\eqref{cr:avoid}.

\paragraph{What a five-cycle forces.}
In comparing cycles we consider both sides of each witness
cut and use the same letter for a set and its arc. The
two nonneighbors of a member of a five-cycle form its
\emph{opposite pair}. They are neighbors of each other.
In the row for $x$ above, the opposite pair of $H_2$ is
$H_5,H_0$.

\Needspace{9\baselineskip}
\begin{claim}[A five-cycle and its omitted atom]\label{cr:onecycle}
Let a five-cycle of sides of witness cuts omit an atom
$x$. It omits no other atom. For any witness cut let $N$
be its side missing $x$.
\begin{enumerate}
\item $N$ meets at most three consecutive members of the
cycle, and $\overline N$ contains two consecutive members.
\item If $N$ meets two nonadjacent members, replacing
their common neighbor by $N$ gives a five-cycle omitting $x$.
\end{enumerate}
\end{claim}
\begin{proof}
The five arcs cover the circle by Claim~\ref{gc:or:coverarc}.
Each neighboring overlap is a single run, since no two
arcs cover the circle. On each arc the two overlaps are at opposite
ends, since its neighbors are disjoint and neither contains
it. Thus the overlaps occur in cyclic order with a single
member between successive overlaps.

The arc of $N$ meets consecutive members. If it meets four,
it visits three successive overlaps, say $A_0\cap A_1$,
$A_1\cap A_2$, $A_2\cap A_3$ in cyclic numbering. Between
the first and third visits it covers every slot of
$A_1\cup A_2$ outside $A_0\cup A_3$. Thus $N,A_0,A_3,A_4$
cover the circle while omitting $x$, a contradiction.
Hence $\overline N$ contains two consecutive members.

If two distinct atoms were omitted, a witness cut separating
them would have two consecutive members on each side.
These pairs would share a member or have neighbors across
the cut. Both are impossible, since neighbors meet.

If $N$ meets two nonneighbors, it avoids the two members
other than these and their common neighbor. Each of the
nonneighbors meets an avoided member and so cannot lie
in $N$. Neither contains $N$ since they are disjoint.
These crossings give the new five-cycle.
\end{proof}

For the cover argument, suppose that $A$ is central at $x$
and omits $z\notin\{x,o\}$, and that $K_x$ meets $I_z$. Then
\begin{equation}\label{cr:nest}
                        I_x\subsetneq I_z .
\end{equation}
Indeed, if $I_x\not\subseteq I_z$, some witness containing
$z$ omits $x$. Its arc meets $K_x$ and puts $I_z$ strictly
inside $I_x$. The extreme witnesses defining $I_x$ thus
contain $z$, since their arcs contain $I_z$. Neither
trimming arc contains $I_z$, since both miss $K_x$.
Consequently the complements of the two extreme witnesses,
the two trimming sets and $A$ all omit $z$ as well as $x$,
contrary to Claim~\ref{cr:onecycle}. Equality $I_x=I_z$ would
give identical patterns, proving strictness.

\paragraph{Comparing two five-cycles.}
When a member of each cycle contains the atom omitted
by the other, Claim~\ref{cr:onecycle} gives two
containments of consecutive pairs. Locating at least one of these
pairs will show that if the endpoints of $I_x$ and $I_y$
interleave, the central arc at $x$ misses $I_y$ or the one at $y$ misses $I_x$.

\Needspace{4\baselineskip}
\begin{claim}[Opposite pairs in two five-cycles]\label{cr:twocycles}
Let $\mathcal X,\mathcal Y$ be five-cycles of sides of
witness cuts omitting $x,y$, respectively. Suppose
$P\in\mathcal Y$ contains $x$ and $Q\in\mathcal X$
contains $y$. Then $P$ contains the opposite pair of $Q$
in $\mathcal X$ or $Q$ contains the opposite pair of $P$
in $\mathcal Y$.
\end{claim}
\begin{proof}
Suppose both alternatives fail. The consecutive pair
in $P$ given by Claim~\ref{cr:onecycle} excludes $Q$,
since $y\in Q\setminus P$. Of the three possible pairs,
the middle one is the opposite pair of $Q$, which we have excluded.
Orient $\mathcal X$ to put the contained pair just after
$Q$ and $\mathcal Y$ to put the pair contained in $Q$
just before $P$. Label the cycles
\[
             (Q,U_1,U_2,U_3,R),\qquad (U_4,U_5,U_6,P,S).
\]
Since the opposite pairs are $U_2,U_3$ and $U_4,U_5$,
\[
 U_1,U_2\subseteq P,\quad U_3\not\subseteq P,\qquad
 U_5,U_6\subseteq Q,\quad U_4\not\subseteq Q .
\]
The eight cuts $P,Q,U_1,\ldots,U_6$ weigh at most
$8\beta<10$ in total. To contradict this by
Lemma~\ref{cr:patterns} we seek realized membership
patterns $p_i$ and positive integer radii $r_i$ with
\[
      \sum_i r_i=10,\qquad
      d(p_i,p_j)\ge r_i+r_j\quad(i\ne j).
\]
List only the one bits, writing $j$ for $U_j$. The
atoms $x,y$ and the intersections $U_1\cap U_2$,
$U_2\cap U_3$, $U_4\cap U_5$, $U_5\cap U_6$ give, in order,
\[
                  P,\quad Q,\quad P12,\quad P23,\quad Q45,\quad Q56 .
\]
For instance, $x$ misses all members of $\mathcal X$,
misses $U_4$ since $x\in P$, and misses $U_5,U_6$ since they lie in
$Q$. Also $U_2\cap U_3$ lies in $P$ and avoids $Q,U_1$.
It avoids $U_4$ since $U_4$ misses $P$, and $U_5,U_6$
since they lie in $Q$. The same inclusions and disjointness
of nonneighbors give the other patterns.

Two more pairs give the following patterns, one in the
middle column or two in the last.
\[
\begin{array}{c|c|c}
 \text{pair}&\text{intersection nonempty}&\text{disjoint}\\ \hline
 U_3,U_4&34&3,\ 4\\
 U_1,U_6&PQ16&PQ1,\ PQ6
\end{array}
\]
In the first row, take an atom in $U_3\cap U_4$ if
possible, and otherwise one in each of $U_3\setminus P,U_4\setminus Q$,
which are nonempty by our orientation. All these atoms miss $P,Q$,
since $U_3$ misses $Q$ and $U_4$ misses $P$. The other
four $U_j$ lie in $P$ or $Q$. In the second row, take
an atom in $U_1\cap U_6$ if possible, and otherwise one in each
of $U_1\cap Q,U_6\cap P$, which are nonempty since neighbors meet.
These atoms lie in $P\cap Q$, which misses all four other
$U_j$.

Give odd patterns radius one and even patterns radius
two, for a total of $6+2+2=10$. Distinct odd patterns
are at distance at least two, and the two possible even
patterns $34,PQ16$ are at distance six. Their only odd
neighbors on the list, respectively $3,\ 4$ and $PQ1,\ PQ6$,
occur only in the alternative column of the same row.
All other even--odd distances are at least three, giving
the contradiction.
\end{proof}

\paragraph{Endpoints of $I_x$.}
For a center $x$, write $I_x=(L_x,R_x)$,
using the boundary points before its first slot and
after its last. Even a single slot has distinct boundary
points. We will use part~(2) below to compare successive central
arcs, and part~(1) to compare arcs separated by a run of one center.

\Needspace{9\baselineskip}
\begin{lemma}[Relative positions of $I_x$ and $I_y$]\label{cr:endpoint}
Let $A,a$ be witnesses central at distinct atoms $x,y$,
respectively. Some slot lies outside $I_x\cup I_y$. In the
clockwise order from any such slot the following hold.
\begin{enumerate}
\item If $L_x<L_y<R_x<R_y$, then the arc of $A$ misses $I_y$
or the arc of $a$ misses $I_x$.
\item If $A,a$ cross and the arc of $A$ starts first, then
$L_x\le L_y$ and $R_x\le R_y$, with exactly one equality.
\end{enumerate}
\end{lemma}
\begin{proof}
Open outside the four positive arcs defining $I_x$ and $I_y$.
Such a slot exists by Claim~\ref{gc:or:coverarc},
since all four witnesses omit $o$. Under either hypothesis
$I_x$ and $I_y$ meet. Thus every opening outside both gives the
same order of their boundaries and central arcs.

Write the five-cycles at $x,y$ as $(D,E,A,B,C)$ and
$(d,e,a,b,c)$. Here $D,C$ are the complements of the
extreme positive witnesses, $E,B$ trim the ends of $I_x$
and $A$ covers $K_x$. Lowercase letters play the same roles
at $y$. In the six-vertex rim example $A=H_2=e$, $a=H_3$,
$d=\overline B$ and $C=c=H_5$. Each diagram has its own
scale, with $I_x$ and $I_y$ shaded in their respective diagrams.
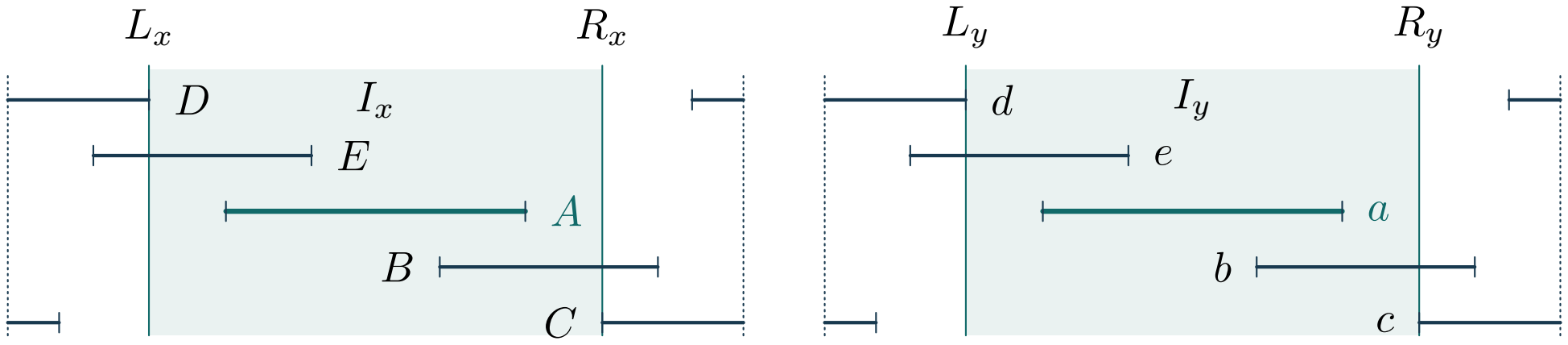
\[
\begin{tikzpicture}[x=1pt,y=1pt,line cap=round,font=\small]
  \foreach \offset/\atom/\leftarc/\prefixarc/\middlearc/\suffixarc/\rightarc
    in {0/x/D/E/A/B/C,191/y/d/e/a/b/c}{
    \begin{scope}[xshift=\offset pt]
      \fill[teal!9] (33,-3) rectangle (139,59);
      \draw[navy,densely dotted] (0,-3)--(0,58) (172,-3)--(172,58);
      \draw[teal] (33,-3)--(33,60) (139,-3)--(139,60);
      \node at (33,69) {$L_{\atom}$};
      \node at (139,69) {$R_{\atom}$};
      \node at (86,52) {$I_{\atom}$};
      \draw[navy,thick] (0,52)--(33,52) (160,52)--(172,52)
                         (0,0)--(12,0) (139,0)--(172,0);
      \draw[navy,thick] (20,39)--(71,39) (101,13)--(152,13);
      \draw[teal,very thick] (51,26)--(121,26);
      \foreach \px/\py in {33/52,160/52,20/39,71/39,51/26,121/26,101/13,152/13,12/0,139/0}
        \draw[navy] (\px,{\py-2.3})--(\px,{\py+2.3});
      \node[anchor=west] at (35,52) {$\leftarc$};
      \node[anchor=west] at (73,39) {$\prefixarc$};
      \node[anchor=west,teal] at (123,26) {$\middlearc$};
      \node[anchor=east] at (99,13) {$\suffixarc$};
      \node[anchor=east] at (137,0) {$\rightarc$};
    \end{scope}
  }
\end{tikzpicture}
\]
The dotted lines show the two copies of the opening.
Write $P^-,P^+$ for the start and end of an arc $P$ around
the circle. Since we opened outside the four positive arcs,
we encounter the end of each of $D,C,d,c$ before its start.
Consecutive arcs cross and nonneighbors are disjoint, so
\[
\begin{aligned}
   L_x &=D^+ < A^- < E^+ < B^- < A^+ < C^- = R_x ,\\
   L_y &=d^+ < a^- < e^+ < b^- < a^+ < c^- = R_y .
\end{aligned}
\]

\paragraph{Interleaving endpoints.}
If $L_x<L_y<R_x<R_y$, then $x\in d$ and $y\in C$.
Indeed, the arc of $\overline d$ starts too late to
contain $I_x$ and that of $\overline C$ ends too early
to contain $I_y$. By Claim~\ref{cr:twocycles} with
$P=d,Q=C$, either $d$ contains $E,A$ or $C$ contains $a,b$.
Thus $A$ misses $I_y$ or $a$ misses $I_x$.

\paragraph{Crossing central witnesses.}
Suppose $A^-<a^-<A^+<a^+$. Then $A$ misses $y$ and
$a$ misses $x$, since otherwise $A$ would contain $I_y$
or $a$ would contain $I_x$. Both arcs meet both $I_x$ and $I_y$.
By part~(1) and its reflection, $I_x$ and $I_y$ are nested.
They differ since they determine distinct patterns. Reflect and exchange
names if necessary to get $I_y\subsetneq I_x$ while
preserving the displayed order.

The complements of $D,C$ have arcs containing $I_x$ and
hence $I_y$, so $y$ lies in neither $D$ nor $C$. Nor does $y$ lie in $E$,
since $a^+>A^+>E^+$. By Claim~\ref{cr:onecycle}, the cycle omits only
$x$. As $y\notin A$, this
forces $y\in B$. Thus $I_y\subseteq B$ and
$L_y\ge B^->A^->L_x$.

Since $A^-<L_y=d^+<a^-<A^+$, the arc $A$ meets $d$ just
before $L_y$ and also meets $a$. These are nonneighbors
in the cycle omitting $y$, and $A$ misses $y$.
Claim~\ref{cr:onecycle}(2) lets $A$ replace $e$. In
particular $A$ is disjoint from $c$.

If $R_y<R_x$, then $x\in c$ since the arc of the complement
of $c$ does not contain $I_x$. Apply Claim~\ref{cr:twocycles}
with $P=c$ and $Q=B$ to the cycles
\[
                (D,E,A,B,C),\qquad (d,A,a,b,c).
\]
The opposite pair of $B$ is $D,E$, and that of $c$ is
now $A,a$. Yet $c$ cannot contain $E$, which meets $A$,
and $B$ cannot contain $A$, which it crosses. This
contradiction gives $R_y=R_x$. Reflecting back gives
equality on the left in the other case.
\end{proof}

\subsubsection{A third placement for the sets missed by the first two}

\Needspace{3\baselineskip}
\begin{lemma}[A slot for the third placement]\label{cr:slot}
Each inside atom $y$ has a slot in $I_y$ that lies outside
every arc $J_A$ for which $y\notin A$ and $A$ is central
at some atom.
\end{lemma}
\begin{proof}
Suppose otherwise. Take an inclusion-minimal cover of $I_y$
by the arcs excluded in~\eqref{cr:avoid}, those of central
witnesses omitting $y$.
Each central witness has a unique center. If it were central
at distinct $x,z$, its arc would contain $K_x$ and lie in $I_z$.
By~\eqref{cr:nest} this gives $I_x\subsetneq I_z$ and
symmetrically the reverse. We can therefore follow the centers
along the proposed cover.

\paragraph{When $I_y$ is a proper arc.}
Let $y\ne o$. There are at least three arcs, since
adding the complements of the two extreme witnesses
defining $I_y$ covers the circle and all sets omit $y$
(Claim~\ref{gc:or:coverarc}). Restrict the arcs to $I_y$.
They give intervals since their witnesses omit $y$.
In left-to-right order the first and last slots increase
strictly by minimality. Successive intervals overlap
since distinct cuts cannot share an endpoint. Thus the
full arcs meet and are incomparable. Their witnesses
cross by faithfulness, since both omit $o$.

An interior arc misses both end slots of $I_y$, so it lies
strictly inside $I_y$. For its center $u$ we have
$K_u\subseteq I_y$, whence $I_u\subseteq I_y$
by~\eqref{cr:nest} if $u\ne y$, with equality if $u=y$.

Let $x$ and $z$ be the centers of the first and last arcs.
Open outside $I_x\cup I_y\cup I_z$. Indeed, one positive witness
for each of $x,y,z$ gives three arcs missing a common slot
by Claim~\ref{gc:or:coverarc}. The first central arc contains
the first slot of $I_y$ and lies strictly inside $I_x$, so
$I_x$ starts strictly before $I_y$. Likewise $I_z$ ends strictly
after $I_y$.

The full arcs start in the order of their restrictions,
since restricting can delay but never reverse two starts.
Group successive arcs with equal centers into runs. At
each change of center from $u$ to $v$ the two adjacent arcs
cross, so exactly one endpoint advances from $I_u$ to $I_v$
by Lemma~\ref{cr:endpoint}(2). The first and last centers
cannot occur at interior positions, since every interior
arc has a center $u$ with $I_u\subseteq I_y$. Thus there are at least three runs.
The first change advances the left endpoint and the last
change advances the right one. Take the \emph{first} right advance
and the left advance just before it. For the three successive
centers $u,v,w$ this gives the following configuration.
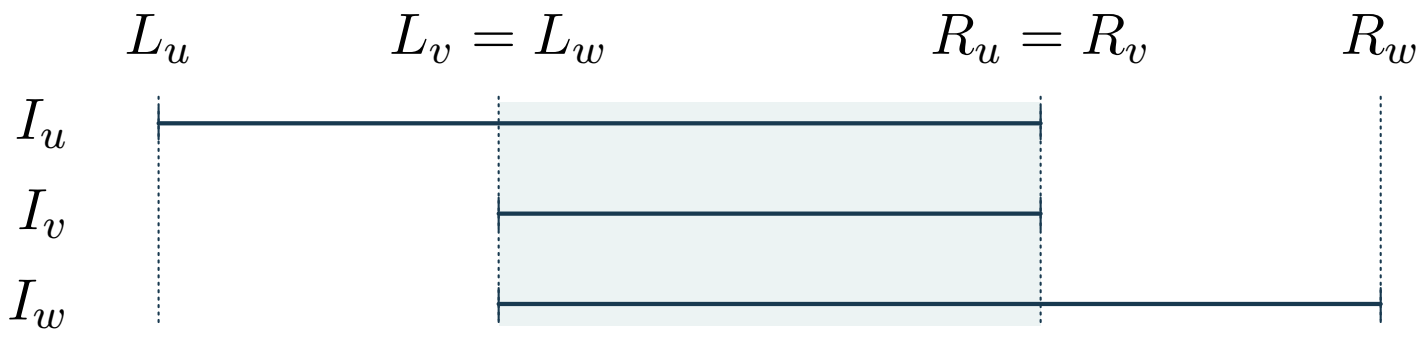
\[
\begin{tikzpicture}[x=1pt,y=1pt,line cap=round]
  \fill[teal!8] (64,-4) rectangle (166,38);
  \foreach \pos/\lab in {0/{L_u},64/{L_v=L_w},166/{R_u=R_v},230/{R_w}}{
    \node at (\pos,50) {$\lab$};
    \draw[navy,densely dotted] (\pos,39)--(\pos,-4);
  }
  \foreach \site/\heightpos/\leftpos/\rightpos in {u/34/0/166,v/17/64/166,w/0/64/230}{
    \node[anchor=east] at (-13,\heightpos) {$I_{\site}$};
    \draw[navy,thick] (\leftpos,\heightpos)--(\rightpos,\heightpos);
    \draw[navy] (\leftpos,{\heightpos-3})--(\leftpos,{\heightpos+3})
      (\rightpos,{\heightpos-3})--(\rightpos,{\heightpos+3});
  }
\end{tikzpicture}
\]
Here $I_v=I_u\cap I_w$ and $L_u<L_v<R_u<R_w$. Take the
last central arc of the run at $u$ and the first of the run
at $w$. Each meets an arc of the middle run, possibly a
different one. Thus both meet $I_v$, so the arc at $u$ meets
$I_w$ and the arc at $w$ meets $I_u$, contradicting
Lemma~\ref{cr:endpoint}(1).

\paragraph{A cover of the whole circle.}
For $y=o$, choose for each arc a slot covered by it alone
and order the arcs by these slots, as in
Claim~\ref{gc:or:coverarc}. Successive arcs cross and
cover the stretch between their chosen slots. If their centers
are $x,z$, opening outside $I_x\cup I_z$ misses this stretch,
preserving the order of the starts.

One center $x$ cannot suffice, since its arcs lie strictly
inside $I_x$. Form cyclic runs of equal centers.
At each change exactly one endpoint advances clockwise
by Lemma~\ref{cr:endpoint}(2). If both kinds of step occur,
take successive centers $u,v,w$ with a left advance
followed by a right one. As before, one positive witness
per center gives a slot outside $I_u\cup I_v\cup I_w$.
Opening there preserves both comparisons since $I_v$ meets
both $I_u$ and $I_w$. The strict advances give $I_v=I_u\cap I_w$ with
$L_u<L_v<R_u<R_w$, so $u\ne w$. As in the diagram, the
last arc at $u$ and the first at $w$ each meet $I_v$,
contradicting Lemma~\ref{cr:endpoint}(1).

If all steps advance the same endpoint, the other is shared
by the arcs $I_x$ of all the centers. Every central arc misses the slot
just inside that endpoint, again contradicting coverage.
\end{proof}

\begin{proof}[Proof of the placement assertion of Lemma~\ref{cr:placements}]
Keep the outside atoms in their exact positions. If both
placements using the ends of $K_x$ fail for $Q$, then $Q$
has a center, forcing $\beta\ge6/5$. In that range choose
each inside atom's third slot by Lemma~\ref{cr:slot}.
For any $Q$ missed by both placements, each $y\notin Q$
is omitted by a central witness containing $Q$
(Section~\ref{cr:centralcondition}), so
its slot lies outside $J(Q)$ by~\eqref{cr:avoid} or by
exactness. The same placement thus works for all such
$Q$. In every placement $y\in Q$ implies $I_y\subseteq J(Q)$,
and nesting follows from the definition of $J(Q)$.
\end{proof}

\subsection{Preserving an order under deletion}\label{cr:deletion}

We now choose, for each admitted $R$, an order that displays
every set on every admitted deletion path from $R$. Return to the
original graph and vertex $o$, still using units of $\lambda$. Let
$I=\{1,2\}$ for $\beta<6/5$ and $I=\{1,2,3\}$ otherwise.
For each $i\in I$, read placement
$i$ of Lemma~\ref{cr:placements} in slot order at every
nontrivial component, breaking ties arbitrarily. Use the
same arbitrary order for each $i$ at isolated components.
Expand the orders of index $i$ together by
Lemma~\ref{gc:or:components}. For $\beta\ge6/5$ reserve
index $4$ for the handles by Lemma~\ref{cr:build}, using
any order if $\mathcal H$ is empty.

For $R\in\A$ define its \emph{usable indices} $L(R)$ as
follows. These may omit indices where $R$ happens to be
consecutive.
\begin{itemize}
\item If $R\in\mathcal H$, set $L(R)=\{4\}$.
\item If $R\notin\mathcal H$ and its cut is given by a
tree edge, set $L(R)=I$. Every expansion keeps each branch
consecutive.
\item Otherwise $R$ is a union of branches at a unique
distinguished node $K$ of the tree of $\W$. Write $R_K$
for the corresponding set of atoms in the quotient.
Let $L(R)$ consist of the $i\in I$ for which placement $i$
at $K$ puts exactly $R_K$ in $J(R_K)$. At least one such
index exists by Lemma~\ref{cr:placements}.
\end{itemize}
By Theorem~\ref{cross:transfer} the last two cases exhaust
$\A\setminus\mathcal H$.
Thus $L(R)$ is nonempty, and each order with index in
$L(R)$ displays $R$ because the expansion preserves local displays.

\paragraph{Adding the two sets of a deletion.}
Suppose $S=R\setminus\{x\}$ and both sets are represented at
one distinguished node $K$. The two inclusions we need go in
opposite directions,
\[
       J(S_K)\subseteq J(R_K)
       \qquad\text{and}\qquad
       L(R)\subseteq L(S).
\]
The first holds by nesting. Thus for each index in $L(R)$, no atom
outside $R_K$ can enter $J(S_K)$. Only $x$ remains to be excluded. We do so by proving that $\{x\}$ is an outside atom.
If both sets are witnesses, this follows from
Proposition~20 of~\cite{gcbg}, since their restrictions to
the outside atoms must differ.

Either set may instead be an intersection. In that case we
temporarily adjoin the needed intersections. Karlin, Klein and Oveis
Gharan~\cite[extended version, proof of Lemma~4.23]{kko}
also enlarge the family on the atoms. Here we must
exclude new combs for $\beta\ge6/5$. The next argument
works on the quotients as well, since their cuts still
weigh at least one.

\Needspace{5\baselineskip}
\begin{lemma}[Intersections create no new handles]\label{cr:closure}
Let $\mathcal B$ be a family of nonempty subsets of
$V\setminus\{o\}$ of weight at most $\beta$. Adjoining
any collection of nonempty intersections of members of
$\mathcal B$, each intersection of weight at most $\beta$,
leaves the set of handles unchanged. No side of a handle
in the enlarged family is an intersection of strict
supersets from $\mathcal B$.
\end{lemma}
\begin{proof}
By Lemma~\ref{intro:triple} two factors suffice. If a side
$H$ of a handle were the intersection of two strict supersets,
their complements would be proper subsets of $\overline H$
of weight at most $\beta$ covering it. Each meets at most
one tooth by Lemma~\ref{cr:substitute}(2), whereas all three
meet $\overline H$. Thus no new cut is a handle.

Let $H\in\mathcal B$ define a handle in the enlarged family.
If an added set $R$ crosses $H$, its factors agree at a
vertex of $R\setminus H$ and omit $o$. Their restrictions
to $H$ are nested, since otherwise $10,01$ on $H$ and
$11,00$ outside give four patterns of one parity with the
bit for $H$. Hence one original factor agrees with $R$ on
$H$ and crosses $H$, taking both values on each side.

Choose the three teeth disjointly. Replace each added
tooth by such a factor, complemented if necessary to agree
on $H$. The resulting sets are disjoint on $H$, hence
everywhere by Lemma~\ref{cr:substitute}(1). So $H$ already
defined a handle.
\end{proof}

\Needspace{3\baselineskip}
\begin{lemma}[Monotonicity of usable indices]\label{down:main}
If $R,S\in\A$ and $S=R\setminus\{x\}$ for some $x\in R$,
then $L(R)\subseteq L(S)$.
\end{lemma}
\begin{proof}
By Lemma~\ref{cr:substitute}(4) neither $R$ nor $S$ belongs
to $\mathcal H$. Hence $L(R)\subseteq I$. If a tree edge
gives $S$, then $L(S)=I$ and we are done.

Otherwise let $K$ be the distinguished node for $S$.
If $R$ has a distinguished node, it too is $K$, since
Corollary~\ref{cross:one} gives $|R\setminus S|\ge2$ at
distinct nodes. Adjoin $S_K$ to the local witnesses.
Adjoin $R_K$ as well if $K$ is the distinguished node of $R$.

Each added set uses at least two branches on each side,
so it crosses an original witness by Theorem~\ref{cross:transfer}.
Thus the crossing graph stays connected. Each set weighs
at most $g<\beta$ and is a local witness or an intersection
of two, so Lemma~\ref{cr:closure} excludes combs. Taking both
sides gives a symmetric family, still without three- or
four-cycles by Section~\ref{cr:handles}.

The \hyperref[cr:bgfacts]{polygon facts} therefore apply
to the enlarged family. Its atoms are unchanged, since each
added set is a union of atoms. Every old cycle omitting an
atom persists, so every atom outside now was outside before
and has an exact position in the \emph{original} placements.
All arcs below, including $J(S_K)$, are the original ones.

\paragraph{Both sets at the same node.}
The difference $R\setminus S$ is a union of whole branches
at $K$, hence the single branch $\{x\}$. The restrictions
of $R_K,S_K$ to the outside atoms of the enlarged family
differ by Proposition~20 of~\cite{gcbg}. Thus $\{x\}$ is
outside.

Take $i\in L(R)$. By Lemma~\ref{cr:placements},
$J(S_K)\subseteq J(R_K)$, so no atom outside $R_K$ can
enter $J(S_K)$ at index $i$. Some defining witness of
$S_K$ misses $\{x\}$, so the exact position of this atom
lies outside $J(S_K)$ too. Every atom of $S_K$ lies in all
its positive arcs and hence in $J(S_K)$. Thus $i\in L(S)$.

\paragraph{From a tree edge to a distinguished node.}
Suppose a tree edge gives $R$, so $L(R)=I$. Root the tree
at $o$. The set $S$ uses at least two branches at $K$ away
from $o$ and omits at least one more. An edge below $K$
reaches only one such branch, so the edge giving $R$ must
lie on the path from $o$ to $K$. Thus $R$ contains all
branches away from $o$ at $K$. Since $R$ adds just one vertex
to $S$, it is exactly their union and the omitted branch
is $\{x\}$.

The complement of $S_K$ consists of $\{x\}$ and the atom
containing $o$. It is inclusion-minimal in the enlarged
family, since a nonempty proper subset would be a singleton
whereas every member crosses another. Both atoms are outside
by Proposition~10 of~\cite{gcbg}. Each is missed by some
defining witness of $S_K$, so both exact positions lie
outside $J(S_K)$ in every placement. All atoms of $S_K$
lie in $J(S_K)$, giving $L(S)=I=L(R)$.
\end{proof}

\begin{proof}[Proof of Theorem~\ref{gc:or:variation}]\leavevmode\phantomsection\label{proof:joint}%
Fix $R\in\A$ and choose any $i\in L(R)$. On every admitted
path $R=R_0,\ldots,R_s$, Lemma~\ref{down:main} gives
$i\in L(R_0)\subseteq\cdots\subseteq L(R_s)$. Thus the
same order displays every set on every such path, including
the path of length zero. We never compute $L(R)$.

Theorem~\ref{gc:or:index} constructs the witnesses in
$O_g(hp+h^2n)$ time and space, taking $\beta,\rho$ as in
Section~\ref{sec:comb}. If the lists are empty, $\A$ is
empty and any order suffices. For $\beta\ge6/5$,
Lemma~\ref{cr:build} orders and removes the handles in
$O_g(h^2n)$ time and space. For $\beta<6/5$ there are none.
The remaining $\ell=O_g(h)$ lists have $q=O_g(hn)$
occurrences. The crossing search of Section~\ref{cross:compute}
costs $O(\ell q+\ell^2n)$. Building the tree and quotients
and expanding orders of like index costs $O(p+\ell(n+q))$
by Lemma~\ref{gc:or:components}.

Over nontrivial components the same lemma gives $\sum v=O(n)$
even with repeated witnesses, and $\sum p'=O(p+n+q)$.
Only the atom count is multiplied by $\ell^2$, so the
placements of Lemma~\ref{cr:placements} cost
\[
      O\left(\ell\sum p'+\ell^2\sum v\right)
        =O_g\bigl(h(p+n+hn)+h^2n\bigr)=O_g(hp+h^2n)
\]
in time and space. We used $\lambda$ only in the analysis.
The algorithm adds, subtracts and compares weights, clearing
fixed denominators in tests involving $T$. It never enumerates
the admitted sets or their deletion paths.
\end{proof}

\subsection{Computing the placements}\label{cr:computation}

It remains to prove the algorithmic bounds of
Lemma~\ref{cr:placements}. Fix a nontrivial component with
$v$ atoms, $p'$ quotient edge records and $\ell$ local
inclusion trees. Ordering all outside atoms would let us
draw the arcs, yet we need arcs to test which atoms have
exact positions. We therefore first find enough outside atoms to
draw the arcs and then locate the rest by counting how many
arcs cover each slot.

\subsubsection{Finding a faithful order}

Find an outside atom $s$ in a smallest side by subtree
sizes and representatives, as in Section~\ref{cr:outside}.
Until all outside atoms are placed, the \emph{chosen side}
of each cut omits $s$, even if it contains $o$.

Each tree has a leaf for every atom, including $o$.
Label the edge above each listed set by its occurrence.
Reroot at the leaf of $s$, keeping the labels on the edges.
The side away from $s$ on a labeled edge is the chosen
side. These sides remain laminar within a list since
the cuts are compatible and all chosen sides omit $s$.

\paragraph{A first set of outside atoms.}
Let $P_x$ consist of the occurrences of chosen sides
containing $x$. Put
\[
           D_x=\{y:P_x\subseteq P_y\}=\bigcap_{A\in P_x} A .
\]
Each $D_x$ contains an outside atom. For $P_x=\varnothing$
it is the whole quotient. Otherwise open a faithful order
of all outside atoms at $s$. The sides in $P_x$ meet at
$x$, so their restrictions are pairwise intersecting
intervals, with an outside atom in common.

Mark the set $\mathcal M$ of atoms with inclusion-maximal
$P_x$. Since atoms have distinct patterns, $x\in\mathcal M$
exactly when $D_x=\{x\}$, so every mark is outside. Every
nonempty intersection of chosen sides meets $\mathcal M$,
since every pattern extends to a maximal one.

To test maximality it suffices to inspect neighbors.
Indeed, $D_x$ is connected on the positive support by
Lemma~\ref{intro:triple}, since all chosen sides omit $s$
and weigh at most $\beta<4/3$ and the quotient minimum
is at least one. The whole quotient is connected too.
Thus $D_x$ contains another atom exactly when some
positive-weight edge $xy$ has $P_x\subsetneq P_y$.

In each tree the occurrences in $P_x$ are the labeled
edges on the path from $s$ to $x$. Record their number
and the last one by a traversal. For containment in
$P_y$ it suffices to test that last edge, if any, for
membership on the path to $y$, since all earlier edges
are then shared. Subtree tests thus cost $O(\ell)$ per
edge after $O(\ell v)$ preprocessing.

\paragraph{Marking the differences.}
Intersections of chosen sides meet $\mathcal M$ whenever
nonempty, and two complements both contain $s$. We still
need outside atoms in the nonempty differences $A\setminus B$.
For example, take the five
adjacent pairs $H_i=\{i,i+1\}$ modulo five on the rim of
Figure~\ref{fig:center}.
With $s=0$ we have $\mathcal M=\{2,3\}$.
The difference $\overline{H_0}\setminus H_2$ contains
$4$ and the hub, yet only $4$ is outside. The crossing
pair $H_3,H_2$ forces us to mark $H_3\setminus H_2=\{4\}$.
This suggests handling crossing pairs first.

\Needspace{4\baselineskip}
\begin{claim}[A difference missed by the maximal patterns]\label{cr:missing}
Let $A,B$ be chosen sides with $A\setminus B$ nonempty
and disjoint from $\mathcal M$. If $A\setminus B$ contains
an inside atom, then $B\subsetneq A$ and there is a chosen
side $F\subseteq A$ crossing $B$.
\end{claim}
\begin{proof}
Fix an inside atom $x\in A\setminus B$ and open a faithful
order of all outside atoms at $s$. Use the same letters
for sets and arcs. The arcs of the sides in $P_x$ intersect
in an interval $I\subseteq A$ containing a mark since
$\mathcal M$ meets $D_x$. The complements of the two
extreme arcs defining $I$ cover its exterior. Since
$x$ is inside, the arcs of chosen sides omitting $x$ cover $I$ by
Claim~\ref{gc:or:coverarc}.

Every chosen side $Y$ omitting $x$ and meeting $A$ meets $B$, since
$Y\cap A$ meets $\mathcal M$ and $\mathcal M\cap A\subseteq B$.
These sides include $B$. Their arcs have union $L\cup B\cup R$,
where $L$ starts first and $R$ ends last. This interval
covers $I$. All three arcs are necessary, since otherwise
two of them and the two complements above would cover the
circle while omitting $x$.

If $B$ extended to the left of $A$, then $B\cup R$ would
already cover $I$. The right side is symmetric. Hence
$B\subsetneq A$. Both $L$ and $R$ cross $B$, since each
meets $B$ and none of the three intervals is redundant.
In particular, $L$ starts and ends before $B$ does, and
$R$ starts and ends after $B$ does. If neither were
contained in $A$, their union with $B$ would extend past
both ends of $A$. Adding $\overline A$ would give four
arcs covering the circle, all for sides omitting $x$, since
$x\in A$. Thus one of $L,R$ serves as $F$. Faithfulness
gives the same relations on all atoms.
\end{proof}

First mark an atom in each difference of crossing sides
missed by $\mathcal M$. Any atom there is outside by
Claim~\ref{cr:missing}, since crossing excludes containment.
Then mark every difference $A\setminus B$ still missed.
All its atoms are outside too. Otherwise the claim gives
a nonempty $F\setminus B\subseteq A\setminus B$ already
met in the first round. For $\beta<6/5$ one round over
all differences suffices, since even the five arcs in
the proof could not cover the circle.

\paragraph{Finding the marks without listing the differences.}
Start with $E=\mathcal M$, adding the new marks only at
the end of each round. For each ordered pair of lists and
each set $A$ in the first list, seek sets $B$ in the second
with $A\cap E\subseteq B$ and $A\not\subseteq B$.
These pairs give exactly the nonempty differences still to
meet, subject to the crossing test in round one. The candidates
$B$ form a chain since $A\cap E\ne\varnothing$. One atom
of $A$ outside the largest candidate meets every required
difference. If any candidate crosses $A$, the largest does
too, since it misses part of $A$ and contains an atom
outside $A$.

Skip singleton sets $A$, which already have a mark. In
the second tree, find the lowest common ancestor of the
first and last leaves of $A$ in that tree's preorder.
This is the lowest node containing all of $A$. Every
candidate misses part of $A$ but contains all its marks,
so it lies below this node in the subtree of the child toward any one
mark.

This child misses part of $A$ and gives the largest
candidate precisely when its incoming edge is labeled and
it contains both extremes of $A\cap E$. If it misses a
mark, so do its descendants. If the edge is unlabeled,
the child is a singleton leaf. Indeed, only leaf edges
were unlabeled before rerooting, which reverses just one
of them, the edge at $s$ above the common ancestor.

An extreme of $A$ outside this child supplies a new mark.
For a crossing also require the child to have a leaf outside
$A$, tested by its extremes in the first tree's preorder.
Postorder scans give the extremes in both directions.
Level ancestor queries locate the children. Both ancestor
queries take constant time after linear preprocessing~\cite{lca,level}, giving $O(v)$ work per pair of lists.

\paragraph{From marks to arcs.}
Add $s$ to $E$. These marks are outside and meet every
nonempty intersection of two sides. Prune copies of the
trees to $E\setminus\{s\}$, discard empty and unary nodes,
and make the remaining internal nodes P-nodes. Intersect
these PQ-trees by Lemma~\ref{lead:intersect}. A common
frontier exists by restriction of the outside order.
Restoring $s$ gives a faithful order on $E$.

In the unpruned trees find each chosen side's first and
last marks by postorder scans. Integer sorting on these
pairs identifies equal sides by faithfulness and orders the
endpoints as in Section~\ref{cr:outside}. Keep all occurrence
identifiers at shared endpoints.

\paragraph{Placing all outside atoms.}
Open at $s$ and write $J_A$ for the interval of slots
of a chosen side $A$. For each atom $x$ search
$\bigcap_{A\in P_x}J_A$, taking the whole line for $s$.
This interval is nonempty since $\mathcal M$ meets $D_x$.
Within each list the sides in $P_x$ are nested. Take the
deepest such side in each list that has one, then use the
latest start and earliest end of their arcs.

Count the chosen arcs covering each slot by interval
differences. Throughout the search interval all $|P_x|$
occurrences in $P_x$ contribute, so equality with $|P_x|$
means the slot is exact. Count each copy in the sweep and,
if it belongs to $P_x$, on the tree path from $s$ to $x$.

By Claim~\ref{gc:or:coverarc}, $x$ is outside exactly
when the minimum count on its interval is $|P_x|$.
Then any minimizing slot works. Static range minima via
lowest common ancestors in a Cartesian tree~\cite{lca}
give these slots in $O(\ell v)$ time. Keep the original
slots of $E$. Distinct patterns give distinct positions.

The maximality tests take $O(\ell p')$ time and the two rounds
of marking differences take $O(\ell^2v)$. Sorting endpoints,
intersecting the PQ-trees and locating the exact positions
take $O(\ell v)$ additional time. The space bounds are the same.

\subsubsection{Finding the positions of the inside atoms}

Keep the endpoints and outside atoms fixed. Return to the
witnesses omitting $o$, complementing each arc whose
chosen side contained $o$. An occurrence is now positive at an atom
if its side omitting $o$ contains the atom.

\paragraph{Computing the arcs $I_y$.}
Root the trees at the leaf of $o$. In one traversal of each tree
we count, for every atom, its positive occurrences in the
corresponding list and record the deepest one, if any. For $y\ne o$ take these deepest
witnesses, whose arcs lie in all other positive arcs of
their respective lists. Choose one of these arcs as a reference. Since
the arcs all avoid a common slot, each intersects the reference arc in a
single interval. Rank the slots from the start of the reference arc by
subtracting indices modulo the number of slots. Take the latest start and
earliest end of the \emph{intersections}, so an overlap
containing the first slot starts at rank zero. This gives
$I_y$ in $O(\ell)$ time. If $o$ is inside, take the whole
opened circle for $I_o$.

\paragraph{Trimming $I_y$ to obtain $K_y$.}
Sweep the slots with one stack per list. By faithfulness
and laminarity, arcs of a list covering a slot form a chain.
Initialize at the first slot by a tree traversal, ancestors
below descendants. At endpoints push starting occurrences
in nesting order or pop ending ones in reverse order.

At either end of $I_y$, every positive witness at $y$ in
a given list is on the stack. These witnesses form an initial segment
from the bottom, since their ancestors are positive.
The next entry, if any, is the largest negative witness
covering that end. Indexing by the positive count takes
constant time per list, even for count zero. If $o$ is inside,
arcs through the opening contribute to both trims at $o$.
The longest prefix and suffix over the lists give $K_y$
and the first two placements, sufficient for $\beta<6/5$.

\paragraph{Avoiding the central arcs.}
For $\beta\ge6/5$ sweep once more. At slot $b_x^0$ of
each inside atom $x\ne o$, start at the first negative
entry of each stack and scan toward the top while the
arcs contain $b_x^1$. Each meets $I_x$ in one interval,
so it contains $K_x$ exactly when it contains both ends.
By nesting the scan finds exactly the witnesses central
at $x$. Each success identifies an occurrence central
at a unique atom, as proved before Lemma~\ref{cr:slot}.
Thus there are $O(\ell v)$ successes and at most one
failure per atom and list.

Count central arcs covering each slot by interval differences.
On $I_y$ every central witness containing $y$ contributes
throughout. By Lemma~\ref{cr:slot}, some slot in $I_y$ is covered by no
other central arc. Thus every slot of minimum count in $I_y$ belongs to
the set in~\eqref{cr:avoid}.
Static range minima give all third positions, splitting
$I_y$ at the opening when needed.

Integer buckets suffice for queries, endpoints and final
positions. Each sweep processes $O(\ell v)$ slots and updates
the stacks once per endpoint occurrence. Including the
$O(\ell)$ lookups per atom and all successful tests gives
$O(\ell v)$ time and space. This completes the proof of
Lemma~\ref{cr:placements}.
\endgroup

Corollary~\ref{gc:variations:all} now puts the alternatives
for one or two crossings in a common order. To use it, we
must still show that the alternative cuts are light enough
and that each occurs in some input order. The weight
estimates for the recursion begin in Section~\ref{chapter:chain}.

\section{Estimating the minimum cut weight and grouping edges}\label{chapter:chain}

To construct a cover, we start with a lower bound on $\lambda$. Each
trial in Section~\ref{overview:scale} scans the original graph
and either finds $\lambda$ or increases the bound by a fixed
factor. To limit the number of trials, we need a constant-factor
estimate of $\lambda$.

Theorem~\ref{gc:sc:thm:scale} gives such an estimate
$\lambda\le\widehat\lambda\le2^{14}\lambda$ in linear time.
We start with $\underline\lambda=\widehat\lambda/2^{14}$.

To see why a lower bound suffices, recall that a trial must
cover the cuts of weight at most $a\underline\lambda$, where
$\max\{g,6/5\}\le a<5/4$. Choose a unit $U$ strictly between
$a\underline\lambda$ and $5\underline\lambda/4$.
Each required cut then weighs less than $U$, and every cut
weighs more than $4U/5$. As long as these inequalities hold,
we may use thresholds up to $U$ in Theorem~\ref{gc:or:variation}.
Section~\ref{gc:descent} specifies how much the weights may change.

Both the estimate and the trials add edges to an \emph{active graph}
in decreasing weight ranges. A lighter edge may wait through many
contractions. We classify the retained edges once and group their
incidences so that one update per group suffices after a contraction.
The following four graphs have the same vertex set.
\begin{center}
\begin{tabular}{@{}lp{.82\linewidth}@{}}
\toprule
$G_0$ & Sum parallel edge weights and discard loops and zeroes.\\
$G$ & Cap edge weights at a bound $Z\ge\lambda$ obtained from
a maximum spanning tree. The choice of $Z$ limits how many
tree edges can be light.\\
$G'$ & Keep the tree, discard some edges and classify the
remaining edges by weight. We bound the loss on every cut of
weight at most $Z$ in $G'$.\\
$G_*$ & Give the incidences in each group a common endpoint.
We use the same groups for the estimate and all trials.\\
\bottomrule
\end{tabular}
\end{center}
A heavy cut could become a minimum cut after deletion. We
therefore bound the loss on cuts light \emph{after} deletion,
including every minimum cut of $G'$ since it weighs at most
$\lambda\le Z$. Some required cuts of $G_0$ may weigh more than
$Z$. For these it suffices that capping and deletion never increase
the weight of a cut. Moving endpoints can change either bound, so we
limit the absolute change to a small fraction of the weight of the
tree edges crossing the cut.

For a graph $A$ and binary labeling $y$, write $A(y)$ for the total
weight of edges joining opposite bits and $\operatorname{wt}(A)$
for the total edge weight. A cut requires both bits, but we also
compare costs of constant labelings. Quotient labelings lift to
labelings constant on each block, preserving lower bounds on cuts.

We first find vertices that agree on every light cut and can
therefore be contracted. Allowing a few exceptions will let us
replace many active edges by stars and later classify edges using
incidences in tree order.

\subsection{A maximum-adjacency scan with a stopping rule}\label{gc:scan}

In the maximum-adjacency scan of Nagamochi and Ibaraki~\cite{NI},
each unscanned vertex counts its unit edges to scanned vertices.
Cap each count at $D$ and scan a vertex of maximum count. Put the
edge giving the $j$th increase into forest $F_j$. The endpoints of
each edge of $F_D$ are connected in every earlier forest, so a cut
separating them crosses at least $D$ selected edges. We allow edges to
arrive in \emph{bundles}, each consisting of a positive integer number
of parallel unit edges. The scan ignores loops and caps
multiplicities at $D$. On an empty vertex set it returns
no components or edges.

\Needspace{12\baselineskip}
\begin{lemma}[Forests from a maximum-adjacency scan]\label{gc:layers}
Let $D\ge1$ be an integer. On $v\ge1$ vertices and $p$
bundles, the scan constructs
edge-disjoint forests $F_1,\ldots,F_D$ of unit edges.
Let $E_j$ consist of the unit edges joining different components
of $F_j$ and put $F=\bigcup_{j=1}^D F_j$. Then
\begin{enumerate}
\item $E_j\subseteq\bigcup_{i<j}F_i$ and
$|E_j|\le(j-1)(v-1)$ for $1\le j\le D$.
\item If $|\partial_F X|<D$, then $X$ is a union of
components of $F_D$.
\end{enumerate}
The scan makes at most $vD$ successful unit requests in total
and at most one failed request per bundle, in $O(p+vD)$ time with
$\Theta(\log(2+p+vD))$-bit words.

For $p$ individually listed unit edges, given $\min(D,p+1)$
one can compute $F$ and the components of $F_D$ in
$O(p+v)$ time with $\Theta(\log(2+p+v))$-bit words.
\end{lemma}
\noindent See Appendix~\prooflocation{app:layers} for the proof.

\paragraph{The scan at a threshold.}
For an integer $h\ge0$, a \emph{scan at $h$} applies
Lemma~\ref{gc:layers} with $D=h+1$ and returns the components
of the last forest. At most $h(v-1)$ edges join different components.
For individually listed edges we save the indices of the at most
$(h+1)(v-1)$ selected edges. To certify agreement within each component,
it suffices to bound crossings among these edges alone by $h$.
For bundles we decrement the multiplicity on each use, without sorting.

\paragraph{Common threshold tests.}
Comparing $p$ register weights with $R2^{-e}$, for a register $R$
and integer $e\ge0$, takes $O(p+(1+e)\log(2+p))$ operations.
Find a median by deterministic linear-time selection~\cite{BFPRT}.
Doubling it $e$ times and comparing with $R$ settles at least half
the list, including all ties at the median. Repeat on the rest.
The list sizes decrease geometrically. For fixed rational multipliers,
clear denominators first.

To preserve cuts of real weight at most $A$, we can ignore edges
lighter than about $A/\max\{1,p/v\}$ when choosing components.
This limits the scan to $O(1+p/v)$ forest layers while leaving
only $O(vA)$ total weight between components.

\Needspace{6\baselineskip}
\begin{lemma}[Contracting vertices at a given weight threshold]\label{gc:sc:lem:cap}
Let $H$ be a graph on $v\ge2$ vertices with $p$ positive
nonloop edges. Given $A>0$, one can partition $V(H)$ in
$O(v+p)$ time and space so that no cut of weight at most
$A$ separates two vertices in the same class and the total
weight of edges between classes is at most $3(v-1)A$.
The threshold $A$ may be a weight stored in a register
divided by a fixed power of two.
\end{lemma}
\begin{proof}
Write $N=v-1$. Let $\ell$ be the least power of two at least $\max(1,p/N)$.
When choosing the classes, ignore edges of weight below
$A/\ell$. Their total weight is at most $NA$. If no edges
remain, keep every vertex separate. Otherwise let $a_*$ be
the least remaining weight and put $D=1+\lfloor A/a_*\rfloor$.
Treat each remaining edge of weight $w$ as a bundle of
$\lfloor w/a_*\rfloor$ unit edges and contract the components
of $F_D$ in Lemma~\ref{gc:layers}. A cut dividing any
component crosses at least $D$ selected unit edges, so its
original weight is at least $Da_*>A$. For each remaining
edge between components, the earlier forests contain its entire
bundle. Since $w<2a_*\lfloor w/a_*\rfloor$, the total weight
between components, including the ignored edges, is at most
\[
        NA+2a_*(D-1)(v-1)\le3(v-1)A .
\]
Write $A=U/B$ with $B$ a fixed power of two, possibly one.
The common test at $U/(B\ell)$ costs $O(p+1)$ operations since
$\log\ell=O(1+\log(2+p))$. Subtract $B a_*$ repeatedly from
$U$ to find $D\le1+\ell$. For each bundle keep a copy
of its weight. Supply a requested unit if this copy is
at least $a_*$, subtracting $a_*$ on success.
Lemma~\ref{gc:layers} gives at most $vD=O(N+p)$ subtractions
and at most $p$ unsuccessful tests in all.
\end{proof}

\begingroup
\subsection{Replacing groups of edges by stars}\label{gc:star}

Contraction bounds the surviving weight but may leave many light
edges to scan. To reduce their number, we route each edge within a
group of vertices through a common center. After pooling parallel
spokes, we need at most one record per vertex of the group. A crossing
edge still contributes its own weight. If the vertices of a group
agree outside a small exceptional set, giving the center their common
bit limits any excess to edges between exceptions.

In a simple graph of maximum degree $D=B^{10}$, a scan at $D$
could leave $D(v-1)$ edges between parts, as many as the original
bound allows up to constants. To save a factor of $B$, we allow
exceptions at vertices incident to many crossing edges.
Section~\ref{gc:classification} uses this same agreement property
for rows of incidences. In the next two lemmas the size parameter
for index words includes $B$.

\Needspace{11\baselineskip}
\begin{lemma}[Agreement outside an exceptional set]\label{gc:group}
Let $B$ be a sufficiently large power of two, and let $H$
be a simple graph on $v$ vertices with $p$ edges and maximum
degree at most $D=B^{10}$. In deterministic $O(p+vB^9)$ time
and space one can find disjoint parts of $V(H)$, possibly
leaving some vertices unassigned, such that
\begin{enumerate}
\item there are $O(v/B^5)$ parts and $O(vB^9)$ edges outside
their interiors, including all edges incident to unassigned
vertices, and
\item for every labeling with $t\le D$ crossing edges, if $X$
is the set of vertices incident to more than $2B^7$ crossing
edges, then $|X|\le t/B^7$ and each part is monochromatic
outside $X$.
\end{enumerate}
\end{lemma}

\begin{proof}
If $B^9\ge v$, leave all vertices unassigned, since
$p\le\binom v2\le vB^9$. Otherwise all powers below have
polynomial range in $v$. Put $Q=B^9$ and $J=128B^7$.

\paragraph{Choosing neighbors.}
We assign some vertices to neighbors. All vertices assigned
to the same neighbor $z$ form one provisional part. Since $z$
may itself be in $X$, we compare these vertices through the
neighbors of $z$. At each vertex choose up to $J$ distinct
neighbors, one per color $j=1,\ldots,J$. For any two vertices
outside $X$ assigned to $z$, we will find a color in which
both agree with the neighbor chosen by $z$.
We can test many proposed assignments at once by projecting
them onto the chosen neighbors of each color and scanning the
resulting graph. The scan may leave many edges between components
if each color uses many distinct neighbors.

Call a vertex finished once it lacks choices in at most $J/64$
colors. Visit each possible neighbor $y$ once and list its
unfinished neighbors. While the list has size $a\ge64Q$, choose
a color missing at $a/64$ or more members, assign $y$ to all
members lacking that color and remove them from this list.
Such a color exists by averaging. Store a binary tree of counts
of missing colors at each vertex. Descend the trees of the list
together, taking the half with larger total count at each step.
The average per color cannot decrease. The descent and updates
cost $O(a\log J)$ for at least $a/64$ assignments, hence
$O(vJ\log J)=O(vB^9)$ work beyond the edge scans.

Write $S_j$ for the neighbors chosen in color $j$. Each new
neighbor-color pair supplies at least $Q$ assignments, so
$\sum_j|S_j|\le vJ/Q$. The vertices still unfinished have degree
sum at most $vJ+64vQ$, since each incidence was used for a choice
or left on a final list at its opposite end. Set them aside,
retaining choices pointing to them.

\paragraph{Forming the provisional parts.}
In the graph induced by finished vertices an arc $u\to z$
proposes assigning $u$ to $z$. Limit the outdegree to $B^2$
to allow $J$ tests per arc. Visit each vertex $z$ once.
If at least $J$ neighbors still have outdegree below $B^2$, draw
arcs from any $J$ of them to $z$. At most $vB^2/J$ vertices receive
arcs. The vertices of final outdegree below $B^2$ have degree sum
in the induced graph at most
\[
                      vJ+(vB^2/J)D=O(vB^7).
\]
Indeed, count at the opposite endpoints. Each vertex that
received no arcs had fewer than $J$ eligible neighbors when
visited. Each vertex that received arcs has degree at most $D$.

For each color $j$ project the arcs onto $S_j$. Each arc gives
a unit edge between its endpoints' chosen neighbors if both choices
exist and differ. Keep parallel edges separate. Scan at $260D$,
the crossing bound proved below for most colors. Accept an arc
if in at least $15J/16$ colors both choices exist and belong to
the same component of the last forest. Equal choices pass.

A rejected arc has choices in different components in more than
$J/32$ colors, since each endpoint lacks at most $J/64$ choices.
At most $260D|S_j|$ edges join different components in color $j$,
so at most
\[
                  (32\cdot260D/J)\sum_j|S_j|=O(vB)
\]
arcs are rejected. There are at most $vB^2J=O(vB^9)$ tests.
Counting sort or arrays of size $O(vJ)$ give the edge lists in
this time. By Lemma~\ref{gc:layers} the scans take time linear
in the total number of projected edges plus $\sum_j|S_j|$.

For each $u$ with an accepted outgoing arc, choose one such arc
$u\to z$ and assign $u$ to $z$. The vertex $z$ may itself be
assigned elsewhere. Every
unassigned vertex of outdegree $B^2$ has $B^2$ rejected arcs,
so there are $O(v/B)$ such vertices of total degree $O(vB^9)$.
Together with the two earlier degree bounds this accounts for
all edges incident to unassigned vertices.

\paragraph{Agreement within a part.}
Fix a labeling with $t\le D$ crossings. Counting crossing
incidences gives $|X|\le t/B^7$. Each incidence serves at most
one choice, so at most $2t$ choices disagree with the choosing
vertex. In all but at most $J/64$ colors there are at most
$128t/J$ disagreements per color. In each such color at most
\[
                    2t+(128t/J)(J+B^2)\le260D
\]
projected edges cross. Indeed a crossing requires a crossing
arc or a disagreement at an endpoint. An edge gives at most two
arcs, and each disagreement affects at most $J$ incoming and
$B^2$ outgoing arcs. The chosen neighbors in each component
of the last forest therefore agree.

For two vertices outside $X$ assigned to the same $z$, exclude the at
most $J/64$ colors with too many disagreements, $2J/16$ failing
one of the two arc tests and at most $2J/64$ where either vertex disagrees
with its choice. In every remaining color both vertices agree
with the same neighbor chosen by $z$.

\paragraph{Merging parts.}
Project the edges with both endpoints assigned onto the
provisional parts. Scan at $D(1+B^3)$ and merge the parts in
each resulting component. To see why this preserves agreement,
give each provisional part its common bit outside $X$, or an
arbitrary bit if necessary. Only edges meeting $X$ can change
status, so at most $t+D|X|\le D(1+B^3)$ projected edges cross.
The scan costs $O(v+p)$, leaving at most $vB^2/J=O(v/B^5)$
parts and $(vB^2/J)D(1+B^3)=O(vB^8)$ edges between them.
\end{proof}

\subsubsection{Routing edges through centers}
If each edge weighs at least $U/B^{10}$, a cut of weight at
most $U$ has at most $B^{10}$ crossing edges and hence at most
$B^3$ exceptional vertices. We can afford to route edges of
weight at most $U/B^9$, since at most $\binom{B^3}{2}$ pairs
of exceptions can contribute excess cost.

In a graph $G$, route each positive pooled edge directly or
along two \emph{spokes} through one new center. Give every
edge of the route the original weight and sum the weights
of parallel spokes. The centers are pairwise nonadjacent,
each resulting weight is a positive sum of input weights,
and isolated vertices stay isolated. For the resulting
graph $A$ and a labeling $z$ of the original vertices, write
\[
                 A^*(z)=\min_{y:\ y|_{V(G)}=z} A(y).
\]

\Needspace{12\baselineskip}
\begin{lemma}[Replacing edges by stars]\label{gc:sc:lem:star}
Let $C,U>0$, with $U$ given in a register, and let $B\ge2$
be a power of two. Let $G$ have $n$ vertices and $p$ records of nonnegative
weight. After removing loops and zeroes and pooling parallel edges,
suppose
\[
           \operatorname{wt}(G)\le CnU,\qquad
           w_e\ge U/B^{10}\quad(e\in E(G)).
\]
In $O_C(p+nB^9)$ deterministic time and space one can
route the edges of $G$ to obtain a graph $A$ and an
$O(p)$-word routing map with the following properties.
\begin{enumerate}
\item $A$ has $O_C(nB^9)$ records, at most $n$ centers and
$O_C(n)$ distinct spokes. Each center has weighted degree
at least $U$, and $\operatorname{wt}(A)\le2\operatorname{wt}(G)$.
\item For every labeling $z$ of $V(G)$,
\[
  A^*(z)\ge G(z),\qquad
  G(z)=xU\le U\ \Longrightarrow\ A^*(z)\le G(z)+x^2U/B^3 .
\]
\end{enumerate}
\end{lemma}

\begin{proof}
Pool parallel edges by two counting passes on endpoints, deleting
loops and zeroes. With $D=B^{10}$, the remaining edge count
$p'$ is at most $CnD$. Keep all edges direct if $p'\le nB^9$
or $B$ is below a sufficiently large constant depending on $C$.
Otherwise simplicity gives $B^9<n$.

To apply Lemma~\ref{gc:group}, split each incidence list into
pieces of length $D$ with a possibly shorter last piece. Make a
copy of the vertex per piece and keep isolated vertices. The graph
remains simple and has $v\le n+2p'/D\le(1+2C)n$ vertices.
Find the parts of the lemma. Keep direct all edges outside their
interiors and the $\lceil C\rceil nB^9$ heaviest edges overall,
or all if fewer, using linear selection~\cite{BFPRT} with ties
broken by index. The remaining edges weigh at most $U/B^9$ each.

In a part with remaining internal weight below $U/2$, keep the
fewer than $D/2$ remaining edges direct. Otherwise route them
through a new center of weighted degree at least $U$. Pool spokes
at each copy and identify copies of the same vertex. There are
$O_C(n/B^5)$ parts, giving at most $n$ centers for our choice of
the lower bound on $B$, at most $v$ pooled spokes and only
$O_C(nB^5)$ additional direct edges. This proves the size bound.
Each input weight contributes at most twice.

\paragraph{Comparing a cut with its extensions.}
Each crossing edge contributes exactly its weight for every
extension, since a routed crossing uses exactly one spoke even
after pooling. This gives $A^*(z)\ge G(z)$. If $G(z)=xU\le U$,
give each copy its vertex's bit. At most $xD$ edges cross, so
$|X|\le xB^3$ in Lemma~\ref{gc:group}. Give each center the
common bit outside $X$ in its part, choosing arbitrarily if
necessary. Only edges between two copies opposite the center
add to the cost. Both copies belong to $X$, so simplicity bounds
the excess by
\[
                  2\binom{|X|}{2}\frac{U}{B^9}\le x^2U/B^3 .
\]
The scans and grouping take $O_C(p+nB^9)$ time and space.
The discrete keys have polynomial range. On real weights
we use only copying, comparison, addition and subtraction.
Store the direct edge or the two spokes for each pooled input
edge in $O(p)$ words. Subsequent scans read only the records of $A$.
\end{proof}

\endgroup

\subsection{Classifying edges while preserving light cuts}\label{gc:classification}

A weight threshold serves two purposes. It gives a lower bound on
the weight of each edge processed so far, needed for the star
construction, and an upper bound on the weight of each deferred edge.
Even a binary search among the thresholds for every edge could take
more than linear time. We therefore use a maximum spanning tree to set
the thresholds and to bound the loss from ending some searches early.

\subsubsection{Spanning forests by comparisons}\label{mst:section}

By Kruskal's rule, a maximum spanning tree spans each component
formed by edges at or above any given threshold. To obtain such a tree,
we reverse the comparison of \emph{pooled} weights in the
minimum spanning forest algorithm below. Section~\ref{gc:forest}
uses the usual order on auxiliary costs.

\Needspace{7\baselineskip}
\begin{theorem}[Spanning forests by comparisons]\label{mst}
For each fixed undirected multigraph on $v$ vertices and
$p$ edges, a comparison tree of depth $O(p)$ finds a minimum
spanning forest (MSF) for any assignment of edge weights.
A uniform deterministic algorithm finds an MSF in $O(v+p)$
time and space, counting parallel edges separately.
\end{theorem}

Khanna, Putterman and Song~\cite[Theorem~4.1 and
Corollary~4.2]{kps} give the comparison bound and its
consequence for general graphs. The latter follows by the
reduction of Pettie and Ramachandran~\cite[Theorem~5.8 and
Section~6]{gcpr}. Appendix~\ref{proof:mst} adapts
the comparison argument of Khanna, Putterman and Song. Bounding the number of
possible decisions in a recursive call lets the comparison
tree fix a schedule and infer most decisions by examining
only a few edges. The uniform running time includes
construction of the comparison trees for small
graphs~\cite[Section~4.1]{gcpr}.

\begingroup
\def\lgp{\log_2}
\subsubsection{Selecting the edges to retain}

Let $G_0$ have $n\ge2$ vertices, $m_+$ edges and minimum cut weight
$\lambda>0$. Put $P=2+n+m_+$ and let
$Z$ be the upper bound on $\lambda$ constructed below.
At level $j$ we use a threshold $h_j$ for processing edges
and a higher threshold $\tau_j$ for selecting edges to retain.
A cut of weight at most $Z$ in the retained graph crosses
at most $Z/\tau_j$ retained edges of weight at least $\tau_j$.
We use these edges to bound the number of crossing edges discarded
at $j$, each of weight below $h_j$. The gap between the two
thresholds limits the total weight we can lose.

Fix $0<\delta_*\le10^{-8}$ and suppress dependence on it.
Take a fixed integer $a_0$ sufficiently large in terms of
$\delta_*$ and put
\begin{equation}\label{gc:pr:eq:grid}
 a_{j+1}=\lceil1.001a_j\rceil,\qquad b_j=4a_j,\qquad D_j=2^{b_j},
 \qquad h_j=Z/D_j^{100},\quad \tau_j=Z/D_j .
\end{equation}
Start at $j=0$ and stop at the first $\ell$ with
$40b_\ell\ge\lgp P$. Put $s=\ell+1$. Call $e$ \emph{heavy}
at level $j$ if $w_e\ge\tau_j$. We seek its first index
\[
          j_e=\min\bigl(\{j\in[0,\ell]:w_e\ge h_j\}\cup\{s\}\bigr),
\]
with $j_e=s$ exactly when $w_e<h_\ell$.

\Needspace{12\baselineskip}
\begin{theorem}[Classifying edges and bounding the loss on light cuts]\label{gc:pr:thm:prune}
For $G_0$ with $P=2+n+m_+$ and the grid~\eqref{gc:pr:eq:grid},
a deterministic algorithm computes in $O(P)$ time and space
\begin{enumerate}
\item a maximum spanning tree $F$ of $G_0$ for the pooled weights
and a register value $Z$ with
\begin{equation}\label{gc:pr:rank}
  \lambda\le Z\le4m_+\lambda,\qquad
  \#\{e\in F:w_e\le y\}\le8m_+ y/Z\quad(0<y<Z),
\end{equation}
\item a subgraph $G'$ of the graph $G$ obtained by capping
weights at $Z$, together with the exact index $j_e$ of
each edge of $G'$. The subgraph contains the capped tree
$F$ and satisfies, for every cut $X$,
\begin{equation}\label{gc:pr:eq:loss}
        G'(X)\le Z\quad\Longrightarrow\quad
        G'(X)\le G(X)\le(1+\delta_*)G'(X).
\end{equation}
\end{enumerate}
\end{theorem}

\paragraph{Where to start searching.}
Keep the tree and the heavy edges selected below.
For each other edge, choose a starting level $0\le\widehat j_e\le s$
and search \emph{backwards} for $j_e$. If $\widehat j_e=s$,
start testing at $\ell$, where a failure gives $j_e=s$.
Always starting at the last level could be too expensive.

\emph{Starting too late} costs extra comparisons. Within a
constant number of levels after $e$ meets $h_j$ it becomes heavy,
unless we reach the end first. It will therefore suffice to count
pairs $(e,j)$ with $e$ already heavy at $j<\widehat j_e$.

\emph{Starting too early} means $\widehat j_e<j_e$, so
$w_e<h_{\widehat j_e}$. We discard $e$ and must bound the loss on
every cut $X$ with $G'(X)=xZ\le Z$. At level $j$ such a cut crosses at most $xD_j$
retained heavy edges. The tree lets us order incidences with
only $O(xD_j)$ changes of side. We will charge discarded crossings
either to these changes or to retained heavy crossings, choosing
all starting levels independently of $X$.

\subsubsection{Exact tests on a dyadic grid}

The rank bound~\eqref{gc:pr:rank} will pay for finding tree
components at many thresholds. We choose $Z$ to obtain this
bound and to make each individual threshold test take constant time.

\paragraph{Choosing the scale from the tree.}
Compute $F$ by Theorem~\ref{mst}, preferring larger pooled
weights and breaking ties by increasing edge index. All subsequent
tests use unperturbed weights, including at equality.

Pooling matters even for the bound $\lambda\le m_+u_1$, where
$u_1$ is the lightest tree weight. Give each edge of a four-vertex
path weight $3$ and each remaining pair twelve parallel edges
of weight $2$. The individual weights select the path, giving
$m_+u_1=18$. Yet the three pooled edges of weight $24$ form another
path. Its fundamental cuts cross two, three and two edges of
weight $3$, respectively, and crossing two edges of weight $24$
costs at least $48$. Thus $\lambda=30$.

Write $u_1\le\cdots\le u_{n-1}$ for the pooled tree weights
before capping, in increasing order for the analysis. Removing
the first $j$ tree edges leaves $j+1$ parts. Each edge joining
distinct parts weighs at most $u_j$, by exchange with a removed
edge on its tree path for a nontree edge. Summing the boundary
weights gives $(j+1)\lambda\le2m_+u_j$.

Round the multiplier $2m_+/(j+1)$ up to a power of two.
For each power $d$ from one through the first power at least
$m_+$ we need only the smallest eligible rank. Set
\[
 j(d)=\max\{1,\lceil 2m_+/d\rceil-1\},\qquad
 Y=\min_{d:\ j(d)<n}d\,u_{j(d)} .
\]
Each candidate is at least $\lambda$. For any $1\le j<n$
the least power $d\ge2m_+/(j+1)$ occurs in this range and
has $j(d)\le j$, so
$Y<4m_+u_j/(j+1)$. In particular $Y<2m_+u_1\le2m_+\lambda$,
since every cut crosses the tree. Obtain the ranks by deterministic
linear selection~\cite{BFPRT} on successively shorter prefixes,
breaking ties by index. Their lengths sum to $O(n+m_+)$ by
geometric decrease of $2m_+/d$. Forming the products by doubling
costs $O(1+\log^2 P)=O(P)$ additions in all.

\paragraph{Implementing the threshold tests.}
For large $a_0$, $16D_j\le D_{j+1}\le D_j^{1.0011}$.
Thus $s=O(1+\log\log P)$ and $\zeta=100b_\ell$ is
$O(1+\log P)$ and at least $2.5\lgp P$. To avoid repeated
doublings per edge, choose $Z$ so we can test against its dyadic
fractions with one comparison each.

Find the least positive pooled weight $r\ge Y2^{-\zeta}$ by
the common test of Section~\ref{gc:scan}. The weight $u_1$
qualifies since $Y<2m_+u_1$ and $2^\zeta>2m_+$. Thus
$r\le u_1\le Y$. Double $r$ up to the first $Z=2^h r\ge Y$,
saving all intermediate registers. Then $h\le\zeta$ and
$Y\le Z<2Y$. If the count in~\eqref{gc:pr:rank} is $j>0$,
use $u_j\le y$ to get $Z<8m_+y/(j+1)$.

For $0\le d\le\zeta$, test $w_e\ge y_d:=Z2^{-d}$ by comparing
with the stored $2^{\max(0,h-d)}r$. When $d>h$ no pooled weight
lies in $[y_d,r)$ since $y_d\ge Y2^{-\zeta}$. Cap at $Z$ in
$G$ and $F$. This preserves all these tests, the tree's spanning
property at every threshold and the rank bound below $Z$. The
minimum stays $\lambda$ since a cut crossing a capped edge still
weighs at least $Z\ge\lambda$.

\subsubsection{Assigning edges to incidence lists}\label{gc:pr:order}

An edge can be heavy at many levels. Following the preorder
construction of GHM~\cite[Section~34.1]{ghm4}, we put its two
incidences in a single list and reuse it as the threshold falls.

Root $F$. Starting with singletons, for $d=0,\ldots,\zeta$ merge
along all qualifying tree edges at threshold $y_d$. Record $d$
on each newly qualifying edge. In the merge tree make one node
of index $d$ for each component joining two or more previous
components, with those components as children. Nodes of equal
index represent disjoint subtrees of $F$.

After step $d$ at most $8P2^{-d}$ tree edges remain below threshold
by~\eqref{gc:pr:rank} for $d>0$ and $n\le P$ for $d=0$.
Scanning and contracting the current tree at each step therefore
takes $O(P)$ total time. The last threshold satisfies
$y_\zeta\le r\le u_1$, so there is one root. After linear
preprocessing a lowest common ancestor query~\cite{lca} gives
the first component containing both endpoints of any edge.

Assign the edge to that component's list. A list of index $d$
comes into use at the first level $j$ with $b_j\ge d$, or at $s$
if none. Every edge heavy at $j<s$ belongs to a list in use
since $F$ spans the components at threshold $\tau_j$.
Build all lists by integer sorting on list identifier and tree
preorder, breaking ties within a vertex arbitrarily. Each incidence
occupies a separate position and takes its vertex's bit.

\Needspace{4\baselineskip}
\begin{lemma}[Changes of side in the incidence lists]\label{gc:pr:variation}
For every binary labeling $X$ of $V(G)$ and every $0\le j<s$,
the total number of bit changes between successive positions
within the lists in use by level $j$ is at most $4D_j F(X)/Z$,
where $F(X)$ uses the capped tree edge weights.
\end{lemma}
\begin{proof}
At each index $d$ the lists come from disjoint subtrees.
Preorder restricted to a connected subtree is its own
preorder. Traverse each subtree by the doubled tree walk.
Successive positions with different bits force a crossing
edge of weight at least $y_d$ on the intervening segment.
These segments use each tree edge at most twice, so at index
$d$ there are at most $2F(X)/y_d$ changes. Summing
$2^{d+1}F(X)/Z$ over $0\le d\le b_j$ gives the bound.
\end{proof}

\subsubsection{Selecting heavy edges}

At level $j<s$ put $D=D_j$, $W=D^{39}$. Divide each list in use
into \emph{rows} of $W$ consecutive positions, allowing a shorter
last row.

We must choose a starting level $\widehat j_e$ for each
edge $e$ that we are free to discard. We first find a level
$u_e$ at which we can account for its loss using only the
rows and groups of edges between them. Starting there for
every edge might cost too many comparisons. A second test,
on a graph of the rows, lets us start earlier on many edges
while retaining the loss bound.

For the analysis fix any subgraph $G'$ containing $F$
and all edges selected here and below, and a cut $X$ with
$G'(X)=xZ\le Z$. A row meeting both sides is \emph{mixed}.
Since $F(X)\le xZ$, Lemma~\ref{gc:pr:variation} gives at most
$4xD$ mixed rows, containing at most $4xDW$ positions in all.

\paragraph{One edge per group.}
An edge with both positions in one row can cross only in a
mixed row. Between two distinct unmixed rows either all edges
cross or none do. A single retained heavy edge can therefore
account for many lighter ones.

We want the edges between any pair of rows of a list to be
consecutive at \emph{every} level. Sort the edges once, first by list and
then by a key formed by interleaving the bits of the two zero-based
position indices. Read the bit pairs from most to least significant,
taking the bit of the smaller index first in each pair, as in
GHM~\cite[Section~34.6]{ghm4}. Since $W$ is a power of
two, the two row indices specify a prefix of this key. With
$\lceil(\lgp P)/4\rceil$ bits per digit the table for interleaving
pairs of digits has $O(\sqrt P)$ entries and takes $O(P)$ time
to fill even bit by bit. Each position uses a bounded number of
digits, so interleaving and radix sorting take $O(P)$ time.

At each level divide this same array from the beginning into
groups of $D$ edges, ignoring a short last group. Mark a group
if its first and last edges join the same two distinct rows of a
list in use and its maximum weight is at least $\tau_j$. Retain
a maximum-weight edge of each marked group. For any pair of
distinct rows in use at most $2D-2$ heavy edges lie outside
marked groups. Every whole group between those rows containing
a heavy edge is marked, leaving only the two end fragments.

Let $u_e$ be the first level using the list of $e$ at which
either its positions share a row or its group is marked. Use $s$
if neither event occurs. If we discard $e$ at $u_e<s$, a crossing
meets a mixed row or forces the retained maximum of its group to
cross.

\paragraph{Finding $u_e$.}
Build one binary tree of maxima on the array padded to a power
of two. Each full group is a node, giving $O(P/D)$ tests per
level. Record each mark with its level. Propagate minima down to
the leaves to find the first mark for each edge. To find the
first shared row, let $r$ be the highest differing bit of the
position indices, numbering bits from zero. The smallest aligned
dyadic row containing both has width $2^{r+1}$. Look up the
first level with $39b_j>r$, taking the later of this level and
the first use of the list. The earlier of the two events gives
$u_e$, with $s$ for a missing event.

\paragraph{Selecting incidences.}
Call $e$ \emph{eligible} from the first use of its list up to but
excluding $u_e$. In each row choose the first $W/D$ incidences
of eligible heavy edges, or all if fewer. Retain their edges.
Form a simple graph on the rows from one chosen edge per row
pair. The maximum degree is at most $W$. A row supplying $W/D$
incidences has at least $W/(2D^2)=D^{37}/2$ distinct neighbors,
since at most $2D-2$ incidences come from each neighbor by the
end fragment bound. Lists of length at most $W$ have no eligible
edges, so we store only $v=O(P/W)$ rows at this level.

One scan of the positions suffices for all levels. For each list
enumerate the levels from its first use until $W$ reaches its
length or the level reaches $s$. Store the rows consecutively at
each such level, recording their beginnings and the offset of
the first row. These levels are consecutive, so we can index the
offsets from the first level. Position $q$, numbered from zero,
lies $\lfloor q/2^{39b_j}\rfloor$ rows beyond the first.
The first length test costs one step per list and each further
test can be charged to a preceding row.

Keep a counter for each level and reset it at the start of each row at
that level. Maintain a mask of the levels whose counts are below $W/D$. At each position intersect
a copy of the mask with the interval of eligible levels of its edge.
Take and clear the highest set bit, test the edge against $\tau_j$
at that level and on success select the incidence and update the
counter and mask. Continue until the copy is empty or a test fails,
since earlier thresholds are higher. With $s=O(1+\log\log P)$
the mask fits in one word. Tabulate the highest set bit of nonzero
masks by shifting right once and using the previous answer, in
$O(2^s)=O(P)$ time. The same method on short digits of an
exclusive-or gives the highest differing bit used above.

We pay for at most one failure per position and $O(vW/D)=O(P/D)$
successes per level. We sort the chosen pairs for all levels together.
The total time to record the rows, select incidences and build the simple
graphs is linear.

\subsubsection{Agreement within a level and between levels}

We may start before $u_e$ if the two rows must agree whenever
both are unmixed. To prove agreement, give each row the bit of
its first position. Between unmixed rows each edge of the simple
graph joining different bits represents a retained heavy crossing
of $X$. There are at most $xD$ of these. The at most $4xD$ mixed
rows contribute up to $4xDW$ more crossings, but at most $4xD$
at any one unmixed row by simplicity.

\paragraph{Grouping the rows.}
The width must be small enough to apply Lemma~\ref{gc:group}
and large enough that few rows supplying $W/D$ choices remain
unassigned. With $W=D^{39}$ and $B=2D^4$ both the maximum degree
$W$ and the crossing bound $xD+4xDW$ are at most $B^{10}$.
The degree lower bound $D^{37}/2$ for a row supplying $W/D$
choices exceeds $B^9$ by a factor of order $D$.

Apply the lemma. No unmixed row is exceptional, since it has at
most $5xD\le2B^7$ crossings. Give each part a fixed identifier
independent of $X$. For the cut $X$, give each part the common bit of
its unmixed rows, or an arbitrary bit if all are mixed. At most
$4xDW$ positions in assigned rows can disagree with their part.

There are $N_j=O(v/B^5)=O(P/D^{59})$ parts. Beyond scanning
$O(P/D)$ chosen edges, the work is $O(vB^9)=O(vD^{36})$.
This expression also bounds the degree sum of unassigned rows, since
all their incident edges lie outside part interiors. Dividing by
$D^{37}/2$ gives $O(v/D)$ unassigned rows supplying $W/D$
choices. They contain $O(vW/D)$ positions. Each other unassigned
row has fewer than $W/D$ eligible heavy incidences. Thus only
$O(P/D)$ eligible heavy edges meet unassigned rows.

\paragraph{Carrying agreement to earlier levels.}
If $e$ is heavy at its last eligible level and both positions are
assigned, we test the parts containing them. To carry agreement
back one level, we also test the parts containing the same
position at levels $j-1$ and $j$ whenever it is assigned at both
levels. One scan performs both tests. A successful test certifies
that the two parts have the same bit.

Form a multigraph on the parts at levels $j-1$ and $j$, using
distinct identifiers across levels. At $j=0$ the preceding set
is empty. Add two kinds of unit edges.
\begin{enumerate}
\item For each position assigned to parts at both levels, join
those parts. The row widths are increasing powers of two, and the rows at
both levels are aligned with the start of the list. Thus each smaller row
lies in a single larger row, even if the last row is short. Represent the edges of an assigned
row pair by one bundle of the smaller row's length.
\item For each edge $e$ whose last eligible level is $j$, if it
is heavy and both positions are assigned, join their parts at
level $j$ by one unit edge.
\end{enumerate}
Apply Lemma~\ref{gc:layers} with $H+1$ layers for $H=16DW$,
ignoring loops. A bundle or individual edge passes if its endpoints
lie in the same component of the last forest. Loops pass
automatically. Retain
each original edge $e$ whose edge of the second kind is selected in
any forest.

Only crossings among \emph{selected} edges matter. For an edge of
the first kind to cross, its position must disagree with its part
at one of the two levels. This accounts for at most $8xDW$ units
since the widths and $D_j$ increase. For a selected edge of the
second kind to cross, either a position disagrees with its part
or the retained heavy edge crosses $X$. This accounts for at most
$4xDW+xD$ more. Thus at most $12xDW+xD\le H$ selected edges
cross, proving that a passed test certifies agreement.

Every failed unit edge belongs to an earlier forest. To count
the selected edges we need the parts of both levels. For $j>0$,
$59b_{j-1}\ge58b_j$ since $b_j\le1.0011b_{j-1}$. Hence
\[
 (H+1)(N_j+N_{j-1})
 =O\left(D_j^{40}\frac{P}{D_{j-1}^{59}}\right)
 =O(P/D_j^{18}).
\]
At $j=0$ take $N_{-1}=0$ and use $N_0=O(P/D_0^{59})$.
This counts every unit of a failed bundle. Visiting the smaller
rows once per consecutive pair of levels constructs the bundles.
Each input edge is considered for the second kind only at its last
eligible level, if any. With one record per bundle the scans
therefore take linear total time.

\subsubsection{Using the agreement tests to choose the starting levels}

For each position store a mask with bit $j$ set if its bundle
linking levels $j-1,j$ exists and passes. These flags depend only
on the forests. Compute them by exclusive-or differences at both
ends of each passing bundle's interval and a prefix scan per list.
At a given level the intervals are disjoint.

If the edge of the second kind for $e$ is absent or fails,
put $\widehat j_e=u_e$. This includes an empty eligible range.

Otherwise the two parts agree at the last eligible level.
A common flag at $j$ carries equality back from $j$ to $j-1$,
so a missing flag stops us at $j$ itself.

Form a mask of the eligible levels other than the first.
Clear the bits set at both positions. If the mask is nonempty, take its highest set
bit as $\widehat j_e$. If it is empty, take the first
eligible level. This costs constant time per edge. If
$\widehat j_e<u_e$, both positions have assigned parts with
the same bit at $\widehat j_e$, so $e$ can cross $X$ only if
one of its positions disagrees with its part.

\paragraph{The cost of a late start.}
If $e$ is heavy at $j<\widehat j_e$, its list is in use and
$j<u_e$, so it is eligible. It stays heavy through its last
eligible level. At some eligible $k\ge j$ a position must be
unassigned or a test must fail, for otherwise we would have
carried agreement back to $j$. At $k$ the first case accounts
for $O(P/D_k)$ eligible heavy edges, and the second for
$O(P/D_k^{18})$ failed unit edges. Each failed bundle is counted
once per position, and each position belongs to just one edge. A failure
at $k$ for $e$ accounts for at most $k+1$ pairs $(e,j)$. Hence
\begin{equation}\label{gc:pr:failures}
 \sum_{j<s}\#\{e:w_e\ge\tau_j,\ \widehat j_e>j\}
       =O\left(\sum_{k<s}(k+1)P/D_k\right)=O(P).
\end{equation}

\begin{proof}[Completion of the proof of Theorem~\ref{gc:pr:thm:prune}]
\emph{Finding the exact indices.}
The merge scan gave the first dyadic index $d$ of each tree
edge. Look up the first $j$ with $100b_j\ge d$, or $s$ if none.
For each edge selected at level $j$, search backwards from $j$.
It qualifies there since $w_e\ge\tau_j\ge h_j$. Representatives,
chosen incidences and selected edges of the second kind give
$O(P/D_j)$ choices. At $j+1$ tests per choice the total is
$O(\sum_{j<s}(j+1)P/D_j)=O(P)$.

Of the remaining edges, discard $e$ exactly when $\widehat j_e<s$
and $w_e<h_{\widehat j_e}$. Otherwise search backwards from
$\min(\ell,\widehat j_e)$. Fix an integer $c$ with
$1.001^c\ge100$. Each success at $i$ with $i+c<\widehat j_e$
gives a distinct pair $(e,i+c)$ in~\eqref{gc:pr:failures}, since
$b_{i+c}\ge100b_i$ and $\tau_{i+c}\le h_i$. This leaves at most
$c+1$ other successes and one failure per edge.

\emph{The loss from early starts.}
Fix $X$ with $G'(X)=xZ\le Z$ and group discarded edges by
$j=\widehat j_e<s$. Write $D=D_j$ and $W=D^{39}$.
For $j<u_e$, counting positions that disagree with their parts
gives at most $4xDW$ crossing edges. For $j=u_e$ at most $4xDW$
edges meet a mixed row. A remaining crossing must join distinct
unmixed rows in a marked group and forces the retained maximum
to cross. These groups are disjoint at this level, so at most
$xD$ groups contribute, each of size $D$. Every discarded
edge weighs less than $h_j$. Thus
\[
 G(X)-G'(X)\le\sum_{j<s}(8xD_j^{40}+xD_j^2)h_j
       \le 9xZ\sum_{j<s}D_j^{-60}\le\delta_* xZ
\]
by increasing $a_0$. All choices were independent of $X$.
\end{proof}
\endgroup

\begingroup
\def\lgp{\log_2}
\subsection{Estimating the minimum by repeated contraction}\label{gc:scale}

The lower bound $Z/(4m_+)$ from~\eqref{gc:pr:rank} could require
$O(\log(2+m_+))$ trials, each scanning $G_0$. To obtain a
constant-factor estimate, we decrease the scale while contracting
a copy of the graph. We group the deferred endpoints before any
contraction and then use stars to limit the number of active records.

\subsubsection{Grouping incidences for endpoint updates}\label{gc:packets}

Unlike the rows used to select edges, each group for endpoint
updates must have a single index $j_e$ so that its incidences
leave the deferred list together. Start with $G'$. Leave tree edges
and edges of index zero unchanged. Sort the nontree incidences
once by index and then by preorder of $F$ using integer keys.

For $0\le j\le\ell$, read the portion with $j_e=j+1$, including
$j_e=s$ at the last step. Start a new run when successive vertices
lie in different components at threshold $\tau_j$. The merge tree
of Section~\ref{gc:pr:order} tests this in constant time. Between
runs the tree walk traverses an edge lighter than $\tau_j$.
Each tree edge is traversed at most twice, giving at most
$1+16P/D_j$ runs by~\eqref{gc:pr:rank}.

Divide each run into groups of $D_j^{39}$ consecutive incidences
with a possibly shorter last group. Give each group the endpoint
of its first incidence. Each incidence points to a \emph{header}
storing its group's current endpoint and number of surviving
incidences. Use individual headers for unchanged endpoints.
A contraction updates just the headers. Discard loops when the
edges enter the active graph.

\paragraph{The effect on a cut.}
A group can affect $X$ only if consecutive incidences in it
have opposite bits. Their tree path contains a crossing edge of
weight at least $\tau_j$. Each such edge occurs at most twice
on the doubled tree walk, so at most $2D_jF(X)/Z$ groups can
affect $X$ at this level. Each incidence weighs less than $h_j$,
bounding the change per group by $D_j^{39}h_j$ even when both
ends of an edge move. Thus the resulting graph $G_*$ satisfies
\[
 |G_*(X)-G'(X)|\le2F(X)\sum_{j<s}D_j^{-60}\le\delta_* F(X).
\]
The capped tree $F$ remains in both graphs, so $F(X)\le G'(X)$.
Every cut in $G'$ weighs at least
$\lambda/(1+\delta_*)$, by~\eqref{gc:pr:eq:loss} if it
weighs at most $Z$ and directly otherwise. Combining these
bounds with $G'(X)\le G_0(X)$ gives
\begin{equation}\label{gc:prepared}
 F\subseteq G_*,\qquad
 \lambda_0:=\frac{1-\delta_*}{1+\delta_*}\lambda
          \le G_*(X)\le(1+\delta_*)G_0(X)
          \qquad(X\text{ proper}).
\end{equation}

\paragraph{Cost of updating the headers.}
For $I_{j+1}$ nontree incidences of index $j+1$ there are at most
\[
       I_{j+1}/D_j^{39}+1+16P/D_j+16P/D_j^{100}
\]
headers at this index. The terms count full groups, at most one
short group per run, and individual tree ends by~\eqref{gc:pr:rank}
since a tree edge of index $j+1$ weighs less than $h_j$.
Allow $100b_j$ updates per header. Multiplying by this allowance
and summing over $0\le j\le\ell$ gives $O(P)$, since
$\sum_{j<s}I_{j+1}\le2P$, $\sum_{j<s}b_j=O(1+\log P)$ and
the $D_j$ grow at least geometrically. The estimate and each
trial use this allowance separately, starting from the original
headers.

\subsubsection{Edge weights and work at a threshold}\label{gc:release}

Processing edges through level $j<s$ adds all edges of index at
most $j$ that have yet to enter the active graph. Each weighs
at least $h_j$, while the remaining \emph{deferred} edges weigh
less than $h_j$ each. To estimate the minimum, we vary the unit
$U$ and replace the whole surviving active graph by stars.
A trial, by contrast, fixes $U$ and replaces only the new batch.

To express $h_j=Z2^{-100b_j}$ in units of $U$, choose $d'\ge0$
with $4/5\le Z2^{-d'}/U\le2^{14}$ and write $d'=100u+z$,
$0\le z<100$. For $b_j\ge2u$ and a sufficiently large fixed
$C$ chosen after $b_0$, set
\begin{equation}\label{gc:release:eq}
 B=2^{b_j-u},\qquad \nu=\lceil CP/B^{94}\rceil,\qquad
 \frac{h_j}{U}=\frac{Z2^{-d'}}U\,2^z B^{-100}.
\end{equation}
The exponent $100$ makes the processed edges heavy enough to use
Lemma~\ref{gc:sc:lem:star} with parameter $2B^{10}$, while
limiting the total deferred weight to $O(PB^{-100})$ units.
On $\nu$ vertices the star construction costs $O(\nu B^{90})$
beyond the scan. The choice of $94$ gives deferred weight
$O(\nu/B^6)$ in these units and work $O(CP/B^4)$ beyond
the scan when $CP/B^{94}\ge1$.

\Needspace{12\baselineskip}
\begin{lemma}[Processing edges through level $j$]\label{gc:release:bounds}
Let $0\le j<s$. Write $d'=100u+z$ for integers $u\ge0$,
$0\le z<100$, and suppose $b_j\ge2u$ and
$4/5\le Z2^{-d'}/U\le2^{14}$. With $B,\nu$ as
in~\eqref{gc:release:eq} and $C$ sufficiently large,
the processed and deferred edges satisfy
\[
 \begin{cases}
    w_e\ge U B^{-100}/2 & \text{for processed $e$},\\
    w_e< 2^{114}U B^{-100} & \text{for deferred $e$},
  \end{cases}
 \qquad
 \sum_{e\ \mathrm{deferred}} w_e\le\nu U/B^6 .
\]

Suppose $CP/B^{94}\ge1$. Let $H$ have at most $\nu$ vertices,
$p$ records and $\operatorname{wt}(H)\le\nu U$, with each
edge weight a positive sum of weights of processed edges. In $O(p+CP B^{-4})$
time and space the routing of Lemma~\ref{gc:sc:lem:star}
with parameter $2B^{10}$ gives a graph $A$ with
$O(CP B^{-4})$ records, at most $\nu$ centers of weighted
degree at least $U$ and $\operatorname{wt}(A)\le2\operatorname{wt}(H)$.
For every labeling $y$ of $V(H)$,
\[
 A^*(y)\ge H(y),\qquad
 H(y)=xU\le U\ \Longrightarrow\
 A^*(y)\le\bigl(x+x^2/(2B^{10})^3\bigr)U .
\]
\end{lemma}
\begin{proof}
The individual bounds follow from~\eqref{gc:release:eq}.
There are at most $P$ deferred edges and
$2^{114}PB^{-100}\le\nu/B^6$ for $C\ge2^{114}$. Discarding
loops formed by contraction preserves both bounds.

Pad the graph to $\nu$ vertices with isolated vertices.
The total weight is at most $\nu U$, and every edge weighs
at least $(B^{-100}/2)U\ge(2B^{10})^{-10}U$.
Apply Lemma~\ref{gc:sc:lem:star} with parameter $2B^{10}$
and its constant $C$ set to one. The routing leaves isolated
vertices isolated, so we can remove the padding. Its centers
are pairwise nonadjacent and every output weight is a positive
sum of input weights. The lemma gives the degree, weight and
extension bounds. Beyond the input scan the work and output
size are $O(\nu B^{90})=O(CP B^{-4})$ since $CP/B^{94}\ge1$.
\end{proof}

We now apply this bound to a copy of $G_*$, saving the original
headers for the trials. As in Theorem~\ref{gc:pr:thm:prune},
fix $0<\delta_*\le10^{-8}$ and choose $a_0$ sufficiently
large in terms of $\delta_*$.

\Needspace{12\baselineskip}
\begin{theorem}[Estimating the minimum cut weight and preparing the graph]\label{gc:sc:thm:scale}
Let $G_0$ have $n\ge2$ vertices, $m_+$ edges and minimum cut weight
$\lambda>0$. For $P=2+n+m_+$ and the
grid~\eqref{gc:pr:eq:grid}, a deterministic algorithm computes
in $O(P)$ time and space
\begin{enumerate}
\item a maximum spanning tree $F$ and a scale $Z$ satisfying~\eqref{gc:pr:rank},
\item a register value $\widehat\lambda$ and an integer $d$ with
\[
     \widehat\lambda=Z2^{-d},\qquad
     \lambda\le\widehat\lambda\le2^{14}\lambda,\qquad
     0\le d\le\lgp(4P),
\]
\item a graph $G_*$ containing the capped tree $F$ and
satisfying~\eqref{gc:prepared}, with its incidence headers
and the exact index $j_e$ of each retained edge.
\end{enumerate}
Starting from these headers, up to $100b_j$ endpoint updates
per header of index $j+1$ take $O(P)$ time per trial,
summed over $0\le j\le\ell$.
\end{theorem}

\begin{proof}
At step $i$ we contract at a small fraction of a nonincreasing
unit $U_i$, stopping when one vertex remains. While several
vertices survive, their total weighted degree is small. Yet each of
them has degree at least a constant times $\lambda$, counting deferred
edges. This lets us lower the unit without going below $\lambda$.
If the stopping unit were too large, a minimum cut would have
survived every contraction.

\paragraph{Choosing the unit.}
Put
\[
 K=4096,\qquad \Lambda_i=PZ2^{-i},\qquad m_i=P2^{-i/2}.
\]
Let $v_i$ count the current vertices, including centers.
We maintain $v_iU_i\le\Lambda_i$, so contraction at $U_i/K$
leaves active weight at most $3\Lambda_i/K$ by
Lemma~\ref{gc:sc:lem:cap}. We also need $v_i\le m_i$ to afford
the star replacement. The square root in $m_i$ comes from the
tree rank bound. If $k$ tree edges still have their endpoint
labels at distinct vertices, their weights sum to
$\Omega(k^2Z/P)$, which we will bound by the surviving weight.

Start with $v_0=n$, $U_0=Z$, $p_0=0$ and no active edges.
At later steps choose the largest $U_i=Z2^{-p_i}\le U_{i-1}$
with $v_iU_i\le\Lambda_i$. Try exponents $d'$ starting at
$p_{i-1}$ until $2^iv_i\le2^{d'}P$. These are integer tests.
The bound $U_i\ge\lambda\ge r$ proved below gives $p_i\le h$,
so index $h-p_i$ of the stored list $r,2r,\ldots,2^hr=Z$,
numbered from zero, supplies the unit.

\paragraph{Adding edges and contracting.}
Process edges through the first $j$ with $100b_j\ge i+12$,
discarding loops. The deferred weight is at most
$Ph_j\le\Lambda_i/K$. Apply Lemma~\ref{gc:sc:lem:cap} to the
active graph at $U_i/K$. If one vertex remains, return
$\widehat\lambda=U_i$ with $d=p_i$.
Otherwise update the deferred headers, discard active loops and
apply Lemma~\ref{gc:release:bounds} to the whole contracted
active graph. Its output starts the next step. New centers
have no original labels or incident deferred edges.

\paragraph{Feasibility of a step.}
We prove by induction that
\[
                U_i\ge\lambda,\qquad p_i\le i/2,\qquad v_i\le m_i .
\]
These bounds hold at zero. While $v_i\ge2$ we have
$i\le2\lgp P-2$, so the required level exists. Indeed
$100b_\ell\ge\max\{100b_0,2.5\lgp P\}\ge2\lgp P+10$,
using the first bound for $\lgp P\le20$ and the second otherwise.

Write $q=i-p_i\ge i/2$. For $j>0$ minimality gives
$100b_j\le1.0011\cdot100b_{j-1}<1.0011(i+12)$.
Since $.0011i\le.0022q$ and $v_iU_i\le\Lambda_i$, we get
\[
 q+12\le100b_j-p_i\le1.0022q+O(1),\qquad v_i\le P2^{-q},
\]
where the additive constant covers $j=0$. Also
$100b_j\ge i+12\ge2p_i$, so $b_j\ge2\lfloor p_i/100\rfloor$.
Taking $d'=p_i$ in~\eqref{gc:release:eq} gives
$Z2^{-d'}/U_i=1$ and
\[
 94\lgp B\le .94(100b_j-p_i)+94
            \le .94(1.0022q+O(1))+94\le q+O(1).
\]
Thus $v_i\le CP/B^{94}$ for sufficiently large $C$. After
contraction the active graph has at most $\nu$ vertices and
weight at most $3v_iU_i/K\le\nu U_i$. The cutoff $j$ never
decreases, so all active weights are positive sums of weights
of processed edges. This verifies the hypotheses of
Lemma~\ref{gc:release:bounds} whenever the step continues.

\paragraph{Two lower bounds on cuts.}
Including deferred edges, every labeling costs at least as much
as its restriction to the original labels in $G_*$. Moving a
batch into the active graph leaves the sum unchanged, contraction
restricts the labelings and the star bound holds for every
extension.

For a cut keeping all original labels together this comparison
gives only zero. Such a cut costs at least $U_i$ in the active
graph alone. Initially there is no such cut. Adding edges and
contracting preserve the bound. After a star replacement a cut
either restricts to a cut on the old vertices, where the extension
lower bound applies, or separates a new center from all old
vertices. Even one such center contributes its full weighted
degree, at least $U_i$, since no two new centers are adjacent.
The next unit can only decrease.

\paragraph{Counting surviving vertices.}
Just after contraction, let $k$ count the edges of $F$ whose endpoint
labels are at distinct vertices. The edges themselves may already
have been replaced by stars. Sum the comparison with $G_*$ over
singleton cuts and divide by two. The current graph contributes
at most $4\Lambda_i/K$, including deferred edges. In $G_*$
each of the $k$ tree weights contributes once. The $t$th smallest
is at least $tZ/(8P)$ by~\eqref{gc:pr:rank}, also at the cap.
Hence
\[
       Zk(k+1)/(16P)\le4\Lambda_i/K,\qquad k\le m_i/8 .
\]
Since $F$ connects the original labels, at most $k+1$ vertices
carry them, even after the star replacement.

The replacement at most doubles the active weight, to
$6\Lambda_i/K$ or less. Each vertex without original labels
has active degree at least $U_i$ by the second lower bound.
Summing these degrees gives
$v_{i+1}-1\le k+12\Lambda_i/(KU_i)$.
Since $\Lambda_i/U_i=P2^{p_i-i}\le m_i$ and $v_{i+1}\ge2$,
\[
 v_{i+1}\le 2(v_{i+1}-1)\le 2(m_i/8+12m_i/K)\le m_i/2<m_{i+1}.
\]
Thus $Z2^{-\lceil i/2\rceil}\le U_i$ is feasible for the next
unit, since even $v_{i+1}Z2^{-i/2}\le(m_i/2)Z2^{-i/2}=\Lambda_{i+1}$.
It follows that $p_{i+1}\le\lceil i/2\rceil\le(i+1)/2$.

\paragraph{A lower bound on the next unit.}
Including deferred edges raises the weight bound to $7\Lambda_i/K$.
Every vertex now has degree at least $\lambda_0$. If isolating it
separates original labels, use the first lower bound
and~\eqref{gc:prepared}. Otherwise its active degree alone is
at least $U_i\ge\lambda$. Summing gives
\[
 v_{i+1}\lambda_0\le14\Lambda_i/K,\qquad
 \Lambda_{i+1}/v_{i+1}\ge K\lambda_0/28>2\lambda .
\]
Rounding the ratio down to the dyadic grid loses at most a factor
of two. Taking the smaller of this rounded value and $U_i$ gives
$U_{i+1}\ge\lambda$, completing the induction.

\paragraph{Accuracy at the stopping step.}
Since $m_i$ decreases to zero, a contraction eventually leaves
one vertex. The invariant gives $\widehat\lambda=U_i\ge\lambda$,
so $d=p_i\le\lgp(Z/\lambda)\le\lgp(4P)$ by~\eqref{gc:pr:rank}.

Write $B(i)$ for $B$ at step $i$ and $\eta_i=(2B(i)^{10})^{-3}$.
Since $100b_j\ge i+12$ and $p_i\le i/2$, we have
$\lgp B(i)\ge\max(b_0/2,i/200)$. Thus $\sum_i B(i)^{-4}=O(1)$.
Increasing $b_0$ makes $\sum_i\eta_i$ arbitrarily small, so
$\prod_i(1+\eta_i)<3/2$.

Suppose the stopping unit exceeds $2K\lambda$. Fix a minimum cut
$X$ of $G_0$ and let $c_i$ be the contribution to $G_*(X)$ of
the edges processed through step $i$. Just before contraction at
step $i$ there is an extension of $X$ with active cost at most
\[
       c_i\prod_{t<i}(1+\eta_t)
       \le (1+\delta_*)\lambda\cdot 3/2 < 2\lambda < U_i/K
\]
by~\eqref{gc:prepared} and monotonicity of the units. Initially
the cost is $c_0$. The strict bound preserves the labeling under
contraction. If the step continues, its cost is below $U_i$, so
Lemma~\ref{gc:release:bounds} allows an extension multiplying
the bound by at most $1+\eta_i$. The next batch adds exactly
$c_{i+1}-c_i$, since its endpoints follow the contractions.
This proves the bound by induction. The last contraction would
then preserve $X$, impossible with only one vertex. Hence
$\widehat\lambda\le2K\lambda<2^{14}\lambda$.

\paragraph{Running time.}
The exponents $p_i$ and the cutoffs $j$ never decrease, so finding
them takes $O(1+\log P)$ integer tests over all steps. Each deferred
group of index $k>j$ has $100b_{k-1}\ge i+12$, so its header needs
at most $100b_{k-1}$ updates, within the allowance of
Section~\ref{gc:packets}. Each original record enters at most once
and each star output is scanned only at the next step. Beyond these
scans the work on vertices and stars at step $i$ is
$O(CP B(i)^{-4})$, summing to $O(P)$.
\end{proof}
\endgroup

We keep $\widehat\lambda$ and its exponent $d$.
Each trial starts afresh from $G_*$ with the original
incidence groups. Within a trial the unit stays fixed,
even as the graph shrinks.

\section{Constructing the orders with one quotient per level}\label{chapter:return}

\begingroup
\def\eps{\varepsilon}
We now prove Lemma~\ref{gc:cover}. For fixed $1\le g<5/4$ we
must find $\lambda$ and four orders of $V(G_0)$ covering
every cut of weight at most $g\lambda$.

Different cuts may need different forests. To make just
one recursive call, we give each forest two partitions
and contract the common refinement of all these partitions. A light cut may
split a block. On descent we can make its labeling constant
on each block, keeping all terminal bits fixed with little
or no increase in cost. The new labeling may even be constant
on the whole graph. On return we may need several cuts of the quotient
to recover a crossing. All forests use the same four orders
of the quotient.

Section~\ref{gc:descent} gives the algorithm, stating the
three results on forests, terminals and expansion as we use
them. Sections~\ref{gc:forest}--\ref{gc:cells} prove these
results. Section~\ref{gc:near} finishes the proof of Theorem~\ref{gc:joint}.

\subsection{The recursive algorithm}\label{gc:descent}

Choose a rational $a$ with $\max\{g,6/5\}\le a<5/4$.
Theorem~\ref{gc:sc:thm:scale} gives an estimate
$\lambda\le\widehat\lambda\le2^{14}\lambda$. For any
$\widehat\lambda/2^{14}\le\underline\lambda\le\lambda$,
a \emph{trial} constructs four orders covering the cuts
of $G_0$ of weight at most $a\underline\lambda$.
We call these cuts \emph{required}. There may be none.

Start at $\underline\lambda=\widehat\lambda/2^{14}$.
After each trial, search the four orders on $G_0$ by
Lemma~\ref{ch:sweep}. The
least displayed weight $\mu$ is at least $\lambda$,
with equality if $\lambda\le a\underline\lambda$, since
then all minimum cuts are required. Thus if
$\mu\le a\underline\lambda$, we have found $\lambda$.
Otherwise replace $\underline\lambda$ by $a\underline\lambda$.
At most 54 trials suffice, since $(6/5)^{54}>2^{14}$.
The successful threshold may fall short of $g\lambda$,
so we make a final trial at $\underline\lambda=\lambda$.
This trial covers all cuts of interest since $a\lambda\ge g\lambda$.

We implement a trial in $O_g(P)$ time and space for
$P=2+n+m_+$, where $m_+$ is the number of edges in $G_0$.

\subsubsection{What a recursive call must preserve}

We will reduce lists to four orders by
Theorem~\ref{gc:or:variation} at thresholds at most one
on graphs with minimum cut weight at least $r>4/5$,
so the factor $1/r$ is below $5/4$. Choose rationals
\[
 \frac45<r<\theta<1/a,\qquad
 \tau=\tfrac1{100}\min\{\theta-r,1-a\theta\},\qquad
 \delta_*=\min\{10^{-8},\tau\}.
\]
Then $1-r\ge(\theta-r)+(1-a\theta)\ge200\tau$.
Use the same unit $U=\underline\lambda/\theta$ throughout
the trial. By~\eqref{gc:prepared}, the prepared graph
$G_*$ has minimum cut weight at least
$\lambda_0=(1-\delta_*)\lambda/(1+\delta_*)$. We have
\begin{equation}\label{gc:units}
 \frac{\lambda_0}U>r+90\tau,\qquad
 G_0(X)\le a\underline\lambda\ \Longrightarrow\
           \frac{G_*(X)}U\le(1+\delta_*)a\theta<1-96\tau .
\end{equation}
Indeed $\lambda_0/U\ge(1-2\delta_*)\theta\ge r+98\tau$,
and $(1+\delta_*)a\theta\le a\theta+\tau\le1-99\tau$.

\paragraph{What one recursive call returns.}
Measure weights in units of $U$. A call on $X_i$ receives
the active edges $K_i$ inherited from earlier levels and
the deferred edges $L_i$ stored by the incidence headers of
Section~\ref{gc:packets}. It returns a graph $J_i$ replacing
$L_i$ and four orders of $S_i=K_i+J_i$, including all new
centers. The orders cover every cut of $S_i$ of weight at
most $W_i\le1$. We repeat orders as needed, using any order
for an empty family. Returning $J_i$ separately lets the
parent reattach it at the terminals saved on descent.

For a labeling $x$ of $X_i$ compare the cost on entry with
the least extension cost on return,
\[
  \ell_i(x)=K_i(x)+L_i(x),\qquad
  \Phi_i(x)=\min_{y\text{ extending }x} S_i(y).
\]
We prove in Lemma~\ref{gc:lift} that these costs differ
by at most $\eps_i$ if either is at most $W_i$. A small
entry cost then guarantees a cheap extension. Conversely,
a lower bound on entry costs gives a lower bound on cut
weights in $S_i$. Only the proof uses $\Phi_i$.

Here is the recursive step. We specify the vertex bound
$\nu_i$, threshold $W_i$ and error $\eps_i$ below.
\begin{center}
\phantomsection\label{gc:levelgraphs}
\begin{tabular}{@{}lp{.78\linewidth}@{}}
\toprule
Stop & If $|X_i|\le2$ or $\nu_i\le P^{1/10}$, pool parallel
edges of $L_i$ and discard loops to obtain $J_i$. Return $J_i$
and four covering orders of $K_i+J_i$ as in
Section~\ref{gc:base}.\\
Batch & Write $L_i=E_i+R_i$ by index. Replace the next batch
$E_i$ by a graph $H_i$ of stars and direct edges (Lemma~\ref{gc:activate}).
The active list is now $A_i=K_i+H_i$. The edges of $R_i$ remain deferred.\\
Terminals & Use the forests for $A_i$ to move the endpoints of
$R_i$ to terminals, obtaining $R'_i$ as in~\eqref{gc:move}.
If $A_i$ has no edges, leave the endpoints in place as terminals.\\
Blocks & Choose one partition $\mathcal P_i$ for all the forests,
using singleton blocks if $A_i$ has no edges. Save one terminal
in each block incident to $R'_i$.\\
Recurse & Make one call on $X_{i+1}=\mathcal P_i$ with
$K_{i+1}=A_i/\mathcal P_i$ and $L_{i+1}=R'_i/\mathcal P_i$.
Receive $J_{i+1}$ and four orders of $K_{i+1}+J_{i+1}$.\\
Lift & Attach the incidences of $J_{i+1}$ at each block to
its saved terminal, leaving later centers distinct. Call the
result $N_i$ and set $J_i=H_i+N_i$.\\
Return & Expand the child orders for $S_i=K_i+J_i=A_i+N_i$
and reduce the list to four orders covering all cuts of weight at
most $W_i$. Return $J_i$ and these orders.\\
\bottomrule
\end{tabular}
\end{center}
\subsubsection{The starting graph and the size of a level}

First choose $b_0=4a_0$ in~\eqref{gc:pr:eq:grid} large enough
for Section~\ref{gc:classification} and the estimates below,
then $C$ in~\eqref{gc:release:eq}, and finally a cutoff $P_0$
for the large-$P$ inequalities. All depend only on $g$.
For $P<P_0$, find $\lambda$ by minimizing over cuts
separating a fixed vertex from each other vertex, and then
use Section~\ref{gc:base} directly on $G_0$ at $a\lambda$
with factor $a$. This costs $O(P^8)=O_g(P)$. Henceforth
assume $P\ge P_0$.

\paragraph{A common starting graph.}
Use $G_*$, its capped tree $F$ and $\widehat\lambda=Z2^{-d}$
from Theorem~\ref{gc:sc:thm:scale}, with $0\le d\le\log_2(4P)$.
In $G_*$ every required cut weighs less than
$U\le\widehat\lambda/\theta<2\widehat\lambda$ in original
units by~\eqref{gc:units}. Every minimum cut of $G_0$ weighs
at most $(1+\delta_*)\lambda<2\widehat\lambda$ there, even
if no cut is required.

Contract the edges of $F$ heavier than $2\widehat\lambda$.
The number $v$ of remaining vertices is $O(P2^{-d})$.
Indeed $v\le1+16m_+2^{-d}$ by~\eqref{gc:pr:rank} when
$2\widehat\lambda<Z$, and $d\le1$ otherwise. Apply
Lemma~\ref{gc:sc:lem:cap} to the quotient at $2\widehat\lambda$.
Both contractions preserve the cuts above, so at least two
blocks remain. Every cut of the blocks lifts to a cut
of equal weight in $G_*$.

These blocks form $X_0$. Save their labels for expansion.
Start with $K_0$ empty and all individual edges between
blocks in $L_0$, with their indices $j_e$. Their total
weight is at most $6(v-1)\widehat\lambda$ in original units.

\paragraph{Scheduling the batches.}
Since $4/5<\theta\le\widehat\lambda/U\le2^{14}$, we
use~\eqref{gc:release:eq} with $d'=d$. Set $u=\lfloor d/100\rfloor$
and take the first $j_0$ with $b_{j_0}\ge2u$. The first batch
includes all indices through $j_0$. Each subsequent nonterminal
level $i$ processes index $j_0+i$. Put
\begin{equation}\label{gc:levelparameters}
 \begin{array}{@{}ll@{}}
 B_i=2^{b_{j_0+i}-u}
       & \text{scale of the current range},\\
 \nu_i=\lceil CP/B_i^{94}\rceil
       & \text{bound on $|X_i|$ and the total weight of each list},\\
 \eps_i=1/B_i
       & \text{allowed error in the minimum extension cost},\\
 f_i=r+2\eps_i
       & \text{lower bound on proper cut weights in $K_i+L_i$},\\
 W_i=1-64\eps_i
       & \text{cut threshold for the orders returned at this level}.
 \end{array}
\end{equation}
As in Section~\ref{gc:release}, the exponent $94$ leaves
room for $O(\nu_i B_i^{90})$ work on the batch and
$\nu_i/B_i^6$ weight still deferred. The decrease in $f_i$ from level
to level allows us to move deferred endpoints. The increase in $W_i$
allows us to move crossings when expanding the child orders.

Start each trial with a fresh copy of the headers.
Map endpoints to starting blocks, discard loops and
adjust incidence counts in one scan. A header of index
$k>j_0$ then needs at most $k-j_0\le100b_{k-1}$ updates
while deferred, since the $b_j$ are strictly increasing
positive integers. Theorem~\ref{gc:sc:thm:scale} bounds
this work by $O(P)$.

\paragraph{Growth and stopping rule.}
For large $b_0$ the grid satisfies
$b_j+4\le b_{j+1}\le1.0011b_j$. We have
$B_0\ge2^{b_0/2}$ since $b_{j_0}\ge2u$. Take $b_0$ large
enough that $\eps_0\le\min\{\tau,10^{-5}\}$. Thus
$66\eps_i<1-r$, giving $f_i<W_i$. If $j_0=0$ then
$B_0\le2^{b_0}$. Otherwise $b_{j_0-1}<2u$ gives
$\log_2 B_0<1.0022u$ and $94\log_2 B_0\le d$.
In either case $v,6v\widehat\lambda/U\le\nu_0$ for large
$C$, since $v=O(P2^{-d})$ and $\widehat\lambda/U\le2^{14}$.

As $b_{j_0+i}\le2\log_2 B_i$ and $94\cdot .0022<1/4$,
\begin{equation}\label{gc:growth}
 16B_i\le B_{i+1}\le B_i^{1.0022},\qquad
              \nu_{i+1}\ge\nu_i/(2B_i^{1/4}).
\end{equation}
The factor two allows for rounding up when $CP/B_i^{94}\ge1$.
For $\nu_i=1$ the bound is immediate.

Stop before processing edges at the first $t$ with
$|X_t|\le2$ or $\nu_t\le P^{1/10}$. The last exponent
$b_\ell\ge(\log_2 P)/40$ and $u\le(\log_2(4P))/100$ give
$b_\ell\ge2u$ and $b_\ell-u\ge .015\log_2 P-O(1)$.
Since $94\cdot .015>1$, $j_0$ exists and $j_0+t\le\ell$
for large $P$. Before stopping,
$B_i^{94}<CP/(P^{1/10}-1)$ gives $B_i<P^{.0096}$, hence
$B_i^6<P^{1/10}<\nu_i$ and $CP/B_i^{94}\ge1$.
The linear bound has large implicit constants. For example,
combining~\eqref{gc:growth} with the bound on $B_i$ gives
$4\le .0022\log_2 B_i<.0022\cdot .0096\log_2 P$ at every
nonterminal level.

\subsubsection{Adding a batch of edges}

At entry we maintain $|X_i|,\operatorname{wt}(K_i),
\operatorname{wt}(L_i)\le\nu_i$ and $\ell_i(x)\ge f_i$
for every nonconstant $x$. These hold initially by the
choice of $C$, \eqref{gc:units} and $\eps_0\le\tau$.
For $i<t$ let $E_i$ consist of the edges in $L_i$ whose indices are at
most $j_0+i$. The rest, $R_i$, weigh at most
$\nu_i/B_i^6$ by Lemma~\ref{gc:release:bounds}. Only $E_i$
undergoes the star construction. We may pool parallel
edges in the resulting graph $H_i$, but we keep each
active record intact thereafter until it becomes a loop
or we reach level $t$.

\Needspace{12\baselineskip}
\begin{lemma}[Adding edges through centers]\label{gc:activate}
At each level $i<t$ one can replace $E_i$ by a graph $H_i$
on $X_i\cup\mathcal D_i$, where $\mathcal D_i$ consists of at
most $\nu_i$ new pairwise nonadjacent centers of weighted degree
at least one. Each vertex of $X_i$ incident to $H_i$ was
incident to $E_i$. Let $A_i=K_i+H_i$.
\begin{enumerate}
\item For each labeling $x$ of $X_i$, the minimum extension cost
$H_i^*(x)=\min_{y:\,y|_{X_i}=x} H_i(y)$ satisfies
\[
 H_i^*(x)\ge\min\{1,E_i(x)\},\qquad
 E_i(x)\le1\ \Longrightarrow\
 H_i^*(x)\le E_i(x)+\eps_i/8 .
\]
\item Every cut of $A_i+R_i$ weighs at least $f_i$.
Each record of $A_i$ has weight in $[B_i^{-101},1]$, and
$\operatorname{wt}(A_i)\le3\nu_i$.
\item $H_i$ has $O(CP B_i^{-4})$ records. The construction
takes $O(|E_i|+CP B_i^{-4})$ work.
\end{enumerate}
\end{lemma}
\begin{proof}
Discard loops of $E_i$ and apply Lemma~\ref{gc:release:bounds}
with parameter $2B_i^{10}$, using $CP/B_i^{94}\ge1$
and the entry bounds. This gives the center, incidence
and work bounds, and for $E_i(x)\le1$ an excess of at
most $(2B_i^{10})^{-3}\le\eps_i/8$.

Cap each output weight at one. This preserves the upper
bound and leaves every center of weighted degree at least
one. If $H_i(y)<1$ no capped edge crosses, so the lower
bound before capping gives $H_i(y)\ge E_i(x)$. Hence
a cut of $A_i+R_i$ of weight below one must separate
vertices of $X_i$, since a center opposite all of $X_i$
would contribute at least one. Its weight is therefore
at least $\ell_i(x)\ge f_i$.

Before capping, the new positive weights are at least
$B_i^{-100}/2$ and total at most $2\nu_i$. They remain
at least $B_i^{-101}$. Inherited weights total at most
$\nu_i$ and retain their earlier lower bounds since
$B_i$ increases.
\end{proof}

Only recent batches can contribute very light records.

\Needspace{3\baselineskip}
\begin{lemma}[Size of the active graph]\label{gc:oldlinks}
For every level $i<t$ the active graph $A_i=K_i+H_i$
has $O(CP B_i^{-3})$ records.
\end{lemma}
\begin{proof}
There are at most $3\nu_i B_i^{91}=O(CP B_i^{-3})$ records
of weight at least $B_i^{-91}$. Each lighter record was
created at a level $j\le i$ with $B_j^{101}>B_i^{91}$,
since its weight has stayed at least $B_j^{-101}$. By
Lemma~\ref{gc:activate} and geometric growth
in~\eqref{gc:growth}, the number created at these levels is
\[
 O\left(CP\sum_{\substack{0\le j\le i\\ B_j^{101}>B_i^{91}}} B_j^{-4}\right)
             =O(CP B_i^{-4\cdot91/101})=O(CP B_i^{-3}).\qedhere
\]
\end{proof}

\subsubsection{Choosing terminals and blocks}

The active graph alone may be disconnected. To bound the
contribution of $R_i$, we use its headers to count the incidences
at each $v\in V=X_i\cup\mathcal D_i$, counting both ends
of a loop. Each deferred edge weighs less than
$2^{114}B_i^{-100}$ by Lemma~\ref{gc:release:bounds}, so the
\emph{demand} $d_v=2^{114}B_i^{-100}\operatorname{count}(v)$
bounds their total weight at $v$. It vanishes at new
centers. With $d(Y)=\sum_{v\in Y}d_v$, at most $2P$
incidences and Lemma~\ref{gc:activate} give
\[
 \begin{aligned}
 d(V)&\le2^{115}PB_i^{-100}\le2\nu_i/B_i^6,\\
 A_i(Y)+d(Y)&\ge A_i(Y)+R_i(Y)\ge f_i
                    &&(\varnothing\ne Y\subsetneq V).
 \end{aligned}
\]

\paragraph{The forest list.}
Suppose first that $A_i$ has a positive edge. For each
labeling of active cost at most one, we want a forest in
which at most two edges join opposite bits. To keep the quotient small, we
also need few trees and little weight between trees.

For a graph $A$, each entry $\sigma$ in the list specifies
a partition of $V(A)$ into classes and a forest on the classes.
The forest edges need not belong to $A$. If $y$ is constant
on each class, let $t_\sigma(y)$ count the forest edges
whose endpoints have different labels. Set $t_\sigma(y)=\infty$
otherwise. Write $c_\sigma$ for the number of trees
and $\xi_\sigma$ for the total weight of edges of $A$
between trees. Within each tree, route every graph edge
between its classes along the unique forest path. The
load of a forest edge is the weight routed through it.

\Needspace{12\baselineskip}
\begin{theorem}[Forests for the active graph]\label{gc:forestlemma}
Let $B$ be a sufficiently large power of two and $\nu\ge B^6$.
Let $A$ have vertex set $V$ and $p$ nonloop records, allowing
parallel edges. Measure weights in units of a positive
register value $U$. Suppose
\[
 1\le |V|\le2\nu,\qquad B^{-101}\le w_e\le1\quad(\text{each record }e),
 \qquad \operatorname{wt}(A)\le3\nu ,
\]
and suppose there exist nonnegative demands $(d_v)_{v\in V}$ with
\begin{equation}\label{gc:fr:input}
 A(Y)+d(Y)\ge4/5\quad(\varnothing\ne Y\subsetneq V),\qquad
 d(V)\le2\nu/B^6 .
\end{equation}
A deterministic algorithm constructs $h=O((1+\log B)^{22})$
entries in $(\nu+p)(1+\log B)^{O(1)}$ time and space such that
\[
       A(y)\le1\quad\Longrightarrow\quad
       \min_{1\le\sigma\le h}t_\sigma(y)\le2
       \qquad(y\in\{0,1\}^V).
\]
Each entry $\sigma$ has $c_\sigma+\xi_\sigma=O(\nu/B^6)$
and all its forest edges have load at most $122$.
\end{theorem}

We use $\Theta(\log(2+\nu+p))$-bit words for indices and
integer keys. The real operations are copying, addition,
subtraction and comparison.

For $A=A_i$, $B=B_i$, $\nu=\nu_i$ we have $|V|\le2\nu_i$
and $\nu_i\ge B_i^6$. Lemma~\ref{gc:activate} gives the
weight bounds and $f_i>4/5$ gives~\eqref{gc:fr:input}.
Section~\ref{gc:forest} proves the theorem.

\paragraph{One endpoint map.}
We move the deferred incidences to a small set of vertices
called \emph{terminals}, so that few bits need to stay fixed
when we move the crossings. In each forest, every incidence
stays in its own tree. If $t_\sigma(y)\le2$, any incidence
changing sides must pass through one of at most two forest
edges joining opposite bits. We bound the weight routed through each.
Write $V^+=\{v:d_v>0\}$. Let $a_v\le d_v$ be the total
weight of deferred incidences at $v$, counting loops twice.

\Needspace{10\baselineskip}
\begin{lemma}[Reassigning deferred incidences]\label{gc:projectionlemma}
At level $i<t$, given the headers of $R_i$ and the $h$
entries of Theorem~\ref{gc:forestlemma} for $A_i$, one can
construct a surjection
\[
  f:V^+\longrightarrow T_i\subseteq X_i\cap V^+,\qquad
  |T_i|=O(h\nu_i/B_i^2).
\]
For every labeling $y$ of $V$,
\[
 A_i(y)\le1\quad\Longrightarrow\quad
 \sum_{\substack{v\in V^+\\y(v)\ne y(f(v))}} a_v\le\eps_i/8 .
\]
The construction uses two header scans and $O(h|V|)$
additional work and space.
\end{lemma}

Apply the map of the lemma, proved in Section~\ref{gc:projection},
to both endpoints of every edge of $R_i$, obtaining $R'_i$.
An edge can change its crossing status only if an endpoint
changes bit, so
\begin{equation}\label{gc:move}
 A_i(y)\le1\quad\Longrightarrow\quad
               |R'_i(y)-R_i(y)|\le\eps_i/8 .
\end{equation}
By Lemma~\ref{gc:activate} every cut of $A_i+R'_i$ weighs
at least $f_i-\eps_i/8\ge f_{i+1}$, since
$\eps_{i+1}\le\eps_i/16$ and active cost above one suffices
on its own. A cut constant on $T_i$ thus weighs at least
$r$ in $A_i$ alone, even if $T_i$ is empty.

\paragraph{One partition for all forests.}
Each entry gives two partitions, one for crossings that can
move independently and one for crossings that must move together.
A labeling constant on any of these partitions is constant
on their common refinement. To bound its size we count
terminals and the weight between blocks. A proper block without
a terminal has boundary weight at least $r$ in $A_i$.
Thus we can choose the blocks before we know the graph
$N$ to be attached at the terminals. Expansion will require
a lower bound on \emph{all} cuts of $A+N$.

\Needspace{13\baselineskip}
Write $\operatorname{cross}_A(\mathcal P)$ for the weight
between blocks of a partition $\mathcal P$ of $V(A)$, and
$[v]$ for the block of $v$. Quotienting leaves vertices
outside $V(A)$ separate.

\begin{theorem}[Common quotient and expansion]\label{gc:ce:main}
Let $A$ have $n$ vertices, $p$ records and terminals
$\mathcal T\subseteq V(A)$. Fix a rational $4/5<r\le0.99$
and let $\eps=1/\kappa\le10^{-5}$ for a positive integer
$\kappa$. Measure weights in units of a positive register
value $U$. Suppose
\begin{equation}\label{gc:ce:floor}
 A(y)\ge r\quad\text{for every cut $y$ with all of $\mathcal T$ on one side}.
\end{equation}
Let the $h\ge1$ given entries have loads at most $131$
and satisfy $\min_{1\le\sigma\le h} t_\sigma(y)\le2$
whenever $A(y)\le1$.

\smallskip\noindent\textup{(i) Partition before recursion.}
Given $A,\mathcal T$, the entries and $U,r,\kappa$, a
deterministic algorithm constructs a partition $\mathcal P$
and the data for part~(ii) in $O(h(n+p)(1+\log\kappa))$
time and space, with
\begin{equation}\label{gc:ce:bound}
 |\mathcal P|+\operatorname{cross}_A(\mathcal P)
    =O\left(\kappa\sum_{\sigma=1}^h
              (|\mathcal T|+c_\sigma+\kappa\xi_\sigma)\right).
\end{equation}
For every labeling $y$ with $A(y)\le1$, some labeling $z$
of the blocks satisfies
\begin{equation}\label{gc:ce:forward}
 z([v])=y(v)\quad(v\in\mathcal T),\qquad
                (A/\mathcal P)(z)\le A(y)+16\eps .
\end{equation}

\smallskip\noindent\textup{(ii) Expansion on return.}
Let $N$ be any graph on $\mathcal T\cup D$ with
$D\cap V(A)=\varnothing$ such that every cut of $A+N$
weighs at least $r$. Let $0<W\le1-16\eps$, with $WU$
given in a register. Using the output of part~(i), one can
convert $k_{\rm in}=O(1)$ circular orders covering all cuts
of weight at most $W+16\eps$ in $(A+N)/\mathcal P$
into $O(h)$ circular orders covering all cuts of weight at
most $W$ in $A+N$. For fixed $k_{\rm in},r$, the deterministic
time and space are $O(h(n+p+|D|+|E(N)|)(1+\log\kappa))$.
\end{theorem}

We use words long enough to store $\kappa$ and to index
the graphs and lists. Section~\ref{gc:cells} proves the theorem.

Apply part~(i)
with $A_i,T_i$ and $\kappa=B_i$. We have $r<1/a\le5/6$,
$\eps_i\le10^{-5}$ and loads at most $122<131$.
For the resulting partition $\mathcal P_i$ and $A_i(y)\le1$,
\eqref{gc:ce:forward} gives a block labeling $z$ with
\begin{equation}\label{gc:mesh}
 z([v])=y(v)\quad(v\in T_i),\qquad
 (A_i/\mathcal P_i)(z)-A_i(y)\le16\eps_i .
\end{equation}
Thus terminals in one block agree under $y$, even when
other vertices in it disagree. The new labeling $z$ may
be constant. We have only an upper bound on the change
in active cost.

Substituting $|T_i|=O(h\nu_i/B_i^2)$ and
$c_\sigma+\xi_\sigma=O(\nu_i/B_i^6)$ in~\eqref{gc:ce:bound}
gives
\[
 \begin{aligned}
 |\mathcal P_i|+\operatorname{cross}_{A_i}(\mathcal P_i)
 &=O\left(B_i\left(h^2\nu_i/B_i^2+h\nu_i/B_i^6+
                              B_i h\nu_i/B_i^6\right)\right)\\
 &=O(h^2\nu_i/B_i)\le\nu_{i+1},
 \end{aligned}
\]
using~\eqref{gc:growth} and $(1+\log B_i)^{44}=o(B_i^{3/4})$
for sufficiently large $b_0$.

\paragraph{No positive active edge.}
There is then no new center. Take singleton blocks and
leave all deferred incidences at their original vertices,
which serve as terminals. Both differences
in~\eqref{gc:move} and~\eqref{gc:mesh} vanish. Since
$|X_i|>2$, summing over singleton cuts gives
$|X_i| f_i\le2\operatorname{wt}(R_i)\le2\nu_i/B_i^6$.
Hence $|\mathcal P_i|\le\nu_{i+1}$ by $f_i>4/5$
and~\eqref{gc:growth}.

\paragraph{Forming the child.}
In either case, contract $\mathcal P_i$ as
in~\hyperref[gc:levelgraphs]{the recursive step} to obtain
$X_{i+1}=\mathcal P_i$, $K_{i+1}=A_i/\mathcal P_i$
and $L_{i+1}=R'_i/\mathcal P_i$.
Discard active loops. In the second header scan, compose
the endpoint map with $v\mapsto[v]$, retaining both ends
of deferred loops. For each block receiving incidences,
save one of their terminal endpoints. This requires no
scan of individual deferred records.
The size bound in either case gives $|X_{i+1}|,\operatorname{wt}(K_{i+1})
\le\nu_{i+1}$, and $\operatorname{wt}(L_{i+1})\le
\nu_i/B_i^6\le\nu_{i+1}$. Each child cut lifts to one of
equal weight in $A_i+R'_i$, hence weighs at least $f_{i+1}$.
This completes the induction on the entry bounds.

\subsubsection{Comparing the two costs on return}

Lift the child's $J_{i+1}$ by attaching all incidences
at each block to its saved terminal, leaving later centers
distinct. With $N_i$ denoting this lift we have
\begin{equation}\label{gc:returns}
                 J_i=H_i+N_i,\qquad S_i=K_i+J_i=A_i+N_i .
\end{equation}
We must show that each required terminal exists and
that every cut of $S_i$ weighs at least $r$, as the expansion requires.
The key is that making the blocks monochromatic changes
the active cost by the same amount on entry and return.

\Needspace{11\baselineskip}
\begin{lemma}[Minimum extension cost after lifting the child graph]\label{gc:lift}
For every $i<t$ the lift defining $N_i$ is well-defined
and $S_{i+1}=S_i/\mathcal P_i$ up to loops and pooling,
with later centers left distinct. At every level $0\le i\le t$
the following hold.
\begin{enumerate}
\item Each vertex of $X_i$ incident to $J_i$ was incident to
$L_i$. Each center outside $X_i$ has weighted degree at
least one in $J_i$ and neighbors only in $X_i$.
\item For every binary labeling $x$ of $X_i$, including the
constant labelings,
\begin{equation}\label{gc:tel}
 \min\{\ell_i(x),\Phi_i(x)\}\le W_i\quad\Longrightarrow\quad
                |\ell_i(x)-\Phi_i(x)|\le\eps_i .
\end{equation}
\item Every cut of $S_i$ weighs at least $r$.
\end{enumerate}
\end{lemma}
\begin{proof}
Use backward induction. At level $t$, pooling $L_t$ and
removing loops gives $J_t$ without adding centers, so
part~1 holds and $\Phi_t=\ell_t$.

For $i<t$ each block incident to $J_{i+1}$ was incident
to $L_{i+1}$ by induction. Hence it received an endpoint
of $R'_i$ and has a saved terminal. That terminal had
positive demand and was incident to $R_i$. Each endpoint
of $H_i$ in $X_i$ was incident to $E_i$. This proves the
incidence assertion for $J_i$. Later centers retain their
degrees and have neighbors only in $T_i\subseteq X_i$.
Lemma~\ref{gc:activate} handles the current centers.
Contracting $\mathcal P_i$ undoes the lift and sends
$A_i$ to $K_{i+1}$, giving $S_{i+1}$.

\paragraph{Replacing edges and moving endpoints.}
Fix $x$ on $X_i$ and extend it to $y$ on $V(A_i)$ by
minimizing $H_i$. Neither $R'_i$ nor $N_i$ meets the current
centers $\mathcal D_i$, so this choice works for every
assignment $b$ to later centers. With $a_y=A_i(y)$ write
\[
 \begin{aligned}
 \delta &= H_i(y)-E_i(x)+R'_i(x)-R_i(x),\\
 \ell_i(x)+\delta &= a_y+R'_i(x),\\
 \Phi_i(x) &= a_y+\min_b N_i(x,b).
 \end{aligned}
\]

Let $\mu=\min\{\ell_i(x),\Phi_i(x)\}\le W_i$.
If $\mu=\Phi_i(x)$ then $a_y\le\mu$. Otherwise
$E_i(x)\le\ell_i(x)=\mu$ and Lemma~\ref{gc:activate}
gives $a_y\le\mu+\eps_i/8$. Thus
$H_i^*(x)=H_i(y)\le a_y\le W_i+\eps_i/8<1$.
The lower bound $H_i^*(x)\ge\min\{1,E_i(x)\}$ now gives
$E_i(x)\le H_i^*(x)<1$ in both cases. The upper bound
of the lemma and~\eqref{gc:move} therefore yield
$|\delta|\le\eps_i/4$.

\paragraph{The same change in active cost on entry and return.}
Choose $z$ by~\eqref{gc:mesh} and put
$\Delta=K_{i+1}(z)-a_y\le16\eps_i$. For each terminal
$v$, $z([v])=y(v)=x(v)$. These are the only vertices
of $A_i$ used by $R'_i$ and $N_i$. Hence
\[
 L_{i+1}(z)=R'_i(x),\qquad
 J_{i+1}(z,b)=N_i(x,b)\quad\text{for every }b .
\]
Adding the new active cost and minimizing over $b$ gives
\[
 \ell_{i+1}(z)=\ell_i(x)+\delta+\Delta,\qquad
 \Phi_{i+1}(z)=\Phi_i(x)+\Delta .
\]
The smaller child cost is at most
$\mu+|\delta|+\Delta\le W_i+17\eps_i<W_{i+1}$, since
$W_{i+1}-W_i=64(\eps_i-\eps_{i+1})\ge60\eps_i$ by~\eqref{gc:growth}.
Thus induction applies even if $z$ is constant.
Subtracting cancels $\Delta$ however far the active cost
has fallen, giving
\[
 |\ell_i(x)-\Phi_i(x)|\le
 |\ell_{i+1}(z)-\Phi_{i+1}(z)|+|\delta|
 \le\eps_{i+1}+\eps_i/4\le\eps_i .
\]

\paragraph{Cut weights in the returned graph.}
For part~3 take a cut of $S_i$ at any level. If it
is constant on $X_i$, some center is opposite all its
neighbors by part~1 and contributes at least one. Otherwise
the restriction $x$ is nonconstant. A cost below $r$ would
give $\Phi_i(x)<r<W_i$ and hence $\ell_i(x)<r+\eps_i$
by~\eqref{gc:tel}, contrary to $\ell_i(x)\ge r+2\eps_i$.
\end{proof}

\subsubsection{From the last level back to the original labels}\label{gc:base}

We now construct the orders of $S_i$ by backward induction.
When $S_i$ has at least two vertices, Lemma~\ref{gc:lift}
allows us to reduce any nonempty covering list at $W_i\le1$
to four orders by Theorem~\ref{gc:or:variation} with
factor $1/r$. At the last level we can afford one order
per qualifying cut.

\Needspace{7\baselineskip}
\begin{lemma}[Enumerating cuts up to a threshold]\label{enumerate:rows}
Let $G$ have $v$ vertices, let $o\in V(G)$ and let
$Q\subseteq V(G)$ be a forbidden set containing $o$. Given
a threshold $T$, one can enumerate all nonempty sets
$X\subseteq V(G)\setminus Q$ with $G(X)\le T$ in
lexicographic order of their bit vectors. After pooling,
starting the list, finding the next set or certifying
exhaustion takes $O(v)$ two-terminal cut tests, each costing
$O(v^5)$ operations. The enumeration uses one bit array and
one reusable network as workspace.
\end{lemma}
\begin{proof}
Start after the zero vector and keep the bits of $Q$ zero.
From right to left, try changing each allowed zero to one while
fixing the preceding bits. A completion exists exactly
when a minimum cut separating the forced ones from the
forced zeros weighs at most $T$. Both sets are nonempty,
since we just forced a one and $o\in Q$. Contract each
set and use shortest augmenting paths~\cite{gcek}. With
$O(v^2)$ pooled edges a test takes $O(v^5)$ operations,
using only comparisons, addition and subtraction on weights.

After the first success fill the suffix from left to right,
choosing zero whenever feasible. The rightmost feasible
change and least feasible suffix give exactly the next
vector. If no change succeeds the list is exhausted.
Each pass needs at most $v$ tests.
\end{proof}

\paragraph{The base case.}
Pool each list separately. With at most two vertices, take
four copies of any order. Otherwise $v=|X_t|\le P^{1/10}$.
In $S_t=K_t+J_t$ list the sides of weight at most $W_t$
avoiding a fixed $o$ by Lemma~\ref{enumerate:rows} with
$Q=\{o\}$. Since $1/r<5/4<4/3$, Corollary~\ref{gc:paircount}
bounds the list by $\binom v2$. Including exhaustion,
the $O(v^3)$ tests cost $O(v^8)=O(P^{4/5})$.
Make each listed side consecutive in its own order, using
$O(v^3)$ words. With $O(v^2)$ orders and $O(v^2)$ pooled
edges, the reduction costs $O(v^5)$. For an empty list, use
any order four times.

The same argument on $G_0$ at $a\lambda$ for $P<P_0$
takes $O(P^8)$ work, including the $n-1$ tests for
$\lambda$.

\paragraph{Expansion.}
If $A_i$ has no positive edge, both contraction and lift
are identities. Keep the four child orders since
$W_i\le W_{i+1}$. Otherwise apply
Theorem~\ref{gc:ce:main}(ii) with $A_i,T_i,N_i$ and $W_i$.
Indeed $N_i$ meets $A_i$ only at terminals, all cuts
of $S_i=A_i+N_i$ weigh at least $r$ and its quotient is
$S_{i+1}$ by Lemma~\ref{gc:lift}. The child orders suffice
since $0<W_i<W_i+16\eps_i\le W_{i+1}\le1$. Expand these
same orders for every entry and reduce the resulting
$O(h)$ orders at $W_i$ to four.

At level zero each required cut survived the starting
contractions and has $\ell_0(x)<1-96\tau<W_0$ by~\eqref{gc:units}. By~\eqref{gc:tel} it has an extension
of cost below $1-96\tau+\eps_0<W_0$ since $\eps_0\le\tau$.
Deleting the centers and expanding each starting block
consecutively therefore displays the cut on the original
labels in one of the four orders.

\subsubsection{Cost of a trial}

We read each deferred record once, either when it enters a batch
or at termination. Together with the initial scan and
header updates, this costs $O(P)$. For $i<t$ put
$s_i=CP B_i^{-3}$. By $|X_i|\le\nu_i$ and
Lemmas~\ref{gc:activate} and~\ref{gc:oldlinks},
$A_i$ has $O(s_i)$ vertices and records. So does $N_i$.
The lift never splits a record. At termination $|X_t|\le2$
or $|X_t|\le P^{1/10}$. Pooling $L_t$ by endpoints and
removing loops leaves $O(|X_t|^2)=O(P^{1/5})$ records in $J_t$.
The records of $N_i$ come from $J_t$ and the graphs $H_j$
constructed at later levels. Their total number is bounded by
\[
              O(P^{1/5})+\sum_{i<j<t}O(CP B_j^{-4})
                    =O(CP B_i^{-3}).
\]
Here we used $B_i<P^{.0096}$ and~\eqref{gc:growth}.
Every later center has an incident record.

On $S_i=A_i+N_i$ we thus spend $s_i(1+\log B_i)^{O(1)}$
time and space beyond the scans. Indeed the stars cost
$O(CP B_i^{-4})$ and Theorem~\ref{gc:forestlemma} takes
$s_i(1+\log B_i)^{O(1)}$ to build $h=O((1+\log B_i)^{22})$
entries. The terminal map costs $O(hs_i)$ beyond the
header scans. Theorem~\ref{gc:ce:main} takes
$O(hs_i(1+\log B_i))$ for the partition and expansion
together, and Theorem~\ref{gc:or:variation} takes
$O_g(h^2s_i)$ for the reduction. This also bounds the
work with the singleton partition and no active edges.

For the thresholds $W_i$ and $W_i+16\eps_i$
from~\eqref{gc:levelparameters}, use $(B_i-64)U$ and
$(B_i-48)U$ respectively, multiplying
temporary copies of the weights and unit by $B_i$
in $O(1+\log B_i)$ additions per record. The records
passed between levels keep their units. At level $t$
inherited records come from the last active list, or
are absent for $t=0$. After pooling, scaling costs
$O_g((1+|X_t|^2)(1+\log P))$ since
$\log_2 B_t\le b_\ell=O_g(1+\log P)$. The flow tests and
reduction cost $O(P^{4/5})$ and $O(P^{1/2})$, respectively.

At earlier levels the fixed power of $1+\log B_i$ is
$O(B_i)$. Thus their total beyond the scans is
$O_g(P\sum_{i<t} B_i^{-2})=O_g(P)$ by~\eqref{gc:growth},
even if we store all levels.

\begin{proof}[Conclusion of Lemma~\ref{gc:cover}]\phantomsection\label{gc:trial}
Write $a=s'/t'$ and $\theta=u'/v'$. After $j$ failures
we use $\underline\lambda=a^j\widehat\lambda/2^{14}$, hence
\[
              U=\frac{v'(s')^j\widehat\lambda}{2^{14}u'(t')^j},
                    \qquad 0\le j\le53 .
\]
The last trial uses $v'\lambda/u'$. Clearing fixed
denominators once per trial lets us form the unit, scaled
weights and both sides of $\mu\le a\underline\lambda$
by additions. Each sweep on $G_0$ takes $O(P)$ time and
space. With at most 54 trials to find $\lambda$ and one
more for the full cover, both bounds are $O_g(P)$.
\end{proof}
\endgroup

\begingroup
\subsection{Forests for the active graph}\label{gc:forest}\label{gc:pricedforests}

A forest of isolated vertices has no crossings under any
labeling. It also leaves every edge of the active graph
$A$ between trees. To prove Theorem~\ref{gc:forestlemma} we
must reduce both the number of trees and the weight between
them to $O(\nu/B^6)$, while ensuring that every labeling
of cost at most one crosses at most two edges in some
forest in a short list.

Measure weights in units of $U$. The bounds $|V|\le2\nu$
and $\operatorname{wt}(A)\le3\nu$ hold at the start.
We need the demands in~\eqref{gc:fr:input} only to prove
that enough components join. To join trees with many light
edges between them, we may add \emph{temporary centers}.
We remove these before applying Theorem~\ref{ft:loads} to
reduce the loads. The star centers already in $V$ stay
in the forest.

\paragraph{Charging a failure.}
Fix any labeling of $V$ of cost at most one. A forest
\emph{fails} for it if every extension to its temporary
centers crosses at least three forest edges. We assign charges
to the records of $A$, independently of this labeling.
Failure will require a weighted sum of charges of at least
$300$ on the crossing records. Yet each record will have
mean charge strictly below $300$ over the list of forests.
Since the crossing records weigh at most one in total,
their mean weighted sum is below $300$. Some forest must
therefore admit an extension with at most two crossings.

We aim for a weighted charge of $100$ per crossing forest edge.
Consider joining two trees by an edge between representatives
of groups of incidences. If both groups are monochromatic
and the new edge crosses, every record joining them crosses.
If a group is mixed, a walk through it already changes bit
on an earlier forest edge. We allow a triple charge on that
edge. To control the mean on each record, we raise its
price as charges accumulate.

\subsubsection{Grouping incidences along a tree}\label{gc:contour}
We use the same grouping rule when constructing forests
and when expanding orders. In a rooted tree, list the selected
incidences in order of first visit on a depth-first walk.
Fix $a>0$. Give each incidence of weight above $a$ a bin
of its own. Pack the intervening incidences greedily into
consecutive bins of weight at most $a$. The first vertex
of each bin represents it. If the total selected weight
is $m_0$, there are $O(1+m_0/a)$ bins, since any two
consecutive bins weigh more than $a$ together.

The \emph{span} of a bin is the part of the walk from its
first to its last incidence. Different spans share no
directed traversal, so each tree edge occurs at most twice
among them. A bin is \emph{mixed} if its selected incidences
have both bits and \emph{pure} otherwise. Only these incidences
matter, even if the walk visits other vertices in between.
The span of each mixed bin contains a crossing tree edge.
With $s'$ such edges, at most $2s'$ bins are mixed.

We join trees at bin representatives, either directly or
by two spokes through a temporary center. Each record
with a complete route gives its weight as credit towards
the merge. For a two-spoke route the next lemma uses only
the larger spoke cost as the path bound.

\subsubsection{Pruning a merge tree}
Give each edge $g$ of $G$ a cost $c_g\ge0$ and each
specified pair $i$ of vertices a credit $w_i\ge0$.
Let $N$ bound the total number of vertices, edges and pairs.
For a forest $F$ on $V(G)$ write $c(F)=\sum_{g\in F}c_g$.
A pair is \emph{internal} if its ends lie in the same
component of $F$, and \emph{exterior} otherwise.
Write $k(G)$ and $k(F)$ for the respective component counts,
including isolated vertices.

Internal credits will pay for selected edges, while exterior
credits control the number of remaining components.
Indeed, summing~\eqref{gc:fr:input} over $k\ge2$ parts
of $V$ gives weight at least $2k/5-\nu/B^6$ between
parts. A bound of $\varphi k$ on exterior credit for
$\varphi<2/5$ will force $k$ small once we account for
uncredited records and temporary centers.

\Needspace{11\baselineskip}
\begin{lemma}[Pair credits]\label{gc:fr:prune}
Suppose each pair $i$ is joined in $G$ by a path of edges
of cost at most $t_i\ge0$. For any $\varphi>0$ one can
select a forest $F\subseteq G$ on $V(G)$, without knowing
the paths or the bounds $t_i$, such that
\[
 \varphi c(F)\le\sum_{i\ \mathrm{internal}}w_i t_i,
       \qquad
 \sum_{i\ \mathrm{exterior}}w_i
                  \le\varphi\big(k(F)-k(G)\big).
\]
Given the Kruskal merge trees, the selection takes linear
work in the number of vertices, edges and pairs. For integer
cost keys of polynomial range in $N$, the entire construction
takes $O(N)$ time
and space with words of $\Theta(\log(2+N))$ bits.
\end{lemma}

\begin{proof}
Run Kruskal's algorithm, making one binary merge tree per
component. Each selected edge joins two trees at a new node
$u$ of height $c_u$ equal to the edge cost. Heights are
nondecreasing toward the root. Ignore pairs with identical
endpoints, which are always internal. The lowest common
ancestor $u$ of the ends of pair $i$ has $c_u\le t_i$ since
a path of edges of cost at most $t_i$ joins them. Let $a_u$
sum the credits of pairs with that ancestor.

A merge needs $\varphi$ units of credit. Its credit can
also pay for cheaper merges below it, but we pass no
surplus up to more expensive merges. Set the shortfall
$D_u$ to zero at leaves, and at a merge of $v,w$ put
\[
                 D_u=(\varphi-a_u+D_v+D_w)_+ .
\]
Start at each root. If $D_u>0$, discard the edge at $u$
and recurse at both children. If $D_u=0$, retain the entire
subtree. This leaves a forest $F$. A pair is exterior
exactly when its merge is discarded, since deleting that
edge separates the children in the Kruskal forest.

Let $I$ be the discarded merges. They satisfy equality in
\[
                  \varphi-a_u\le D_u-D_v-D_w .
\]
Summing over $I$ leaves just the nonnegative root terms
on the right, since the first retained children have
zero shortfall. Hence the exterior credit is at most
$\varphi|I|=\varphi(k(F)-k(G))$.

On each maximal retained subtree, multiply the same inequality
by $c_u$ and sum over the merges. The root term vanishes,
and every other merge contributes
$(c_u-c_{\mathrm{parent}(u)})D_u\le0$ on the right.
The leaves contribute zero. Thus
$\varphi c(F)\le\sum_{u\notin I}c_u a_u$, giving the
internal bound by $c_u\le t_i$ for each pair credited at $u$.

Static lowest common ancestor queries~\cite{lca} supply all
credits in linear work given the merge trees. For integer
keys use Theorem~\ref{mst} or the integer algorithm
of Section~\ref{wd:section}, breaking ties by edge index.
Both give Kruskal's forest in that order. Retain
every credited pair even if parallel edges are discarded
for selection. Radix sort the forest edges by the same keys
and indices and root the forest.

Replay these edges in sorted order from singleton sets.
For each edge, the lower endpoint is still the shallowest
vertex of its set. The two representatives identify the
merge trees to join. Deactivate the lower endpoint, joining
its set to its parent's current set, and store the new node
at the surviving representative. The fixed forest permits
static tree union by Lemma~\ref{gc:or:near} in $O(N)$ work.
\end{proof}

\subsubsection{Growing one forest at given prices}

Put $b=6\log_2 B$ and let $D$ be the least power of two
at least $C_f b$ for a large fixed $C_f$. We call a record
\emph{frozen} once we stop assigning charges to it. For now,
assume the frozen records have total weight at most $3\nu/B^6$.
Each remaining record has a fixed price $\pi_e=R^{\alpha_e}$
where $R=101/100$ and $0\le\alpha_e\le4640b$ is integral.
We justify the frozen weight bound when updating prices.

For one forest we seek integer charges $0\le G_e\le Y=1024D^{21}$,
zero on frozen records, with
\begin{align}
 R\sum_e w_e\pi_e G_e&\le280\sum_e w_e\pi_e,
                                             \label{gc:fr:mean}\\
 \sum_{e\text{ crosses}}w_eG_e&\ge300
                        \quad\text{on failure}.\label{gc:fr:fail}
\end{align}
The first bound controls the charges at current prices,
omitting frozen records. The second applies to every
labeling of cost at most one for which this forest fails.

Starting with isolated vertices, perform $b$ augmentations
or stop earlier if connected. At each augmentation let
$j\ge1$ be the component count minus one and $a$ the weight
of edges of $A$ between components, including frozen records.
We aim to halve $j+a$ up to an additive $O(\nu/B^6)$.

\paragraph{Candidate edges.}
We need a lower bound on the weight supporting each
candidate edge. Otherwise the charge per record could exceed
$Y$ even if every record supporting a crossing candidate
also crosses. A heavy pair of bins can support its own
edge. We route lighter pairs through a common center so
that their weights add on the spokes.

Consider the unfrozen records joining distinct components. In each tree,
group their incidences as in Section~\ref{gc:contour} with parameter
$1/D$. The incidences have total weight at most $2a$, giving
$n_0=O(j+1+Da)=O(D(j+a))$ bins. Their representatives
belong to $V$.

Pool records with the same unordered bin pair and the same
price. At each price, a pair of weight at least $D^{-20}$
gives a direct candidate edge between its representatives.
Group the remaining pairs at that price into ranges
\[
          (2s)^{-10}\le w<s^{-10},
              \qquad s=D^2,2D^2,4D^2,\ldots .
\]
There are $O(b)$ ranges by the lower bound on record weight.
Every bin incident to a pair in such a range weighs at most
$1/D$. Indeed, a heavier bin contains just one incidence,
which would give a direct candidate. Thus on the $n_s$
incident bins these pairs form a simple graph of maximum
degree at most $(2s)^{10}/D$.

For $L=4s$ leave all bins unassigned if there are at most
$n_s L^9$ pairs. Otherwise apply Lemma~\ref{gc:group},
whose degree bound $L^{10}$ holds and whose work is now
linear in the pair count. In either case there are
$O(n_s/L^5)$ parts and $O(n_sL^9)$ pairs outside them.

Route pairs internal to each part through a new center,
with one spoke per bin from its representative. Keep
distinct bins' spokes separate even for coincident
representatives. A spoke is a candidate if the records
using it weigh at least $D^{-4}$.

The records using a candidate $g$ form its \emph{support}.
Their common price $a_g$ is its \emph{base price}. Their
total weight $m_g$ satisfies $D^{-20}\le m_g\le1$ by the
selection thresholds and the weight of an incident bin.
A record losing one spoke still supports the surviving
spoke but gives no merge credit.

\paragraph{Bounding the weight without credit.}
Give each record between old trees credit equal to its weight
if its route consists of a direct candidate or two surviving
spokes. Let $c$ count the new centers and $\ell$ denote the
total weight of records between old trees without credit. Then
\begin{equation}\label{gc:fr:loss}
 \begin{aligned}
 c&=O(n_0 b/D^{10}),\\
 \ell&\le3\nu/B^6+O(n_0b/D^2+n_0b^2/D^4)
              \le3\nu/B^6+O((j+a)/C_f).
 \end{aligned}
\end{equation}
At each of $O(b)$ prices sum $O(n_s/L^5)$ geometrically
from $s=D^2$. The weight outside the parts is
$O(n_s L^9s^{-10})=O(n_s/s)$ per range, hence $O(n_0/D^2)$
per price. Each omitted spoke loses less than $D^{-4}$,
and there is at most one spoke per bin per price and range.
Adding the frozen weight and using $n_0=O(D(j+a))$ and
$D\ge C_f b$ gives the bounds with constants independent
of $C_f$.

\paragraph{Crossing weight at a candidate edge.}
Fix a labeling of cost at most one on $A$ and an extension
to the old forest with at most two crossings. At most four
bins are mixed, each of weight at most $1/D$ since every
heavier incidence is alone. Temporarily give each incidence
the bit of its representative, even if incidences at the
same vertex now disagree. The bin graphs have total
crossing weight at most $1+4/D\le2$.

At each price and range at most $2(2s)^{10}\le L^{10}$
pairs cross. The bins incident to more than $2L^7$ crossing
pairs number at most $L^{10}/L^7=O(s^3)$. Outside these
exceptions all bins of each part agree by Lemma~\ref{gc:group}.
Give its center that bit, choosing arbitrarily if all are
exceptional. Only the analysis uses this extension.

Return to the actual vertex bits. For a crossing direct
candidate with pure bins, every supporting record crosses.
For a crossing spoke at a pure bin, a noncrossing record
must have its other bin mixed or exceptional, since otherwise
that bin has the center's bit. Each other bin supplies at
most one pair at this price and range. Thus the noncrossing
weight in the support of the spoke is at most
\[
           (4+O(s^3))s^{-10}=O(D^{-14})\le m_g/101 ,
\]
since $s\ge D^2$ and $m_g\ge D^{-4}$. Put
$\psi_g=\lceil101/m_g\rceil$ and write $e\sim g$ for
membership in the support. We have
\begin{equation}\label{gc:fr:pay}
 \sum_{\substack{e\sim g\\e\text{ crosses}}}w_e\psi_g\ge100,
 \qquad \sum_{e\sim g}w_e\pi_e\psi_g\le102 a_g .
\end{equation}
The first inequality holds for crossing candidates with
pure incident bins, since at least $100m_g/101$ crosses.
The second holds for every candidate by
$101\le m_g\psi_g\le101+m_g\le102$.

\paragraph{The cost of a mixed bin.}
A mixed bin need not supply enough crossing weight, but
its span contains an earlier forest edge that crosses. Whenever we select
an edge, mark every earlier forest edge on the spans of
its incident bins. We will triple the charge of a marked
edge, regardless of how often it is marked. To pay for
the two extra copies of its base price, assign bin $z$
the reserve $T_z=2\sum_{g\text{ on the span of }z} a_g$,
counting traversals. Give candidate $g$ selection cost
$a_g$ plus $T_z$ for each incident bin $z$. Every edge
on the route of a credited record $e$ between bins $z,z'$
then costs at most $\pi_e+T_z+T_{z'}$.

\paragraph{Joining the components.}
In Lemma~\ref{gc:fr:prune} choose $\varphi=3/8<2/5$.
This leaves room for the reserves since
$102R/\varphi=274.72<280$. Use the candidate graph on
the contracted old trees and new centers. Each credited
record $e$ specifies its two old trees, credit $w_e$
and path bound $\pi_e+T_z+T_{z'}$. Insert the selected
edges at their prescribed vertices and remove isolated
centers. A cycle would contract to a nonempty closed
trail in the selected forest. Since representatives
belong to $V$, centers remain independent and every
component meets $V$.

Let $j'$ be the new component count minus one and $a'$
the remaining weight between components. Then
\[
            (2/5)j'\le a'+\nu/B^6,\qquad
            a'\le(3/8)(j'+c)+\ell .
\]
Sum~\eqref{gc:fr:input} over the components restricted
to $V$ for the first bound, or use $j'=0$ directly.
For the second apply the exterior credit bound before
discarding isolated centers, when there are at most
$j'+1+c$ components. The candidate graph has at least
one, and the uncredited records weigh at most $\ell$.
Subtracting gives $j'/40\le\nu/B^6+3c/8+\ell$.
By~\eqref{gc:fr:loss} and $n_0=O(D(j+a))$, both $j'$ and
$a'$ are $O(\nu/B^6)+O((j+a)/C_f)$. Choose $C_f$ large
enough that
\[
                   j'+a'\le(j+a)/2+O(\nu/B^6).
\]
Initially $j+a\le5\nu$. After $b$ steps $j+a=O(\nu/B^6)$
since $2^b=B^6$, and at earlier termination $j+a=0$.
Adding one to count components preserves the bound since
$\nu\ge B^6$.

\subsubsection{Charging the records of the active graph}

For one forest we have bounded the number of trees and
the weight between them. We now prove the upper bound~\eqref{gc:fr:mean}
on charges at the current prices and the lower bound~\eqref{gc:fr:fail}
on charges to crossing records when the forest fails.
First we bound the selection costs, including the reserves for
marked edges.

Let $E$ be the total selection cost for one forest.
By Lemma~\ref{gc:fr:prune} the internal credits over all
augmentations contribute at least $(3/8)E$ in terms
$w_e(\pi_e+T_z+T_{z'})$. A record contributes only
when its ends first enter the same component. Hence the
price terms sum to at most $\sum_{e\text{ unfrozen}}w_e\pi_e$.

In one augmentation any bin $z$ with a nonempty span
weighs at most $1/D$, so its credits contribute at most
$T_z/D$ in reserves. The spans traverse each old edge at
most twice, counting twice its base price per traversal.
Old base prices sum to at most $E$, giving at most $4E/D$
per augmentation. Since $b/D\le1/C_f$, we have
\[
    E\le(8/3)\left(\sum_{e\text{ unfrozen}} w_e\pi_e+4E/C_f\right).
\]

Charge $\psi_g$ to each record supporting a selected edge
$g$, tripled for a marked edge. Each record belongs to at
most two supports per augmentation, so its total charge
is $G_e\le6b\cdot102D^{20}\le Y$.
The selection costs include every base price and two extra
copies for every marked edge. Indeed, assign the two copies
to one later selected edge witnessing the mark. Distinct
marks use distinct traversals even in the same reserve.
Thus $R\sum_{e\text{ unfrozen}}w_e\pi_e G_e\le102R E$
by~\eqref{gc:fr:pay}, proving~\eqref{gc:fr:mean} since
for $C_f\ge1024$,
\[
           102R\,\frac{8/3}{1-32/(3C_f)}\le280 .
\]

\paragraph{Why failure costs at least $300$.}
Now fix a labeling of cost at most one. Extend it to the
temporary centers one augmentation at a time by the rule
for~\eqref{gc:fr:pay}. Stop at the first step where a
selected edge uses a mixed bin, even if that edge does
not cross, or where at least three forest edges cross.
Each step thus starts with at most two crossings.

If a mixed bin is used at that step, its span contains an
earlier crossing edge selected with pure bins. This marked edge
contributes at least $3\cdot100=300$ by~\eqref{gc:fr:pay}.
Otherwise three crossing forest edges contribute at least $100$ each.
Contributions add even for a record in several supports.
If neither event occurs, the extension crosses at most two
forest edges. This proves~\eqref{gc:fr:fail}.

\paragraph{From one forest to a list.}
For one forest at fixed prices, \eqref{gc:fr:mean} controls
a sum over records. To apply~\eqref{gc:fr:fail}, it suffices
to keep the mean charge over the forests below $300$ on \emph{each}
record. We build $h_0=16bY$ forests, starting each cumulative charge
$z_e$ at zero.
Before each forest, set $\alpha_e=\lfloor z_e/Y\rfloor$
and $\pi_e=R^{\alpha_e}$ on unfrozen records. Afterwards,
add $G_e$ to $z_e$ and freeze the record if $z_e\ge290h_0$.
Thus $\alpha_e<290h_0/Y=4640b$ whenever we need a price,
and $z_e\le290h_0+Y$ since frozen records incur no further
charges.

We must keep the frozen weight at most $3\nu/B^6$.
Initially it is zero. Suppose that the bound holds before
a step. In the potential $\Phi=\sum_{e\in E(A)}w_e R^{z_e/Y}$,
the terms for previously frozen records stay fixed. For
each other term we have
$\pi_e\le R^{z_e/Y}\le R\pi_e$ and by convexity
$R^{G_e/Y}\le1+G_e/(100Y)$ since $0\le G_e/Y\le1$.
Thus the new potential satisfies
\[
 \Phi'-\Phi\le
 \frac{R}{100Y}\sum_{e\text{ unfrozen}}w_e\pi_eG_e
 \le \frac{280}{100Y}\Phi
\]
by~\eqref{gc:fr:mean}. Starting with $\Phi\le3\nu$, we
obtain $\Phi'\le3\nu\exp(2.8j/Y)$ after step $j\le h_0$.
Each record frozen by then contributes at least
$w_eR^{290h_0/Y}$. Their total weight is at most
\[
       3\nu\exp\big((2.8-290\ln R)h_0/Y\big)\le3\nu/B^6 ,
\]
since $\ln R\ge1/101$ and $16(290/101-2.8)>1>\ln2$,
while $h_0/Y=16b$ and $B^6=2^b$. This proves the weight
bound by induction.

Each record has mean charge $z_e/h_0\le290+Y/h_0<300$.
By the averaging argument at the start of this section
and~\eqref{gc:fr:fail}, every labeling of active cost at
most one extends with at most two crossings in some forest.
The bits at temporary centers can depend on the labeling.
Three fixed choices per forest suffice to remove them.

\Needspace{5\baselineskip}
\begin{lemma}[Removing temporary centers]\label{gc:fr:suppress}
Given a forest constructed above, one can form in linear
time three forests on $V=V(A)$ inducing the same component
partition on $V$ as the given forest. For every labeling
of $V$ that extends to the given forest with at most two
crossings, at most two edges cross in at least one of the
three forests.
\end{lemma}
\begin{proof}
Remove temporary centers of degree one and replace each
of degree two by an edge between its neighbors. This
preserves the components on $V$ and cannot increase the
number of crossings. If the new edge crosses, at least
one of the two edges it replaces crossed as well.

At every remaining temporary center, number three incident
edges from one to three. For $j=1,2,3$, contract edge $j$
at every such center. No two centers are adjacent, so each
contracts to a vertex in $V$ and no two vertices of $V$
are identified. Each construction takes linear time. In
an extension with at most two crossings, at most two indices
occur on crossing edges across all centers together. A remaining
index contracts only edges joining equal bits.
\end{proof}

\subsubsection{Implementation and final load bounds in \texorpdfstring{$A$}{A}}\label{prices:impl}

Pool records by unordered bin pair and price exponent
using integer sorting. Finding a pair's weight range takes
$O(b)$ doublings and comparisons. Over all prices and ranges
the total number of incident bins is at most twice the
number of pairs. We apply Lemma~\ref{gc:group} only when
its work is linear in the pair count. Compute $\psi_g$ by binary search for
selected edges, comparing multiples of $m_g$ in original
units with $101U$. Multipliers up to $102D^{20}$ suffice.

Put $N=\nu+p$. The recurrence gives
$\sum(j+a)=O(\nu+b\nu/B^6)=O(\nu)$ over the augmentations,
so temporary centers use $O(\nu)$ space by~\eqref{gc:fr:loss}.
Each record supplies at most two incidences, two candidates
and one credited pair per step. Clear the fixed denominator
of $\varphi$ in the credit tests. After multiplying all prices
by $100^{4640b}$, the selection costs use $O(b+\log(2+N))$ bits
(Appendix~\prooflocation{app:prices}). Since $\nu\ge2^b$,
the keys have polynomial range in $N$. With a large enough
constant multiple of $N$ as the size bound,
Lemma~\ref{gc:fr:prune} takes $O(N)$ time per step.

Scan each span once for reserves. For marking, flag the
bins incident to selected edges and scan each flagged span
once. Each pass visits a tree edge at most twice. Retain
the selected supports until the forest is complete, at
most $2bp$ record occurrences. Only the analysis uses the
potential. For all $h_0=O(b^{22})$ forests the time and
space are $(\nu+p)(1+\log B)^{O(1)}$.

\begin{proof}[Completion of the proof of Theorem~\ref{gc:forestlemma}]
Apply Lemma~\ref{gc:fr:suppress} to each forest. For each
of the three results, collect \emph{all} records of $A$
internal to its trees, including frozen and uncredited
records and those made internal by later augmentations.
Apply Theorem~\ref{ft:loads} to the entire forest with
these lists at unit $U$.

After removal of the centers, each labeling of active cost
at most one crosses at most two edges in some forest. Its
internal cost is at most one, so some replacement preserves
it on monochromatic classes with at most two crossings.
Each replacement retains the components on $V$,
so the weight between trees is unchanged. Its loads count
all internal records and are at most $122$. Both steps take
linear time per forest and give
$h\le3\cdot65 h_0=O((1+\log B)^{22})$ entries in all.
\end{proof}
\endgroup
\begingroup
\subsection{Choosing terminals for the deferred edges}\label{gc:projection}

The list of forests is now fixed. Lemma~\ref{gc:projectionlemma}
asks for one map from deferred endpoints to terminals,
chosen before we know which entry works for a given labeling.
We keep each endpoint in the same tree in every entry and
bound the weight moved across \emph{each} forest edge.
For a labeling $y$ of active cost at most one we can then choose
$\sigma$ with $t_\sigma(y)\le2$ and consider just those crossings.

At level $i$ write $B=B_i$, $\nu=\nu_i$. We cut a few edges
of each forest so that little demand lies below any remaining
edge within its piece.

\subsubsection{Counting blocks of a common refinement}

Two vertices can share a terminal if they lie in the same
piece in every forest. Here and in Section~\ref{gc:cells}
we bound the size of a common refinement by the weight
between blocks. Suppose $f>0$ and $D_{\rm def}\ge0$ satisfy
$\sum_{X\in\mathcal Q}(f-A(X))_+\le D_{\rm def}$ for every
partition $\mathcal Q$ of $V(A)$ into at least two parts.
If a family of partitions has total crossing weight $E$,
its common refinement $\mathcal P$ satisfies
\begin{equation}\label{gc:refine}
 \operatorname{cross}_A(\mathcal P)\le E,\qquad
 |\mathcal P|\le 1+(2\operatorname{cross}_A(\mathcal P)+D_{\rm def})/f .
\end{equation}
Each edge between blocks crosses at least one input
partition. For at least two blocks, summing their boundary
weights counts the crossing weight twice, and adding the
shortfalls gives at least $f|\mathcal P|$. The extra one
covers a single block.

By~\eqref{gc:fr:input} we may take $f=4/5$ and
$D_{\rm def}=d(V)$ since each shortfall is at most $d(X)$.
If every nonempty proper set avoiding $t$ fixed terminals
has boundary weight at least $f$, take $D_{\rm def}=ft$,
since at most $t$ blocks meet terminals.

\begin{proof}[Proof of Lemma~\ref{gc:projectionlemma}]
In one header scan, count the deferred incidences at
each $x$, including both ends of loops. Their demand is
$d_x=2^{114}B^{-100}\operatorname{count}(x)$, zero at
new centers. Write $E_d=\sum_{x\in V}d_x\le2\nu/B^6$.
In each entry, sum the demands of vertices in each class.
Root its trees. In postorder, accumulate each class's demand
and the residuals from its children. When a nonroot residual
exceeds $B^{-4}$, cut the edge above it and pass zero instead.
The detached demands are disjoint, so we cut at most
$B^4 E_d\le2\nu/B^2$ edges. Below any uncut edge the demand
on the descendant side \emph{within its piece} is at most
$B^{-4}$, the bound on the residual passed at that edge.

For each entry, the weight between pieces is at most
$\xi_\sigma+122 B^4 E_d$, since every separated record
internal to a tree contributes to the load of a deleted
edge. Form the partitions on $V$, including the current
centers, and refine them by successive integer sorts on pairs
of block indices. Use~\eqref{gc:refine} with $f=4/5$ and
$D_{\rm def}=E_d$. Since $\xi_\sigma=O(\nu/B^6)$, the
common refinement has $O(h\nu/B^2)$ blocks.

The bound on demand leaving a subtree does not yet control
what enters it. In each block, divide the vertices of positive
demand into groups of $B^2$, allowing a shorter last group.
Map each group to a member $x$ of largest incidence count.
It receives demand at most $B^2d_x$ and belongs to $X_i$
since its demand is positive. There is at most one short
group per block and $O(\nu/B^2)$ full groups in all, giving
$O(h\nu/B^2)$ terminals.

Now take a labeling $y$ of active cost at most one and choose
$\sigma$ with $t_\sigma(y)\le2$. An endpoint and its representative
lie in the same piece of this forest. If their bits differ,
the path between their classes contains an edge joining
opposite bits. Within this piece the demand originating on
the descendant side of that edge is at most $B^{-4}$. Summing $B^2d_x$ over
representatives on that side bounds the demand mapped
there by $B^2\cdot B^{-4}=B^{-2}$.
Counting both directions for at most two such edges bounds the
total weight of incidences changing bit by
\[
                 2(B^{-4}+B^{-2})\le\eps_i/8
                    \qquad (B\ge32).
\]
Both ends of a loop have the same representative.

For the residual tests, compare $2^{114}$ times the incidence
count with $B^{96}$. The tree traversals and sorts take
$O(|V|)$ time and space per entry. One linear pass forms
the groups. The second header scan applies the map, composed
in the recursion with the map to quotient blocks.
\end{proof}
\endgroup

\begingroup
\def\eps{\varepsilon}\def\PP{\mathcal P}\def\QQ{\mathcal Q}
\def\cross{\operatorname{cross}}
\subsection{A common quotient and the expansion of its orders}\label{gc:cells}

We now prove Theorem~\ref{gc:ce:main}. On descent we have
the active graph $A$ with $n$ vertices, $p$ records, terminals
$\mathcal T$ and $h$ entries. Each entry consists of a partition
into classes and a forest on the classes. We seek one partition
$\PP$ of $V(A)$ so that every labeling of cost at most one
has a replacement constant on its blocks. The replacement
must preserve the terminal bits and may increase the active
cost by at most $16\eps$, where $\eps=1/\kappa$.

Fix an entry $\sigma$ and consider labelings $y$ constant on
its classes with $t_\sigma(y)\le2$.

\begin{definition}
In a partition of a tree into subtrees, we call each part
a \emph{cell}. We designate one or two vertices of each cell
as its \emph{boundary vertices}. Every vertex of the cell
with a tree neighbor outside the cell must be designated.
\end{definition}
With at most one crossing inside each cell, the crossings
can move independently. If both lie in one cell, moving one
can change the cost of moving the other. We then replace the
labeling of the whole cell, keeping the boundary labels fixed.
These cases give two partitions $\QQ_1,\QQ_2$ per entry.
We take their common refinement over all $h$ entries as $\PP$.

Only on return do we receive a graph $N$ on $\mathcal T\cup D$
and orders covering cuts of weight at most $W+16\eps$ in
$(A+N)/\PP$. We must recover all cuts of weight at most $W$
in $A+N$, where $W+16\eps\le1$ and every cut weighs at least
$r>4/5$. In a trial, $A=A_i$ already includes the current
centers $\mathcal D_i$, whereas $D$ consists of later centers
and $A+N=S_i$ by~\eqref{gc:returns}. Every restriction of
the child orders keeps all of $D$.

If $A$ has no vertices, use the empty partition. The
supplied orders on $D$ then already suffice. Assume henceforth
that $A$ is nonempty.

\subsubsection{Moving endpoints of active edges within one forest}
Fix $\sigma$ and contract its classes to vertices, marking
as terminals the classes meeting $\mathcal T$. We consider
only labelings constant on each class. Root the
trees. Let $c$ count them, $\xi$ be the weight between them
and $b=|\mathcal T|+c+\kappa\xi$, where $\eps=1/\kappa$.

To limit the number of positions that must keep their
bits, we group the endpoints of active edges between trees and
then those of edges between cells in the same tree. The resulting
graph $G$ depends on $\sigma$. The recursion contracts
$A$ itself.

In each pass, group the selected incidences in each tree
or subtree as in Section~\ref{gc:contour} with parameter $\eps$.
If $s'$ tree edges cross, at most $2s'$ bins are mixed, each of
weight at most $\eps$. Moving the incidences to their
representatives can change the cost by at most $2s'\eps$
in either direction. To prevent any decrease, add an edge
of weight $2\eps$ along each edge of the tree or subtree,
even if one is already present. These edges contribute
exactly $2s'\eps$, giving a net increase between zero and
$4s'\eps$.

\paragraph{Dividing a tree into cells.}
First consider edges between trees. Move each endpoint
within its own tree. Distinguish the roots, terminal vertices
and new endpoints. There are $O(c+|\mathcal T|+\xi/\eps)
=O(b)$ distinguished vertices since the incidences weigh
$2\xi$. In each tree mark these vertices and all branching
vertices of the minimal subtree spanning them.

Each marked vertex forms a cell with its branches outside
the subtree. It is the sole boundary vertex of its cell,
even if the cell is the whole tree.

The nonempty interior of each path between successive marks,
together with its branches outside the subtree, forms another
cell. Such a cell contains no distinguished vertex. Exactly
two tree edges leave it, one at each end of the path interior.
Their endpoints in the cell are its boundary vertices, which
coincide if the path has only one interior vertex.
Removing the cell leaves two components, one at each end.

Root each cell at its boundary vertex nearest the tree root.
Suppressing unmarked vertices of degree two in the spanning
subtree and summing degrees gives $O(b)$ cells and $O(b)$
tree edges between cells.

\paragraph{Edges between cells of the same tree.}
Within each tree the first pass added only compensating
edges, so each tree edge between cells has load at most
$131+2\eps$. The total weight between cells of the same
tree is therefore $O(b)$ over the forest, since every path
between distinct cells uses at least one such tree edge.

In the second pass, move the ends of these original edges
within their respective cells. The endpoints of edges
between trees stay at marked vertices. Keep the first compensating edges and add edges
of weight $2\eps$ along tree edges inside cells. The resulting
graph $G$ has weight $O(b)$ between cells, including $\xi$.
There are $O(b+b/\eps)=O(\kappa b)$ bins in this pass,
so all distinguished vertices, boundary vertices and endpoints
of edges between cells number $O(\kappa b)$ in total.
For any labeling $y$ of the classes with $s'$ forest edges crossing,
\begin{equation}\label{gc:ce:dom}
                    A(y)\le G(y)\le A(y)+8s'\eps .
\end{equation}
Here $A(y)$ assigns each vertex the bit of its class.
Each pass adds at most $4s'\eps$, since the second counts
only crossings inside cells.

Within a tree with $s'$ crossings, the original internal
cost is at most $131s'$, since the path of each graph edge
joining opposite bits uses a tree edge joining opposite bits.
The first pass adds just $2s'\eps$
to this cost and the second at most $4s'\eps$. Taking
$s'=1$ on each fundamental cut gives loads at most
$131+6\eps<132$ in $G$, excluding edges between trees.

\paragraph{The cuts to recover on return.}
For the analysis, fix $N,W$ as in part~(ii). In $G+N$,
attach terminal endpoints of $N$ to their classes, keep
$D$ separate and discard loops. A \emph{target} for $\sigma$
is a cut of $A+N$ of weight at most $W$ that is constant on
each class and crosses at most two forest edges. Every cut
of $A+N$ of weight at most $W$ is a target for some $\sigma$
since its restriction to $A$ costs at most one.

By~\eqref{gc:ce:dom} every target weighs at most
$W^+=W+16\eps\le1$ in $G+N$. The two passes can use the
whole allowance, so our replacements will not increase
this cost. Conversely every cut of $G+N$ lifts to a cut of
$A+N$ of no greater weight, hence weighs at least $r$.
Each side of a target is therefore connected in the
positive support of $G+N$, since two components would
contribute at least $2r>W^+$ to its boundary.

\subsubsection{The cost of a labeling of one cell}
Fix a cell and consider only edges of $G$ internal to
its tree. Contract each component outside the cell to the
boundary vertex where it attaches. The resulting cost function
$q$ gives the cost within the tree when every outside component
has the label of the corresponding boundary vertex throughout. This holds
in particular when both crossings lie in the cell. A crossing
outside can make the actual cost differ from $q$.

Any nonempty subset of the cell avoiding its boundary vertices
has $q$-cost at least $r$. It contains no terminal or endpoint
of an edge between trees. Isolating it in $G$ therefore
costs exactly its $q$-cost, and we can apply~\eqref{gc:ce:floor}
and~\eqref{gc:ce:dom}.

For tree edges inside the cell, the loads $d_e<132$ and the
weights $p_{ef}$ are the same for $q$ and for the whole tree
in $G$, since contraction preserves the part of each path in
the cell. Compute the loads on all tree edges, including those
between cells, by attaching each vertex label at a new leaf
and using Lemma~\ref{ch:turn} with linear
preprocessing for lowest common ancestors~\cite{lca}.

Only cells with two distinct boundary vertices need explicit
graphs for $q$. Copy each edge internal to the tree into the
graph of each such cell containing an endpoint, once if both
lie in that cell. Map an outside endpoint to the corresponding
boundary vertex by subtree intervals. Of the edges with both ends
outside, only those joining the two outside components matter.
The load on the tree edge leaving the cell toward the root
counts these and the edges from the upper component to the
cell. Subtract the latter, already copied, and put the difference
on one edge between the two boundary vertices.
Each record enters at most two such graphs and each graph
needs one subtraction, giving linear time and space.

\Needspace{10\baselineskip}
\begin{lemma}[Orders within a cell]\label{gc:ce:local}
For fixed $\sigma$ one can construct, independently of $N$ and
$W$, a bounded list of circular orders on each cell with
the following properties.
\begin{enumerate}
\item For every $N,W$ as in Theorem~\ref{gc:ce:main}(ii),
the list displays every nonconstant restriction of a target
cut to the cell.
\item If a labeling assigns opposite bits to the two boundary
vertices and crosses at most two tree edges of the cell,
the list displays a separation with the same boundary labels
and no greater $q$-cost.
\end{enumerate}
All lists together take linear time and space for this $\sigma$.
\end{lemma}
\begin{proof}
Apply Lemma~\ref{ft:traffic} to the internal edges of each
tree at load bound $132$ and $\rho=1/4$, taking the unique
order for an isolated vertex. Restrict the orders to each
cell. Give every vertex in each outside component the label
of the boundary vertex where it attaches. This adds no crossings,
so the restrictions display every fundamental cut and every
cut crossing exactly two tree edges $e,f$ with $p_{ef}\ge1/4$.

In each cell consider the path between its boundary vertices,
of length zero for a single boundary vertex. These paths are
disjoint. Add a depth-first preorder that visits the child
along each path last. The branches at each path vertex form
a consecutive block with it, and the blocks occur in path
order. Thus any cut crossing just two edges of this path
and no other tree edges in the cell is also displayed.

If the orders miss a nonconstant labeling with at most two
crossings, it crosses two edges $e,f$ with $p_{ef}<1/4$,
one of them, say $f$, off the path. The descendant side of
$f$ contains no boundary vertex, so $d_f\ge r$. Flipping it
preserves the boundary labels and leaves the displayed fundamental
cut of $e$. The saving in $q$ is
\[
      (d_e+d_f-2p_{ef})-d_e>r-1/2>1-r .
\]
This gives part~2. For a target, both crossings would be
in this cell, so each outside component has the label of
the vertex where it attaches. The flip fixes the bits at terminals and at the ends
of all edges between trees, saving the same amount in $G+N$.
The ends of $e$ still differ, giving a cut of weight below
$r$ from one of weight at most $W^+\le1$, a contradiction.
\end{proof}

\paragraph{A side confined to one cell.}
Call a side \emph{local} if it lies in a single cell
and omits the root of the cell. Open each cell order at the root.
By Lemma~\ref{gc:ce:local}, a local side of a target is
a linear interval on one such list. For each index,
concatenate the corresponding lists and append $D$ in
any order, padding shorter families by repetition.
These orders cover every target with a local side.

\subsubsection{Two partitions before recursion}

For each labeling $y$ with $A(y)\le1$ and $t_\sigma(y)\le2$,
we need a replacement preserving terminal bits at no
greater cost in $G$. We construct both partitions before
seeing $N$. For $\QQ_1$ we keep fixed every endpoint of
an edge leaving a cell. For $\QQ_2$ we need only fix the
boundary vertices.

\paragraph{At most one crossing inside each cell.}
We mark vertices again, now within each cell. Mark its
boundary vertices and the endpoints of edges between cells.
This includes the cell root and every distinguished vertex.
Mark also the branching vertices of the minimal subtree
spanning these marks.
There are $O(\kappa b)$ marks in all. Call each path between
successive marks in this subtree a \emph{segment} and orient
it away from the cell root. Attach each branch outside the
subtree to its incident vertex in the subtree.

If the only crossing inside a cell lies on such a branch,
give the whole cell its root's bit. The marks keep their
bits, so edges leaving the cell contribute as before and
the internal cost drops to zero. For a target, the branch
beyond the crossed edge contains all vertices of its bit in the
cell. No edge of $G+N$ leaves the cell from that branch,
since each such endpoint is marked. By connectivity the
branch is an entire side, already covered as a local side.

On a segment, give each gap the load $d_e$ of its tree edge
$e$. To move a crossing from $e$ to $f$, flip the intervening
vertices and their attached branches. All marks keep their
bits. In both $G$ and $q$ only edges internal to the cell
can change their contribution. The two assignments give
fundamental cuts in $q$, so
\[
  \text{change in }G=\text{change in }q=d_f-d_e .
\]
This holds even with a crossing elsewhere in the tree.
Changes in different cells add.

\paragraph{Both crossings within one cell.}
Each outside component now has the label of the boundary
vertex where it attaches. Changing the cell with the boundary
labels fixed changes the full cost by exactly the change in $q$,
since terminals and endpoints of edges between trees keep their
bits. If all boundary vertices have the same bit, use it
throughout the cell, which cannot increase the cost.
For a target, the vertices of the opposite bit in the cell
form a local side by connectivity.

Now let $C$ be a cell whose upper and lower boundary vertices
$u,v$ have opposite bits. Find a cheapest displayed set
$Z_C$ containing $u$ and omitting $v$ in the local orders,
using $q$. Open each order at $v$. For $u$ at position
$k_u$, minimize over $i\le k_u\le j$ by the restricted sweep
of Lemma~\ref{ch:sweep} and take the best over all orders.

A fundamental cut on the path from $u$ to $v$ is displayed,
so $q(Z_C)<132$. By Lemma~\ref{gc:ce:local}, $Z_C$ costs
no more than any cut separating $u$ and $v$ that crosses
at most two tree edges in $C$, even if $Z_C$ itself crosses more.

\paragraph{Separating $u$ and $v$ at cost below $r$.}
On return we can recover a separation of $q$-cost at
least $r$ by two paths of total crossing weight $r$.
For a separation of cost below $r$, this could increase the cost.
Instead we locate each such separation by one gap in a common list.

Consider the nonempty sets displayed on the local orders
that omit $v$ and cost strictly less than $r$ in $q$.
All contain $u$, since a set missing both $u$ and $v$ costs at
least $r$. If $X,Y$ were incomparable, both differences
would be nonempty and omit $u,v$. Posimodularity gives
\[
  2r\le q(X\setminus Y)+q(Y\setminus X)\le q(X)+q(Y)<2r .
\]
Thus these sets are nested even across orders. Apply
Lemma~\ref{gc:atoms:one} with $o=v$ and the strict test
$q<r$ on each order. The two lists already contain every
qualifying interval, since closure under unions and
intersections of overlapping sets adds nothing. Store each
cost on selection. At equality the strict contradiction
fails, so we include equality in the two-path case.

Sort vertices by decreasing number of listed sets containing
them. Compute these counts by interval differences on each order
and sum by vertex. Each listed set is then a prefix, since each
member belongs to strictly more sets than any nonmember.
Give the gap after each such prefix its $q$-cost and merge
the parts across the other gaps. Repetitions mark
the same gap by cardinality, with the same cost. If any displayed separation
of $u$ and $v$ has $q$-cost below $r$, then $q(Z_C)<r$ by
minimality, so the list contains $Z_C$. Otherwise use just
$Z_C,C\setminus Z_C$ with gap cost $q(Z_C)$. In either case
the first part contains $u$ and the last contains $v$.

\paragraph{Which gaps to retain.}
A segment gap for $\QQ_1$ specifies one crossing. A gap in
the list for $C$ in $\QQ_2$ specifies an entire cut separating $u$ and $v$.
In either list, retain a cheapest gap $j$, choosing the
gap of $Z_C$ for $\QQ_2$ even on ties.

This one gap suffices on descent. To recover a different
gap on return we need two alternatives differing on one
block. Retain also a cheapest
gap on each nonempty side of $j$. For any $k<j$, the gap
$s$ retained on the left and $j$ both cost at most as much
as $k$, even if $k<s<j$. The right side is symmetric.
Figure~\ref{fig:transition} shows how to recover a crossing
outside both retained gaps.

\paragraph{The two partitions.}
For $\QQ_1$ cut the forest at every tree edge between cells
and at the retained segment gaps. The remaining components
are its blocks. For $\QQ_2$ split the ordered list of each
cell with two boundary vertices at the retained gaps.
Take one block for each cell with a single boundary vertex. Then
\[
 |\QQ_1|+\cross_G(\QQ_1)=O(\kappa b),\qquad
 |\QQ_2|+\cross_G(\QQ_2)=O(b).
\]
Indeed, $\QQ_1$ cuts at most three tree edges on each
of $O(\kappa b)$ segments. Every graph edge separated
inside a cell uses such an edge of load below $132$.
For $\QQ_2$, at most three separations of $q$-cost below
$132$ divide each such cell into at most four blocks and account
for every graph edge separated inside the cell. Both bounds
include the $O(b)$ weight between cells.

With at most one crossing inside each cell, remove crossings
on branches and move those on segments to minimum-cost gaps.
Every tree edge between cells already joins distinct blocks
of $\QQ_1$. With both crossings in one cell, use $\QQ_2$.
Make the cell constant if its boundary labels agree, and
use $Z_C$ or its complement to match them otherwise.
In either case the result
is constant on the chosen partition, keeps every terminal
bit and costs no more in $G$. Erasure may leave a constant
labeling, sufficient on descent. In a target any erased
side is local.

\subsubsection{Common refinement and expansion}

We can choose the replacement separately for each cut of
active cost at most one and still contract the same blocks.
Pull both partitions of every entry back to $V(A)$ and
refine them by successive integer sorts on pairs of block
indices. Each partition has crossing weight in $A$ at
most that in $G$ by summing~\eqref{gc:ce:dom} over its
blocks and dividing by two. Use~\eqref{gc:refine} with
$f=r$ and $D_{\rm def}=r|\mathcal T|$, since
\eqref{gc:ce:floor} holds for proper blocks missing the terminals.
The common refinement $\PP$ satisfies
\[
 \cross_A(\PP)=O\left(\kappa\sum_{\sigma=1}^h
                    (|\mathcal T|+c_\sigma+\kappa\xi_\sigma)\right),\qquad
 |\PP|\le1+|\mathcal T|+2\cross_A(\PP)/r .
\]
For each $\sigma$, save the two partitions, cells, boundary vertices, local
orders and lists with their retained gaps. A representative
of each block of $\PP$ gives its image in each coarser
partition. Repeating the deterministic construction recovers
all these data within the same time and space bounds.

Given $A(y)\le1$, choose $\sigma$ with $t_\sigma(y)\le2$.
The replacement on
$\QQ_1$ or $\QQ_2$ lifts to a labeling $\widetilde z$
of $V(A)$ constant on $\PP$ and preserving every terminal
bit. For its induced block labeling $z$,
\[
 (A/\PP)(z)=A(\widetilde z)\le G(\widetilde z)
              \le G(y)\le A(y)+16\eps.
\]
In applying~\eqref{gc:ce:dom} we use $t_\sigma(y)\le2$ only
for the original labeling. The replacement $\widetilde z$
may cross more than two forest edges. A constant $y$ needs no change. This proves
part~(i) without using $N$ or $W$.

\paragraph{Four cases for recovering a cut on return.}
We now receive $N$ and child orders covering all cuts of
weight at most $W^+=W+16\eps$ in $(A+N)/\PP$. Add an
arbitrary order if the list is empty. For every entry,
make all four constructions below. To check coverage, take
a target and use the first applicable row.
\begin{center}
\begin{tabular}{@{}p{.43\linewidth}p{.48\linewidth}@{}}
\toprule
Target cut & How to display it\\
\midrule
One side is local & Concatenate the cell orders.\\
At most one crossing inside each cell & Use $\QQ_1$ to recover
the position of each movable crossing.\\
Two crossings in one cell, $q$-cost $<r$ & Use $\QQ_2$ to recover
one gap separating the boundary vertices.\\
Two crossings in one cell, $q$-cost $\ge r$ & Use $\QQ_2$ to retain
the boundary vertices. Two paths give positions for the two arcs
of a cell order.\\
\bottomrule
\end{tabular}
\end{center}
In the last two rows the cell must have two distinct boundary
vertices with opposite bits. Otherwise the cut has a local side.

\paragraph{Restricting the child orders to a coarser partition.}
Use $\QQ=\QQ_1$ in the second row and $\QQ=\QQ_2$ in the third.
Choose one $\PP$-block per $\QQ$-block as its representative, keeping
the same representatives and all of $D$ in every child order.
Identify each representative with its $\QQ$-block.
Each cut of $(A+N)/\QQ$ lifts to one of the same weight
on $(A+N)/\PP$, and deleting positions preserves
consecutiveness. Hence the shortened orders cover every
cut of $(A+N)/\QQ$ of weight at most $W^+$. In particular,
if a replacement cut keeps the blocks of $\QQ$ intact and
weighs at most $W^+$ in $G+N$, it occurs in a shortened
order since its weight in $A+N$ is no greater
by~\eqref{gc:ce:dom}.

A one-vertex quotient needs only its unique order.
Otherwise each cut weighs at least $r$, since it lifts
to $A+N$. Apply Theorem~\ref{gc:or:variation} to the
shortened orders on $(A+N)/\QQ$ at threshold $W^+$ and
factor $1/r$. Choose for $o$ the block of any tree root.
The target may divide this block, but the root is a boundary
vertex and every replacement gives its block the root's bit.
In the second row, the replacements agree on the blocks
containing the ends of each segment. In the third, they agree
on the blocks containing the cell's two boundary vertices.
Only the intervening blocks can vary.

Having put the alternatives in one order, we need to
orient each inserted list without knowing the cut.
The rule for one crossing in Section~\ref{overview:path}
extends to two simultaneous insertions.

\Needspace{12\baselineskip}
\begin{lemma}[Expanding a transition]\label{gc:ce:transition}
Let a circular order have $k\in\{1,2\}$ free positions and
fixed bits $x_a$ elsewhere, with both bits present. Suppose
the order displays both completions in $\{0,1\}$ if $k=1$,
or both completions in $\{01,10\}$ if $k=2$.
\begin{enumerate}
\item The fixed positions form two constant runs. The free
positions lie at distinct transitions between them.
\item For each free position choose two fixed positions $a,b$
with $x_a\ne x_b$ and integers $s,t\ge0$. Writing $x^j$
for $j$ copies of bit $x$, replace the free position by
\[
  \begin{cases}
      x_b^t\,x_a^s &\text{if $a$ precedes $b$ clockwise from that position},\\
      x_a^s\,x_b^t &\text{otherwise}.
  \end{cases}
\]
All choices may be made independently. The resulting order
displays the new labeling.
\end{enumerate}
\end{lemma}
\begin{proof}
Deleting the free positions leaves two constant runs.
Now fix a free position and delete just the other one, if present.
Between equal fixed bits the remaining free position could take
only that bit, so it must lie at a transition. In a single
gap from $0$ to $1$, two free positions could carry $01$
in that order but not $10$. The reverse holds at the other
transition, so the gaps are distinct.

The first of $a,b$ encountered clockwise lies in the
following run. End the list on that side, reversing it if
$a$ comes first. Each gap then has exactly one change
between its fixed neighbors, even for an empty list.
Cyclic indices give constant work per orientation.
\end{proof}

\paragraph{Expanding a block into a list.}
In the second row of the table each crossing inside a cell lies
on a segment, since a crossing on a branch would give a local side.
In the third row the cut separating the boundary vertices appears
in the nested list by Lemma~\ref{gc:ce:local}. Write $x_0,\ldots,x_l$
for the parts along a segment of $\QQ_1$ or in the ordered
list for a cell of $\QQ_2$. On a segment each part includes
the branches at its path vertex. The first and last parts contain
the ends of the segment or the two boundary vertices of the cell.
Gap $k$ precedes $x_k$. Each nonconstant list changes bit at one
gap $k$, describing both crossings in the case of $\QQ_2$.

Write $s,t$ for the retained gaps to the left and right
of the cheapest gap $j$ when present. Expand the two
intermediate blocks as follows.
\[
 \begin{array}{@{}ll@{}}
  \text{Block of $\QQ$} & \text{List for expansion}\\[2pt]
 L=(x_s,\ldots,x_{j-1}) & \widehat L=(x_1,\ldots,x_{j-1})\\
 R=(x_j,\ldots,x_{t-1}) & \widehat R=(x_j,\ldots,x_{l-1})
 \end{array}
\]
If $s$ or $t$ is absent, its block is absent and its list is
empty. The two lists take all interior parts, including
any that belonged to the end blocks. Keep $x_0,x_l$ in place. A mark
shared by several segments stays with its branches and
appears once.

In Figure~\ref{fig:transition} the target gap $k=1$ lies
left of both $s=2$ and $j=5$. In both replacements $x_1$
agrees with $x_0$. Transferring it to $\widehat L$ lets
it agree with $x_8$ in the target. These transfers are
the same for every $k$ and every order.

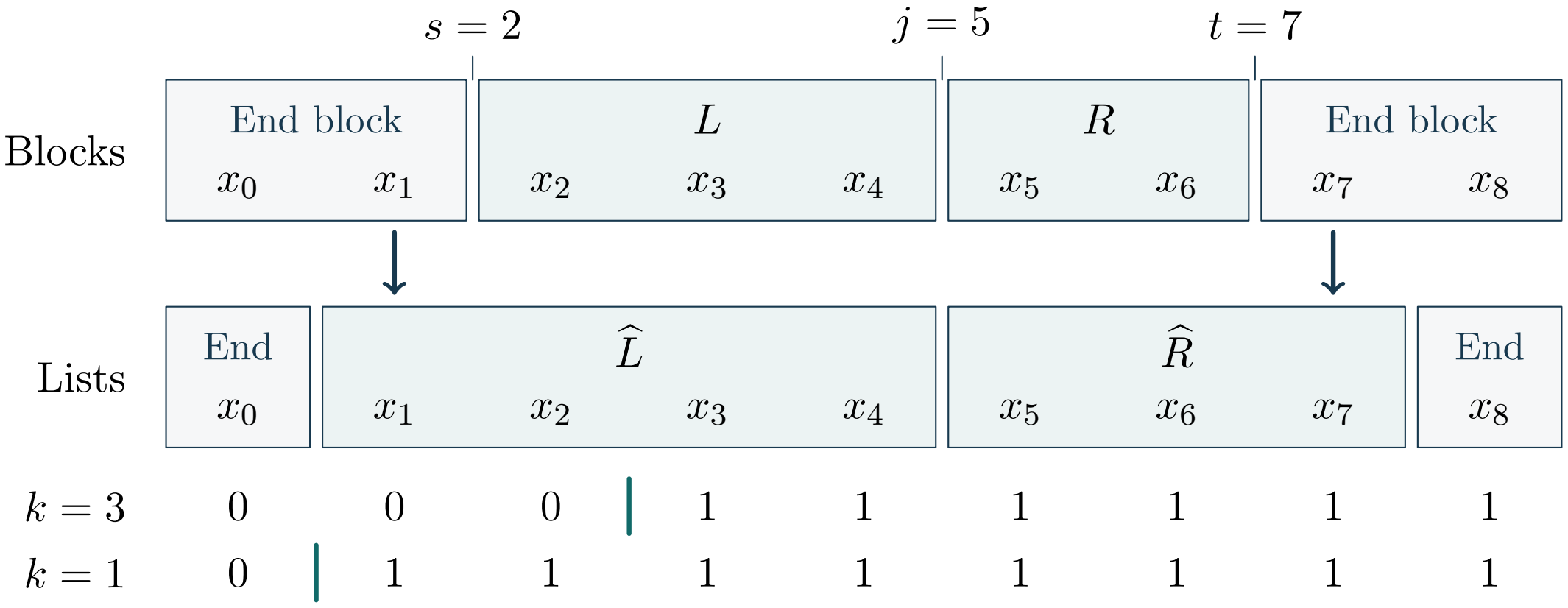
\begin{figure}[!htbp]
\centering
\begin{tikzpicture}[x=40pt,y=1pt,line join=round,line cap=round]
 \node[anchor=east] at (-.62,91) {Blocks};
 \node[anchor=east] at (-.62,33) {Lists};
\node[anchor=east] at (-.62,0) {$k=3$};
 \node[anchor=east] at (-.62,-17) {$k=1$};
 \foreach \a/\b in {-.46/1.46,6.54/8.46}
    \draw[navy,fill=navy!4] (\a,73) rectangle (\b,109);
 \foreach \a/\b in {1.54/4.46,4.54/6.46}
    \draw[navy,fill=teal!8] (\a,73) rectangle (\b,109);
 \foreach \a/\b in {-.46/.46,7.54/8.46}
    \draw[navy,fill=navy!4] (\a,15) rectangle (\b,51);
 \foreach \a/\b in {.54/4.46,4.54/7.46}
    \draw[navy,fill=teal!8] (\a,15) rectangle (\b,51);
 \foreach \i/\name in {1.5/{s=2},4.5/{j=5},6.5/{t=7}}{
   \draw[navy] (\i,109)--(\i,115);
   \node at (\i,123) {$\name$};
 }
 \foreach \i in {.5,7.5} \node[navy] at (\i,99) {\small End block};
 \node at (3,99) {$L$};
 \node at (5.5,99) {$R$};
 \foreach \i in {0,8} \node[navy] at (\i,41) {\small End};
 \node at (2.5,41) {$\widehat L$};
 \node at (6,41) {$\widehat R$};
 \foreach \i in {0,...,8}{
    \node at (\i,82) {$x_{\i}$};
    \node at (\i,24) {$x_{\i}$};
 }
 \foreach \i in {1,7} \draw[->,navy,very thick] (\i,70)--(\i,54);
 \foreach \i in {0,1,2} \node at (\i,0) {$0$};
 \foreach \i in {3,...,8} \node at (\i,0) {$1$};
\draw[teal,very thick] (2.5,-7)--(2.5,7);
 \node at (0,-17) {$0$};
 \foreach \i in {1,...,8} \node at (\i,-17) {$1$};
 \draw[teal,very thick] (.5,-24)--(.5,-10);
\end{tikzpicture}
\caption{A segment in $\QQ_1$ before orientation.
Moving the crossing from $s=2$ to $j=5$ changes just
$L=(x_2,x_3,x_4)$. The arrows transfer $x_1$ to
$\widehat L$ and $x_7$ to $\widehat R$. In the two target
cuts below, the bits of $\widehat L$ are $0011$ for $k=3$
and $1111$ for $k=1$.}
\label{fig:transition}
\end{figure}

\paragraph{Locating the transition.}
For $k<j$, the two replacements at $s,j$ differ only on
$L$. For $k>j$, the replacements at $j,t$ differ only on $R$.
Neither choice costs more than the original. For $k=j$,
leave the gap in place. The first and last parts keep
opposite bits, so both sides remain nonempty.

At most one block varies for $\QQ_2$. For $\QQ_1$ two
blocks can vary only in different cells, where the changes
add. All choices preserve terminal bits and the bits on $D$,
so $N$ contributes the same amount and each version costs
at most $W^+$ in $G+N$.

Let $Y$ be the varying blocks. On $(A+N)/\QQ$ take $X$ to
be the fixed blocks and vertices of $D$ on the side omitting
$o$. If $Y\ne\varnothing$, the first and last parts of a
varying list have opposite bits. One of their blocks therefore
belongs to $X$, so $X\ne\varnothing$.
Every $X\cup B$ for $B\subseteq Y$ omits $o$, weighs at
most $W^+$ and occurs in a shortened order. All are thus
admitted, and Corollary~\ref{gc:variations:all} gives one
order displaying them together. For $Y=\varnothing$ the
target itself is constant on $\QQ$ and a deletion path
of length zero suffices.

On every output order, substitute $\widehat L,\widehat R$,
orienting each by Lemma~\ref{gc:ce:transition} with the
two end blocks as fixed positions. For one varying block this uses
both assignments. With two varying blocks we use only $01$ and $10$,
although we checked that all four assignments give admitted sets.

In the list replacing a varying $L$, the parts before
$x_k$ take the bit of $x_0$ and the rest that of $x_l$.
This works even for $k<s$, including $k=1$
with an empty first run. For $\widehat R$ it includes
$k>t$ and $k=l$. Every other inserted list has its
displayed bit throughout, so either orientation works.
Write the parts left in each block in any order. They
share its bit. This includes cells with no segment for
$\QQ_1$ and cells with a single boundary vertex for $\QQ_2$.

\paragraph{Two paths when the local cost is at least $r$.}
In the last row, both crossings lie in one cell $C$ and
its boundary vertices $u,v$ have opposite bits. Let $X_C$ be the set of
vertices of $C$ on the side of $u$. When $q(X_C)\ge r$, the
separations need no longer be nested. By Lemma~\ref{gc:ce:local} some
local order displays $X_C$. Each arc from $u$ to $v$
changes bit exactly once, since each must change and
the circle has just two changes. We need one position
for each arc on a common order.

Represent each arc by a two-edge path with weight $w$
per edge. The opposite bits at $u,v$ force total cost $2w$ on
the paths regardless of the middle bits. Isolating one
middle vertex also costs $2w$. Thus we need
$r\le2w\le q(X_C)$. Take $w=r/2$, including at equality.

\paragraph{Preserving the labels at $u$ and $v$.}
Replace $X_C$ by $Z_C$ or its complement to match the labels
at $u$ and $v$. The weight in $G+N$ changes by $q(Z_C)-q(X_C)\le0$
since every outside component agrees with the vertex where it attaches.
The result separates $u$ and $v$ and is constant on $\QQ_2$,
so by~\eqref{gc:ce:dom} it gives a cut of $(A+N)/\PP$ of
weight at most $W^+$. Some child order therefore displays it.

Keep every boundary vertex, counting coincident endpoints
only once. For each such class choose a vertex
of $A$ and retain its $\PP$-block, using the same choices
and all of $D$ in every child order. The blocks are distinct
since $\PP$ refines $\QQ_2$, which separates cells and
distinct boundary vertices of a cell. The shortened order displaying
the replacement now displays the original target bits
at every retained position.

\paragraph{A graph on the representatives.}
Keep all edges of $G$ between trees and all of $N$, with
endpoints at boundary vertices or vertices of $D$.
Replace all within-tree edges as follows.
Give each tree edge between cells weight $r$. For each cell
$C$ with distinct boundary vertices $u,v$, add the two paths
\[
                  u\,p_C\,v,\qquad u\,q_C\,v
\]
with new internal vertices and weight $r/2$ on each edge. If there
is no such cell we skip this construction.

Each cut of the resulting graph weighs at least $r$.
Each tree edge between cells contributes $r$ if it crosses.
So do the two paths when their endpoints have opposite bits,
or one nonconstant path when the endpoints agree. Otherwise
the representatives of each tree have a common bit. Extending it over the tree gives a
cut of $G+N$ of the same weight, since only the retained
edges can cross.

For the target, no tree edge between cells crosses. Only $C$
has opposite boundary labels, and all other trees are constant.
The tree of $C$ contributes $q(X_C)$ in $G+N$, so the retained
edges contribute at most $W^+-q(X_C)\le W^+-r$. Outside $C$,
give each middle vertex the common bit of its two neighbors.
The paths in $C$ add exactly $r$ for each of the four assignments to $p_C,q_C$,
so all four cuts weigh at most $W^+$.

\paragraph{Displaying all four assignments.}
In every shortened child order, insert each middle vertex
next to either endpoint of its path, placing both together
if they choose the same endpoint. Order the two endpoints by
depth and try all four pairs of choices, using the same pair
in every cell with distinct boundary vertices.
In the order displaying the retained target bits, each
inserted vertex can copy the bit of the chosen endpoint.
This realizes all four assignments in $C$ and leaves every
other cell with two boundary vertices constant.

Fix any tree root as $o$ and let $X$ consist of the fixed
vertices on the side omitting $o$. It contains exactly one
of $u,v$. Thus the four sets
\[
             X,\quad X\cup\{p_C\},\quad X\cup\{q_C\},
                  \quad X\cup\{p_C,q_C\}
\]
are nonempty, omit $o$, weigh at most $W^+$ and occur in
the constructed orders. Thus all four sets are admitted, even if the
orders miss other light cuts. Apply Theorem~\ref{gc:or:variation}
with threshold $W^+$ and factor $1/r$ on the new graph.
Corollary~\ref{gc:variations:all} gives a single order
displaying all four sets.

\paragraph{Inserting the arcs.}
Replace the middle vertices of each pair of paths by
the two open arcs of the cell's local order, read from
$u$ to $v$. Reverse each arc if $u$ comes first clockwise
from its position, deleting the position for an empty arc.
Try each local order index simultaneously in all such cells,
padding by repetition. For the index displaying $X_C$,
the bits at $u$ and $v$ are opposite, so the assignments
$01,10$ suffice in Lemma~\ref{gc:ce:transition} to orient
both arcs. Every other such cell is constant. Expand each
cell with a single boundary vertex at its sole representative
in any order.

Finally expand each class consecutively in a fixed order.
We obtain a bounded number of orders per entry covering
every target, hence every cut of $A+N$ of weight at most
$W$. This proves part~(ii) of Theorem~\ref{gc:ce:main}.

\subsubsection{Cost and arithmetic}
In each entry the two passes, cell construction, loads
and local orders take $O(n+p)$ work. Each edge is copied
to at most two cell graphs. Each cell has a bounded number
of orders, and each sweep lists only linearly many intervals.
Thus the sweeps, interval differences and sorts by count
also take $O(n+p)$ work. Successive integer sorts and the
maps to the coarser partitions take $O(hn)$ work in all.
The saved partitions, cells, orders and lists occupy
$O(n)$ words per entry.

On return, the two coarser quotients and the auxiliary graph
with paths $u p_C v$ and $u q_C v$ each have size $O(n+p+|D|+|E(N)|)$.
Using the saved maps, we shorten the $k_{\rm in}=O(1)$
child orders in linear time per entry. With just four
placements per shortened order in the two-path construction,
every application of Theorem~\ref{gc:or:variation} at fixed
factor $1/r$ takes linear time and space. Store cyclic
positions before insertion for constant work per orientation.
Each expanded order writes each vertex once.

For the general expansion algorithm, multiply temporary
copies of the weights and the supplied $WU$ by $\kappa$,
using doubling and addition. Compensating edges then weigh
$2U$. Adding $16U$ to $\kappa WU$ gives $\kappa W^+U$.
In a trial we use $(B_i-64)U$ directly for $\kappa WU$
as in Section~\ref{gc:descent}. Clear the fixed denominator
of $r$ for local
comparisons and of $r/2$ in the two-path graph, scaling
its weights and threshold together. The scale passed to
the child is unchanged. This gives the factor
$O(1+\log\kappa)$ in both bounds of
Theorem~\ref{gc:ce:main}.\phantomsection\label{proof:expansion}
\endgroup

\subsection{The structural theorem for the original graph}\label{gc:near}

During expansion we used Theorem~\ref{gc:or:variation} to recover
individual crossings. We now apply it to the original graph
with the prescribed reference vertex $o$, choosing one order
for all permitted deletion paths from each starting set.

\begin{proof}[Proof of Theorem~\ref{gc:joint}]
\leavevmode\phantomsection\label{proof:orders}%
Choose a rational $g'$ with $g\le g'<6/5$ if $g<6/5$,
and with $g\le g'<5/4$ otherwise. Apply Lemma~\ref{gc:cover}
at $g'$ to obtain $\lambda$ and four covering orders on
$G_0$. Set $T=g'\lambda$ and apply
Theorem~\ref{gc:or:variation} to these orders on $G_0$ with
factor $g'$, threshold $T$ and reference vertex $o$.

For nonempty $X\subseteq V(G_0)\setminus\{o\}$ with
$G_0(X)\le g\lambda$, all sets on all permitted deletion
paths from $X$ weigh at most $g\lambda\le T$. Thus they
are admitted even if consecutive sets use different input
orders. One output order for $X$ displays them all, including
$X$ itself. There are at most two orders for $g<6/5$ and
four otherwise. With four input orders and the fixed
denominator of $g'$ cleared, the reduction takes
$O_g(m)$ time and space.
\end{proof}

The orders cover all the cuts needed in
Section~\ref{chapter:read}. The sweeps there use the original
weights to decide which displayed cuts attain the minimum
or meet a given threshold. This distinction also lets us
handle weights of unequal length.

\section{Linear time and space in the input length}\label{input:length}

On a triangle with edge weights $1,1,1+\xi$, where $\xi>0$,
rounding the third weight to one turns a unique minimum
cut into a three-way tie. An order displaying all minimum cuts after
rounding still displays the original minimum cut. Counting the minimum
cuts after rounding, however, gives three instead of one.

Accordingly, we construct the orders with short integers while
keeping every cut of interest below a slightly higher
threshold. This works even for rational weights with
unrelated denominators. We then search the orders with
the original binary integer or aligned fixed-point weights.
The difficulty is to compare two long sums repeatedly
without paying for all their digits at each comparison.
An addition frees the shorter array on each side of the
binary point. We will charge comparisons to the space
freed by later additions.

\begingroup
\paragraph{Input representation.}
Number the $M$ input records, including loops and parallel
copies. For an aligned field $i$, let $I_i,F_i$ count the
bits on either side of the common binary point. The
lengths may vary independently from record to record.
For word width $w$, the input length in words is, up to
constant factors,
\[
 S=2+n+M+\sum_{i=1}^M
   \bigl(\lceil I_i/w\rceil+\lceil F_i/w\rceil\bigr)+S_{\rm aux}.
\]
The term $S_{\rm aux}$ counts additional input words for a
tree, circular orders, a threshold or a common scale. Each field
has a length or delimiter. Short fields need no padding to the
length of the longest one. We can leave a common positive scale
as a factor of the answer. For rational weights with individual
denominators, $I_i$ and $F_i$ instead count the bits of the
numerator and positive denominator. We use words of
$w=\Theta(\log(2+S))$ bits with a sufficiently large implicit
constant. Our primitive operations are array access, addition,
subtraction, comparison, shifts and Boolean operations.
Appendix~\ref{wd:integer} derives the other operations needed
on integers of polynomial magnitude from these primitives.
All bounds include reading the input and writing the output.

Discard loops and put the smaller endpoint first in each
remaining record. Two stable counting sorts, by the second
endpoint and then by the first, group the $m$ distinct pairs,
including pairs of weight zero. Only record indices move.
As we read the fields, we flag positive records. For the
construction of the orders, we round each record separately
before adding the rounded weights within each pair. This
avoids adding fractions with different denominators. For the
exact sweeps on integer and fixed-point inputs, we keep the
unrounded records.

\subsection{Constructing circular orders with short integers}\label{in:short}

The scale for a prescribed tree is $L$, which may be
arbitrarily large compared with $\lambda$. In each row
below, $\mathcal F$ defines the minimum, $\mathcal H$
specifies the cuts to be covered and $\gamma$ is the
upper endpoint of the range of factors.
\[
\begin{array}{c|ccc}
 &\mathcal F&\mathcal H&\gamma\\ \hline
 \text{two global orders} &\text{all cuts}&\text{all cuts}&6/5\\
 \text{four global orders}&\text{all cuts}&\text{all cuts}&5/4\\
 \text{tree }F&\text{fundamental cuts of }F&
                    \text{cuts that 2-respect }F&2
\end{array}
\]
In this subsection $g$ denotes the factor in the chosen row,
so $g=\alpha$ in the tree problem. For weights $c$, set $A_c=\min_{C\in\mathcal F}c(C)$ and
$\mathcal E_g(c)=\{C\in\mathcal H:c(C)\le gA_c\}$.

\Needspace{8\baselineskip}
\begin{proposition}[Rounding for circular orders]\label{in:displays}
Suppose $G_0$ is connected and fix $1\le g<\gamma$.
There is a rational $g'\in(g,\gamma)$ such that, given $M$
records with weights $c$ in either input format, a deterministic
algorithm computes $z\in\mathbb Z_{\ge0}^M$ in $O_g(S)$ time
and space with
\[
     \max_{1\le i\le M}z_i=O_g(M^2),\qquad
     \mathcal E_g(c)\subseteq\mathcal E_{g'}(z).
\]
\end{proposition}
\begin{proof}
Omit the common scale, if any, and write $A=A_c>0$.
We round so that, in the original units, the minimum over
$\mathcal F$ is at least $A$ and each cut in $\mathcal E_g(c)$
weighs at most $g'A$.

\paragraph{Choosing a scale without finding the minimum.}\label{round:scale}
Choose a positive dyadic rational $\eta<1$ and a rational $g'$ with
$(1+\eta)g+\eta\le g'<\gamma$. Allow a relative error $\eta$
when reading a weight and an additive error $\eta A$ per cut
when rounding to a grid. We do not yet know $A$. A lower bound $s$ with
$s\le A<4Ms$ serves both purposes. With grid spacing $\eta s/M$,
rounding up adds at most $\eta s$ to any cut because it crosses
at most $M$ records. Capping a record at $4Ms$ cannot reduce
the minimum over $\mathcal F$.

We find $s$ by looking only at the leading bits. For each
positive nonloop record, find an exponent $e_i$ such that
$2^{e_i}\le c_i<4\cdot2^{e_i}$. For an aligned field, use
the position of its leading bit. For a fraction, subtract the
leading bit position of the denominator from that of the numerator
and then subtract one. Dividing each integer by the power of two corresponding
to its leading bit puts it in $[1,2)$, so the ratio
of the two normalized integers lies between $1/2$ and $2$.
Scan the words in blocks of $\lceil(\log_2 S)/4\rceil$ bits
using the leading-bit table of Appendix~\ref{wd:integer}.
For a partial block, mask off the unused bits, padding with
zeros only in the table lookup. The bit position is measured
from the original binary point or integer end. Each word
supplies a bounded number of blocks. The signed exponents
are $O(S\log(2+S))$ in magnitude and fit in one word.

Set
\[
          e_*=\min_{C\in\mathcal F}\ \max_{i\in\cut C,\ c_i>0} e_i,
          \qquad s=2^{e_*}.
\]
Here $\cut C$ indexes the records crossing $C$. Each cut in
$\mathcal F$ crosses a record of weight at least $s$, and a
cut attaining $e_*$ crosses only records of weight below
$4s$. Thus $s\le A<4Ms$. We store only the exponent of $s$.

For global cuts, $e_*$ is the largest $e$ for which the
records with $e_i\ge e$ connect the graph. For $F$, assign
to each tree edge the largest exponent among records whose
paths use that edge, and take the smallest assigned exponent.
Both computations take $O(S)$ time and space
(Appendix~\prooflocation{app:scale}).

\paragraph{Rounding up and capping.}
For each positive nonloop record, compute a dyadic upper
approximation $u_i$ with $c_i\le u_i\le(1+\eta)c_i$. Store $u_i$
as an exponent and a fixed number of significant bits.
Normalize numerator and denominator separately to $[1,2)$.
For an aligned field, use the stored position of its binary
point in the numerator exponent and use denominator one.
Round the first significand up and the second down to
multiples of $2^{-k}$. The input scan records whether any
discarded bit is nonzero, so an exact grid point is unchanged.
Round their ratio up to the same grid before restoring
the exponent difference.

To bound the relative error, set $d=2^{-k}\le1/4$. Rounding the
two significands increases the ratio by a factor at most
$(1+d)/(1-d)$. The unrounded ratio exceeds $1/2$, so the
final rounding adds at most $2d$ times that ratio. The
total factor is at most $(1+d)/(1-d)+2d\le1+5d$. Choose
$k$ with $5d\le\eta$. A fixed finite table then suffices
for the ratios.

Let $J$ be a power of two in $[M/\eta,2M/\eta)$, so the grid
spacing $s/J$ is at most $\eta s/M$. For loops and zero
records set $z_i=\widehat c_i=0$. Otherwise use
\[
       z_i=\min\{4MJ,\lceil Ju_i/s\rceil\},\qquad
                         \widehat c_i=s z_i/J.
\]
Only $z_i$ is stored. Before shifting, compare the exponents
to the bounds on the result. A positive quantity below one
rounds up to one, and a sufficiently high leading bit position
forces the cap. The remaining shifts use a constant number of words.

Let $\widehat A=A_{\widehat c}$. A cut meeting a capped
record costs at least $4Ms>A$. Every other cut costs at least
its original weight. Thus $\widehat A\ge A$. In the other
direction, $\widehat c_i\le(1+\eta)c_i+s/J$ gives
\[
       \widehat c(C)\le(1+\eta)c(C)+Ms/J
                         \le (1+\eta)c(C)+\eta A .
\]
If $C\in\mathcal E_g(c)$, then
$\widehat c(C)\le ((1+\eta)g+\eta)A\le g'\widehat A$.
Multiplying by $J/s$ gives $z(C)\le g'A_z$, and membership
in $\mathcal H$ is independent of the weights. Finally
$z_i\le4MJ=O_g(M^2)$, and the scans and scale computation
take $O_g(S)$ time and space.
\end{proof}

The distinction between the two scales is essential. On
the prescribed path $1,2,3,4,5$, let $c_{15}=64$, $c_{25}=1$
and $c_{23}=c_{34}=32$, with no other graph edges. The
bridge $\{2,5\}$ gives $\lambda=1$, whereas every fundamental
cut crosses $\{1,5\}$ and $L=64$. Isolating $3$ costs $64$
and crosses two tree edges. Capping at $4M\lambda=16$ would reduce
$L$ to $16$ and leave this cut at $32$, outside the cover
guarantee for every factor below two.

\paragraph{Preserving the cover and the deletion paths under rounding.}
Sum the $z_i$ for each pair of endpoints and apply
Theorem~\ref{gc:joint} or~\ref{ft:display} at factor $g'$.
For the prescribed tree, $\mathcal E_g(c)\subseteq\mathcal E_{g'}(z)$
gives the desired cover. For global cuts, fix $o$ and an
initial side $X$ omitting $o$. Every deletion path from $X$
that met the original threshold meets the rounded threshold
at every step. Hence the order chosen for $X$ in the rounded
graph works for all the original paths simultaneously.

The pooled integers are $O_g(M^3)$. It remains to control
the integers formed during the construction.
\endgroup

\begingroup
\subsubsection{Bounds on intermediate values}\label{wd:section}

Even if each rescaling factor is polynomial, their product
along a recursive path need not be. In one trial the weights
passed to the next call stay in the same units. Larger multiples
used in comparisons are local to a level.

Keep $S$ fixed throughout. For bounded-word integer inputs,
we can use $2+n+m$ for pooled edges or $2+n+M$ for individual
records. After rounding, we keep the original input length
even if only a few pairs remain. Write $W$ for the total
integer weight after loop removal. Each pooled weight is
at most $W$, and $P=2+n+m_+\le S$.

\Needspace{5\baselineskip}
\begin{theorem}[Polynomially bounded integer weights]\label{wd:word}
Let $G_0$ be connected and $c_i\in\mathbb Z\cap[0,S^{d_{\rm in}}]$
for every input record $i$, with $d_{\rm in}\ge0$ fixed.
For fixed factors and a sufficiently large constant in the word length,
the algorithms of Theorems~\ref{gc:main}, \ref{ft:main},
\ref{gc:joint} and~\ref{ft:display} use deterministic $O(S)$
time and space, including preprocessing. The two counting
indices answer separation queries in $O(1)$ time.
\end{theorem}

This gives $O(m)$ for polynomially bounded multiplicities stored
by pair and $O(M)$ for individually listed unit copies. We defer
the exact partitions to Section~\ref{in:threshold} because the
threshold itself can occupy many words.

\Needspace{10\baselineskip}
\begin{lemma}[Bounds on intermediate weights and counts]\label{wd:lem:width}
Fix the factors in Theorem~\ref{wd:word}. In the construction
and search of the orders, both global and for a prescribed tree,
the following bounds hold after clearing denominators, for an
absolute constant $d$ and a constant $K$ depending only on the factors.
\begin{enumerate}
\item Every register used for weights, including those used in
preprocessing and temporary comparisons, has magnitude at most
$K(1+W)S^d$.
\item Every tree-crossing count in a lexicographic objective
and every cut count in either separation index has magnitude
at most $Kn^d$.
\end{enumerate}
\end{lemma}
\begin{proof}
Fix the parameters for the global factor $g$, taking $g=1$
for minimization. Below the fixed size cutoff, the flow
tests use only fixed scale factors. In the search of
Lemma~\ref{gc:cover}, we clear denominators once per trial.
This gives an integer unit $\widehat U$ and a common
multiplier $\sigma$ on the weights. Since the search
makes at most 54 trials before the final call at $\lambda$,
the multipliers on the weights, $\widehat\lambda$ and
$\lambda$ are bounded by constants depending only on $g$.

Follow a single record through one trial. Only the level
that releases it can replace it by edges of a star
(Lemma~\ref{gc:activate}). At that level it contributes
to at most two edges. Pooling spokes and capping the weights
at $\widehat U$ cannot increase their sum. No inherited edge
enters a second star. Moving endpoints, contracting and
lifting in~\eqref{gc:returns} preserve the bound of two copies.
Thus the total weight of each graph passed down or returned
is at most $2\sigma W$.

The other operations need only temporary multiples of
polynomial magnitude. Appendix~\prooflocation{app:width}
proves this for the preprocessing and the work within a
level, including the two-terminal cut tests, and gives
the bounds for the prescribed tree and the counts.
\end{proof}

\begin{proof}[Proof of Theorem~\ref{wd:word}]
Since $W\le S^{d_{\rm in}+1}$, Lemma~\ref{wd:lem:width}
gives $O(\log S)$ bits per register for the weights,
objectives and counts. The prices and counters of the
forest algorithm satisfy the same bit bound
(Appendix~\ref{app:prices}). Each register operation takes
constant time by Appendix~\prooflocation{wd:integer}, with
repeated doublings charged as before.

For sorting, we use counting passes over the local index range.
Each mask in Section~\ref{gc:classification} uses one bit per
level, hence $O(1+\log\log P)$ bits in all.

For both kinds of spanning forests, we can use the
deterministic linear-time algorithm of Fredman and
Willard~\cite{fw94} for integer weights. In
Section~\ref{gc:classification}, complement the fixed-width
field of the pooled weight to put larger weights first.
In Lemma~\ref{gc:fr:prune}, use the integer selection costs
of Appendix~\ref{app:prices}. In both cases, append the edge
index to break ties. The resulting keys fit in one word.
Keep the least key per parallel class for forest selection,
retaining all credited pairs for the subsequent merges.

Process the nontrivial connected components separately.
The algorithm takes linear time in each component, including
its heap preprocessing. The tables of Appendix~\ref{wd:integer}
supply both halves of a word product and the highest set bit
in constant time. We thus obtain the same forests as in
Theorem~\ref{mst} in time linear in the local graph size,
independently of the comparison bound.

Loop removal, pooling and construction of the arithmetic
tables of Appendix~\ref{wd:integer} take $O(S)$ time and
space once. All calls share these tables. Counting passes
and tables for individual subproblems use local index ranges,
so the work and additional space on the pooled graph
remain $O(m)$ for fixed factors.
\end{proof}
\endgroup

Apply Theorem~\ref{wd:word} at factor $g'$ to the rounded
instance. This proves the two order guarantees of
Theorem~\ref{in:main}, even for individual denominators.
The remaining outputs require exact comparisons. In the rest
of this section we use the original binary integer or aligned
fixed-point records.

\begingroup
\subsection{Adding and comparing variable-length numbers}

We omit the common scale. In an interval sweep, a nonloop
record contributes at most two degree terms and one subtraction
of twice its weight. The minimum search keeps sums on blocks
ending at live endpoints. The threshold search also keeps
sums on groups and on the common refinement of the block and
group partitions (Section~\ref{cr:generate}). Make one copy
of each term for each partition. The total length of all copies is
$O(S)$.

A partial sum occupies a \emph{field} with one digit array on
each side of the binary point. When we add two fields, we add
the shorter array on each side into the longer one. The integer
part may thus reuse the storage of one operand and the fractional
part that of the other. Carry propagation could still traverse
a long array after a one-digit change. We allow signed digits
and store enough information to determine the sign without
propagating carries.

\paragraph{Adding fields.}
Use radix $B=2^d$ with $d=\Theta(w)$. Let $C\ge1$ bound the number of
signed input digits contributing to any one coefficient. Count
repetitions, including fixed multiples in threshold tests and
terms in temporary comparisons. There are polynomially many
occurrences per pass, so $C$ can be polynomial in $S$. Each
coefficient has magnitude at most $C(B-1)$. Choose the constant
in $w$ large enough and the ratio $d/w$ small enough that
$(4C+1)B$ fits in a signed word. One scan regroups the input
bits into radix digits. From then on, we add digits without carrying.

Index each array outwards from the binary point and denote
the allocated integral and fractional lengths of $x$ by
$h_x$ and $f_x$. Cancellation leaves both lengths unchanged.
Adding $x$ and $y$ changes a prefix of the longer array on
each side and frees the shorter array. If the initial lengths
sum to $\ell$, including copies, then
\[
 \sum_{\text{additions of }x,y}
   \bigl(\min\{h_x,h_y\}+\min\{f_x,f_y\}\bigr)\le\ell,
\]
since each summand is exactly the decrease in allocated length.
The remaining work per addition is constant.

\paragraph{Signs and thresholds.}
A sign test has to distinguish zero from both positive and
negative numbers, even after extensive cancellation. We summarize
the digits from the outer
ends of both arrays towards the binary point. Write the value
as $\sum_j z_j B^j$. On the integral side we store the subtotal
from position $p$ upwards in units of $B^p$, clipping it once
the remaining digits cannot reverse its sign. On the fractional
side we need the carry into the next position and a bit
indicating whether the remainder vanishes. Set
$F_j=\sum_{k\ge j}z_{-k}B^{j-1-k}$ for $j\ge1$, so $F_1$
is the fractional contribution. For $p\ge0$ and $j\ge1$ store
\[
  H_p=\operatorname{clip}_{[-2C,2C]}(z_p+B H_{p+1}),\qquad
  q_j=\lfloor F_j\rfloor,\qquad e_j=[F_j\in\mathbb Z].
\]
Empty tails have $H=q=0$ and $e=1$. To see why clipping is safe, first consider the integral digits.
If $H_{p+1}$ reaches $2C$, then
$B\cdot 2C-C(B-1)\ge 2C$ at the next digit, and likewise for
negative saturation. Thus $H_p$ is the clipped true subtotal.

On the fractional side, $BF_j=z_{-j}+F_{j+1}$. Divide $z_{-j}+q_{j+1}$ by $B$
with the quotient rounded down to obtain $q_j$. The omitted
part of the dividend lies in $[0,1)$ and cannot change this
quotient. Set $e_j=1$ exactly when both the remainder vanishes
and $e_{j+1}=1$. For a negative dividend $-(aB+b)$ with
$0\le b<B$, the quotient and remainder are $(-a,0)$ if $b=0$
and $(-a-1,B-b)$ otherwise. Shifts and masks give $a,b$.

We now combine the two summaries. Since the fractional array is finite,
$|F_1|\le C(B-1)\sum_{j=1}^{f_x}B^{-j}<C$. Thus clipping the
integral subtotal preserves the sign of the field. Put
$m_0=H_0+q_1$. The sum $H_0+F_1$ lies in $[m_0,m_0+1)$.
It is negative for $m_0\le-1$ and positive for $m_0\ge1$.
For $m_0=0$ it is zero exactly when $e_1=1$ and positive
otherwise.

Only the shorter prefix on each side changes in an addition.
Read the summary just beyond that prefix and recompute
towards the binary point. This costs a constant per changed
digit. For comparisons with a fixed threshold $T$, precompute
the summaries of $-T$ once. Store the summaries of $x-T$
only as far as the arrays of $x$ extend, using the tail of
$-T$ beyond them. After addition these summaries change
on the same prefixes. This works even when an array of
$x$ is empty or $T$ is much longer than $x$.

To compare two changing fields $x,y$ without consuming them,
compute the sign of $x-y$. On each side scan only their
overlap towards the binary point, starting from the summary
of the longer tail. Negate that summary if the tail belongs
to $y$. Negation sends $H$ to $-H$ and $(q,e)$ to
$(-q-(1-e),e)$, since $\lfloor -F\rfloor=-\lceil F\rceil$.

Thus a sign test or a comparison with a preprocessed threshold
costs $O(1)$ after each update. Comparing two changing fields
costs $O(1)$ plus the lengths of the two overlaps. Both fields
survive this comparison, so we need a separate bound on the
total length scanned.

\paragraph{Keeping the least marked value and its ties.}
In an interval sweep, the first block gives the minimum
in the current row. The block may change in the next row,
yet we must remember which rows attain the least value. Copying the field at every tie can be costly.

For example, open the cycle
$o,1,\ldots,N,o$ at $o$. Give all edges weight one except
$\{N-1,N\}$, whose weight $c>1$ occupies $h$ words.
At start $N-1$ the interval ending at $N$ has weight
$(1+c)+(1+c)-2c=2$. At each earlier start the rightmost
minimizing endpoint is again $N$, with weight two. The first
block retains the long array despite the cancellation.
Copying it at each start would write $\Theta(Nh)$ words
on an input of $O(N+h)$ words.

Instead, we \emph{mark} a field by associating its current
value with a fresh identifier of constant size. The identifier refers to the value at that instant, even
if the field later changes or its storage is reused. We need the least marked value
and all its identifiers only at the end of the sweep.

The following lemma allows an adaptive sequence of operations.
We may form fields from signed source terms, replace two fields
by their sum, test the sign of a field and mark a field. The
signs returned so far may determine the next operation.

\Needspace{7\baselineskip}
\begin{lemma}[The least marked value and all ties]\label{in:online}
Let $h$ be the number of operations and $\ell$ the total
length in words of the source terms, counting repetitions.
For marks $(i,x_i)$ with $i\in I$, one can report $I=\varnothing$
or return
\[
              y=\min_{i\in I}x_i,\qquad
              \{i\in I:x_i=y\}
\]
in $O(\ell+h)$ time and space with word length a sufficiently
large constant times $\log(2+\ell+h)$.
\end{lemma}

\begin{proof}
The essential observation is that we need to compare two
previous minima only when their fields merge. Between mergers
we need only the sign of the difference between the current
value and the previous minimum.

Use $\ell+h$ as the size bound for the digit calculation. Each field
inherits all marks of the two fields consumed in forming it. These
marks, together with its own, form its \emph{history}.

Keep two copies of the source terms. In the first we
maintain the current value $X$ of each field for sign
queries. In the second we keep $X$ until the first mark.
At that point, use the second copy of $X$ as $Y$, set
$D=0$ and start a list with the new identifier. Thereafter
the second copy maintains
\[
             X=Y+D,\qquad
             Y=\min\{x_i:i\text{ occurs in the history}\}.
\]
The list contains exactly the identifiers attaining $Y$.
We partition the source occurrences between $Y$ and $D$.

At a later mark, the sign of $D$ compares the current value
with $Y$. Ignore the mark if $D>0$ and append its identifier
if $D=0$. If $D<0$, consume $Y,D$ to form the new minimum
$Y+D$, reset $D$ to zero and start a new list.

To add two fields, combine their first copies as usual.
If neither has a mark in its history, add the second copies as well.
If only one does, add the other field's second copy to its $D$.
If both do, compare their minima and number the fields
so that $Y_1\le Y_2$.
The identity
\[
       X_1+X_2=Y_1+(D_1+D_2+Y_2)
\]
lets us keep $Y_1$ and reuse the terms of $Y_2$ in the new
difference $D=D_1+D_2+Y_2$. Concatenate the lists if
$Y_1=Y_2$. Otherwise keep only the first list.

At termination, combine the remaining fields without marking
any more values. We obtain the least marked value even if the
final sum is smaller. An empty list signals that no value was
marked.

Both copies together take space linear in the source
length, apart from constant space per operation. The
decrease in total array length pays for the digit additions,
since each addition consumes its inputs.

It remains to pay for comparing $Y_1$ with $Y_2$. We cannot
charge this comparison to adding the two minima, since we keep
the smaller one. Instead we count the space saved when the
\emph{fields} merge. Fix one side of the binary point. Give each field credit equal to the
length of its longest array on that side in the second copy,
taking the maximum over $Y,D$ after the first mark. A mark
keeps the arrays or replaces two by one of the same maximum
length, so credit cannot increase. Combining two fields of
credits $a,b$ leaves credit at most $\max\{a,b\}$. The
decrease of at least $\min\{a,b\}$ pays for scanning the
overlap of $Y_1,Y_2$. The initial credits on both sides
sum to $O(\ell)$. Partitioning the sources preserves the
coefficient bound in both copies. With head and tail
pointers, the work on the lists is constant per operation
plus a final linear scan.

To write the minimum in binary, record its sign and negate
its digits if negative. Propagate carries once from the
lowest position upwards. Each carry has magnitude at most
$C$, since a digit plus the incoming carry has magnitude
at most $C(B-1)+C=CB$. Thus the final carry occupies only
a constant number of words.
\end{proof}

\subsection{Exact minima and threshold comparisons}
\subsubsection{Finding the lightest cuts}

Each exact minimum calculation now reduces to deciding when to mark a
sum. In a tree traversal, we mark a subtree sum before passing it to the
parent. In an interval sweep, we mark the minimum for a given
start after its last update and before advancing the sweep.

\Needspace{6\baselineskip}
\begin{lemma}[Lightest fundamental cuts]\label{in:lam}
Given a tree $F$ on $V$, let $C_e$ be the cut induced by $F-e$.
In $O(S)$ time and space, a deterministic algorithm finds the minimum
fundamental cut weight $L$ and the set $E_L$ of all edges inducing cuts
of that weight, where
\[
 L=\min_{e\in E(F)} c(C_e),\qquad E_L=\{e\in E(F):c(C_e)=L\}.
\]
\end{lemma}
\begin{proof}
Use the subtree sums of Lemma~\ref{ch:turn}. For each edge record, add
its weight at both endpoints and subtract twice its weight at their
lowest common ancestor. These terms
have total length $O(S)$. Before adding a child's subtree sum to its
parent's running total, mark the sum with the edge joining the two
vertices.
Lemma~\ref{in:online} returns $L$ and $E_L$.
\end{proof}

\paragraph{Minima on the orders.}
For each left endpoint $i$ in the sweep of Lemma~\ref{ch:sweep},
finish the updates and deletions and mark the first block
sum $c(i,r_i)$ with identifier $(i,r_i)$. Store the order and
direction with the list. The updates in~\eqref{ch:prefix} and
the boundary deletions use only sign tests and additions that
consume their operands. Processing parallel records separately
takes $O(n+M)$ operations on terms of total length $O(S)$.
Lemma~\ref{in:online} gives the exact minimum. For each left endpoint it
also gives the longest interval starting there that attains this minimum,
if one exists. The reverse sweep does the same for each right endpoint.

\paragraph{Global minima.}
Use the orders for any fixed $1\le g<5/4$. The least marked
weight is $\lambda$. On the orders attaining it, the two
lists of extreme intervals suffice for Lemma~\ref{lead:reader}.
After the sweeps, that construction uses the graph only to
tell which branches of a cycle node are joined by positive
weight. Record the two child indices at the turn of each
positive record joining distinct children and discard
duplicates by counting sort (Lemma~\ref{ch:turn}). This
takes $O(n+M)$ time and space without adding any weights.
The remaining work on the cactus and its index uses only
indices and counts.

\paragraph{Minima for a prescribed tree.}
Of the quantities compared in Section~\ref{ft:sec:parity},
only the original cut weight $c$ can occupy many words.
Use Lemma~\ref{in:lam} to find the least fundamental cut
weight $L$ and the set $E_L$ of edges attaining it. Apply
Proposition~\ref{in:displays} at $\alpha=1$ with the scale
for $F$. Since $\mu_F\le L$, these orders display every cut
of weight $\mu_F$ crossing exactly two tree edges.

For each order, apply the parity test of Lemma~\ref{ft:par}.
For each parity class with at least two gaps, keep just those
gaps and contract each stretch between them to a block. Project $F$
and $G$ onto these blocks, discarding loops. On the resulting circle,
minimize the pair $(t,c)$ of the number of tree crossings
and the original cut weight, in lexicographic order.
Here $t$ is positive and even. The least of $L$ and the
weights obtained with $t=2$ over both parity classes and all orders
is $\mu_F$. Retain the cacti for classes attaining $(2,\mu_F)$.

For the count and the separation queries, an optimum with
two crossings can occur in several retained classes, whose
blocks may differ. For an intersection of $j$ classes,
return to the original vertices and search the first
expanded order as in Lemma~\ref{cross:meets}, minimizing
\[
        \left(\sum_{i=1}^j b_i,\ \sum_{i=1}^j r_i,\ t,\ c\right)
        \qquad\text{with target}\qquad (0,2j,2,\mu_F).
\]
Here $b_i$ counts the edges cut on paths within the blocks
of order $i$, and $r_i$ counts changes of side around the
expanded order. The first two coordinates attain $(0,2j)$
exactly when all blocks are intact and every order displays
the cut. Then the original $F$ and $G$ give the same pair
$(t,c)$ as every projection.

In both searches, process parallel records separately.
Carry the integer coordinates
in every sum and difference in Lemma~\ref{in:online}. They
occupy a constant number of words. Translation preserves
lexicographic order, and we compare long fields only on ties
in earlier coordinates, so the same bound on total overlap
applies. The order on each circle gives the branch positions
for its cactus.

There are only a constant number of classes and intersections.
The final comparisons may therefore scan entire weights
in $O(S)$ total time. If $\mu_F=L$, use $E_L$ for the
fundamental cuts. The indices of Section~\ref{ft:sec:parity}
still answer queries in constant time.

\subsubsection{Testing interval weights against the threshold}\label{in:threshold}

For the minimum, we can wait until the end of a sweep to
report the least marked value and its ties. To compute the
partitions, we must decide immediately whether the next
interval meets the threshold. A successful test can merge
two groups, whereas a failure can lead to repeated tests
at the same boundary. We maintain one comparison per
boundary so that each test takes constant time.

Fix a rational $1\le g=p/q<5/4$ and take orders covering
all cuts of weight at most $g\lambda$. For this threshold,
use weights $q c_e$ and compare with $T=p\lambda$, where
$\lambda$ is the exact minimum from the preceding sweeps.
The fixed multiples take $O_g(S)$ time and space. For a
supplied $0\le T\le g\lambda$, use the original weights
and read $T$ in the same aligned units, counting its length
in $S$.

\paragraph{Which comparison to maintain.}
Recall the \hyperref[ch:groups]{blocks and groups} of
Section~\ref{cr:generate}. The right endpoints are partitioned in two ways. A block
ends at its only live endpoint. A group contains at least
one live endpoint at the time of a test and can extend beyond
the last one. The sweep tests only the first live endpoint of
a group. Maintain sums of the
consecutive differences $b_t$ over blocks, groups and
their common refinement, with one copy of each source term
per partition. Write $X_G$ for the sum over $G$ and $Y_G$
for the sum over its first piece, from the start of $G$
through its first live endpoint $a_G$. Thus $Y_G$ can
differ from $X_G$ even if $a_G$ is the only live endpoint
in $G$.

In row $i$, with the weights in the same units as $T$,
we have $c(i,j)=\sum_{t=i}^j b_t$ by~\eqref{ch:prefix}.
For the first group $G$, the test is $Y_G\le T$. On success,
if a group $H$ follows, the interval ending at $a_H$
includes all of $G$ and the first piece of $H$. We select
it and merge $G,H$ if
\[
                         X_G+Y_H-T\le0 .
\]
After a merger, the enlarged first group plays the role
of $G$. We maintain the sign of $X_G+Y_H-T$ at \emph{every}
boundary between adjacent groups $G,H$. When $G$ becomes
the first group, $X_G+Y_H$ is exactly $c(i,a_H)$ and the
comparison is already available.

While the boundary survives, $X_G$ can acquire terms by
an update or a merger on the left. When the first live
endpoint of $H$ is deleted, $Y_H$ extends to the next live
endpoint. If $H$ loses its only live endpoint, we merge
$H$ into its right neighbor $K$, which exists since the last
position stays live. Just before deletion, $H$ consists of
its first piece and at most one trailing piece. Combine
these pieces and add the first piece of $K$. This forms
$X_H+Y_K$ in the refinement without copying the group sum
$X_H$.

Thus neither summand at a surviving boundary loses a source
term. At a disappearing boundary we discard the comparison
before adding the two group sums. Each update in~\eqref{ch:prefix} affects
one sum per partition, and each update or boundary deletion
affects only a constant number of comparisons.

\paragraph{Updating a comparison.}
At each boundary, keep digit summaries of $X_G+Y_H-T$ only
where the arrays of $X_G$ and $Y_H$ overlap, separately on
each side of the binary point. Beyond the
overlap at most one summand remains. The field for that
summand already stores the summaries with $T$ subtracted.
Start the recurrence from these summaries, or from the tail of $-T$ if
the lengths agree. Thus the calculation includes the threshold exactly
once.

Neither field loses terms while the boundary survives.
The overlap cannot shrink, since cancellation never
shortens an array.

Suppose one field of length $a$ acquires an array of length
$r$ by addition and its neighbor has length $b$. The overlap
grows from $k=\min(a,b)$ to $k'=\min(\max(a,r),b)$. Only the
first $r$ digits can change. Among them at most $\min(a,r)$
were shared before, and the rest of the shared digits are
new. Thus the number to refresh is at most
\[
                    \min(r,b)\le \min(a,r)+(k'-k).
\]
If $r<k'$, start from the unchanged summary just beyond the
first $r$ digits. Otherwise start at the end of the new overlap
using the longer field or the tail of $-T$ as above.

\paragraph{Total time and space.}
An addition pays for refreshing positions that were already
shared. Each boundary will pay for the positions it acquires.
Indeed, the terms $\min(a,r)$ sum to $O(S)$ by the decrease in total
array length. A group sum participates only in the comparison
on its right, and a first piece only in the comparison on its
left. For each boundary the increments $k'-k$ telescope.
Together with the initial overlap they give the final overlap.
Doubling the summary arrays as needed costs time and space
proportional to this overlap plus a constant.

If the boundary disappears, $G$ and $H$ merge. Every source
term of $Y_H$ also occurs in $X_H$, and cancellation never
shortens an array. On each side of the binary point, the
final overlap of $X_G,Y_H$ is therefore bounded by the shorter
length in the addition of $X_G,X_H$. Charge it to that addition.
Each merger removes just one boundary.

If a boundary survives to the end, its final overlap
is at most the length of $X_G$ on its left. These fields
belong to distinct groups, so their lengths sum to $O(S)$.
Together the two cases bound the total final overlap by
$O(S)$, giving $O(S)$ time and space for the selections.

The selections now use exactly the threshold tests of
Lemma~\ref{gc:atoms:one} on the original weights. The
remaining steps of Theorem~\ref{gc:atoms:global} use only
indices. An order and two gaps specify a separating cut
in constant time, and this cut is nontrivial for the KT partition. Traversing
either arc between the gaps lists its vertices in time
proportional to its size.
\endgroup

\begin{proof}[Proof of Theorem~\ref{in:main}]
\leavevmode\phantomsection\label{proof:structures}%
Proposition~\ref{in:displays} and Theorem~\ref{wd:word}
give both order constructions in deterministic $O(S)$ time
and space for fixed factors, including rational weights with
individual denominators. For binary integers and aligned
fixed-point weights, the searches on the original records
take the same time and space. The threshold tests give the
atoms and the KT partition with separating cuts. Both the global search
and the search with a prescribed tree return an optimal cut, its exact
weight up to the common scale, the labeled cacti, the number of distinct
optimal cuts and the separation index.
\end{proof}

\Needspace{8\baselineskip}
\section{Discussion}\label{discuss}

Given a cover by a constant number of circular orders,
the searches of Section~\ref{chapter:read} recover the
partitions and, at the minimum, the entire cactus.
This applies both to our orders and to those of Gholami,
Hajiaghayi and Mittal (GHM)~\cite[Theorem~4]{ghm4}, whose
cover extends to $g_0\lambda$ for $g_0=1+10^{-9}$.
The two constructions differ in the range of cut weights,
the cuts displayed together and the use of recursion.

\subsection{Comparison of the constructions}

\paragraph{Contraction and expansion.}
Both constructions refine several partitions and place related
cuts in a common order to recover cuts lost under contraction.
GHM~\cite[Lemmas~29.4--29.5 and Algorithm~12, lines~11--17]{ghm4}
make a separate recursive call on a transformed copy of
each nontrivial quotient.
We choose the terminals and
blocks for all forests together (Lemma~\ref{gc:projectionlemma}
and Theorem~\ref{gc:ce:main}) and recurse once. For each forest, we
expand the same four orders returned by the recursive call, retaining the
vertices added at deeper levels. We developed this common quotient
and its expansion independently of version~4 of GHM
(14~December 2026).

\paragraph{Searches on trees and circular orders.}
Our preprint of 3~November 2026~\cite{sun} gave a randomized
linear-time search on a prescribed tree and a deterministic
linear-time search recovering all ties on a circular order.
Three arguments from that preprint also appear in later
algorithms for finding one minimum cut~\cite{gh,ghm,ghm4}.

For a pair of tree edges, let $P,Q$ be the sets of graph edges
routed through them. Our sampling event~\cite[Lemma~2.2]{sun}
is that the two tree edges carry the same nonempty sample, or
equivalently that the sample hits $P\cap Q$ and misses
$P\triangle Q$. Gholami and Hajiaghayi and later GHM use the
same event with a different sampling probability~\cite[Lemmas~11.1--11.2]{gh,ghm}. They analyze a shortest
optimal pair strictly improving on the best fundamental cut.
Our bound holds for each fixed optimal pair, including ties.
Karger and Panigrahi~\cite[Lemma~3.8]{kp09} used a related event
for a minimum cut and a disjoint set of certificate edges.

For a circular order, the shortest minimizing interval has
strictly larger suffix weights at its interior gaps than at
either boundary gap~\cite[Lemma~G.1 and Corollary~G.3]{sun}.
GHM~\cite[Lemma~35.3]{ghm4} use the same observation to search
with two stacks. To recover all ties, our earlier
algorithm~\cite[Lemmas~G.4--G.5 and Theorem~G.6]{sun} also groups gaps
of equal weight with no lighter gap between them. Its five
lists pair a gap with the nearest strictly lighter gap on
either side, pair consecutive gaps in a group, and pair gaps
two places apart for each parity. GHM~\cite[Section~28.1]{ghm4} use these
pairings at rounded levels in lists (L1)--(L5) and add a sixth
list. Section~\ref{ft:sec:interval} instead computes the extreme
intervals of~\cite[pp.~46--47]{sun} directly.

\paragraph{Forests and edge weights.}
We are grateful to Gholami, Hajiaghayi and Mittal for the
constructions in version~3~\cite{ghm} that suggested routing
light edges through stars (Section~20), using forest layers
(Section~18), grouping incidences along a tree traversal
(Section~21.3) and freezing records (Sections~21--22).
We use the observation in case~(a) of their Lemma~22.5 that
the span of a group meeting both sides contains an earlier
forest edge crossing the cut. We triple the charge on the
records supporting that edge. Their Lemma~27.1 also
uses integer operations related to those in Appendix~\ref{wd:integer}.

For large loads, we adapt the grouping rule of
GHM~\cite[Section~24]{ghm}. Where they identify facing endpoints
of sectors to form cactus quotients, we compute $p_{ef}$,
the weight routed through both tree edges, using nested unions
of sibling subtrees and realize the cuts for a
fixed end edge by an inclusion tree. Their deterministic tree
search~\cite[Definition~25.1 and Lemma~25.6]{ghm} returns one
optimum under hypotheses on bags, pairs and spokes.
Theorem~\ref{ft:main} represents all optimal cuts for a prescribed tree
on $V$.

The incidence lists in Section~\ref{gc:pr:order} were suggested
by GHM~\cite[Section~34.1]{ghm4}. We retain each edge in the
first tree component containing both ends and reuse its list at
later levels. Both constructions interleave position bits.
GHM~\cite[Sections~34.3 and~34.6]{ghm4} form a tree of nested
squares. We reuse a single sorted array at all levels.

GHM~\cite[Algorithm~7 and Lemma~35.2]{ghm4} try a constant
number of guesses, discarding runs that fail a check or
exceed a linear time bound. In our trials the least weight
found on the four orders in the original graph either gives
$\lambda$ or certifies a constant-factor increase in the lower
bound (Section~\ref{gc:descent}).

\paragraph{Input lengths.}
For integer weights fitting in one word each,
GHM~\cite[Lemma~35.5]{ghm4} find one minimum cut in linear
time on a word RAM. Section~\ref{input:length} allows
binary integers and aligned fixed-point weights of
unequal lengths. Its sweeps preserve the ties needed for
the global cactus and for counting minimum 2-respecting cuts.

\subsection{Consequences of the GHM cover}

Searching the GHM orders with the original weights gives
$\lambda$ by Lemma~\ref{ch:sweep}. For each fixed rational
$1\le g\le g_0$, the selections of Lemma~\ref{gc:atoms:one}
at $g\lambda$ give the atoms, KT partition and separating cuts
(Section~\ref{chapter:threshold}). At $\lambda$ they give the
labeled cactus by Section~\ref{sec:reader}.

Fix $o$ and take $T=g_0\lambda$. Every set on every allowed
deletion path occurs in some GHM order and is therefore
admitted. Since $g_0<6/5$, Theorem~\ref{gc:or:variation} gives
two orders. For each starting set, one of them displays all
its deletion paths. Both applications take deterministic linear
time with unit-cost operations on real weights.

These deductions use only coverage of individual cuts. In
Section~\ref{gc:cells} we need a common order for related cuts
on auxiliary graphs where the cover may be partial. Both
GHM~\cite[Lemma~28.8]{ghm4} and Theorem~\ref{gc:or:variation}
accept partial covers. GHM assume a minimum cut weight of at
least $1-\alpha$ and a threshold of at most $1+\alpha$,
with $\alpha\le 10^{-8}$. In our applications the ratio of
threshold to minimum can approach $5/4$.

For one moving position, we need both alternatives in one order.
For two positions, we check that all four assignments give admitted sets
so that Corollary~\ref{gc:variations:all} applies. We then use only $01$
and $10$ to orient the insertions. Theorem~\ref{gc:joint} on the original
graph gives a common order for entire deletion paths.

\clearpage
\appendix
\section*{\centering\LARGE Appendix}
\addcontentsline{toc}{appendixgroup}{Appendix}
\addtocontents{toc}{\protect\AppendixEntries}

\section{The comparison bound for spanning forests}\label{proof:mst}

For real weights, we use a minimum spanning forest (MSF)
algorithm in two places. Section~\ref{gc:classification}
reverses the comparison of edge weights to find a maximum
spanning tree. Section~\ref{gc:forest} minimizes the
auxiliary costs of Lemma~\ref{gc:fr:prune}, for which the
integer algorithm of Section~\ref{wd:section} also suffices.

We prove Theorem~\ref{mst} by adapting the argument of Khanna,
Putterman and Song~\cite[Sections~3--4]{kps}. The main task is
to bound the number of comparisons for each fixed graph. In this
model the graph and the preceding outcomes determine the next
comparison. Once we have a comparison tree of linear depth, the
reduction of Pettie and Ramachandran~\cite{gcpr} gives a uniform
linear-time algorithm.

\subsection{Reducing the number of edges}

Count parallel edges separately throughout this appendix.
Write $M$ for the number of input edges before the
Bor\r uvka phases. Within a subproblem, $p$ counts its edge
records and $n$ its incident vertices. We discard loops and
isolated vertices. Let $w(e)$ be the key of $e$, consisting
of its weight with ties broken by the original edge index.
Every copy of $e$ keeps this key through contractions,
projections and MSF computations.

A forest $F$ \emph{supports} an edge $e=uv$ if $u$ and $v$
are connected in $F$ at threshold $w(e)$, that is, by edges
of key at most $w(e)$. If $e\notin F$, it is then strictly
heaviest on its cycle with $F$ and can be discarded. Thus
given any $F$, it suffices to compute the MSF of $F$ together
with the unsupported edges.

We build a forest supporting most edges by successive
\emph{updates}. Each update inserts a list of edges and
replaces the union by its MSF. An MSF preserves connectivity
at every threshold, so support persists. Index the updates
over all calls in the construction of the supporting forest.
Let $p_i$ count the input edges of update $i$, including
the old forest. An edge used in several updates is counted
once per use.

\begin{lemma}[Supporting forest]\label{mst:cert}
Fix $\varepsilon>0$. For a graph with $p$ edges and $n$
incident vertices one can construct a forest $F$ such that
the set $U$ of edges unsupported by $F$ satisfies
\[
       |F|+|U|+\sum_i p_i
            \le \varepsilon p+O_\varepsilon(\sqrt{np}).
\]
Outside the MSF updates the construction uses
$O_\varepsilon(p)$ comparisons.
\end{lemma}

We can make the coefficient of $p$ small by fixing $\varepsilon$ and
then make the second term small compared with the original edge
count by contracting vertices. This yields an induction on the
number of edges. The proof of Lemma~\ref{mst:cert} itself recurses
on fewer vertices and charges MSF updates only for the sizes of
their inputs.

\begin{proof}[Proof of Theorem~\ref{mst} using Lemma~\ref{mst:cert}]
\emph{Comparison depth.}
Perform a fixed number $b$ of Bor\r uvka phases, contracting
a lightest incident edge at each nonisolated vertex in every
phase. The cut property justifies the choices. Each new
nonisolated vertex contains at least two previous ones, so
the number of incident vertices falls from at most $2M$ to
$n\le 2M/2^b$. If no edges remain, return the selected edges.

Apply the lemma to the remaining graph with $p\le M$ edges
and $\varepsilon=1/4$. Choose $b$ large enough that
$O_\varepsilon(\sqrt{np})\le M/4$. Thus
\[
                   |F\cup U|+\sum_i p_i\le M/2 .
\]
To identify $U$, an edge joining different trees of $F$
needs no comparison. For every other edge we need the
maximum key on the path joining its endpoints. Root each
tree, assign each parent edge to its child and split every
query path at its lowest common ancestor. This gives two
downward paths excluding the common ancestor. Omit empty
paths. By Koml\'os~\cite{kom}, the maxima on all $q$ such
paths take $O(n+q)$ comparisons. One comparison between
the two maxima when both are present, and one with the
edge itself, suffice per edge. We now compute the MSF of
$F\cup U$ and restore the edges selected by the Bor\r uvka
phases. The cycle and cut properties give an MSF of the
input graph.

The Bor\r uvka phases, the support tests and the work of
Lemma~\ref{mst:cert} outside the updates use $O(M)$ comparisons.
The recursive MSF computations, including the last one on
$F\cup U$, have at most $M/2$ input occurrences altogether.
Induction on $M$ gives linear comparison depth.

\emph{Uniform running time.}
Discard loops and retain a minimum-key edge in each parallel
class by grouping endpoints with two counting passes.
On the resulting simple graph, apply the algorithm of Pettie and
Ramachandran~\cite[Theorem~5.8 and Section~6]{gcpr} to each
nontrivial connected component. Their algorithm constructs
optimal comparison trees for small graphs by exhaustive
search~\cite[Sections~4.1 and~8]{gcpr}. Its time bound
includes this preprocessing. The comparison bound just
proved therefore gives linear time and space, including
the initial scan of all vertices.
\end{proof}

\subsection{Building the supporting forest}

Call the vertices to which edge endpoints are moved
\emph{portals}. Suppose the endpoints $u,v$ of an edge move
to portals $u',v'$ and we find a path from $u'$ to $v'$
at threshold $w(uv)$. To support $uv$ we must lift
the path and connect each endpoint to its portal at the same
threshold. Testing all these connections at every depth would
be too expensive. We test selected edges and count the
exceptions separately.

\paragraph{Spokes and projections.}
A call at depth $d\ge1$ starts with an empty forest $F$
on its $n$ incident vertices. Put
\[
               t=Ad^3,\qquad r=8t^3,\qquad k=r^2
\]
for a large fixed integer $A$. The call has $t$ blocks of
$t$ rounds.

A \emph{spoke} at $u$ is an incident edge chosen to connect
$u$ to a portal. A call starts without spokes or portals
of its own. Within a block the spokes stay fixed. At the end of the
block we may choose new spokes and add portals. A vertex chosen
as a portal remains one for the rest of the call. Only a
lighter edge can replace a spoke, possibly changing the portal
used by $u$. All spokes come from MSF updates, so $F$ continues
to support every spoke chosen in the call.

To project an edge $e=uv$, replace its ends by their portals
and record the two spokes used. Each successive projection
appends a pair to this record. We call $e$ \emph{admissible}
if every recorded spoke has key at most $w(e)$. All edges
are admissible at depth one. We maintain this property for
the edges of $F$ at every depth.

Projection reduces the number of vertices, but nearly all
edges may survive to the next depth. We postpone admissibility
tests until we process a batch. We inspect the pairs of
spokes on an edge in order, starting with the
first projection. At the first spoke heavier than $e$ we
\emph{reject} $e$ and record the depth of that projection.
For example, a test at depth three inspects the second pair
only if the first passes. If the first fails, the edge goes
back to depth one even if both spokes in the second pair are
light. In general, the copy just before the first failing
projection is admissible.

\paragraph{One action per edge.}
Assign each edge to just one round of the call. In that round, we either
project the edge to a child or add it to a \emph{batch} for processing at
the end of the block. Projection can connect portals
immediately, whereas the batch lets us choose new spokes.
The forest can change after each round, but the spokes
stay fixed throughout the block.

The following rule defines the \emph{preferred action} for
$e=uv$ at the start of a round. If an endpoint lacks a spoke
or the two spokes lead to the same portal, batching is
compulsory and preferred. Otherwise let $\kappa_e$ be the
larger of the two spoke keys. We prefer to batch $e$ if
$F$ connects $u,v$ at threshold $\kappa_e$, and to project
it otherwise.

Even if $u$ and $v$ are already connected at the cost
$\kappa_e$ of reaching their portals, a batch can still
lower the spoke keys.

In the compulsory cases, we batch without any comparisons.
Otherwise we act on an estimate of the preferred action.
Computing every preference exactly could again cost one
comparison per edge at every depth. Section~\ref{mst:assignments}
gives the assignment of edges to rounds and bounds the
effect of estimation errors.

\paragraph{What a child returns.}
In each round, recurse on the projected edges. The child
returns a forest and a list of rejections. Lift each forest
edge to its copy before projection. Take the same copy of
each rejected edge whose first failure occurred at the
current depth. Insert all these edges in one update.
The forest edges are admissible by induction, and each
rejected edge inserted here is admissible before its first
failure. Pass rejections due to earlier projections up to
the caller. Skip empty calls and empty updates.

Process the batch at the end of each block as described
below. After the last block, return the final forest and
the outstanding rejections. At depth one no rejections
remain. The path maximum queries in the proof above find
$U$ separately from this final forest.

\paragraph{Lifting support.}
Suppose the child forest supports the projection of $e$.
Consider any edge on the supporting path. Its key is at
most $w(e)$, and by admissibility so are the keys of the
two spokes recorded for it at this depth. The parent inserts
the lifted edge and still supports both spokes, even if the
spokes have left the forest. These three connections replace
the projected edge at threshold $w(e)$. Following the path
therefore connects the two \emph{portals} of $e$ at that
threshold. To reach the endpoints of $e$ itself, we also
need its own two spokes, whose larger key is $\kappa_e$.
Thus at the end of the round the parent connects the ends
of $e$ at threshold
\[
                             \max\{\kappa_e,w(e)\}.
\]
Subsequent updates preserve this connection.

\paragraph{Processing a batch.}
The last bound gives support for $e$ if both spokes have
key at most $w(e)$. At the end of a block we therefore give
every batch edge that we do not reject either direct support
or two such spokes. We also limit the number of portals to
keep the child graphs small.

At each vertex, group the incident batch edges by neighbor.
The representative of a group is its lightest admissible
edge, if any. We seek the $k$ lightest representatives, or
all of them if there are fewer. The selection procedure
below inspects admissibility only as needed. It rejects
each edge that fails a test and tests every representative
it selects. Insert the selected edges in one MSF update.

Each vertex selecting $k$ representatives gives a list of
$k$ \emph{distinct} neighbors. We need only one portal from
each full list. Repeatedly pick a vertex in at least $r$
lists that have yet to be met. This takes at most $n/r$
picks, since each pick meets at least $r$ new lists.
The remaining lists contain fewer than $nr$ incidences in
total. Since $k=r^2$, there are fewer than $n/r$ such
lists. Add one vertex from each. Designate the at most
$2n/r$ chosen vertices as portals. For every full list,
take one of its representatives leading to a chosen portal
as a candidate spoke. If a spoke already exists, keep the
lighter of the two.

Even counting portals from all $t$ blocks, we have at most
$2tn/r$ portals. Every child graph uses only these vertices,
so the $t^2$ rounds give at most $2t^3n/r=n/4$ child vertices
in total. In particular, the recursion terminates.

\paragraph{Finding the representatives.}
For a list of $h$ edges and quota $k$, we use $O(h)$ comparisons
outside admissibility tests and $O(k\log(1+h))$ successful
tests. For zero quota, return the empty list. If $h\le k$,
test all edges and return the lightest admissible one in each
group having one. Otherwise use median selection~\cite{BFPRT}
to split off the $\lfloor h/2\rfloor$ lightest edges. Scan
the lower half, skipping groups in which a test has already
succeeded during this scan. Stop as soon as tests have
succeeded in $k$ distinct groups. If this happens, recurse
only on the lower half. Otherwise, for each group in which
a test succeeded, find its lightest admissible edge in the
lower half by a recursive call with quota one. Remove all
these groups from the upper half and recurse on the remaining
edges with the reduced quota.

If the scan finds $k$ groups, all $k$ desired representatives
lie in the lower half. Otherwise every group found there
must contribute its minimum and the remaining groups can
contribute only from the upper half. This proves the
selection rule.

For quota one, we only halve the list and never start a
separate group search. There is at most one successful test
per step. For a general quota, the main list halves at each
step up to rounding. There are at most $k$ separate searches
with quota one, since each reduces the remaining quota by one.
Their input sets are disjoint subsets discarded from the main
list. Thus the work outside tests is linear in $h$, and the
main search and the separate searches each use at most
$O(k\log(1+h))$ successful tests in all. After the first
failed test of an edge, later tests reuse the recorded
depth of its first heavier spoke.

\paragraph{Support for untested edges.}
Consider a batch edge $e$ that was not rejected. If tested,
it was admissible. If neither endpoint ever tested it, we
can treat it as admissible in the analysis. Indeed, the
selection rule is correct for arbitrary answers to the
admissibility tests. Changing an unqueried answer cannot
change either endpoint's search. In particular it cannot
change the representatives we insert, all of which passed
actual tests.

Under this choice, the group of $e$ offers a representative
of key at most $w(e)$ at each end. If either endpoint selects
that group, the inserted representative joins the endpoints
of $e$ and gives support. Otherwise both lists are full and
all their selected keys are at most $w(e)$. Thus both endpoints
have spokes of key at most $w(e)$ after the update.

\subsection{Scheduling the edges}\label{mst:assignments}

We now choose the round in which each edge acts. Our aim is to
leave few edges unsupported and to spend few comparisons on
failed projections.

A batch may leave an edge with two light spokes but without
support. A projection may connect its endpoints at threshold
$\kappa_e$ when we need the lower threshold $w(e)$. To see
when these outcomes matter, consider the preference for
$e$ at the start of \emph{every} round, even though the
edge acts in just one round.

\paragraph{Rounds that can leave an edge unsupported.}
Within a block, spokes stay fixed and connectivity persists
at every threshold. Thus the rounds preferring projection
form a prefix of the block. If a preferred projection connects the
ends of $e$ at $\kappa_e$, the prefix ends there. Mark the last
round of every nonempty prefix.

For batching we want another chance to use the two light
spokes in a later block. In the last block containing any
preference for batching, mark all rounds preferring it.
Thus $e$ has at most $t$ marks of each kind, at most $2t$
among its $t^2$ rounds. Call its assignment \emph{bad} if
the assigned round is marked or if the action taken differs
from the preferred action.

\begin{claim}[Bad assignments]\label{mst:bad-assignment}
Each $e\in U$ has a bad assignment in the initial call or
in a call containing a projection of $e$. For every rejected
edge, the assignment at the first depth where a projection
uses a spoke heavier than the edge is bad.
\end{claim}
\begin{proof}
At the depth of the first heavier spoke, $\kappa_e>w(e)$.
The procedure inserts $e$ as soon as the child returns the
rejection. If projection was preferred, this was the last
such round of the block, since $F$ now connects the endpoints
at threshold $\kappa_e$. Otherwise the actual projection
disagreed with the preference. Either case gives a bad
assignment.

Now follow an edge with no bad assignments down to the call
where it is batched. The first part of the proof rules out
rejection. If the batch does not already give support, it
gives two spokes of key at most $w(e)$. The assigned
round was unmarked, so batching is preferred in some round
of a later block. By then both endpoints still have spokes
and neither spoke is heavier. If the portals coincide, the
spokes give support. Otherwise the preference for batching
gives connectivity at $\kappa_e\le w(e)$.

Lift this support one depth at a time. If $\kappa_e>w(e)$
at a projection, the lift would connect the endpoints at
$\kappa_e$, making batching preferred throughout the rest of
the block. Since projection was preferred in the assigned
round, that round would be marked, a contradiction. Hence
each lift gives support at threshold $w(e)$.
\end{proof}

\paragraph{Counting possible preferences.}
For fixed marks, a uniformly chosen round would hit a mark
with probability at most $2/t$. The schedule, however, affects
the forest in later rounds and hence the marks themselves.
We need one schedule that works for every possible array of
preferences on all $p$ edges in all $t^2$ rounds.

Fix the node of the comparison tree where the call begins.
The preceding comparison outcomes determine its input
graph. Each child will choose its own schedule at its
starting node.

Put $H=\sqrt{np}$, with $n\le2p$. For one round we claim
there are at most $\exp(O(H))$ possible preference vectors.
First count the possible forests and spokes. There are at
most $\binom{p+n}{n}$ forests by padding with dummy items to
size $n$, and at most $\prod_v(1+\deg v)$ ways to choose
the spokes, allowing a missing choice at each vertex. By
the binomial bound and the arithmetic--geometric mean
inequality with $\sum_v\deg v=2p$, both logarithms are
$O(n\log(2+p/n))=O(H)$.

Fix the forest and spokes. Omit coordinates where batching
is compulsory and those where $u,v$ are disconnected in
the forest. Their answers are known. For each remaining
edge, take the maximum over the forest path and its two
spokes. Count a separate item for each forest edge and each
designated spoke, at most $2n$ items altogether. Break ties
between copies of one edge in fixed order, with spoke copies
above the forest copy. Then the maximum is a spoke exactly
when the path connects the endpoints at threshold $\kappa_e$,
including equality. This determines the preference.

For these fixed query sets we use the counting argument
attributed to Fredman in~\cite[Lemma~3.9]{kps}. A histogram
recording only how often each item wins determines the
entire vector of maxima. To see this, rank the items by a
strict order realizing one vector of answers. Any different
vector choosing one item from each of the same sets has
smaller total rank, since every changed coordinate decreases.
Equal histograms would force equal totals. With at most
$p$ queries and $2n$ items there are at most
$\binom{p+2n}{2n}$ histograms, again $\exp(O(H))$. This
proves the claim.

\paragraph{Fixing the schedule.}
Consider all arrays of $t^2$ such vectors satisfying the
prefix condition within each block. Multiplying the one-round
bounds gives at most $\exp(O(t^2H))$ arrays, including every
array the call could produce.

For a fixed array $a$, mark its rounds for each edge as above.
Assign the edges independently to uniformly random rounds.
Let $B_a$ count the edges assigned to marked rounds. Each
edge contributes one with probability at most $2/t$.
Independence for this fixed array and summation over all
arrays give
\[
 \E 2^{B_a}\le(1+2/t)^p,\qquad
 \E\sum_a 2^{B_a}\le \exp(O(t^2H+p/t)).
\]
Fix a schedule for which the sum is at most this bound.
Every summand satisfies the same bound, so
$B_a=O(p/t+t^2H)$ simultaneously for every $a$, including
the array produced by this schedule.

\paragraph{Estimating the preferred actions.}
The same count lets us avoid computing the preference of
every edge. An estimate of the whole vector with at most
$p/t^3$ errors per round suffices. Even counting errors on
edges assigned to other rounds, this gives at most $p/t$
over all $t^2$ rounds.

For one round, fix two possible preference vectors differing
in more than $p/t^3$ places. A list of $q$ independent
uniform edge coordinates misses all their differences with
probability at most $(1-1/t^3)^q\le\exp(-q/t^3)$. Taking
$q$ a sufficiently large constant times $t^3H$, rounded up,
makes the union bound over $\exp(O(H))$ pairs less than one.
Thus a fixed list of $O(t^3H)$ coordinates distinguishes
all such pairs.

At the start of a round, we obtain the answers on this list
by batched path maxima and comparisons with the two spokes.
For each possible list of answers, the comparison tree can
prescribe a matching preference vector consistent with the
current forest and spokes. Such a vector exists because
the true vector is one. These vectors agree on the list
and on all compulsory decisions, so they differ in at most
$p/t^3$ places. Since $n=O(H)$, the comparison cost over
all $t^2$ rounds is $O(t^2(n+t^3H))=O(t^5H)$.

Both random choices serve only to establish existence. At the start of
each call, the comparison tree fixes the schedule and the
list of coordinates. The marked rounds and the estimation
errors together account for $O(p/t+t^2H)$ bad assignments.

\subsection{Summing the costs}

\begin{proof}[Proof of Lemma~\ref{mst:cert}]
A projection can retain nearly all the edges at every depth.
We therefore separate terms linear in the number of edges
from terms that also depend on the number of vertices.
A call on $n'$ vertices and $p'$ edges has children with at
most $n'/4$ vertices in total by the portal bound. They have
at most $p'$ edges altogether, since each edge has just one
assigned round. Write $H'=\sqrt{n'p'}$ for this call.

Let $n,p$ denote the input sizes of Lemma~\ref{mst:cert}.
At depth $d$ the vertex counts sum to at most $4^{1-d}n$
and the edge counts to at most $p$. By Cauchy--Schwarz,
\[
    \sum_{\text{calls at depth }d} H'
         \le \sqrt{4^{1-d}np}=2^{1-d}\sqrt{np}.
\]
Let $B_d$ count the bad assignments at depth $d$. Each call
contributes $O(p'/t+t^2H')$, including marks and estimation
errors. We weight the count by $d$ because testing a projection
history may require that many comparisons. With $t=Ad^3$,
\[
 \begin{aligned}
 \sum_{d\ge1} dB_d
   &\le O\left(p\sum_{d\ge1}\frac{d}{Ad^3}\right)
           +O\left(\sqrt{np}\sum_{d\ge1}d(Ad^3)^2 2^{1-d}\right)\\
   &= O(p/A)+O_A(\sqrt{np}).
 \end{aligned}
\]
The constant in $O(p/A)$ is absolute. More generally, the
geometric bounds above let us multiply the sums of the
vertex counts and of $H'$ by any fixed polynomial in $d,t$
and still get $O_A(n)$ and $O_A(\sqrt{np})$ over all depths.

\emph{Unsupported edges and failed tests.}
By Claim~\ref{mst:bad-assignment}, every unsupported edge in
the initial call has a bad assignment at some depth. Each
projected edge comes from just one original edge, so at most
$\sum_{d\ge1} B_d$ original edges lack support.

A test discovering a first failing projection at depth $d$
stops after $O(d)$ comparisons even if made in a deeper
call. We cache this depth and insert the edge once, at depth
$d$. Since an edge has at most one descendant per depth,
its bad assignment there accounts for at most one failed
test and one insertion. Thus failed tests use
$O(\sum_{d\ge1}dB_d)$ comparisons, and the insertions add
at most $\sum_{d\ge1} B_d$ input occurrences in the MSF updates.

\emph{Other inputs to the updates.}
In a call on $n'$ vertices, all other input occurrences in
the updates total $O((t^2+tk)n')$. Each round contributes
at most two forests, and each block contributes the current
forest and at most $k$ selected edges per vertex.
These contributions sum to $O_A(n)$.

\emph{Remaining comparisons.}
For the median selections, each original edge belongs to
just one final batch, with one incidence at each end.
Comparisons outside admissibility tests in these selections
therefore total $O(p)$. A successful test at depth $d$ uses
$O(d)$ comparisons. Bounding each batch degree by the degree
in the current call, the successful tests over its $t$ blocks
use at most
\[
 O\left(dt k\sum_v\log(1+\deg v)\right)=O(dt k H')
\]
comparisons. Spoke updates and preference estimates also
cost a polynomial in $t$ times $H'$. The total outside the
MSF updates is therefore $O_A(p)$, since $n\le2p$.

Including $|F|\le n$, we obtain
$|F|+|U|+\sum_i p_i=O(p/A)+O_A(\sqrt{np})$.
Choose $A$ large enough that the coefficient of $p$ is at
most $\varepsilon$. The second constant then depends only on
$\varepsilon$.
\end{proof}

\section{Tree algorithms and crossing families}\label{app:trees}

\appendixentry{app:tree}{Weights between subtrees}
\begin{proof}[\entrynumber Weights between subtrees (Lemma~\ref{ch:turn})]
A graph edge can cross many subtree boundaries, but its
path turns at just one node. For each nonloop record, find
the lowest common ancestor of its endpoint leaves. From
each leaf, a level ancestor query at the depth just below
this ancestor finds the child through which the path passes.
Both types of query take constant time after linear
preprocessing~\cite{lca,level}. Number the nodes consecutively,
write the smaller child index first and group records by
child pair with two stable counting sorts. Keep both record
endpoints. For the scans in Section~\ref{ft:band}, sorting
incidences by ancestor and endpoint preorder also makes each
child subtree consecutive within the list of its parent.

Summing each nonempty list gives the weight $w_{ij}$ between
the subtrees of siblings $i,j$. All omitted pairs have
weight zero. Of the weight $d_i$ leaving the subtree at $i$,
exactly $\sum_{j\ne i}w_{ij}$ goes to siblings. The remainder
$p_i$ leaves the parent subtree, and every edge leaving it
comes from one child. This proves~\eqref{ch:exterior}.
Starting with the weighted degrees at the leaves, compute
these sums in postorder, processing each nonempty list
once for each member of its child pair. For a set $I$ of
children, $\sum_{i\in I}d_i$ counts each edge between two
of their subtrees twice in addition to the boundary of
their union, giving~\eqref{in:boundary}.

For the boundaries alone, Karger's
formula~\cite[Lemma~5.9]{karger} uses one postorder sum.
Add each edge weight at both endpoints and subtract it twice
at their lowest common ancestor. Within a subtree the
terms cancel if both ends are inside, and a record with
just one endpoint inside contributes exactly once.
\end{proof}

\appendixentry{app:lam}{A bounded laminar decomposition}
\begin{proof}[\entrynumber Decomposition into laminar families (Lemma~\ref{gc:or:lam})]
We are given $q$ intervals on $1,\ldots,N$, no $w+1$ of
which cross pairwise. For $w=1$ the family is laminar.
For $w>1$ we partition it into $O_w(1)$ families with
clique bound $w-1$ and recurse. We use breadth-first
levels of the crossing graph. A crossing clique at one
level can grow by one if all its intervals cross a common
interval at the previous level. Our coloring will force
this condition on every monochromatic crossing clique
at positive depth.

First make all endpoints distinct. At each position, put
starts before ends, so that intervals meeting just there still
meet. Order tied starts by decreasing end and tied ends
by decreasing start. For identical intervals, reverse the
order of copies at their right endpoints. This preserves
nesting, disjointness and crossings. Renumber the endpoints
consecutively.

\paragraph{Finding the levels.}
Start each component at a longest undiscovered interval.
By the search rule in Section~\ref{ch:search}, when we
process $X$ it suffices to find the undiscovered intervals
$Y$ meeting both $X$ and its complement. These are the
intervals \emph{mixed} by $X$.

An interval $Y=[l,r]$ is mixed by $X$ exactly when the
range $[l,r-1]$ of gaps internal to $Y$ contains a boundary
gap of $X$. Ignore empty ranges. If two such ranges meet
without containment, the original intervals overlap as well.
Extending both right endpoints by one preserves the strict
endpoint comparisons. Thus the same clique bound $w$ holds
for the gap ranges. Before tied endpoints are separated, the
converse need not hold. The intervals $[1,2]$ and $[2,3]$
overlap but have disjoint internal gap ranges.

\paragraph{Reporting the intervals that contain a given gap.}
Construct a directed acyclic graph with one input per
gap and one output per nonempty range. Each input must
reach precisely the outputs whose ranges contain its gap.
To process $X$, activate its two boundary gaps, propagating
along outgoing arcs. Enqueue each undiscovered interval
whose output is reached. Finish propagating before taking
the next interval from the queue. We scan the arcs from
a node only on its first activation, since all reachable
outputs are then discovered. This holds across components
as well. Thus the total cost is linear in the size of the
directed graph plus the number of intervals.

Group consecutive positions in blocks of four, allowing
a shorter last block. Link each position to its block.
A range consists of a possibly empty run of complete
blocks and at most six other positions. Link the latter
directly to its output. Identify equal nonempty runs by integer sorting.
Recurse with the blocks as inputs and the distinct runs
as ranges, linking each recursive output to all ranges
that gave its run. This gives the desired reachability.
With at most four positions, just link inputs to outputs
directly.

If two runs meet without containment, they share a complete
block. Each also has a complete block with at least one
position outside the other range. Thus the two original
ranges meet without containment.
On $p$ blocks, draw the run $[l,r]$ as a chord joining
gaps $l-1,r$ of a convex polygon. Properly crossing
chords give overlapping runs. The Capoyleas--Pach
bound~\cite{gccp} gives at most $2w(p+1)$ distinct
chords on $p+1$ vertices without $w+1$ pairwise crossings.
Thus after the first stage the number of ranges at each
stage is linear in its number of positions for fixed $w$.
The positions decrease geometrically, giving $O_w(q+N)$
total work and space. Buckets by interval length give
the initial set of each component within the same bound.

\paragraph{Reducing the clique bound within a level.}

An interval $X$ at level $d>0$ cannot contain an interval
$P$ at level $d-1$ of its component. If $P$ started the
component, this follows from its maximum length and the
distinct endpoints. Otherwise the parent of $P$ in the
search, at level $d-2$, crosses $P$. Every interval
containing $P$ meets both sides of this parent, so $X$
would have been discovered by level $d-1$.

Fix one component and a level $d>0$. Mark the endpoints
of the preceding level. Each interval at level $d$
contains a mark, since it crosses its parent. Conversely,
each mark it contains certifies a crossing with the
interval supplying it, since it cannot contain that
interval. A crossing clique sharing a mark can therefore
have size at most $w-1$. We color this level so every
monochromatic crossing clique shares a mark.

Make the gaps between marks, including the two outer
gaps, vertices of a graph. Each interval joins the two
distinct gaps containing its endpoints. Remove duplicate
edges. Properly crossing chords in this order of the
gaps give crossing intervals. Thus each induced subgraph
on $p$ vertices has at most $2wp$ edges by~\cite{gccp}.
Repeatedly remove a vertex of degree at most $4w$ and
color greedily in reverse order with $4w+1$ colors.
Give each interval the color of its left endpoint's gap.

In a monochromatic crossing clique, let $l$ be the
largest left endpoint and $r$ the smallest right
endpoint. Pairwise intersection gives $l\le r$.
If $[l,r]$ contained no mark, $l$ and $r$ would lie in
the same gap. The interval ending at $r$ would then join
its left gap to the gap of $l$. Those gaps are adjacent
and so have different colors, contradicting that the
intervals ending at $r$ and starting at $l$ have the
same color. Thus the clique has a common mark and size
at most $w-1$.

The initial intervals of all components form a laminar
list. Group the remaining intervals by color and parity
of their level, across all components. An edge of the
crossing graph joins levels at distance at most one.
Hence a crossing clique within a group lies at a single
level of one component. Recurse on each group with
bound $w-1$.

Each endpoint is used at most twice per stage, for its
own level and as a mark. Bucket sorts by component, level
and position, then by gap pair, and linear-time vertex
removal suffice. Since both the depth and the branching
of the recursion are bounded in terms of $w$, the total
time and space are $O_w(q+N)$.
\end{proof}

\appendixentry{app:mixed}{Minimal mixed sets}
\paragraph*{\entrynumber Finding the minimal mixed sets (Lemma~\ref{gc:or:mixed}).}
We are given two inclusion trees on the same leaves. For
each listed source $X$ we need the minimal listed targets
$R$ meeting both $X$ and its complement. The handle test in
Section~\ref{chapter:host} also needs representatives of
$R\cap X$ and $R\setminus X$. Searching down the target
tree for each $X$ could traverse a long chain many times.
We reverse the search. Fix a listed target $R$. We seek
the sources $X$ that divide $R$ but none of its children.
Such an $X$ contains one whole child and misses another.
A child may be an individual leaf.

For each target node $D$ let $a_D$ be the lowest common
ancestor of its leaves in the source tree. A listed source
$X$ contains $D$ exactly when it lies at or above $a_D$.
For each child $D$ of $R$, the path from $a_D$ up to but
excluding $a_R$ thus gives the sources containing $D$
but missing part of $R$. Taken together, these paths give
all candidates for $R$. We need to avoid repeated work on
shared paths and exclude the candidates that divide some
other child of $R$.

\paragraph{Combining the paths.}
Compute the $a_D$ by a postorder traversal of the target
tree using constant-time lowest common ancestor queries.
For each listed $R$, form a tree on the $a_D$ of its
children and their lowest common ancestors, rooted at
$a_R$. Each edge of this small tree represents a path
in the source tree. Including its lower endpoint and
excluding its upper endpoint makes these paths disjoint.

Construct all these trees together. Sort by target $R$
and source preorder, insert the lowest common ancestors
of consecutive entries for each $R$, and then sort again.
Every branch point occurs between consecutive entries
in different child subtrees. Remove duplicates and find
parents with a stack of ancestors. The total size is
linear, since each child contributes one entry and we
add at most one ancestor per consecutive pair. Integer
sorting thus takes linear time.

\paragraph{Stopping a search.}
Process the listed targets $R$ in postorder. For every
edge of the small tree at $R$, walk up its source path,
skipping individual leaves. At a listed source $X$, stop
this walk if a strict descendant of $R$ has already been
recorded for $X$. Otherwise record $R$ for $X$ and
continue.

By induction in postorder we have already recorded all
minimal mixed targets strictly below $R$. Such a record
exists for $X$ exactly when $X$ divides some child $D$
of $R$. Thus if the test fails to find a record, $R$
is minimal for $X$.

If the test finds a record, we can skip the rest of this
path. Indeed, $X$ meets $D$ but misses a leaf of $D$,
so $a_D$ is strictly above $X$. Since $a_D$ is a node
of the small tree, it cannot lie strictly inside the path
of one of its edges. The walk excludes the upper endpoint
and therefore stays strictly below $a_D$. Every remaining
source on this walk still meets $D$ without containing
it. None can have $R$ as a minimal mixed target.

Entry and exit times test ancestry in constant time.
The disjointness bound in the proof of Lemma~\ref{gc:or:mixed}
allows at most three recorded targets per source. Thus each
step tests at most three nodes. There are at most three
successful steps per source, and at most one unsuccessful
step and one skipped leaf per edge of a small tree.

\paragraph{A vertex on either side.}
For $R\cap X$, store at each small tree node, including
each branch point, a child $D$ of $R$ whose $a_D$ is at
or below that node. Propagate one choice upward. A leaf
of the child stored at the start of a walk belongs to
every source reached by it. For $R\setminus X$, take the
first or last leaf of $R$ in source preorder. At least
one lies outside $X$, since $X$ is an interval in that
order and misses part of $R$. Postorder traversals give
both extrema within the same linear bound.

\appendixentry{app:components}{The component tree}
\paragraph*{\entrynumber Finding parents in the component tree (Lemma~\ref{gc:or:components}).}
Each of the $q$ occurrences in the $H$ laminar lists has
a parent in its own inclusion tree. A crossing component
$K$ may share no list with its parent in the auxiliary tree. We must place $K$ above exactly the leaves
in $U_K$, the union of its sets. We can find its parent
from a single leaf, without enumerating the union.

Give the occurrences distinct priorities $1,\ldots,q$,
sorting by increasing cardinality, then list index, then
postorder in that list. Priorities increase strictly up
each inclusion tree. Let $d_K$ be the largest priority
in $K$ and choose a vertex $x$ of the corresponding set.
Among the occurrences containing $x$, take the one of least
priority greater than $d_K$. Its component is the parent
of $K$. Attach each vertex leaf to the component
of the least-priority set containing it. In both rules,
use the common root if there is no qualifying occurrence.

To see why the rule works, consider intersecting occurrences
$A,B$ in different components, with $A$ earlier. If the sets
are distinct, then $A\subsetneq B$. By the \hyperref[cross:nesting]{nesting
argument in Theorem~\ref*{cross:transfer}}, the union of the component of
$A$ lies inside $B$. Hence all occurrences of that component
precede $B$. Equal copies in different components must be
isolated, and the priority rule orders them as well.

Fix any leaf $y\in U_K$ and read the occurrences
containing $y$ in increasing priority order. As soon as
we pass from a member of $K$ to a member of another
component, we have passed \emph{all} priorities in $K$,
even if the last member containing $y$ has priority
less than $d_K$. Every occurrence in the remaining
suffix contains all of $U_K$. Thus the occurrences of
$K$ containing $y$ are consecutive, and the suffix
after them is the same for every $y\in U_K$. In
particular, its first occurrence can be found using
$x$. The parent rule therefore puts exactly these
components, in order, on the path from a vertex leaf
to the root. The leaves below $K$ are $U_K$, and each
child of $K$ lies wholly in one atom of $K$.

Postorder traversals give sizes and representative leaves.
Stable counting sorts give the priorities. For each list
deactivate the individual leaves of its inclusion tree.
Process the parent queries in order of increasing threshold,
using $d_K$ for $K$ and zero for a vertex leaf. Deactivate
a listed set when the threshold reaches its priority.
The nearest active ancestor of the chosen leaf is then
the qualifying set of least priority in this list.
Reaching the artificial root, which stays active, means
no set qualifies. Bucketing queries by threshold and
taking the least qualifying priority across lists costs
$O(H(n+q))$ work by Lemma~\ref{gc:or:near}.

\paragraph{Grouping children.}
Choose a leaf below each child of $K$. In every list,
find the deepest set of $K$ containing this leaf. Traverse
one list at a time with a stack of ancestor sets for each
component. Before pushing a set, the top of its stack
gives its parent within the component. Bucket the queries
by leaf and answer them as the traversal reaches that
leaf. The $H$ answers, using a special symbol for absence,
determine the child's membership in all sets of $K$.

Group children with equal tuples within each component
by $H$ stable counting passes and a final pass on the
component index. All passes run over all components
together with key ranges $O(n+q)$. Each group gives one
atom that omits $o$. In the local inclusion tree
for each list, attach a leaf for this atom below its
deepest containing set, or at a local artificial root if
there is none. Attach the atom containing $o$ at that root as well.

\appendixentry{app:query}{Separation queries}
\paragraph*{\entrynumber Constant-time separation queries (Section~\ref{query:atport}).}
A query asks how many distinct cuts represented by the cactus
separate two labels. Work on the marked tree rooted at $o$, before
replacing its cycle nodes. At a cycle node $Q$ of degree
$d_Q$, the contribution beyond the marked edges for a
path using distinct ports $a,b$ at cyclic distance $s$ is
\[
                     h_Q(a,b)=s(d_Q-s)-2 .
\]
We store root distances that account for all these
contributions except possibly the one at the lowest
common ancestor.

Give each downward tree edge length one if marked and
zero otherwise. If its upper endpoint is a cycle node
$Q$, add $h_Q(p,a)$ to the length, where $p$ is the
parent port and $a$ the port of this edge. Store the
resulting distance $d(x)$ from the root to every node $x$.

For leaves $u,v$ carrying the queried labels, let $z$
be their lowest common ancestor. Start with
$d(u)+d(v)-2d(z)$, which is zero for $u=v$. This counts
each marked edge on the path and the contribution at
every cycle node where the path uses the parent port.
Only $z$ can use two child ports. If $z$ is a cycle
node $Q$ with child ports $a,b$ on the path, replace
$h_Q(p,a)+h_Q(p,b)$ by $h_Q(a,b)$.

Static lowest common ancestor and level ancestor queries
identify the two children in constant time~\cite{lca,level}.
For the latter queries, use the ordinary tree depth, counting
edges regardless of length. Port indices give $s$. All counts fit in a
constant number of index words. The products $s(d_Q-s)$ can use
the digit multiplication table of Appendix~\ref{wd:integer},
built for $n$ in linear time and space. The tree, cactus
and query index take linear space, and all construction
passes take linear time.

\section{Graph algorithms and arithmetic}\label{app:implementation}

\appendixentry{app:layers}{Capped forest layers}
\begin{proof}[\entrynumber Proof of Lemma~\ref{gc:layers}]
The scan assigns a unit edge to layer $j$ when it raises a
vertex's key to $j$. We show that every unit edge joining
different components of layer $j$ must have been selected in a
lower layer. This gives both assertions of the lemma.

Ignore loops. Give every vertex an initial key of zero.
At each step, scan an unscanned vertex of maximum key.
For a bundle of multiplicity $a$ leading to an unscanned
neighbor of key $k$, perform just $\min\{a,D-k\}$ unit
increases of that key. Put the unit edge raising the key
to $i$ in $F_i$. Once the key reaches $D$, we ignore all
further increases.

In each layer, a vertex has at most one edge to an earlier
vertex in the scan. The last vertex of a cycle would need
two, so each layer is a forest.

Fix $1\le j\le D$. Just before each step, all unscanned
vertices of key at least $j$ lie in one component of the
current $F_j$. Initially there are none. If any exist, the
chosen vertex is one of them. Each neighbor whose key
reaches $j$ in this step joins the chosen vertex in $F_j$.
If the set was empty, all new members are thus connected
through the chosen vertex. This proves the invariant.

Consider a unit edge placed above layer $j$ or ignored at
the cap. If its unscanned endpoint began the step with key
at least $j$, the chosen vertex did too, so the invariant
connects them in $F_j$. Otherwise the key reached $j$
during this step, joining the two endpoints in $F_j$.
Thus every edge joining different components of $F_j$ belongs
to an earlier layer and
$|E_j|\le(j-1)(v-1)$.

In particular, the endpoints of each edge of $F_D$ are joined
by a path in every earlier layer. Any cut separating these endpoints
crosses a distinct selected edge in each of the $D$ layers.
Hence $|\partial_F X|<D$ forces $X$ to be a union of
components of $F_D$.

Store vertices in buckets by key. A pointer to the largest
occupied bucket moves up by at most one per unit increase,
so its total downward movement is at most the number of
increases. The scan makes at most $vD$ successful unit
requests and at most one failed request per bundle, for
$O(p+vD)$ time.

When the $p$ unit edges are listed individually, at most
$p$ increases occur. In this case, if $D>p$ we need only
$p$ positive buckets and $F_D$ is empty. Thus $\min(D,p+1)$
suffices. Recording the selected edges and traversing the
last forest give $F$ and the components of $F_D$ in
$O(v+p)$ time.
\end{proof}

\appendixentry{app:scale}{The scale for rounding}
\paragraph*{\entrynumber Finding the scale for rounding (Section~\ref{round:scale}).}
For each cut in the family defining the scale, consider the largest
exponent of a record crossing it. We need the least of these maxima,
$e_*$. Use only positive nonloop records. \emph{For global cuts},
the records of exponent at least $t$ meet every cut
precisely when they connect the graph. Thus $e_*$ is the
largest such $t$. At the median exponent $t$, if the records
strictly above $t$ connect the graph, keep only those records.
If even the records at or above $t$ leave it disconnected,
contract their components and keep the lower records joining
different components. This preserves connectivity at every
lower threshold. In the remaining case, return $t$.
Each continuing step at least halves the number of records.
The remaining graph is connected, so it has at most one more
vertex than it has records. Linear-time median selection~\cite{BFPRT}
and the graph scans thus take linear time in total.

\emph{For the prescribed tree $F$}, shift the exponent keys
by subtracting their minimum. Sort the records by decreasing
key, retaining the original exponents. Since the shifted
keys are $O(S\log(2+S))$, a constant number of counting passes
in radix $2^{\lceil\log_2 S\rceil}$ costs $O(S)$ time and
space. Root $F$ and assign to each tree edge the first
record whose path uses it. Keep the root active throughout
and every other vertex active until its parent edge receives
a record.

Split each path at the lowest common ancestor of its
endpoints, found in constant time after linear
preprocessing~\cite{lca}. On each piece, start at the lower
endpoint and find its nearest active ancestor by
Lemma~\ref{gc:or:near}. Stop if this ancestor is no deeper
than the upper endpoint. Otherwise assign the record to
the ancestor's parent edge, retire the ancestor and repeat.
There is one retirement per edge and one stopping test per
piece, so the total time is linear. Since the positive support is connected, every tree
edge receives the largest exponent among records crossing
its fundamental cut. The least of these exponents is $e_*$.

\appendixentry{app:width}{Bounds on intermediate weights and counts}
\paragraph*{\entrynumber Bounds on intermediate weights and counts (Lemma~\ref{wd:lem:width}).}
Let $W$ be the total integer weight after loop removal.
We first bound the values carried from one step to the next.
The grid of Section~\ref{gc:classification} starts at $Z$.
Each candidate for $Y$ multiplies a tree weight by at most
$2m_+$, so $Z<2Y\le4m_+W$. Capping at $Z$ can only decrease
the total.

In the repeated contractions of Section~\ref{gc:scale}, a
scan on $v$ vertices with unit $U$ leaves total weight
$O(vU)$ between the classes. Replacing those edges by stars
at most doubles this amount. Introducing the next batch adds
at most $W$. Each new scan therefore starts with $O(P^2W)$
total weight, since $v\le P$ and $U\le Z$. This also
bounds the intermediate degrees, independently of how many
times we form stars.

The grid was obtained by doubling a positive pooled integer
$r\le u_1\le\lambda$ up to $Z$. Each unit used in these
contractions is a dyadic fraction of $Z$ at least $\lambda$,
so it is one of the stored doublings of $r$. In particular,
$\widehat\lambda$ is an integer at most $Z$. The search
starts at $\underline\lambda=\widehat\lambda/2^{14}$.
Clearing the fixed denominators in Section~\ref{gc:descent}
therefore gives integer units for the trials.

\paragraph{Temporary comparisons.}
The algorithm forms the larger multiples needed for a test
on temporary copies. We bound the multipliers in the order
in which they arise.
\begin{itemize}
\item To start the grid, we multiply a median by $2^{100b_\ell}$.
If the last grid index $\ell$ is positive, then
$40b_{\ell-1}<\log_2 P$ and $b_\ell\le1.0011b_{\ell-1}$.
For $\ell=0$ the exponent is fixed. Thus the multiplier is
polynomial in $P$. The stored doublings up to $Z$ suffice for
subsequent grid tests and supply every unit for the repeated
contractions.
\item In Lemma~\ref{gc:sc:lem:cap}, write the threshold
as $U/B$ with $B$ a fixed power of two. With $p$ edges and
$v\ge2$ vertices, the lemma takes $\ell$ to be the least
power of two at least $\max\{1,p/(v-1)\}$. Its median
test compares a weight multiplied by $B\ell$ with $U$.
Here $\ell=O(1+p)$. The repeated subtractions decrease
the remainders.
\item For the star construction, let $B=2^{b_j-u}$ be the
scale in~\eqref{gc:release:eq}. Lemma~\ref{gc:release:bounds}
applies Lemma~\ref{gc:sc:lem:star} with parameter $2B^{10}$.
Its tenth power is $2^{10}B^{100}$. We have $0\le2u\le b_j$
and $0\le z<100$. If the last grid index $\ell$ is positive,
then $b_j\le b_\ell\le(1.0011/40)\log_2 P$.
Otherwise $b_j=b_0$ is fixed. Hence the
exponents have magnitude $O_g(1)+O(\log P)$ with an
absolute coefficient of $\log P$. To reassign deferred
endpoints, we compare $2^{114}$ times an incidence count
with $B_i^{96}$.
\item In Section~\ref{gc:pricedforests}, the weight ranges
are tested with $s^{10}$ and $(2s)^{10}$. Since each positive
weight is at least $B_i^{-101}$, the multipliers are polynomial
in $B_i$. The tests on supporting weights use multiples
up to $102D^{20}$, with $D=O(1+\log B_i)$. To decide which
merges to keep, clear the denominator of $\varphi=3/8$.
By the recurrence in Appendix~\ref{app:prices}, the resulting
shortfall at a merge is at most $3U$ times the number of
merges in its subtree. Each credit enters the recurrence
at just one merge.
\item For the expansion at level $i$, we scale temporary
copies by $B_i$, so $W_i$ and $W_i+16\varepsilon_i$ have
registers $(B_i-64)U$ and $(B_i-48)U$. The two paths
between the boundary vertices of a cell require only the additional fixed multiplier
clearing the denominator of $r/2$. Each load is the sum of polynomially
many scaled weights. In Theorem~\ref{gc:or:variation}
at threshold $T$, we compare sums of consecutive differences
with $\rho T$ for fixed rational $\rho$. Storing the first
live endpoints of the groups uses these same sums.
In a projection, the two
endpoint additions and the subtraction at their lowest
common ancestor contribute total absolute weight at most
four times the input weight, even before cancellation.
The last reduction uses the integer instance at its input
scale.
\end{itemize}
The child receives weights at the original trial scale.
Consequently, only a bounded number of these multipliers
enter any one product, regardless of the number of levels.
The choices of witnesses for a given set and the comparisons
of extension costs in Lemma~\ref{gc:lift} occur only in the
proof.

\paragraph{Flows and signed differences.}
Each flow test at the last level starts with the original
aggregates scaled by $B_t$. Augmentation subtracts from one
direction exactly what it adds to the reverse. Both residuals
stay nonnegative and their sum is twice the scaled undirected
capacity. The total scaled capacity bounds the flow value.
The same argument applies to the tests on small inputs with
a fixed multiplier.

In a sweep on a graph of total weight $A$, each edge
contributes to at most two degrees and gives at most one
term of coefficient $-2$ in~\eqref{ch:prefix}. Even during the updates,
$\sum_t |b_t|\le 4A$. Each block or group sum obeys this same
bound. The same reasoning applies to the augmented graphs in
the local sweeps. The final sweeps of Lemma~\ref{lead:reader}
have $A=W$, and recovering the order of the branches requires
only indices and tests for positive edge weight.

\paragraph{The prescribed tree.}
Let $F$ be the prescribed tree and $L\in(0,W]$ its least
fundamental cut weight. For Theorem~\ref{ft:display}, set
$U=2L$. When reducing large loads, we cap each graph edge at
$123U$ and split it by subtraction into at most $123$ pieces
of weight at most $U$ each. For sums of these pieces, store
a signed integer multiple of $U$ and a remainder in $[0,U)$. Adding
or subtracting remainders needs at most one carry or borrow.
There are at most $123m$ pieces after pooling by pair,
so the integer parts are $O(1+m)$ in magnitude. Processing
individual records instead gives bounds $123M$ and $O(1+M)$.
In either case the endpoint additions and subtractions at
lowest common ancestors have total absolute value at most
$4W$ in one pass. The tests for bounded loads in
Lemma~\ref{ft:traffic} use only a fixed dyadic parameter,
so fixed multipliers clear the denominators. The same
bounds apply to the forests in Section~\ref{gc:forest}
with their trial unit and the active graph in place of
the input graph.

To minimize over 2-respecting cuts, we compare the number
of crossings of $F$ and then the integer weight. In an
intersection of retained families indexed by $J$, each
expanded order contributes at most $n$ cycle edges and
$n-1$ path edges within blocks. Thus each of the added
counts is at most $n|J|$. The sweep bound applies separately
to each coordinate.

Each 2-respecting cut is determined by one or two tree edges.
Each global minimum cut is determined by two gaps in the
common order of Lemma~\ref{lead:reader}. Thus each family has $O(n^2)$
distinct cuts. The products of arc lengths, path sums,
intersection counts and inclusion--exclusion sums over a
constant number of families have magnitude at most a fixed
multiple of $n^d$ for an absolute constant $d$.
In particular, the separation indices need only
$O(\log n)$-bit integers. Together with the bounds on the
units and the temporary multipliers, this proves
Lemma~\ref{wd:lem:width}.

\appendixentry{wd:integer}{Integer operations}
\paragraph*{\entrynumber Integer operations (Section~\ref{wd:section}).}
With $d=\lceil(\log_2 S)/4\rceil$ bits per digit, we can
tabulate digit products and highest set bits in
$O(2^{2d})=O(S^{1/2})$ time and space. Fill each row of
the product table by repeated addition. For a digit greater
than one, shifting it one bit to the right reduces the index
of its highest set bit by one. This gives the second table
in increasing order, starting at one. A nonnegative integer
below a fixed power of $S$ has a bounded number of these
digits. Multiplication therefore takes a bounded number of
digit products, shifts and additions with carries.

The product table for the separation index can be smaller.
Queries use only path sums and port indices, with counts
and products bounded by $n^{O(1)}$. Using $n$ in place of
$S$ gives a table of $O(\sqrt n)$ entries. Thus the index
occupies $O(n)$ words and answers a query in constant time
even if one weight occupies more than $n$ words.

\paragraph{Division with remainder.}\label{wd:shortdiv}
Locating a field in packed words requires dividing its bit
offset by $w$. The quotient identifies the word and the
remainder the position within it. For polynomially bounded
integers, we can compute both in constant time after
preprocessing, using a reciprocal accurate enough that one
correction suffices.

For a positive divisor $z$, find its bit length $\ell$
from the highest nonzero digit and the leading-bit table.
Write $v=z/2^\ell\in[1/2,1)$. With the digit width $d$
above take $j=\lceil 2^d v\rceil$ and tabulate
$y=2^{-d}\lfloor 2^{2d}/j\rfloor$ for all these $j$. The
table costs $O(2^d d)$ by long division. Since
$v\le j/2^d<v+2^{-d}$ and $y$ rounds $2^d/j$ down within
$2^{-d}$, we have $0\le1-vy\le 3\cdot 2^{-d}$. Each exact
dyadic step $y\gets y(2-vy)$ squares this error. Fix $c>0$
and suppose $0\le x<S^c$. Since $2^{-d}\le S^{-1/4}$, a constant
number of steps gives $1-vy<S^{-c}$ for sufficiently large $S$.
Each step at most doubles the previous bit length and adds
$O(\log S)$ bits, so all intermediate lengths are $O(\log S)$.
Now
\[
            0\le x/z-xy/2^\ell=(x/z)(1-vy)<1 .
\]
Thus $a=\lfloor xy/2^\ell\rfloor$ is the desired quotient
or one less. If $x-az\ge z$, increment $a$. The remainder
is $x-az$ with the corrected $a$. For a negative dividend,
we round the quotient down. Write its absolute value as
$az+b$ with $0\le b<z$. Return $(-a,0)$ for $b=0$ and
$(-a-1,z-b)$ otherwise. For bounded $S$, use direct computation.

\appendixentry{app:prices}{Representing prices by integers}
\paragraph*{\entrynumber Representing prices by integers (Section~\ref{prices:impl}).}
In Theorem~\ref{gc:forestlemma} put $b=6\log_2 B$ and
$N=\nu+p$. In the trial at level $i$ these parameters are
$B=B_i$, $\nu=\nu_i$ and $p=|E(A_i)|$, counting parallel
records separately. We use integer keys for the selection
costs, which include the base prices and reserves. Once
we have the merge trees, the tests for keeping a merge
use the credits and the unit register alone.

Every price is a power of $R=101/100$ with integer exponent
between $0$ and $4640b$. With the common denominator
$100^{4640b}$, the numerators are
\[
             101^j100^{4640b-j},\qquad 0\le j\le4640b .
\]
Each takes $O(b)$ bits. Repeated multiplication by the
fixed integers $100$ and $101$ computes the list in $O(b^2)$
additions. This is $O(N)$ since $2^b\le\nu$.

For a bin $z$, each traversal in its span contributes twice
the numerator of the corresponding base price to the scaled
reserve. Each tree edge occurs at most twice in the walk.
A selection cost thus sums $O(N)$ numerators and uses
$O(b+\log(2+N))=O(\log(2+N))$ bits. Multiplying the costs
by the common denominator preserves the Kruskal order,
with edge indices breaking ties.

The credits use the actual record weights. At a merge $u$
with children $v,w$, let $C_u$ be the sum of the weights of
the records credited at $u$, in the original units.
With unit register $U$ and $\varphi=3/8$,
store the shortfalls of Lemma~\ref{gc:fr:prune} in registers
$\Delta_u=8U D_u$, initially zero at leaves, with
\[
       \Delta_u=\max\{0,3U-8C_u+\Delta_v+\Delta_w\}.
\]
Thus the algorithm needs only additions, subtractions and
comparisons on these registers. The products $w_i t_i$ of
credits and costs occur only in the proof.

For the list of $h_0=16bY$ forests with $Y=1024D^{21}$,
a counter below $290h_0$ can grow by at most $Y$ before
we test again whether to freeze the record. Thus
$z_e\le290h_0+Y$ for each record. These counters fit in
$O(\log(2+N))$ bits. Since $Y$ is a power of two, a shift
gives $\lfloor z_e/Y\rfloor$. The
fractional powers used in the potential are never evaluated.
Finding $\psi_g$ costs $O(1+\log D)$ comparisons of multiples
of weights, each formed by $O(1+\log D)$ doublings and
additions. The forest construction uses $O(N(1+b)^{O(1)})$
time and space at this level, summing to $O_g(P)$ by
Lemma~\ref{gc:oldlinks} and~\eqref{gc:growth}.

\section*{AI Disclosure}
The author used GPT~6.3~Astra, GPT~6.2~Astra and GPT~6~Astra
(OpenAI) through ChatGPT and Codex in developing the algorithms
and proofs, checking arguments and revising the exposition
throughout this paper. Claude Opus~5.6 and Claude Fable~5.2
(Anthropic) helped review earlier drafts. The author takes
responsibility for the results, proofs and references.
In future versions, the author will continue to refine the
exposition to make the main ideas and proofs easier to follow.

\end{document}